\documentclass[10pt,a4paper,twoside]{article} 
\usepackage[latin2]{inputenc} 
\usepackage{bm}
\usepackage{epsfig}
\usepackage{rotate}
\usepackage{amsmath}
\usepackage[lflt]{floatflt}
\usepackage{verbatim}
\usepackage{fancyhdr} 
\usepackage[T1]{fontenc}
\usepackage{graphics}  
\usepackage{graphicx}
\usepackage{mwe}
\usepackage{lmodern}
\usepackage{tocloft}

\usepackage{makecell} 

\usepackage{amsmath,amssymb,amsfonts}

\usepackage{epsfig}
\usepackage{amsmath}
\usepackage{graphicx,psfrag}
\usepackage{dcolumn}
\usepackage{bm}
\usepackage{slashed}
\usepackage{epstopdf}
\usepackage[makeroom]{cancel}

\newcommand{\plainsection}[1] {\section{#1} \thispagestyle{plain}}

\newcommand{\beq}{\begin{equation}}
\newcommand{\eeq}{\end{equation}}
\newcommand{\bea}{\begin{eqnarray}}
\newcommand{\eea}{\end{eqnarray}}
\newcommand{\hf} {\frac{1}{2}}

\newcommand{\nn}{\nonumber\\}

\newcommand\eqn[1]     {Eq.\,(\ref{#1})}

\newcommand\fig[1]     {Fig.\,{\ref{#1}}}

\newcommand\tab[1]     {Table~\ref{#1}}

\def\Tr{{\rm Tr}}

\def\eq#1{(\ref{#1})}
\def\s0#1#2{\mbox{\small{$ \frac{#1}{#2} $}}}
\def\0#1#2{\frac{#1}{#2}}
\def\Eq#1{Eq.~(\ref{#1})}

\def\mb#1{{\vec{#1}}} 
\def\cd#1{{\cal D}[#1]}

\def\tu{{\tilde u}}

\def\ord#1{{\cal O}(#1)}
\def\mb#1{{\mathbf{#1}}}
\def\mr#1{{\mathrm{#1}}}

\begin{document}

\begin{titlepage}
	\begin{center}
		{\Large Lecture Note}\\
		\vspace*{3cm}
		{\huge \bf Functional Renormalization Group Study \\ of Sine-Gordon Type Models}\\		
		\vspace*{3.5cm}
		{\Large  Istv\'an N\'andori}\\
		\vspace*{5cm}
			
	\end{center}
\end{titlepage}

\newpage

\title{Non-perturbative renormalization \\ of sine-Gordon type models}

\author{I. N\'andori}
\date{} 

\thispagestyle{empty}

\begin{abstract} 
The goal of this lecture note is to give a presentation of some key issues regarding the non-perturbative renormalization of periodic 
quantum field theories, i.e., sine-Gordon models in the framework of the functional renormalization group (FRG) method. Sine-Gordon 
type Lagrangians consist of scalar fields similarly to the simplest and well-studied scalar theory, the $\varphi^{2n}$ model, however, 
they have an additional symmetry to the reflection one, i.e., the periodicity which makes their phase structure even more complex with 
a wider range of applicability. Thus, sine-Gordon models represent an excellent playground to discuss the subtleties of the FRG 
method which is one of the aims of this lecture note. The first part of the lecture note is devoted to applications of sine-Gordon models to Higgs, 
inflaton, branon and axion physics, topological phase transitions, superconductivity, superfluidity, bosonisation, spin-models, topological 
defects and conformal field theory. The second part stands for the introduction of the FRG method where the relation between the 
Wetterich, the Wegner-Houghton and the Polchinski equations is discussed and after that the FRG method is applied for sine-Gordon models.
\end{abstract}


\newpage

\tableofcontents

\newpage

%
%

\plainsection{Introduction, Motivation, Aims}
\label{sec_intro}

\subsection{Motivation}
Quantum Field Theory (QFT) is a natural choice to describe the physics of elementary particles. In QFT the construction of
models is based on symmetry considerations. However, the requirement of quantisation and relativistic description leads
to energy (or length) scale-dependent parameters. In order to obtain the low-energy effective theory of a particular QFT one 
has to take into account that scale-dependence which requires renormalization. Therefore, at the heart of every quantum 
field theory, there is the need for renormalization.

In the framework of the well-known perturbative renormalization procedure, the interaction Lagrangians are decomposed in 
a Taylor series in the fields which generates the vertices of the theory. Keeping only a finite number of terms each interaction 
vertex can be treated independently. However, there are theories which cannot be considered in this traditional way since the 
symmetries of the Lagrangian impose the requirement of taking infinitely many interaction vertices into account and any 
truncation of these infinite series would lead to an unacceptable violation of essential symmetries of the model. Sine-Gordon 
type scalar quantum field theories contain a periodic self-interaction thus belong to these problematic models where the 
Lagrangian of the sine-Gordon model reads as 
\bea
\label{periodic}
{\cal{L}} = \frac{1}{2} (\partial_\mu \varphi)^2 + u \cos(\beta \varphi)
\eea
where the Fourier amplitude $u$ and the frequency $\beta$ are the parameters of the model. Both the sine-Gordon 
theory and its generalizations have important physical realizations. 
\begin{itemize}
\item For example, the {\em sine-Gordon} model has been used to describe the vortex dynamics and the topological phase 
transitions of superfluid films, it is equivalent to the Coulomb-gas in arbitrary dimensions which is a neutral gas of interacting 
point-like charges with Coulomb interaction, in $d=2$ dimensions it is equivalent to the XY classical spin model and to the 
fermionic Thirring-model (via bosonisation). The sine-Gordon model has been received application in Higgs, inflaton, branon 
and axion physics and it is a paradigmatic example of Integrable and Conformal Field Theory thus its conformal properties 
such as the c-function have been studied in detail.
\item One possible extension is the {\em massive sine-Gordon} model which contains an explicit mass term in addition to 
the periodic self-interaction and it has been used to describe the vortex dynamics of superconducting films and in Higgs, 
inflaton and branon physics. It is equivalent to the Yukawa-gas, to the XY spin model with external field and to the 
two-dimensional Quantum Electrodynamics (QED$_2$). 
\item Another example is the {\em layered sine-Gordon} model, i.e., system of coupled periodic scalar quantum 
field theories, which has been used to describe the vortex dynamics of magnetically coupled superconducting films, it is 
equivalent to the layered vortex-gas, to a layered XY spin model where the coupling between the layers mediated by the 
external field, finally it is the bosonic counterpart of the multi-flavor QED$_2$ and with a different coupling of the layers, 
to the multi-color two-dimensional Quantum Chromodynamics (QCD$_2$). 
\item The analytic continuation of the original periodic Lagrangian to imaginary frequencies $\beta \to i\beta$ which is called 
the {\em sinh-Gordon} theory is another paradigmatic model of Conformal Field Theory similarly to the interpolating models 
between the sine- and sinh-Gordon models, i.e., the so called {\em shine-Gordon} and {\em sn-Gordon} Lagrangians. 
\end{itemize}
Therefore, sine-Gordon models are of relevance for both statistical physics, quantum field theory, conformal field theory,  
high energy physics and cosmology but they are perturbatively non-renormalizable if their Taylor series is truncated 
(however, I show that in two-dimensions all terms of the Taylor expansion can be summed up). 

The general goal of this lecture note is to present the non-perturbative renormalization of sine-Gordon type theories in the 
framework of the Functional Renormalization Group (FRG). The history of FRG approach runs back over decades rooted
from Kenneth G. Wilson and Leo P. Kadanoff. Starting from the Wegner-Houghton RG equation published in 1973, which is 
based on the Wilson-Kadanoff blocking, through the Polchinski RG equation formulated in 1984, one arrives at the modern 
form of FRG which is usually called the Wetterich equation,
\beq
\label{frg_wetterich}
k \partial_k \Gamma_k [\varphi] = \hf \mathrm{Tr}  
\left[\frac{k \partial_k R_k }{\Gamma^{(2)}_k [\varphi] + R_k} \right],
\eeq 
where $\Gamma_k [\varphi] = \int \mr{d^d x} \, {\cal L}_k[\varphi]$ is the effective action depending on the running scale $k$, 
$\Gamma^{(2)}_k [\varphi]$ denotes its second functional derivative and the trace Tr stands for an integration over all the 
degrees of freedom of the field $\varphi$, while $R_{k}$ is a regulator function, the choice of which is arbitrary within certain limits. 
When the running scale goes to zero $k\to 0$ the scale-dependent effective action $\Gamma_{k=0}[\varphi]$ is the exact effective 
action of the intended quantum field theory. 

By inserting \eq{periodic} into \eq{frg_wetterich} one can perform the non-perturbative renormalization of the sine-Gordon 
scalar model which is the aim of this lecture note where details of the FRG study of SG models are given explicitly which, 
I hope, helps the reader to understand the findings more easily.

\subsection{Aims}
Let me summarise the research goals, aims of this lecture note which are centered around the FRG method and its application
to sine-Gordon (SG) type models. 

\begin{enumerate}
\item {\bf The application of the FRG method for sine-Gordon models}

Symmetries and dimensionality can be used to determine the phase structure. SG type models are periodic, thus, one 
has to use a method which retains their essential symmetry, i.e. the periodicity. The FRG method is suitable to perform the 
renormalization non-perturbatively without violating the periodicity which motivates the use of the FRG method for SG type 
models. 

It is known that the SG model, which contains a periodic self-interaction, undergoes an infinite-order (topological) phase 
transition in $d=2$ dimension if the frequency of the model is chosen as a critical value $\beta^2_c = 8\pi$. However, 
the complete mapping of the phase structure, the examination of the model in higher dimensions, the renormalization and 
the phase structure of theories obtained by different generalizations of the SG model need to be understood which is
given in this lecture note.

Thus, one of the most important goals here is to develop and apply a method suitable for the RG study of SG 
models in the framework of the FRG approach \cite{sg1,wh_z,polch_rg_sg}. This procedure allows to obtain the critical 
frequency $\beta^2_c = 8\pi$ of the 2D-SG model  \cite{sg1} and to study whether it depends on the choice of the 
regulator function or the approximations used \cite{sg2,sg3}. It provides us the complete mapping of the phases of the 
massless, massive, layered (coupled) SG models \cite{ layered_sg_frg_1,layered_sg_frg_2,layered_sg_frg_4} in different 
dimensions and the generalization for imaginary (sinh-Gordon) and complex (shine-Gordon) frequencies and the discussion 
on the elliptic deformation, i.e., the sn-Gordon model.

\item {\bf  Sine-Gordon models in low-dimensions}

The use of bosonization transformations is an important tool for the study of fermion and gauge fields in low dimensions. 
These allow us to rewrite the action of a model containing fermion and gauge fields onto a scalar theory of bosons. Such 
low-dimensional models play an important role in Integrable and Conformal field theory. For example, the bosonic forms 
of the fermionic Thirring model, the single and multi-flavor QED$_2$ and the multiflavor QCD$_2$ are SG-like theories. 
Various results have already been obtained for these models, including the mapping out their phase structure and the 
study of conformal properties of their SG counterparts. However, a systematic RG study of the corresponding SG 
theories is an open question which is given in this lecture note.

In addition SG models receive application in the vortex dynamics of superconductors with high transition temperatures 
which are mostly layered, so the resulting superconducting condensate shows a strong anisotropy. Such a layered 
arrangement can be formed not only due to the crystal structure, but also from artificially layered superconducting 
films separated by insulating layers where the elementary excitations with the lowest energy are superconducting 
eddy currents, which have magnetic moment, i.e., vortices and antivortices. It is known that SG models, like the 
pure SG and the massive SG theories can be used to map out the vortex dynamics of superfluid and superconducting 
films. Their generating functional can be rewritten into the partition function of the two-dimensional Coulomb and 
Yukawa gases and can be mapped onto two-dimensional XY spin models, too. However, it is interesting quetsion
to ask which SG model should be used to study the vortex dynamics of a system with superconducting layers. 
Will there be a difference if we assume a magnetic or Josephson coupling between the layers? How does the phase 
transition temperature depend on the number of layers? 

Thus, one of the aims of this lecture note is to investigate the low-energy behavior of the two-dimensional SG models 
obtained by bosonization by using the FRG method and to study how their phase structure depends on the number 
of flavors and colors \cite{msg_lpa_2}. In addition, the FRG method provides us a framework to consider the conformal 
properties such as the c-function and central charges of these SG-type models \cite{c_func_npb,sng_shg_criticality}. 
Another goal here is to examine the phase structure of layered superconducting systems in the framework of the FRG 
method \cite{ layered_sg_frg_3,layered_josephson_supercond,layered_megnetic_supercond} and to study the 
dependence of the critical temperature on the number of layers and to compare the coupled SG models 
which are the bosonised version of multiflavor QED$_2$ and multicolor QCD$_2$ to the layered SG models used 
for the vortex dynamics of high transition temperature superconductors and to investigate the phase structure 
of the corresponding XY spin models \cite{amplitude_fluct, prl_coupled_xy} too.

\item {\bf Sine-Gordon models in higher dimensions}

SG type scalar field theories are known to play an important role in low dimensions. One might expect 
no room for any physical application for SG models in $d>2$ dimensions, however, scalar fields naturally 
appear in various cases which opens the door for possible applications of SG type models in $d=4$ 
dimensions, too. The four most natural situations among these are the followings (i) the physics of large 
extra dimensions with an SG type Randall-Sundrum warp factor which results in an SG type effective 
Branon action, (ii) SG type inflationary potentials, (iii) mass generation by SG type Higgs potentials, 
(iv) the axion potential which naturally appears as a periodic function. 

The main concepts of these cases are the followings. In inflationary cosmology the so called natural inflation 
i.e., a periodic potential has already been used as a competing inflationary model and one can generalise
this idea by using the massive SG model which contains an explicit mass term in addition to the periodic one
thus it can also be used as a possible extension of the standard model Higgs potential. In the framework of 
models of large extra dimensions, in particular in the so-called Brane World Scenario, the usual choice for the 
Randall-Sundrum warp factor are the absolute value and the quadratic functions which can be replaced by 
the SG or massive SG models which result in SG type effective Branon actions. Finally, one has to mention 
the periodic axion potential which was proposed to retain the CP conserving nature of QCD where gauge 
symmetry and renormalizability allow the inclusion of CP violating terms but experimental data do not favour 
such an extension.

The same SG type model can be used in the above examples and each of these can be associated to a particular 
energy (or length) scale such as (i) the transplanckian physics of the early Universe (ii) the cosmic inflation at the 
GUT scale, (iii) the Higgs physics at the Electroweak scale. Thus, it is a natural question whether the RG running 
\cite{sg4,d_dim_cg_sg} can be used to connect these energy scales which is considered in this lecture note in the 
framework of the FRG method after discussing the applications of the massive SG model in Branon, Inflaton and 
Higgs physics \cite{d_dim_cg_sg,sg_higgs_inflation,rg_inflation,nondiff}.

\item {\bf Methodical issues of the FRG approach}

The functional RG method is suitable to perform renormalization non-perturbatively, however, the use of 
approximations cannot be avoided which has important consequences. For example, physical quantities 
(such as critical exponents) obtained by approximated FRG equations could become regulator-dependent, 
i.e, they depend on the choice of the so-called regulator function. In addition, the usual (standard) perturbative 
RG equations are derived with a particular choice of the renormalization scheme, thus, $\beta$-functions (with 
higher loop coefficients) are scheme-dependent, so the scheme-dependence of the perturbative RG approach 
is expected to be connected to the regulator-dependence of the FRG method. Thus, it is unavoidable to study 
the regulator-dependence of the FRG method.

Indeed in order to make the FRG method predictive, the optimization of the regulator-dependence is required. 
A rather general optimization procedure (the Litim--Pawlowski method) leads to the Litim regulator which gives 
the closest theoretical propositions to the experimental results, at least in the lowest order of the gradient 
expansion, however, it is not a smooth function, so it cannot be used at higher orders. Another commonly 
used optimization is the Principle of Minimum Sensitivity (PMS), where the optimal parameters of a given 
regulator are chosen such as to make physical quantities as insensitive as possible to any conceivable 
changes of the parameters entering the regulator. It can be applied at any order of the gradient expansion, 
however, one cannot compare different regulators in this way.

The aims in this lecture note are to study the regulator dependence by using known results on critical value of the 
single flavour QED$_2$ \cite{msg_beyond_lpa} and to introduce the so called Compactly Supported Smooth (CSS) 
regulator \cite{css} which solves the problem of differentiability (in case of the Litim--Pawlowski optimization) and the 
comparability (in case of the PMS method)\cite{css_msg_ising}. In addition, to discuss new optimisation strategies 
based on SG type models \cite{opt_d1_ssb} by using the appearance of Spontaneous Symmetry Breaking for cases 
where it is not allowed but the truncated FRG equation signals it \cite{trunc_frg_ssb}. To investigate the FRG treatment 
of the field independent term \cite{subtractions} which is used in the RG evolution of the cosmological constant. 
Finally, to find connections between perturbative and non-perturbative renormalization group equations, with a 
particular emphasis on the sine-Gordon model in $d=2$ dimensions \cite{perturb_nonperturb}.

\end{enumerate}

\newpage

\plainsection{The classical and the quantum sine-Gordon model}

\subsection{The classical sine-Gordon model}
Classical field theory can be used to describe the mechanics of continuous systems. In this section, the classical 
sine-Gordon scalar field theory is introduced by taking the continuous limit of a discrete model, i.e., torsional harmonic 
oscillators that can oscillate with a rotational motion around the axis of the torsion spring, clockwise and counterclockwise.
This system contains a chain of massless rigid rods (pendulums) spaced a distance $a$ apart and connected by an 
infinitely long horizontal torsion spring wire. The displacement of each pendulum rod is perpendicular to the axis 
of the wire. At the end of each pendulum rod with a uniform length $l$ one finds point like particles with equal mass $m$ 
which feel gravitational force towards the Earth. The kinetic and potential energies of such classical and discrete system 
with coupled pendulum rods read as \cite{perturb_nonperturb}
\bea
T = \sum_{n} \frac{1}{2} \Theta \, {\dot \varphi}_n^2, \hskip 1.0cm
V = \sum_{n} \frac{1}{2} \kappa (\varphi_{n+1}-\varphi_{n})^2 +\sum_{n} mgl(1-\cos \varphi_{n}),
\eea
with $\Theta = m l^2$ where $\varphi$ is the angle of the twist from its equilibrium position ($\dot{\varphi}$ is its time
derivative) and $\kappa$ denotes the torsion coefficient. Let me note,  $\varphi$ is not a compact variable, thus, its value is 
not restricted into the regime $[-\pi,\pi]$ but can be arbitrary. The Lagrangian of the system $L = T - V$ is the following,
\cite{perturb_nonperturb}
\begin{align}
L &= \sum_{n} \left[\frac{1}{2}\Theta \dot \varphi_n^2 - \frac{1}{2} \kappa (\varphi_{n+1} - \varphi_{n})^2 - mgl(1-\cos \varphi_{n})\right]
\nn &= \sum_{n} a \left[ \frac{1}{2}\frac{\Theta}{a} \dot{\varphi}_{n}^2 -\frac{1}{2}\kappa  a \left (\frac{\varphi_{n+1} - \varphi_{n}}{a}\right )^2\
-\frac{m}{a}gl(1- \cos \varphi_{n}) \right].
\end{align}
By introducing the mass-density $\mu = m/a$ and $\kappa' = \kappa a$ (using the fact that $\kappa$ depends inversely 
on the length $a$, so, $\kappa'$ is independent of $a$), one can take the continuous limit, i.e., $a\to 0$ which results in the 
Lagrangian  \cite{perturb_nonperturb}
\bea
L = \int dx  \left [\frac{1}{2}(\mu l^2) \left (\frac{\partial \varphi}{\partial t} \right)^2 - \frac{1}{2}  \kappa'  \left(\frac{\partial\varphi}{\partial x} 
\right)^2 -\mu gl(1-\cos \varphi)\right],
\eea
from which one can obtain the equation of motion, i.e., the Euler-Lagrangian equation which is a wave equation with the propagation 
velocity $v=\sqrt{\kappa'/(\mu l^2)}$. This Lagrangian can be easily extended to higher (spacial) dimensional cases and by introducing 
the variables $x_0 = v t$, $x_1 =x$, $x_2=y$ and $x_3 = z, ...$, and rescaling the Lagrangian density (${\cal L} \to {\cal L}/{\kappa'} $) which 
can be written as
\bea
{\cal L} =  \frac{1}{2} \left (\frac{\partial \varphi}{\partial x_0} \right)^2 - \sum_{j=1}^{d-1} \frac{1}{2} \left(\frac{\partial\varphi}{\partial x_j} 
\right)^2 - u (1-\cos \varphi),
\hskip 0.5cm
S[\varphi] = \int d^{d} x {\cal L},
\hskip 0.5cm
d^{d} x = dx_0 dx_1 ... dx_{d-1}
\eea
with the action $S[\varphi]$ where, for the sake of simplicity, $u$ denotes the prefactor of the periodic term, i.e., the Fourier amplitude. 
The covariant form of the above Lagrangian density can be taken by assuming that the propagation velocity in the wave equation is the 
speed of light, i.e., $v=c$. Thus, the corresponding relativistic (but not quantised) field theory and its equation of motion in $d=1+1$ 
dimensions reads
\bea
\label{SG}
{\cal{L}_{\mr{SG}}} = \frac{1}{2}  \, (\partial_{\mu} \varphi)(\partial^{\mu} \varphi) - u \, (1-\cos \varphi), 
\hskip 1cm
\partial_{x_0}^2 \varphi - \partial_{x_1}^2 \varphi + u \sin(\varphi) = 0,
\eea
which is the celebrated sine-Gordon model \cite{sg_coleman} and sine-Gordon equation where the field can be redefined by a rescaling 
in order to introduce the frequency $\beta$, 
\bea
\label{SG_rescaled_new}
{\cal{L}_{\mr{SG}}} = \frac{1}{2} \, (\partial_{\mu} \varphi)(\partial^{\mu} \varphi) - \frac{u}{\beta^2} \, (1-\cos (\beta \varphi)).
\eea
The "name" of the former is related to the well-known Klein-Gordon model (free massive field theory), 
\bea
\label{KG}
{\cal{L}_{\mr{KG}}} = \frac{1}{2}  \, (\partial_{\mu} \varphi)(\partial^{\mu} \varphi) - \frac{M^2}{2} \varphi^2
\eea
and it is a field theoretical integrable model. The sine-Gordon model was know since the beginning of the previous century 
and was investigated in great detail. It is a non-linear wave-equation with a feature of having soliton and multisoliton solutions. 
The general solution of the sine-Gordon equation \eq{SG} can be obtained through the solution of the corresponding equation for the 
static case, $\varphi \equiv \varphi(x_1)$  by applying a Lorentz boost, $x_1 \to (x_1 -v x_0/c)/\sqrt{1-v^2/c^2}$, \cite{mondaini}. 
The 1-soliton (static) solution of \eq{SG} reads as, see for example \cite{pitchman_thesis}
\bea
\label{soliton}
\varphi_{\mr{soliton}} = 4 \arctan{\left(e^{\pm \sqrt{u} (x_1-x_c)}\right)}, 
\eea
which is considered as a particle (excited state) localised at the point $x_c$ which represents a stable configuration 
with a well defined energy. Since solitons are the solutions of non-linear wave equations, the superposition principle does not hold for 
them. The 1-soliton solution with a positive (negative) sign in the exponent called a {\em kink} ({\em antikink}) with the asymptotic 
conditions $\partial_{x_0} \varphi(x_0,\pm \infty) = 0$ and $\varphi(x_0, \pm \infty)= 0$(mod $2\pi$).
Thus, the vacuum states, related to these asymptotic cases are constant solutions with zero energy. In the kink configuration the field 
approaches these different asymptotic values in opposite directions in space, i.e., the kinks (antikinks) represent twists in the field
variable which take the system from one asymptotic case $\varphi = 0$ to another $\varphi = 2 N \pi$ and the difference is $2 N \pi$, 
characterized by the integer $N$, called the kink number. 
The stability of the kinks is the consequence of the topology. There is a conservation law which corresponds to the stability of the 
kinks and the corresponding topological current $j^\mu$ ($\mu=0,1$):   
\bea
\label{top-current}
j^\mu ={1\over2\pi}\epsilon^{\mu \nu}\partial_\nu\varphi(x_0,x_1)
\eea
(where  $\epsilon_{\mu \nu}$ is antisymmetric, with $\epsilon_{0 1}=-\epsilon_{1 0}=1$ and $\epsilon_{0 0} = \epsilon_{1 1} = 0$ ) 
is conserved in the semi-classical expansion: $\partial_{\mu}j^{\mu}=0$. The conserved charge $Q$ is equal to the kink number $N$:
\bea
\label{kink1}
Q=\int_{-\infty}^{\infty} {\mathrm d} x_1 \,\, j^0 = {1\over2\pi} 
\int_{-\infty}^{\infty} {\mathrm d} x_1 \,\, {\partial\varphi\over\partial x_1}
={1\over2\pi} \, [\varphi(x_0,\infty)-\varphi(x_0,-\infty)] = N.
\eea
This conservation law can be violated in quantum theory, and the topological current can become anomalous.

\subsection{The quantum sine-Gordon model}
The quantisation and the study of properties of the quantised sine-Gordon model are the main goals of the present 
lecture note, thus, in this section I give a brief introduction to QFT with a special attention paid on the sine-Gordon
scalar field theory. 
The quantisation of a classical field theoric model, such as the previously introduced sine-Gordon or 
Klein-Gordon scalar theories can be done in the traditional way in two steps: (i) the field $\varphi$ and the canonically 
conjugated momenta $\pi = \partial {\cal L}/\partial \dot{\varphi}$ are considered operators over the Fock space, 
(ii) between them the following commutation relations are assumed,
\bea
[\hat\varphi(x_0,x),\hat\pi(x_0,x')] = i \hbar \delta(x-x'), \hskip 1cm
[\hat\varphi(x_0,x),\hat\varphi(x_0,x')] = [\hat\pi(x_0,x),\hat\pi(x_0,x')] = 0,
\eea
where $x$ denotes the set of all spacial coordinates and $\hbar = h/2\pi$ is the reduced Planck-constant.
This is, however, not the most convenient way of obtaining the
quantised field theory, at least, it is not suitable for calculating a cross section which is one of the key issue in high 
energy physics. Instead, I use the more reliable path-integral (Feynman or functional integral) formalism which is 
the standard choice in particle physics. It requires the introduction of the Euclidean spacetime metric,
\bea
\label{euclidean}
x_0 = i (x_E)_0, \hskip 0.3cm  d^d x = i \, d^d x_E,  \hskip 0.3cm 
x_\mu x^\mu = - (x_E)^2_0 - \sum_{j=1}^{d-1} (x_E)^2_j, \hskip 0.3cm 
\partial_\mu \partial^\mu  = - \partial^2_{(x_E)_0} - \sum_{j=1}^{d-1} \partial^2_{(x_E)_j}
\eea
which assures the convergence of the path-integral used in the definition of the (Euclidean) partition function
\bea
\label{partition}
Z_E[J] = {\cal N} \int {\cal D} \varphi \exp{\left[-\frac{1}{\hbar} \int d^d x_E \left({\cal L}_E + \hbar J \varphi \right) \right]} 
\eea
where $J$ is the source term, ${\cal N}$ is an appropriately chosen normalization ($Z_E[J=0]=1$). 
The letter $E$ denotes quantities which are calculated in the Euclidean metric, however, in the following 
I do not indicate it explicitly and this convention has been used along the lecture note. From Eq.~\eq{partition} 
one can obtain observable quantities, but the presentation of the details of the path-integral method is not the aim 
of this lecture note, so, I just briefly summarise its main properties. For example, the path-integral in \eq{partition} 
can be evaluated if the Lagrangian density contains only quadratic terms of the field and its derivatives which is the 
case for the Klein-Gordon model \eq{KG} where the result reads as
\bea
Z_{\mr{KG}}[J] = \exp\left[\frac{\hbar}{2} \int  d^d x \, d^d y \, J(x) \Delta(x-y) J(y) \right]
\eea
where $\Delta(x-y)$ is the solution of the differential equation $(-\partial_\mu \partial^\mu + M^2) \Delta(x) = \delta^4(x)$ and 
called as the scalar propagator (Green's function) which has a simple form in momentum space, $\Delta(k) = 1/(k^2 + M^2)$. 
Let me now calculate the partition function of the $\varphi^4$ scalar theory (continuous Ising model) which contains 
a quartic self-interaction term in addition to the Klein-Gordon Lagrangian
\bea
\label{ising_phi4_L}
{\cal{L}_{\mr{\varphi^4}}} = {\cal{L}_{\mr{KG}}} + {\cal{L}_{\mr{int}}}, \hskip 1cm
{\cal{L}_{\mr{int}}} = - \frac{g_4}{4!} \varphi^4.
\eea
Using the following expression
\bea
-\frac{\delta Z_{\mr{KG}}[J]}{\delta J(x)} = {\cal N} \int {\cal D} \varphi \, \, \varphi(x) \, \, 
\exp{\left[-\frac{1}{\hbar} \int d^d x \left({\cal L}_{\mr{KG}} + \hbar J \varphi \right) \right]}.
\eea
the partition function of the $\varphi^4$ theory is written as
\bea
Z_{\mr{\varphi^4}}[J] &=& {\cal N} \int {\cal D} \varphi \exp{\left[-\frac{1}{\hbar} \int d^d x {\cal L}_{\mr{int}}\left(\varphi\right)\right]}
\exp{\left[-\frac{1}{\hbar} \int d^d x \left({\cal L}_{\mr{KG}} + \hbar J \varphi \right) \right]} \nn
&=& {\cal N} \exp{\left[- \frac{1}{\hbar} \int d^d z {\cal L}_{\mr{int}}\left(\frac{\delta}{\delta J(z)}\right)\right]} Z_{\mr{KG}}[J]
\eea
which can be evaluated in the framework of perturbation theory using the Taylor expansion of the interaction exponential 
generating a series in terms of the coupling $g_4$. Let me note, the calculation can be done in a more convenient way by using 
Feynman rules, i.e., graphical representations. For example, if the scalar propagator $\Delta(x-y)$ is represented by a line,
$\Delta(0) = \Delta(x-y)\vert_{x=y}$ is equivalent to a closed loop. This perturbative treatment of scattering amplitudes
(or S-matrices which are operators mapping the incoming free particles to the free outgoing ones) leads to Feynman diagrams.
Let me apply the above scenario for the sine-Gordon model \eq{SG} which requires the Taylor expansion of the interaction Lagrangian,
\bea
{\cal L}_{\mr{SG}} = \frac{1}{2} \partial_\mu \varphi \partial^\mu \varphi - u (1-\cos{\varphi}) 
=  \frac{1}{2} \partial_\mu \varphi \partial^\mu \varphi + u \sum_{n=1}^{\infty}  \frac{(-1)^n}{(2n)!}\varphi^{2n}
\eea
however, in order to preserve the essential symmetry of the model one has to keep infinitely many interaction terms. Thus, if
for any reason one has to truncate the summation, the perturbative treatment cannot be applied for the sine-Gordon theory. 

Let me give an example for the case when every term of the Taylor expansion can be summed up. In particular the $\phi^4$ 
theory is considered in $d=1+1$, i.e., in a single spatial dimension \cite{dorey}. As a first step, calculate the scattering amplitude 
of a $2\to 4$ process (when we have 2 incoming and 4 outgoing particles). At the so-called tree-level, i.e., when no loops are 
included in the Feynman diagrams this is found to be a constant and proportional to $-g_4^2/M^2$. Thus, by adding 
$-\frac{1}{6!} \frac{g_4^2}{M^2} \varphi^6$ term to the original Lagrangian \eq{ising_phi4_L} it provides us a theory where the $2\to 4$ 
process vanishes. Introducing $\beta^2 = g_4/M^2$ this new model reads
\bea
{\cal{L}}  =  \frac{1}{2} \partial_\mu \varphi \partial^\mu \varphi 
- \frac{M^2}{\beta^2} \left[ \frac{1}{2} \beta^2 \varphi^2 + \frac{1}{4!} \beta^4 \varphi^4  + \frac{1}{6!} \beta^6 \varphi^6 \right].
\eea
Repeating this procedure and summing up all the monomials of the field, one finds that the scattering amplitudes of all 
$2\to 2n$ processes vanish, i.e., there is no particle production at tree level in the following Lagrangian,
\bea
{\cal{L}}_{\mr{ShG}}  =  \frac{1}{2} \partial_\mu \varphi \partial^\mu \varphi 
- \frac{M^2}{\beta^2} \left[\sum_{n=1}^\infty  \frac{1}{(2n)!} \beta^{2n} \varphi^{2n} \right]
= \frac{1}{2} \partial_\mu \varphi \partial^\mu \varphi 
- \frac{M^2}{\beta^2} \left[\cosh{(\beta\varphi)} -1 \right],
\eea
which is the so-called sinh-Gordon scalar theory and by the replacement $\beta \to i \beta$ it recovers the sine-Gordon
model (in case of a periodic interaction the sign of the Fourier amplitude is irrelevant). The details of the calculation are 
given in \cite{dorey} and it was also shown that no particle production is found in the sinh-Gordon theory model even beyond 
tree-level, i.e., at one-loop. Thus, it represents an example for the case where infinitely many terms are summed up
and as a result, the sine-Gordon model is obtained.

\subsection{Renormalization, Renormalization Group}
Here, some properties of the renormalization and renormalization group are presented with a special attention on the 
sine-Gordon model but similarly to the previous subsection, leaving the details for the rest of the lecture note. Before I 
discuss the renormalization let us introduce the so called effective action $\Gamma[\varphi]$ which is related
to the classical action
\bea
S[\varphi] = \int d^dx {\cal L}[\varphi]. 
\eea
In order to find that relation, one has to define $\Gamma[\varphi]$ by the following Legendre transformation
\bea
\Gamma[\varphi] + W[J] - \int d^dx J \varphi = 0, 
\hskip 1cm
\varphi(x) = \frac{\delta W}{\delta J(x)},
\hskip 1cm
J(x) = \frac{\delta \Gamma}{\delta \varphi(x)},
\eea
where $W[J] = \ln{Z[J]}$ is the generating functional of the so called connected Green's functions. In the previous section
the partition function \eq{partition} of a scalar field theoric model was introduced which is considered as a generating functional,
i.e., generator of the n-point Green's functions $G^{(n)}(x_1,...,x_n)$,
\bea
G^{(n)}(x_1,...,x_n) \equiv \frac{ \int {\cal D}\varphi \,\, \varphi(x_1) \cdots \varphi(x_n) \exp{\left[-\frac{1}{\hbar} S[\varphi]\right]}}
{\int{\cal D}\varphi \,\, \exp{\left[- \frac{1}{\hbar}S[\varphi]\right]}}, 
\hskip 0.4cm
G^{(n)}(x_1,...,x_n) = \frac{\delta^n Z[J]}{\delta J(x_1) \cdots \delta J(x_n)}
\eea
where $x_1, ..., x_n$ represent d-dimensional spacetime variables. Green's functions have great importance in QFT since
scattering amplitudes of physical processes can be given by them. Moreover, Feynman diagrams can also be related to 
Green's functions. The connected Green's functions generated by $W[J]$ are related to connected components of Feynman diagrams. 
Let me come back to the effective action which generates one particle irreducible (1PI) correlation functions. Every measurable 
physical quantity (observables) can be derived from $\Gamma[\varphi]$ or can be expressed by 1PI correlation functions and 
quantum effects are incorporated in the effective action. Indeed, the relation between the classical and the (full quantum) effective 
action is given by the perturbation series of $\Gamma[\varphi]$ in terms of $\hbar$,
\bea
\Gamma[\varphi] = \Gamma_0 + \hbar \Gamma_1 + \hbar^2 \Gamma_2 + \ord{\hbar^3},
\hskip 1cm
\Gamma_0 = S[\varphi],
\hskip 1cm
\Gamma_1 = \frac{1}{2} \Tr  \ln\left[\frac{\delta^2 S[\varphi]}{\delta \varphi^2}\right]
\eea
and the trace in $\Gamma_1$ is understood as integration over the momentum space. The angular part in the d-dimensional 
momentum integral can be evaluated and the remaining integral runs from zero to infinity which could be divergent with respect to 
its upper (UV -- ultraviolet divergent) and lower (IR -- infrared divergent) bound. In order to obtain reliable results for measurable 
quantities these divergencies/infinities should be handled somehow and the renormalization is the procedure which takes care of it. 
Similar divergencies appear in Feynman, and phase-space integrals. Due to the Kinoshita-Lee-Nauenberg theorem 
the Standard Model is IR safe (IR divergences from phase space and Feynman loop integrals cancel each other), but still in 
practice, an appropriately chosen subtraction method is required for numerical purposes. Thus, perturbation series taken either in 
the coupling constant of the model (e.g. $g_4$ in case of the $\varphi^4$ model) or in $\hbar$ require the renormalization of the model. 
The expansion in $\hbar$ up to the $n$-th order corresponds to Feynman diagrams with up to $n$ loops. Series 
expansions in the coupling and in $\hbar$ are related to each other: higher order terms in the coupling requires higher loops in the 
corresponding diagrams. 

The first step in renormalization is to introduce a regulator in order to observe the UV and IR divergences of momentum integrals.
Various types of regulators are known: (i) momentum cutoff $\Lambda$ (finite upper bound for the integral), (ii) lattice regularization
with a lattice space $a$ (discrete spacetime), (iii) Pauli-Villars regularization by introducing an auxiliary field with a mass  
(which suppresses the path-integral), (iv) dimensional regularization by the analytic continuation of the integrals to $d=4-\epsilon$ 
dimensions (where no divergences observed) etc. Of course, regulators are unphysical parameters, thus, they should be removed 
from the theory but before doing that one has to re-define (renormalize) the original parameters of the Lagrangian which are called 
"bare" couplings. The bare couplings such as $u$ and $\beta$ in the sine-Gordon model, or $M^2$ and $g$ in the $\varphi^4$ polynomial 
model have no direct physical meanings, so, they can be redefined and they could be even infinite. For example, the physical mass 
(in the quantised theory) is not the one found in the Lagrangian but defined by the pole of the propagator which is the 
2-point 1PI function. Therefore, in the second step of renormalization the bare couplings are changed by adding appropriately 
chosen counter terms to the action (same type of monomials of the field found in the original model) which keep the physical
quantities finite even when the regularization parameters are removed from the theory, e.g. $\Lambda\to \infty$ or $\epsilon \to 0$. 
The new couplings are the so called renormalised ones. 

Physical observables can be expressed as a function of bare couplings and the regularization parameter, i.e., 
$P(\Lambda,M_{\mr{B}},g_{4,\mr{B}})$ which have finite values in the limit $\Lambda\to\infty$ and can also be expressed by 
renormalized parameters $M_{\mr{R}}$ and $g_{4,\mr{R}}$. However, as a consequence of the procedure a dependence on a new, 
artificial energy (momentum) scale $k$ (usually denoted by $\mu$) appears in the renormalized physical quantities, i.e., 
$P_{\mr{R}}(k,M_{\mr{R}},g_{4,\mr{R}})$. Since the original bare quantities do not depend on $k$, the renormalized physical 
quantities are invariant against the change of the $k$-scale, 
\bea
0 = k \frac{\partial}{\partial k} P(\Lambda,M_{\mr{B}},g_{4,\mr{B}}) 
= k \frac{\partial}{\partial k} P_{\mr{R}}(k,M_{\mr{R}},g_{4,\mr{R}})
\eea
which results in differential equations (with the so called $\beta$-functions) for the couplings
\bea
k \frac{\partial g_{4,\mr{R}}}{\partial k} = \beta_{g_4}(g_4,M), 
\hskip 1cm
k \frac{\partial M^2_{\mr{R}}}{\partial k} = \beta_M(g_4,M),
\eea
called renormalization group (RG) equations. It is important to note that the above scenario of renormalization has been done in the 
framework of perturbation theory, so, perturbative RG equations are obtained up to a given order of the coupling. As an example,
one can mention the perturbative renormalization around the Gaussian fixed point ($M^2 = g_4 = 0$) of the 4-dimensional $\varphi^4$ 
model where the RG flow equation for the quartic coupling in the so-called minimal subtraction (MS) scheme, at 1-loop order reads as 
(see for example Eq.~(10.52) of \cite{kleinert} or Eq.~(45) of \cite{yanagisawa}),
\beq
\label{g_prg}
{\rm 1-loop, MS-scheme:} \hskip 1cm k \partial_k g_{4,k} = \frac{3}{16 \pi^2} g^2_{4,k} + \ord{g_{4,k}^3},
\hskip 0.3cm \to \hskip 0.3cm
g_{4,k} = \frac{g_{4,\Lambda}}{1-\frac{3 g_{4,\Lambda}}{(4\pi)^2} \log \frac{k}{\Lambda}}
\eeq
where its solution signals the appearance of the Landau pole at very high energies while in the low energy ($k\to 0$)
limit the quartic coupling tends to zero. The dependence of the couplings on the energy scale predicted by RG equations was 
confirmed by experiments. For example, it was known from RG arguments that the value of the fine structure constant of QED 
scales logarithmically as the energy scale increased which was observed at the LEP accelerator: 
it was measured to be about $1/127$ at 200 GeV, as opposed to its known value close to $1/137$ at zero energy.  

It was shown that RG equations emerge from the renormalization of the quantum field theories where one has to handle the
problems of divergences, however, it is important to note that RG exists independently of the infinities. The physics behind RG 
equations is related to the requirement of quantisation and relativistic description at the same time which results in the so called 
vacuum polarisation effect which turns the parameters of the theory to be scale-dependent. A quantum field theoric model at 
zero-temperature is usually equivalent to a classical (not quantised) model of statistical physics at non-zero temperature. 
Quantum fluctuations in the former play the same role as thermal fluctuations in the latter case.  Thus, the argument on the 
scale-dependence of the parameters is valid also in classical statistical physics. Indeed, the canonical partition function of a 
statistical model (canonical ensemble)
\bea
Z = {\cal N} \, \, \Tr \exp{\left(-\frac{1}{k_{\mr{B}} T} H \right)}  
\eea
with a Hamiltonian $H$, can be related to the generating functional for the Green's function 
of a QFT. The Helmholtz free-energy $F[T] = -k_{\mr{B}} T \ln[Z]$ corresponds to $W[J]$ and by introducing the Gibbs free-energy 
(i.e. the internal or total energy) $U[S]$ as a function of the entropy $S$ one finds the Legendre transformation
\bea
U[S] - F[T] = T \, S, \hskip 1cm T = \frac{dU[S]}{dS}, \hskip 1cm S = -\frac{d F[T]}{d T}
\eea
similar to that of written for the effective action in QFT. The RG equations found in QFT have the same importance in 
statistical physics because the thermodynamical limit cannot be performed in a reliable manner without taking into account
the scale-dependence of the parameters of the microscopic theory.

\subsection{Perturbative renormalization for the sine-Gordon model}
Finally, let me note that a perturbative RG treatment is possible for the sine-Gordon model but as it was argued, not in the
case when the potential is expanded in Taylor series and only finite terms are kept. In $d=2$ dimensions, either one follows
the scenario of \cite{sg_coleman,rajaraman,kleinert,yanagisawa} when all terms of the Taylor expansion summed up and the 
perturbative renormalization can be performed, or by using the idea of an auxiliary mass term \cite{amit,balog_hegedus}.

\begin{figure}[ht] 
\begin{center} 
\begin{minipage}{14cm}
\begin{center}
\includegraphics[width=0.50\linewidth]{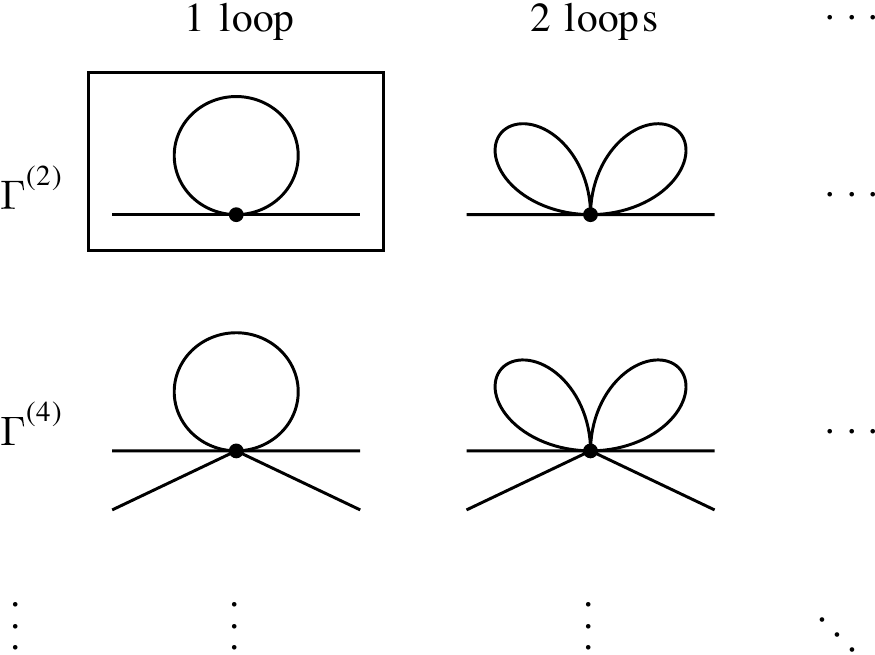}
\caption{
The only UV divergent graph for scalar fields in $d=2$ dimensions is the one with a single vertex (see the boxed graph) and its 
trivial generalization (see the other graphs). Both $\lambda$ and $M^2$ pick up divergent corrections but these corrections cancel 
in $\lambda/M^2$ thus only the mass term $M^2$ requires the renormalization as an overall prefactor.
\label{fig1}}
\end{center}
\end{minipage}
\end{center}
\end{figure}

In the first case the action for the SG model in $d=2$ dimensions should be written as
\begin{align}
\label{rajaraman_sg}
S &= \int d^2 x \left[ \hf \partial_\mu\varphi \partial^\mu \varphi 
- \frac{M^4}{\lambda} \left(1- \cos\left(\frac{\sqrt{\lambda}}{M}\varphi\right) \right) \right]
\nn &= \int d^2 x \left[ \hf \partial_\mu\varphi \partial^\mu \varphi 
- \frac{1}{2} M^2 \varphi^2 + M^2 \frac{1}{4!} \frac{\lambda}{M^2} \varphi^4 -  M^2 \frac{1}{6!} \frac{\lambda^2}{M^4} \varphi^6 +...\right].
\end{align}
and using the rescaling of the field $(\sqrt{\lambda}/M) \, \varphi \to \varphi$ and the spacetime $M \, x^\mu \to x^\mu$, it
reduces to the usual definition of the sine-Gordon model. Considering the expanded form, one can treat it as a polynomial scalar 
field theory where the (UV) divergent graphs contains only a single vertex, i.e. tadpole and its trivial generalisations, see \fig{fig1}.
%
%
This is because the scalar field is dimensionless in $d=2$, so, canonical dimension of any vertex V is simply $\delta[V]=-2$, consequently
the canonical dimension of a graph $\delta[\gamma] = 2 + \sum v_i \delta[V_i]$ (where $v_i$ is the number of vertices) cannot be 
positive and can be zero only if it contains a single vertex. Using a normal ordered form with respect to the mass, 
no UV divergencies appear. This means that the potential term has to be modified in a following way
\begin{equation}
\label{rajaraman_sg_2}
V = (M^2 + \delta M^2) \frac{M^2}{\lambda} \left[1- \cos\left(\frac{\sqrt{\lambda}}{M}\varphi\right) \right]
=  \left(1+\frac{\delta M^2}{M^2}\right) \frac{M^4}{\lambda} \left[1- \cos\left(\frac{\sqrt{\lambda}}{M}\varphi\right) \right] 
\end{equation}
where the counter term $\delta M^2$ is calculated at 1-loop order by the boxed graph of \fig{fig1},
\begin{align}
\frac{\lambda}{2} \int \frac{d^2 p}{(2\pi)^2} \frac{1}{p^2+M^2} =& \frac{\lambda}{8\pi} \int dp^2 \frac{1}{p^2+M^2}
= \frac{\lambda}{8\pi} \int_{0}^{\Lambda^2/k^2} d\left(\frac{p^2}{k^2}\right) \frac{1}{\frac{p^2}{k^2}+\frac{M^2}{k^2}} 
\nn =& \frac{\lambda}{8\pi} \left[-\log\left(\frac{M^2}{k^2}\right) + \log\left(\frac{\Lambda^2 + M^2}{k^2}\right)   \right] 
\nn
\Longrightarrow \mr{1-loop}&: \hskip 1cm \delta M^2 =  - \frac{\lambda}{8\pi} \log\left(\frac{\Lambda^2}{k^2}\right) \nonumber
\end{align}
where $k$ is an arbitrary momentum scale and $\Lambda$ is the momentum cutoff. (Either $\Lambda \to \infty$ at fixed $k$ or
$k \to 0$ at fixed $\Lambda$). Substituting it into \eq{rajaraman_sg_2} one finds
\begin{align}
\label{rajaraman_sg_3}
V^{\mr{1-loop}} &= \left[1 - \frac{\lambda}{M^2 8\pi} \log\left(\frac{\Lambda^2}{k^2}\right) \right] \frac{M^4}{\lambda} \left[1- \cos\left(\frac{\sqrt{\lambda}}{M}\varphi\right) \right] 
\nn &= \left[1 + \log\left[\left(\frac{k}{\Lambda}\right)^{\frac{\lambda}{M^2 4\pi}}\right] \right] \frac{M^4}{\lambda} \left[1- \cos\left(\frac{\sqrt{\lambda}}{M}\varphi\right) \right] 
\end{align}

%
%
%
%
%
thus, at 1-loop one finds $1 + \log(k/\Lambda)^{\lambda/(M^2 4\pi)} \approx \exp[\log(k/\Lambda)^{\lambda/(M^2 4\pi)}]$ 
which becomes exact summing up all loop corrections, so, the RG running, $\beta^2 \equiv \frac{\lambda}{M^2}$,
$u_k \equiv \frac{M^4}{\lambda} \left(\frac{k}{\Lambda}\right)^{\frac{\lambda}{M^2 4\pi}}$, gives the critical frequency 
$\beta_c^2 = 8\pi$. If $\beta^2$ larger or smaller then this critical value, the dimensionless Fourier amplitude 
$\tilde u_k = u_k k^{-2} \sim k^{\frac{\beta^2}{4\pi}-2}$ is either decreasing or increasing in the limit $k \to 0$, i.e., 
the model has two phases which is separated by $\beta_c^2 = 8\pi$. Thus the perturbative treatment produces the 
correct phase structure for the sine-Gordon model in $d=2$ dimensions. Indeed, in Ref.~\cite{yanagisawa} one finds 
a perturbative RG approach using the following parametrisation of the sine-Gordon theory
\begin{align}
\label{perturb_sg}
S[\phi] = \int d^2x \left[ \frac{1}{2t} (\partial_\mu \phi)^2 - \frac{\alpha}{t}\cos(\phi) \right]
\end{align}
with Eqs.~(159) and (160) of \cite{yanagisawa} where $\tilde \alpha_k = \tilde u_k \beta_k^2$ and $t_k = \beta_k^2$,
\begin{align}
\label{perturb_rg}
 k \frac{d\tilde \alpha_k}{dk}  = & \tilde \alpha_k \left(\frac{t}{4\pi} -2\right), \hskip 0.5cm
& k \frac{dt_k}{dk} = \tilde \alpha_k^2 \frac{t}{32\pi}, 
\\ \hskip 0.5cm  \rightarrow \hskip 0.5cm
 k \frac{d\tilde u_k}{dk}  =  & \tilde u_k \left(\frac{\beta_k^2}{4\pi} -2\right) -  \tilde u_k^3 \frac{\beta_k^4}{32\pi}, \hskip 0.5cm
& k \frac{d\beta_k^2}{dk} = \tilde u_k^2 \frac{\beta_k^6}{32\pi}.
\end{align}
In this lecture note I perform the non-perturbative renormalization of the sine-Gordon model (and its generalizations) in 
the framework of the Functional Renormalization Group method.

%
%
%
%

\newpage

\plainsection{Sine-Gordon type models, bosonization and conformal properties}
Sine-Gordon (SG) type models considered in this lecture note are reviewed in this section putting emphasis on their symmetries 
and their phase diagrams. In addition, I show that some of the SG models are the co-called bosonised versions of 
two-dimensional fermionic and gauge theories which demonstrates their importance. Finally, I argue that SG models 
have received interest due to their conformal properties which are also summarised in this section.

\subsection{Sine-Gordon type models and their symmetries}
\label{sec_sg_models}
Symmetry considerations are important since together with the dimensionality, they can be 
used to determine the phase structure. Before going into the discussion of sine-Gordon models let me first analyse the
the $\phi^{2n}$ polynomial scalar field theory defined by the Euclidean action
\bea
\label{ising_phi4_action}
S_{\mr{\varphi^4}}[\varphi] = \int d^d x  \left[ \frac{1}{2}  \, (\partial_{\mu} \varphi)^2 + \frac{M^2}{2} \varphi^2
+ \frac{g_4}{4!} \varphi^4 \right]
\eea
which has the reflection (or $Z_2$) discrete symmetry. Depending on the dimensionality (above a lower critical dimension
$d_c$) it undergoes a phase transition. At tree-level (when no quantum corrections are taken into account) the so called 
broken phase corresponds to $M^2 <0$ where the potential has a double-well structure and the ground state of the system 
stays at one of these two minima (not at $\varphi = 0$), thus, the reflection symmetry has been broken spontaneously by the 
ground state of the system. It is known that the critical dimension of the Ising model is smaller than $d=2$. However, if one
extends the model replacing the single component field variable by an $N$-component vector, the discrete symmetry of the
original Ising model is changed to a continuous $O(N)$ one which modifies the lower critical dimension. Indeed, in agreement
to the Mermin-Wagner-Coleman theorem \cite{Mermin66,Hohenberg67,Coleman73}, the continuous symmetry of the extended 
model cannot be broken spontaneously in $d=2$ dimensions, thus, the two-dimensional $O(N)$ theory has a single phase
for $N>2$ (the special case $N=2$ is discussed later).

For dimensions $d>d_c$ (and below the upper critical dimension) the Ising model has two phases and known to undergo
a so called second order phase transition which means that the second derivative of the thermodynamic potential becomes
discontinuous near the transition point. In general, phase transitions can be classified according to the behaviour of the 
derivatives of the thermodynamic potential of the model, so one finds, for example, first, second and as special case (for 
the $O(N=2)$ model), infinity order phase transitions.

\subsubsection{Sine-Gordon model}
The Euclidean action of the sine-Gordon (SG) model \cite{sg_coleman} contains a periodic self-interaction and reads as
\bea
\label{sg}
S_{\mr{SG}}[\varphi] = \int d^d x  \left[ \frac{1}{2}  \, (\partial_{\mu} \varphi)^2 + u \cos(\beta\varphi) \right].
\eea
where $u$ is the Fourier amplitude and $\beta$ is the frequency. In addition to the reflection ($Z_2$) symmetry, the 
action of the SG model \eq{sg} under the transformation 
\bea
\label{pertr}
\varphi(x) \to \varphi(x) + \frac{2\pi}{\beta}
\eea
remains unchanged, thus, it has another discrete symmetry: it is periodic in the field variable. Due to this additional symmetry 
one expects changes in the phase structure compared to the Ising model \eq{ising_phi4_action}. Indeed, the SG model has two phases 
in $d=2$ dimensions and it is known to undergo an infinity order (topological), i.e., Kosterlitz-Thouless-Berezinski (KTB) \cite{ktb1,ktb2} 
type phase transition which is controlled by the frequency, i.e., its critical value $\beta^2 = 8\pi$ separates the two phases. 
Let me note, both the periodicity and the reflection symmetry have been broken spontaneously in one of the phases of the model 
but this is in agreement to the Mermin-Wagner-Coleman theorem since they are discrete symmetries.  Up till now the properties of 
the SG model has been discussed in $d=2$ dimensions, however, it is interesting to study the dependence of its phase structure on the 
dimensionality which is also the goal of the present lecture note.

\subsubsection{Massive Sine-Gordon model}
The massive sine-Gordon (MSG) model \cite{msg_lsg_fischler} contains an explicit mass term in addition to the periodic 
self-interaction and its Euclidean action reads as
\bea
\label{msg}
S_{\mr{MSG}}[\varphi] = \int d^d x  \left[\hf (\partial_{\mu} \varphi)^2 + \hf M^2 \varphi^2 + u \cos (\beta \varphi) \right]
\eea
where the explicit mass term breaks the periodicity of the model. It has, however, a $Z_2$ symmetry, so one expects an
Ising-type phase structure. This question is suitable to study in the framework of the FRG method which is presented here.

\subsubsection{Layered Sine-Gordon model}
Consider the extension of the original one-component SG model to a multi-component theory \cite{msg_lsg_fischler,lsg_hosotani}
where the action is periodic
in every field variable. In this case, an appropriately chosen mass term (mass matrix) can be used to study the consequences 
of a partial break down of the periodicity on the phase structure. I show that the number of the non-zero mass eigenvalues    
of the mass matrix determine whether the model undergoes a topological phase transition or not. Thus, the Euclidean action 
of the so called multi-layer or layered sine-Gordon (LSG) model in $d=2$ dimensions reads as \cite{msg_lpa_2}
\begin{equation} 
\label{lsg} 
S_{\mr{LSG}}[\varphi] = \int {\rm d}^2 x \left[ \hf (\partial_{\mu} \underline\varphi) (\partial_{\mu} \underline\varphi)^{\rm T} +
\hf \underline\varphi \,  {\underline{\underline M}}^2  \underline\varphi^{\rm T} + \sum_{n=1}^N  u_n \cos (\beta \varphi_n) \right] 
\end{equation} 
with the $O(N)$ multiplet $\underline{\varphi}=\left(\varphi_{1}, \dots, \varphi_{N}\right)$. The mass matrix couples the 
components of the field, i.e., layers and can be chosen arbitrarily. If all the mass-eigenvalues are non-zero than the periodicity
of the LSG model (in every layers) has been broken by the mass term and one expects no infinite order phase transition. 
However, if one consider a mass matrix (let me call it magnetic-type interlayer interaction) \cite{msg_lpa_2,layered_megnetic_supercond}
\begin{gather}
\label{m-lsg}
\hf \underline\varphi \,\,
{\underline{\underline M}}_{\rm{M-LSG}}^2 \,\,  
\underline\varphi^{\rm T} 
= \frac{1}{2} G \left(\sum_{n=1}^{N} a_n \varphi_{n}\right)^2,
\nn
{\underline{\underline M}}^2_{N=2} = 
\left( \begin{array}{cc} 
G  &\hspace*{0.5cm} -G\\
-G &\hspace*{0.5cm}  G\\
\end{array} \right),  
\hskip 0.5cm
{\underline{\underline M}}^2_{N=3} =
\left( \begin{array}{ccc} 
G  &\hspace*{0.5cm} -G &\hspace*{0.5cm}  G\\
-G &\hspace*{0.5cm}  G &\hspace*{0.5cm} -G\\
G  &\hspace*{0.5cm} -G &\hspace*{0.5cm}  G\\
\end{array} \right) 
\end{gather}
where the coupling strength between the layers denoted by $G$ and $a_n=\pm 1$ are free parameters of the model, one finds a
single non-vanishing mass-eigenvalue $M^2_N = N G$ and an infinite order phase transition could be expected. (Based on 
symmetry considerations any choice with $a^2_n = 1$ should reproduce exactly the same phase structure, as a consequence, 
the Fourier amplitudes (i.e. fugacities) $u_n \equiv u$ for $n=1,2,\ldots,N$.) The LSG model with magnetic type mass term 
interpolates between the SG and MSG models, since for $N=1$ it reduces to the MSG model \eq{msg} and for $N\to \infty$ it is 
expected to recover the original SG theory \eq{sg} since the mass matrix has infinitely many zero and only single non-zero 
eigenvalue.

Another definition for the mass term of Eq.\eq{lsg} (let me call it Josephson-type interlayer interaction) 
\cite{msg_lpa_2,layered_josephson_supercond}
\begin{gather}
\label{j-lsg}
\hf \underline\varphi \,\,\,\, 
{\underline{\underline M}}_{\rm{J-LSG}}^2 \,\,\,\,  
\underline\varphi^{\rm T} 
= \frac{1}{2} \sum_{n=1}^{N-1}  J (\varphi_{n+1} -\varphi_{n})^2,
\nn
{\underline{\underline M}}^2_{N=2} = 
\left( \begin{array}{cc} 
J  &\hspace*{0.5cm} -J\\
-J &\hspace*{0.5cm}  J\\
\end{array} \right), 
\hskip 0.5cm
{\underline{\underline M}}^2_{N=3} =
\left( \begin{array}{ccc} 
J  &\hspace*{0.5cm} -J &\hspace*{0.5cm}  0\\
-J &\hspace*{0.5cm} 2J &\hspace*{0.5cm} -J\\
0  &\hspace*{0.5cm} -J &\hspace*{0.5cm}  J\\
\end{array} \right) 
\end{gather}
has a single zero and $N-1$ non-zero mass-eigenvalues. Therefore, the Josephson coupled LSG model is invariant under the 
particular exchange of the layers $\varphi_n \leftrightarrow \varphi_{N-n+1}$, hence, $u_n \equiv u_{N-n+1}$. 

In the latter case one finds a natural way to derive the mass matrix based on the discretised version of the 3D SG model 
which has  the following action \cite{layered_sg_frg_4}
\begin{equation}
S = \int d^3 r \left[ {\frac12} (\partial_{\mu} \varphi_{3D})^2 + u_{3D} \cos(\beta_{3D}\varphi_{3D})\right],
\end{equation}
where $\varphi_{3D}\equiv\varphi_{3D}(x,y,z)$ is a one-component scalar field and $\beta_{3D}$, $u_{3D}$ are the 
dimensionful parameters of the theory. The model is constructed in $d=3$ spatial dimensions with an Euclidean metric. The 
anisotropic 3D-SG model reads as
\begin{equation}
\label{aniso-3dsg}
S = \int d^3 r \left[ \frac{1}{2\beta^2_{\parallel}}[(\partial_{x} \theta)^2 + (\partial_{y} \theta)^2]  
+ \frac{1}{2\beta^2_{\perp}} (\partial_{z} \theta)^2 + u_{3D} \cos(\theta)\right],
\end{equation}
where $\theta = \varphi_{3D} \beta_{3D}$ is introduced. In the isotropic limit $\beta_{\parallel} = \beta_{\perp} \equiv \beta_{3D}$ 
is assumed. Rescaling the field $\Phi = \theta / \beta_{\parallel}$, the action (\ref{aniso-3dsg}) becomes
\begin{equation}
\label{modif-3dsg}
S = \int d^3 r \left[ \frac{1}{2}[(\partial_{x} \Phi)^2 + (\partial_{y} \Phi)^2]  
+ \frac{\beta^2_{\parallel}}{2\beta^2_{\perp}} (\partial_{z} \Phi)^2 + u_{3D} \cos(\beta_{\parallel}\Phi)\right].
\end{equation}
In case of very strong anisotropy, the continuous derivation and the integration in the $z$-direction is replaced by finite difference 
and summation, respectively, 
\begin{equation}
\partial_z {\Phi}(x,y,z)\to \frac{\Phi(x,y,z+s)-\Phi(x,y,z)}{s}, 
\hskip 1cm
\int dz \to \sum_{z=1}^N s,
\end{equation}
where $s$ is the interlayer distance. Using this discretisation, one arrives at the LSG model with $N$ layers
\begin{equation}
S =  \int d^2 r \left[{\frac12} \sum_{i=1}^N (\partial \varphi_i)^2  + \frac{1}{2} \, J \, \sum_{i=1}^{N-1} (\varphi_{i+1} - \varphi_{i})^2 
+   \sum_{i=1}^N u_i \cos(\beta\varphi_i)\right] \,,
\end{equation}
where $\varphi_i(x,y)\equiv \sqrt{s} \Phi(x,y,z=i s)$, $J \equiv \beta^2_{\parallel}/ (\beta^2_{\perp} s^2)$, 
$\beta\equiv\beta_{\parallel}/\sqrt{s}$ and $u\equiv s u_{3D}$ are introduced. Therefore, in the continuum limit $N\to \infty$ 
the LSG model can be considered as the discretized version of the 3D-SG model and for $N=1$ the LSG model reduces to the 
2D-SG model. 

Finally, let me perform an $O(N)$ rotation of the layered models which diagonalises the mass matrix, consequently, the rotated 
models do not have interlayer interactions. Later I show that it enables us to perform an FRG analysis of the rotated models 
in the framework of the linearized FRG equations. The action of the rotated layered sine--Gordon model reads as \cite{msg_lpa_2}
\begin{align} 
\label{rot_lsg} 
S_{\mr{rot}}[\underline{\alpha}] = \int {\rm d}^2 r \biggl[ \hf (\partial_{\mu} \underline\alpha) (\partial_{\mu} \underline\alpha)^{\rm T} +
\hf \underline\alpha \, {\underline{\underline M}}^2_{\mr{rot}}  \underline\alpha^{\rm T} + U_{\mr{rot}}(\alpha_1, ... ,\alpha_N)
\biggr] 
\end{align} 
with the rotated $O(N)$ multiplet $\underline{\alpha}^T=\underline{\underline{O}}^T \, \underline{\varphi}^T$ where
$\underline{\underline{O}}$ represents the rotation which has the following form for the $N=3$-layers Josephson and magnetic LSG model
\begin{equation} 
\label{rot_matrix}
{\underline{\underline O}}^T_{\mr{J-rot}} = 
\left(\begin{array}{ccc} 
\frac{1}{\sqrt{3}} &\hspace*{0.2cm} 
\frac{1}{\sqrt{3}} &\hspace*{0.2cm} 
\frac{1}{\sqrt{3}} \vspace*{0.1cm}
\\
-\frac{1}{\sqrt{2}} &\hspace*{0.2cm} 
0 &\hspace*{0.2cm} 
\frac{1}{\sqrt{2}} \vspace*{0.1cm}
\\
\frac{1}{\sqrt{6}} &\hspace*{0.2cm} 
-\frac{\sqrt{2}}{\sqrt{3}} &\hspace*{0.2cm} 
\frac{1}{\sqrt{6}} 
\end{array} \right)
\hskip 1cm 
{\underline{\underline O}}^T_{\mr{M-rot}} = 
\left(\begin{array}{ccc} 
\frac{1}{\sqrt{3}} &\hspace*{0.2cm} 
-\frac{1}{\sqrt{3}} &\hspace*{0.2cm} 
\frac{1}{\sqrt{3}} \vspace*{0.1cm} 
\\
0 &\hspace*{0.2cm} 
\frac{1}{\sqrt{2}} &\hspace*{0.2cm} 
\frac{1}{\sqrt{2}} \vspace*{0.1cm} 
\\
\frac{\sqrt{2}}{\sqrt{3}} &\hspace*{0.2cm} 
\frac{1}{\sqrt{6}} &\hspace*{0.2cm} 
-\frac{1}{\sqrt{6}}  
\end{array} \right)
\end{equation} 
The general form of the rotated mass matrix for the Josephson and for the magnetically coupled LSG model are
\begin{equation} 
\label{rot_mass_matrix}
{\underline{\underline M}}^2_{\mr{J-rot}} = 
\left(\begin{array}{ccccc} 
0 & 0 & 0 & \cdots & 0 \\
0 & M_2^2 & 0 & \cdots & 0 \\ 
0 & 0 & M_3^2 & \cdots & 0 \\
\vdots & \vdots & \vdots & \ddots & \vdots \\
0 & 0 & 0 & \cdots & M_N^2\\
\end{array} \right)
\hskip 1cm 
{\underline{\underline M}}^2_{\mr{M-rot}} = 
\left(\begin{array}{ccccc} 
N G & 0 & 0 & \cdots & 0 \\
0 & 0 & 0 & \cdots & 0 \\ 
0 & 0 & 0 & \cdots & 0 \\
\vdots & \vdots & \vdots & \ddots & \vdots \\
0 & 0 & 0 & \cdots & 0\\
\end{array} \right)
\end{equation} 
with the mass-eigenvalues $M^2_{i}$ for the Josephson coupled and $M^2 = NG$ for the magnetically coupled LSG model. In the
rotated models the periodic part is no longer diagonal. For $N=2$ layers this reads
\begin{align} 
\label{rot_per_N=2} 
U^{\mr{rot}}_{\mr{N=2}} = 2u \cos\left(\frac{\beta}{\sqrt{2}} \alpha_1\right) \cos\left(\frac{\beta}{\sqrt{2}}\alpha_2\right),
\end{align} 
and for $N=3$ the rotated periodic parts of the Josephson and of the magnetic LSG model are different, 
\begin{align} 
\label{rot_J-per} 
U^{\mr{J-rot}}_{\mr{N=3}} = 
& u_2 \,\cos\left(\frac{\beta}{\sqrt{3}} \, \alpha_1\right)\,\cos\left(\frac{2\beta}{\sqrt{6}} \, \alpha_3\right)\,
+ 2 u_1 \, \cos\left(\frac{\beta}{\sqrt{3}} \, \alpha_1\right)\,\cos\left(\frac{\beta}{\sqrt{2}} \, \alpha_2\right)\,\cos\left(\frac{\beta}{\sqrt{6}} \, \alpha_3\right)\,
\nonumber\\
& + 2 u_1 \,\sin\left(\frac{\beta}{\sqrt{3}} \, \alpha_1\right)\,\cos\left(\frac{\beta}{\sqrt{2}} \, \alpha_2\right)\,\sin\left(\frac{\beta}{\sqrt{6}} \, \alpha_3\right)\,
\nn
& + 2 u_2 \,\cos\left(\frac{\beta}{\sqrt{3}} \, \alpha_1\right)\,\sin\left(\frac{\beta}{\sqrt{2}} \, \alpha_2\right)\,\sin\left(\frac{\beta}{\sqrt{6}} \, \alpha_3\right)\,,
\end{align} 
and
\begin{align} 
\label{rot_M-per} 
U^{\mr{M-rot}}_{\mr{N=3}} = 
2u \cos\left(\frac{\beta}{\sqrt{3}} \alpha_1\right) \cos\left(\frac{\beta}{\sqrt{2}}\alpha_2\right) \cos\left(\frac{\beta}{\sqrt{6}}\alpha_3\right) 
+ u \cos\left(\frac{\beta}{\sqrt{3}} \alpha_1\right) \cos\left(\frac{2 \beta}{\sqrt{6}}\alpha_3\right) 
\nonumber\\
+ 2u \sin\left(\frac{\beta}{\sqrt{3}} \alpha_1\right) \cos\left(\frac{\beta}{\sqrt{2}}\alpha_2\right)\sin\left(\frac{\beta}{\sqrt{6}}\alpha_3\right) 
- u \sin\left(\frac{\beta}{\sqrt{3}} \alpha_1\right) \sin\left(\frac{2 \beta}{\sqrt{6}}\alpha_3\right).
\end{align} 
%

\subsubsection{Sinh-Gordon model}
By using the analytic continuation of the frequency parameter of the original SG model to an imaginary one $\beta \to i \beta$,
one finds the sinh-Gordon (ShG) model 
\bea
\label{shg}
S_{\mr{ShG}}[\varphi] = \int d^d x  \left[ \frac{1}{2}  \, (\partial_{\mu} \varphi)^2 + u \cos(i\beta\varphi) \right] 
=  \int d^d x  \left[ \frac{1}{2}  \, (\partial_{\mu} \varphi)^2 + u \cosh(\beta\varphi) \right].
\eea
in which periodicity is lost but it has a $Z_2$ symmetry. Therefore, on the one hand one expects an Ising-type phase structure. 
However, even if the self-interaction term is Taylor expanded (which generates an Ising-type model) the expansion terms cannot 
be chosen arbitrarily, otherwise the $\cosh(\beta\varphi)$ is not recovered and this certainly modifies the phase diagram which 
has also been clarified in the present lecture note.

\subsubsection{Shine- and Sn-Gordon models}
Similarly to the LSG model where the mass matrix can be chosen to interpolate between the SG and MSG models, one can 
define an extension of the original SG theory where the resulting model interpolates between the previously introduced ShG and
the original SG model.  In the present lecture note I introduce and study two different classes of interpolating models. 

The first class is built by considering the coupling constant $\beta$ as a complex quantity which is the shine-Gordon (Shine) 
theory and defined by the action,
\begin{align}
\label{shine}
S_{\mr{Shine}}[\varphi] &= \int d^d x  \left[\hf (\partial_{\mu} \varphi)^2 + u \, \mr{Re} \cos[(\beta_1 + i \beta_2)\varphi] \right] 
\nn &= \int d^d x  \left[\hf (\partial_{\mu} \varphi)^2 + u \cos(\beta_1\varphi) \cosh(\beta_2 \varphi)\right]
\end{align}
where $\beta_1$ and $\beta_2$ are real value frequencies. Let me note, that the resulting theory can be treated for each non-zero 
$\beta_2$ as a scalar polynomial field theory.

In the second class, in order to construct an interpolating model first I introduce a periodic function written in terms of the 
Jacobi function \cite{sng_shg_criticality}, 
\bea
S_{\mr{Sn}}[\varphi] = \int d^d x  \left[\hf (\partial_{\mu} \varphi)^2 + u  \, \mr{sn}(\beta \varphi, m) \right] 
\eea
which is termed as the $sn$-Gordon model which has the following limiting cases: for $m=0$, it reduces to $u \, \sin(\beta\varphi)$ 
and for $m=1$, it becomes $u \, \tanh(\beta\varphi)$. Using this idea, the interpolation between the sine-Gordon and sinh-Gordon 
models can be performed with potentials written in terms of Jacobi functions \cite{sng_shg_criticality}, 
\bea
\label{sn}
S_{\mr{SnG}}[\varphi] = \int d^d x  \left[\hf (\partial_{\mu} \varphi)^2 + u \, \mr{cd}(\beta \varphi, m) \, \mr{nd}(\beta \varphi, m) \right] 
\eea
and term as the SnG model where the limiting cases are the required ones, i.e. {\em for m=0}: 
$u \cos(\beta \varphi)$ and {\em for m=1}: $u \cosh(\beta \varphi)$, thus $m$ varies between zero and one. 
Let me note, that in this case the interpolating function is periodic (except for $m=1$). Using the properties of the Jacobi functions 
$\mr{cd}(\varphi,m) = \mr{cn}(\varphi,m)/\mr{dn}(\varphi,m)$ and $\mr{nd}(\varphi,m) = 1/\mr{dn}(\varphi,m)$ it can also be written as
 \cite{sng_shg_criticality}, 
\bea
\label{sn2}
S_{\mr{SnG}}[\varphi] = \int d^d x  \left[\hf (\partial_{\mu} \varphi)^2 + u \,\, \mr{cn}(\beta \varphi, m) \, [\mr{nd}(\beta \varphi, m)]^2 \right].
\eea
Eqs.~\eq{sn} and \eq{sn2} have periodic potential terms, so, they can be expanded in Fourier (Lambert) series
\bea
\mr{cn}(\varphi, m) &=& \frac{2\pi}{K\sqrt{m}} \sum_{n=0}^\infty \frac{q^{n+1/2}}{1+q^{2n+1}} 
\cos\left[(2n+1) \frac{\pi \varphi}{2K} \right],  \nn
\mr{nd}(\varphi, m) &=& \frac{\pi}{2K\sqrt{1-m}} + \frac{2\pi}{K\sqrt{1-m}} \sum_{n=1}^\infty \frac{(-1)^n q^{n}}{1+q^{2n}} 
\cos\left[2n \frac{\pi \varphi}{2K} \right],
\nonumber
\eea
where $q = \exp[-\pi K(1-m)/K(m)]$ and $K(m)$ is the quarter period (complete elliptic integral of the first kind) 
which can be expressed by the hypergeometric function
\bea
K = \int_0^{\pi/2} \frac{d\theta}{\sqrt{1-m \, \sin^2(\theta)}} =   \frac{\pi}{2} \,\,
{}_2F_1\left(\hf,\hf,1,m\right) \nonumber
\eea
which results in  \cite{sng_shg_criticality}, 
\bea
\label{sn3}
S_{\mr{SnG}}[\varphi] = \int d^d x  \left[\hf (\partial_{\mu} \varphi)^2 +  \sum_{n=1}^\infty u_n \cos(n\,b\, \varphi) \right],  \hskip 1cm
b  = \frac{\beta}{{}_2F_1\left(\hf,\hf,1,m\right)}
\eea
thus, the second class of interpolation models are expected to possess properties and phase structure similar to the SG model.

\subsection{Bosonisation in $d=2$ dimensions}
\label{sec_boson}
It is an interesting property of sine-Gordon type models that some of them are the co-called bosonised versions of 
two-dimensional fermionic and gauge theories. The mapping of quantum field theories of interacting fermions onto an 
equivalent theory of interacting bosons called bosonization is well-established in the context of $d=(1+1)$ dimensional 
theories \cite{Co1975,Co1976,msg_lsg_fischler,lsg_hosotani,CoJaSu1975,Ha1976,Ha1975,Ge1985}. The cornerstone of 
bosonization is the existence of a non-local transformation from local fermi fields to local Bose fields. The Lagrangian of a 
free massless Dirac fermion 
\begin{equation}  
{\cal L}_{\mathrm{fermi}} =  
{\bar\psi} i \gamma^{\mu} \partial_{\mu} \psi     
\end{equation}
is equivalent to the theory of a free massless scalar field
\begin{equation}  
{\cal L}_{\mathrm{Bose}} =  
\hf \, \frac{1}{4\pi} (\partial_{\mu} \phi)^2,     
\end{equation}
and the fermion bilinears such as $\bar\psi \gamma^{\mu}\psi$ and $\bar\psi \psi$ can be expressed by bosonic degrees 
of freedom. The bosonization identities, which relate the fermionic current with the topological current of a bosonic theory is 
the consequence of a non-trivial current algebra.

\subsubsection{Massive Thirring model}
The massive Thirring (mT) model \cite{Thirring1958} is a theory of a single Dirac field defined in $d=(1+1)$ dimensions with dynamics 
determined by the Lagrangian density
\begin{equation}  
\label{mT}
{\cal L}_{\mathrm{mT}} =  
{\bar\psi} (i \gamma^{\mu} \partial_{\mu} - m) \psi  
- \hf g j^{\mu} j_{\mu}   
\end{equation}
where $j^{\mu} = {\bar\psi} \gamma^{\mu} \psi$ and $g$ is a free parameter. Let us use the following identifications
and conventions
\begin{gather}
\label{bosonize}
\frac{4\pi}{\beta^2}  = 1+ \frac{g}{\pi}, \hskip 0.5cm
-\frac{1}{2\pi} \epsilon^{\mu\nu} \partial_{\nu} \phi = j^{\mu}, \hskip 0.5cm
u \cos(\phi)  = -m \bar\psi \psi, 
\nn
\gamma^{0} = \left(\begin{array}{cc} 0 &\hspace*{0.2cm} 1\\1 &\hspace*{0.2cm} 0 \end{array} \right), \hskip 0.5cm
\gamma^{1} = \left(\begin{array}{cc} 0 &\hspace*{0.2cm} 1\\-1 &\hspace*{0.2cm} 0 \end{array} \right),
\end{gather}
and $\gamma^5 = \gamma^0 \gamma^1$. Then, Eq.~\eq{mT} can be mapped on the scalar theory
\begin{equation}  
{\cal L} = \hf \frac{1}{4\pi} \left(1+\frac{g}{\pi}\right) (\partial_\mu \phi)^2 + u \cos(\phi) 
\end{equation}
which is identical to the SG model \eq{sg} by performing the redefinition of the field variable $\phi = \beta \varphi$.

\subsubsection{Massive Schwinger--Thirring model}
The Lagrangian of QED$_2$ with a massive Dirac fermion is called the massive Schwinger (mS) model \cite{Sc1962}. 
Its Lagrangian reads as
\begin{equation}
\label{qed_2}
{\cal{L}}_{\mathrm{mS}} = {\bar\psi}
\left(i \gamma^{\mu} \partial_{\mu} - m - e\gamma^{\mu}  A_{\mu} \right)
\psi -\frac{1}{4} F_{\mu\nu} F^{\mu\nu}
\end{equation}
where $F_{\mu\nu} = \partial_{\mu}A_{\nu} - \partial_{\nu} A_{\mu}$. Using bosonization technique the fermionic theory 
\eq{qed_2} can be mapped onto an equivalent Bose form
\begin{equation}
\label{bose_qed_2}
{\cal{L}} = {\cal N}_{M} \left[
\hf (\partial_{\mu} \varphi)^2
+ \frac{M^2}{2} \varphi^2
- c m M 
\cos\left(\sqrt{4\pi} \, \varphi - \theta\right)\right]
\end{equation}
with $M^2 = e^2/\pi$, $c = \exp{(\gamma)}/(2\pi)$ where $\gamma = 0.5774$ is the Euler's constant, $\theta$ is the vacuum 
angle parameter, ${\cal N}_{M}$ denotes normal-ordering with respect to the boson mass $M$ and $\varphi$ is a one-component 
scalar field. The bosonized massive Schwinger model \eq{bose_qed_2} can be considered as the specific form of the 
massive sine--Gordon (MSG) model whose Lagrangian density is written as (for $\beta^2= 4\pi$) \cite{msg_lpa_2}
\begin{equation}
\label{msg4pi}
{\cal{L}}_{\mathrm{MSG}} = \hf (\partial_{\mu} \varphi)^2
+ \hf M^2 \varphi^2
+ u \cos (\sqrt{4\pi} \varphi)
\end{equation}
where the Fourier amplitude $u = e \, m\, \exp{(\gamma)}/(2\pi^{(3/2)})$ and the vacuum angle parameter has to be chosen 
as $\theta =\pm \pi$ for $u>0$ and $\theta =0$ for $u<0$.

The Lagrangian of QED$_2$ with quartic self-interaction among massive Dirac fermions is called the massive 
Schwinger-Thirring (mST) model \cite{IcMu1994}. Its Lagrangian reads as
\begin{equation}
\label{mst}
{\cal{L}}_{\mathrm{mST}} = {\bar\psi}
\left(i \gamma^{\mu} \partial_{\mu} - m - e\gamma^{\mu}  A_{\mu} \right)
\psi -\frac{1}{4} F_{\mu\nu} F^{\mu\nu} -\hf g j^{\mu} j_{\mu}
\end{equation}
where $F_{\mu\nu} = \partial_{\mu}A_{\nu} - \partial_{\nu} A_{\mu}$ and $j^{\mu} = {\bar\psi} \gamma^{\mu} \psi$. Using 
bosonization technique the fermionic theory \eq{mst} can be mapped onto an equivalent Bose form which is an MSG model 
\eq{msg} where, $\frac{4\pi}{\beta^2} = 1 + \frac{g}{2\pi}$ and the Fourier amplitude is related to the fermion mass ($u\sim m$) and 
$M^2 = \frac{e^2}{\pi + g/2}$ \cite{msg_beyond_lpa}.

\subsubsection{Multi-flavor Massive Thirring model}
The Lagrangian of massive Dirac fermions with SU(N$_f$) symmetry is called the $N_f$-flavor [or abelian SU(N)] 
massive Thirring (N-mT) model. Its Lagrangian reads as 
\begin{equation}
\label{n_mt}
{\cal{L}}_{\mathrm{N-mT}} = \sum_{n=1}^{N_f} \left[{\bar\psi}_n
\left(i \gamma^{\mu} \partial_{\mu} - m \right)\psi_n \right]  
- \hf g^2 J^{\mu} J_{\mu}
\end{equation}
where $J^{\mu} = \sum_{n=1}^{N_f} {\bar\psi_n} \gamma^{\mu} \psi_n$. 
The bosonized version of \eq{n_mt} for N$_f$=2 has the following form 
\begin{equation}  
\label{2_sg_rot}
{\cal L} =  \hf \, (\partial_{\mu} \varphi_+)^2 
+ \hf \, (\partial_{\mu} \varphi_-)^2
+ 2u \cos(\beta_{+} \, \varphi_+)  \cos(\sqrt{2\pi} \, \varphi_-)
\end{equation}
where $\varphi_{\pm} = \frac{(\varphi_1 \pm \varphi_2)}{\sqrt{2}}$ and $\frac{2\pi}{\beta_+^2} = 1+ \frac{2g}{\pi}$. Let me notice that an O(2) 
rotation has been applied during the construction of \eq{2_sg_rot}. For $\beta_+^2 = 2\pi$ the unrotated form of Eq.\eq{2_sg_rot} reads
\begin{equation}  
\label{2_sg}
{\cal L}_{\mathrm{2-SG}} =  \hf \, (\partial_{\mu} \varphi_1)^2 
+ \hf \, (\partial_{\mu} \varphi_2)^2
+ u [\cos(\sqrt{4\pi} \, \varphi_1)  +  \cos(\sqrt{4\pi} \, \varphi_2)]
\end{equation}
with the unrotated frequency $\beta^2=4\pi$. (In this case the corresponding fermionic theory is non-interacting, i.e., $g=0$.) This can 
be generalized for arbitrary $N_f$ components 
\begin{equation}  
\label{N_sg}
{\cal L}_{\mathrm{N-SG}} = \sum_{n=1}^{N_f} 
\hf \, (\partial_{\mu} \varphi_n)^2 + u \sum_{n=1}^{N_f} \cos(\sqrt{4\pi} \, \varphi_n). 
\end{equation}
%

\subsubsection{Multi-flavor QED$_2$}
The Lagrangian of QED$_2$ with massive $N_f$-flavor fermions is called the $N_f$-flavor (or multi-flavor) massive Schwinger 
(N$_f$-mS) model \cite{CoJaSu1975,Co1976,msg_lsg_fischler,lsg_hosotani,Ha1976} and its Lagrangian reads as
\begin{equation}
\label{n_qed_2}
{\cal{L}}_{\mathrm{N_f-mS}} = \sum_{n=1}^{N_f} {\bar\psi}_n
\left(i \gamma^{\mu} \partial_{\mu} - m - e\gamma^{\mu}  A_{\mu} \right)
\psi_n -\frac{1}{4} F_{\mu\nu} F^{\mu\nu}
\end{equation}
where $F_{\mu\nu} = \partial_{\mu}A_{\nu} - \partial_{\nu} A_{\mu}$. Using bosonization technique the fermionic theory \eq{n_qed_2} 
can be mapped onto an equivalent Bose form \cite{CoJaSu1975,Co1976,msg_lsg_fischler,Ha1976,lsg_hosotani,GaHiLa1999,FuOn,
Creutz,Sm1997,Ge1985,Lu2000,dmrg_critical,ShMu2005,Adam,Af1986} 
\begin{equation}
\label{n_bose_qed_2}
{\cal{L}} = {\cal N}_{m} \left[
\sum_{n=1}^{N_f} \hf (\partial_{\mu} \varphi_n)^2
+ \frac{M^2}{2} \left(\sum_{n=1}^{N_f} \varphi_n \right)^2
- c m^2  \sum_{n=1}^{N_f}
\cos\left(\sqrt{4\pi} \, \varphi_n - \frac{\theta}{N_f}\right)\right]
\end{equation}
with $M^2 = e^2/\pi$, $c = e^{\gamma}/(2\pi)$ where $\gamma = 0.5774$ is the Euler's constant, $\theta$ is the vacuum angle 
parameter, ${\cal N}_{m}$ denotes normal-ordering with respect to $m$ and $\varphi_n$ $n=1,...,N_f$ are one-component scalar 
fields. The bosonized N$_f$-flavor Schwinger model \eq{n_bose_qed_2} can be considered as the specific form of the $N$-layer 
sine--Gordon model \eq{lsg} with magnetic-type interlayer interaction \eq{m-lsg} whose Lagrangian density is written as 
(for $\beta^2= 4\pi$)
\begin{equation}
\label{m-lsg4pi}
{\cal{L}}_{\mathrm{N-LSG}} = \sum_{n=1}^N \hf (\partial_{\mu} \varphi_n)^2
+ \hf M^2 \left(\sum_{n=1}^{N} \varphi_{n}\right)^2
+ u \sum_{n=1}^N  \cos (\sqrt{4\pi} \varphi_n)
\end{equation}
where the number of layers is identical to the number of flavors ($N = N_f$) and the Fourier amplitude related to the fermion mass 
($u\sim m$) where the exact relation can be determined by using normal-ordering with respect to the boson mass. The vacuum angle 
parameter has to be chosen as $\theta =\pm N\pi$ for $u>0$ and $\theta =0$ for $u<0$. One can generalise the multi-flavor QED$_2$  
to the so-called multi-flavor massive Schwinger-Thirring model by adding a Thirring-type term to \eq{n_qed_2}. The corresponding bosonic 
theory is a layered sine-Gordon model \eq{m-lsg4pi} but with an arbitrary frequency parameter $\beta$ of the periodic self-interaction.

\subsubsection{Multi-color QCD$_2$}
It is tempting to find a bosonised form of QCD$_2$ in the same way I did for QED$_2$. It is indeed possible to arrive at a 
layered sine-Gordon model if one considers multi-color but single flavor QCD$_2$ \cite{Witten,Baluni,singlephase}. 
The Hamiltonian of the QCD$_2$ with a single flavor $N_f=1$ is
\beq
{\cal H} = g^2\sum_{a,b=1}^{N_c}(E_a^{b})^2+\sum_{a,b=1}^{N_c}
\bar\psi^{a}\gamma_1(i\delta_a^b\partial_1-A_a^b)\psi_{b}
+m_g \sum_{a=1}^{N_c}\bar\psi^{a}\psi_{a}
\eeq
in the gauge
\bea
A_0 = 0, \hskip 1cm A_b^a = 0\mbox{~for~} a=b, \hskip 1cm E_b^a = 0\mbox{~for~} a\ne b
\eea
Using the Gauss law the bosonized Lagrangian with one flavor becomes
\begin{align}
\label{qcdbos}
{\cal L} =& \sum_{a} \left[\hf (\partial_\mu \phi_a)^2
-\frac{c m_g \mu}{\pi}{\cal N}_{\mu}\cos(2\sqrt{\pi}\phi_a)\right]
+\frac{g^2}{8\pi N_c}\sum_{a,b}(\phi_a-\phi_b)^2
\nn &+\frac{2c^2\mu^2}{\pi^{3/2}}\sum_{a,b}
\frac{\sin(2\sqrt{\pi}(\phi_a-\phi_b))}{\phi_a-\phi_b},
\end{align}
where the scale $\mu$ should satisfy $\mu = c' g$, with $c'$ a constant, in order to take the interaction energy proportional 
to $g^2$ and ${\cal N}_\mu$ denotes the normal-ordering. The last term in \eq{qcdbos} is non-periodic, hence, it can be expanded 
in Taylor series and keeping only the leading order terms one finds
\bea\label{qcdbosexp}
{\cal L} = \sum_{a,b} \left[\hf (\partial_\mu \phi_a)^2
-\frac{c c' m_g g}{\pi}{\cal N}_\mu\cos(2\sqrt{\pi}\phi_a)
+g^2 c_g(\phi_a-\phi_b)^2\right],
\eea
with $c_g=1/8\pi N_c - 8c^2 c'^2/3$. Let us note, that similarly to the bosonized QED$_2$, the scalar mass term in 
\eq{qcdbosexp} can be written by a mass matrix $\cal{M}_{\mr{QCD}}$ 
\bea
\label{mqcd1}
\hf \Phi {\cal M}_{\rm{QCD}}^2 \Phi   
= g^2c_g \sum_{a,b}   (\phi_{a} -\phi_{b})^2.
\eea
$\Phi = (\phi_1, \phi_2, ..., \phi_{N_c})$ and the summation runs from $a,b=1$ to $N_c$. However, based on symmetry 
considerations the number of zero and non-zero eigenvalues of the mass matrix remains unchanged if ${\cal M}_{\rm{QCD}}$ 
is rewritten as 
\bea
\label{mqcd2}
\hf \Phi {\cal M}_{\rm{QCD}}^2 \Phi   
= g^2c_g\sum_{n=1}^{N_c-1}   (\phi_{n+1} -\phi_{n})^2,
\eea
which reproduces exactly the same phase structure. Thus, one arrives at the layered sine-Gordon model \eq{lsg} with 
Josephson-type interlayer interaction \eq{j-lsg} where $N = N_c$.

\subsection{Conformal field theory and sine-Gordon models}
\label{sec_conformal}
Statistical field theory has undergone an incredible improvement in the last four decades, most of this development has been due to two theoretical 
techniques: renormalization group (RG) and conformal field theory (CFT) which permitted a full understanding of the phase transition mechanism. 

The RG approach has been originally introduced in hydrodynamics and later used to describe the critical phenomena of statistical systems near their 
phase transition point. The quantum field as well as the critical statistical system has infinitely many relevant (important) degrees of freedom; the 
quantum fluctuations and the thermal fluctuations, respectively. The $D+1$ dimensional ($D$ space-like and $1$ time-like dimensional) QFT is 
(usually) equivalent to a statistical system taken in $D+1$ space-like dimensions. Therefore, the understanding of the critical behavior of statistical 
systems close to their phase transitions provides us with a useful method to consider the phase structure of the equivalent QFT models. The cornerstone
of RG is scale invariance: systems near their phase transition points are invariant under the global dilation of the observational scale
(e.g. lattice space), 
\bea 
a \to b \, \, a. 
\eea
More precisely, the fixed points of RG transformations correspond to phase transition points where the system is scale invariant.
On the other hand, in $d=1+1$ dimensions it is straightforward to extend the global dilatation symmetry to a local one,
\bea
a \to b(x) \, \, a
\eea
which changes the length of vectors but leave invariant their relative angles. These are called, the conformal transformations and they are 
part of a symmetry group, called conformal group. The conformal invariance has been demonstrated for two-dimensional field theories which 
allowed to obtain many, previously unknown, exact results and to complete the understanding of phase transition in two dimensions. The 
conformal group in $d$ dimensions (for $d\neq2$) has a number of independent generators equal to $\frac{1}{2}(d+1)(d+2)$, while 
for $d=2$ the conformal group is infinite dimensional where the corresponding generators $L_n, \,\, n=0, \pm 1, \pm 2, ...$ form a 
Virasoro algebra
\bea
[L_n , L_m ] = (n-m) L_{n+m} + \frac{c}{12} (n^3 -n) \delta_{n+m,0}
\eea
where the parameter $c$ is the so-called central charge and can be used to characterise the corresponding CFT.

A bridge between CFT techniques and the RG description of field theories is provided in two dimensions by Zamolodchikov's 
$c$-theorem \cite{c_theorem}. In particular the theorem states that it is always possible to construct a function of the couplings $c(g)$, 
the so-called $c$-function, which monotonically decreases when evaluated along the trajectory of the RG flow. Furthermore, at the fixed 
points this function assumes the same value as the central charge of the corresponding CFT,  
\bea
c(g^\star) = c.
\eea

Based on the previous paragraph one can formulate the so-called sinh-Gordon puzzle which is the following. As a first step, let me discuss 
the conformal properties of the Ising \eq{ising_phi4_action}, SG \eq{sg} and ShG \eq{shg} models. It is known that in $d=2$ dimensions systems 
at criticality where they are scale invariant, give rise to invariance under the group of conformal transformations. As a consequence of 
conformal invariance the central charge $c$ is well defined at any fixed points in the phase structure of the model and its difference  
$\Delta c$ between the values at the trivial Gaussian and non-trivial fixed points characterises the theory. For example, it is known that 
$\Delta c = 1/2, 1,1$ for the Ising, SG and ShG models respectively. The question to be addressed is: why the ShG model has $\Delta c = 1$ 
which is identical to the $\Delta c$ of the SG model but differs from that of the Ising? This is unexpected since the sinh-Gordon model is not 
periodic, so, its self-interaction potential can be expanded in Taylor series which generates ($\phi^{2N}$) terms and the model can be considered 
as an Ising type theory.

One of the goals of the present lecture note is to show how the functional RG method can be used to resolve the above "contradiction". Furthermore, if 
the functional RG treatment can clarify the issue above, there is a natural question to ask what happens if one consider models interpolating 
between the SG and ShG theories, i.e. shine- and sn-Gordon models.

\newpage

\plainsection{Sine-Gordon models in condensed matter physics}
\label{sec_topological}
Besides bosonisation which transforms two-dimensional fermionic and gauge models onto periodic scalar field theories
various types of mappings of sine-Gordon type models can be discussed. For example, SG type generating functionals 
can be mapped onto partition functions of corresponding gas of topological defects (excitations) \cite{cg_sg_mapping,d_cg}.
Another example is the mappings between sine-Gordon theories and classical XY type spin models \cite{Stanley_n_vector} 
which has a connection to the Ginzburg-Landau theory of superconductivity \cite{Gi1952}. These equivalent models are 
known to undergo a topological (infinite order) i.e, Kosterlitz-Thouless-Berezinskii (KTB) type phase transition \cite{ktb1,ktb2}. 
In this section a brief overview of these mappings and the KTB phase transition of various models are given which sometimes 
depend on the dimensionality.

\subsection{Ginzburg-Landau theory of superconductivity}
In order to describe the phenomena of superconductivity one can use three different strategies. The most fundamental one
is the microscopic description; in case of conventional superconductors this is the celebrated BCS theory. The second
opportunity is the so-called Ginzburg--Landau (GL) model which can be derived from the microscopic theory. The third scenario 
is the electrodynamical description which is nothing but the equations of motion derived from the corresponding GL model. 
These three stages work for high transition temperature superconductors as well (e.g. the corresponding GL theory is the 
so-called Lawrence-Doniach model \cite{LaDo1971}), however, no well-accepted (single) microscopic model is available in the 
literature for high-T$_c$ materials. 

Here, I focus on the GL theory \cite{Gi1952} which has been developed by applying a variational method to an assumed 
expansion of the free energy in powers of  $\vert\psi\vert^2$ and $\vert\partial_{\mu}\psi\vert^2$ where $\psi$ is a complex 
order parameter 
\beq
\psi(r) = \vert \psi(r) \vert e^{i \theta(r)} \equiv \psi_{0}(r) \, e^{i \theta(r)}
\eeq
(the inhomogeneous condensate of the superconducting electron pairs) and $\vert\psi\vert^2$ represents the local density 
of superconducting electron pairs (charged superfluid density). The total free energy has the form of a field theory 
\bea
\label{free_energy_1}
F = \int {\rm d}^3 r \, \left( \alpha \vert \psi \vert^2 + {\beta\over 2} \vert \psi \vert^4   
+ \frac{\hbar^2}{2 m_\star} \left\vert \left(\partial_\mu - \frac{i \, e_\star}{\hbar \, c} A \right) \psi \right\vert^2 + \frac{\vert B\vert^2}{8\pi}
\right)
\eea
where $\alpha,\beta$ and $e_\star, m_\star$ are parameters, $A$ is the electromagnetic vector potential and the 
last term stands for the magnetic field energy which does not depend on the material ($B = \nabla \times A$). In the 
absence of electromagnetic fields ($A \equiv 0$), the total free energy becomes
\bea
\label{free_energy_2}
F = \int {\rm d}^3 r \, \left( \alpha \psi_0^2 + {\beta\over 2} \psi_0^4   
+ \frac{\hbar^2}{2 m_\star} \left[ (\partial_\mu \psi_{0})^2 + \psi_0^2 (\partial_\mu \theta)^2 \right]
\right)
\eea
where the functional form of the order parameter has been substituted.

\subsubsection{Layered GL theory -- Josephson coupling}
Let me first discuss the free energy functional in the absence of electromagnetic fields (uncharged superfluid).
Since a strong spatial anisotropy is a typical property of high T$_c$ materials the free energy functional should 
be discretised in one of the spatial direction which results in a layered structure \cite{Pe1964,dG1966,Ef1979,ArKr1990,
BuFe1990,FeGeLa1990,Cl1991,Fi1991,KoVi1991,Pu1993, BlEtAl1994,ClemPancake,GoHo2005,CoGeBl2005}). 
Another important assumption is the so-called London-limit which requires that the superconducting state is 
homogenous in every layer, i.e., $\psi_{0}(r) \equiv \psi_0$ is constant (does not depend on the coordinate). 
Let me first use the London limit, then Eq.~\eq{free_energy_2} reads as (in natural units: $\hbar = c = \epsilon_0 = 1$)
\bea
\label{free_energy_london}
F = \frac{\psi_0^2}{2 m_\star}  \int {\rm d}^3 r  (\partial_\mu \theta)^2 
\eea
and then apply the discertization of the $z$-coordinate which results in \cite{BlEtAl1994}
\bea
\label{free_energy_london_discrete}
F = s \psi_0^2 \int {\rm d}^2 r  \left(
\sum_{n=1}^N  \frac{1}{2 m_{ab}} (\partial_\mu \theta_n)^2 +  \sum_{n=1}^{N-1} \frac{1}{2 m_{c}} \frac{(\theta_{n+1} - \theta_n)^2}{s^2}
\right).
\eea
Here, $m_{ab}$ and $m_{c}$ represent the intralayer and interlayer effective masses, $s$ is the interlayer distance, and $N$ 
stands for the total number of layers. The gradient operator $\partial_\mu$ is two-dimensional where $\mu$ covers the spatial 
coordinates $\mu=x,y$. 

\begin{figure}[ht] 
\begin{center} 
\begin{minipage}{14cm}
\begin{center}
\includegraphics[width=0.62\linewidth]{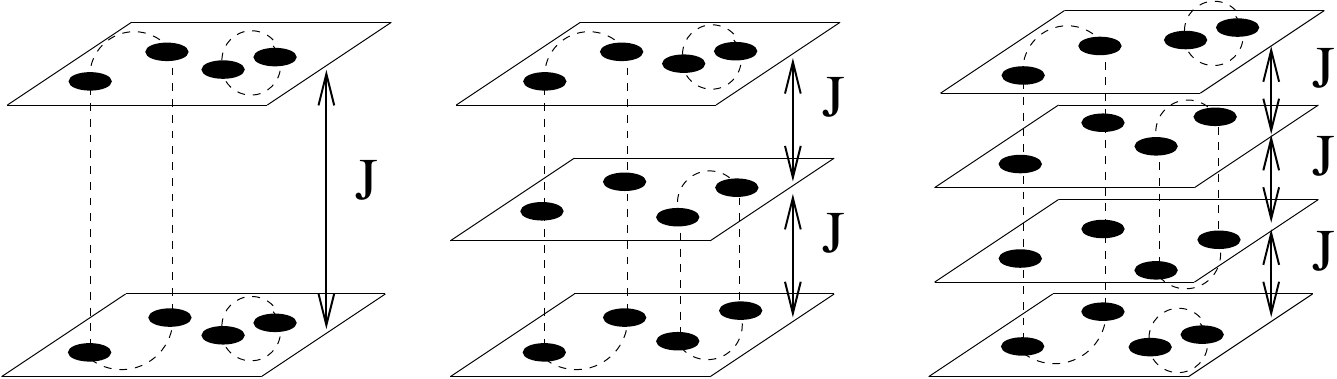}
\caption{
Schematic representation of the Lawrence-Doniach model with $N=2,3,4$ layers which can describe the vortex properties 
of layered superconductors. The planes are coupled by the Josephson coupling $J \sim 1/m_c $. The solid discs represent the 
topological excitations of the model, the vortex-antivortex pairs. Two such pairs belonging to neighbouring layers can form 
vortex loops and rings due to weak Josephson coupling. The critical behaviour of the vortices is found to depend on the 
number of layers and is again different in the limit of an infinite number of layers.
\label{fig2}}
\end{center}
\end{minipage}
\end{center}
\end{figure}

The layered structure has important consequences on the phase structure. The elementary excitations are conducting electrons 
in the 3d bulk model but vortex-antivortex pairs (super-current rings with normal core) in the layered system, see \fig{fig2}. 
%
%
Furthermore, the phase structure and the vortex dynamics depend on the number of layers. For a  single layer $N=1$, 
\eq{free_energy_london_discrete} reduces to 
\bea
\label{free_energy_london_d2}
F = \frac{\psi_0^2}{2 m_\star}  \int {\rm d}^2 r  (\partial_\mu \theta)^2 
\eea
which is known to undergo a topological or also known as KTB type phase transition (strictly speaking if no spin-wave 
fluctuations are taken into account). In the molecular phase the vortices-antivortices form closely bound pairs, in the ionised 
phase they dissociate into a neutral plasma. Let me note, that this situation is related to an uncharged superfluid. A realistic 
description of vortex dynamics in a single superconducting layer requires the incorporation of electromagnetic field (charged 
superfluid) which will be discussed later. For a finite number of layers $1<N<\infty$ the Josephson coupling modifies the phase 
structure and for infinite number of layers $N=\infty$ one expects that Eq. \eq{free_energy_london_discrete} recovers the phase 
structure of the bulk model.

It is constructive to show that Eq.~\eq{free_energy_london_discrete} can also be obtained by the discretised version of 
\eq{free_energy_1} (in the absence of external fields) which is the Lawrence--Doniach model,
\begin{equation} 
\label{LGL} 
F = s \int {\rm d}^2 r \,  
\left(\sum_{n=1}^N\left(\alpha \vert \psi_n \vert^2 +  
{\beta\over 2} \vert \psi_n \vert^4   
+ \frac{ \vert \partial_\mu \psi_n \vert^2}{2 \, m_{ab}}\right) 
+ \sum_{n=1}^{N-1} 
{\vert \psi_{n+1} - \psi_{n} \vert^2\over 2 \, m_{c} \, s^2} \right)\,,
\end{equation} 
and then taking it in the London-limit by introducing a complex layer-dependent order parameter as 
$\psi_n(r) = \psi_{0,n}(r) \, \exp[{\rm i}\theta_{n}(r)]$ with real $\psi_{0,n}(r)$, where the $\theta_{n} \in [0,2\pi)$ 
are compact variables, 
\bea
F =  s \int {\rm d}^2 r  \left( \sum_{n=1}^N \alpha \psi_{0,n}^2 + {\beta\over 2} \psi_{0,n}^4   
+ \frac{1}{2 m_{a,b}} \left[ (\partial_\mu \psi_{0,n})^2 + \psi_{0,n}^2 (\partial_\mu \theta_n)^2 \right] \right. \nn
\left. + \sum_{n=1}^{N-1} \frac{1}{s^2 \, 2 m_c} (\psi_{0,n+1}^2 + \psi_{0,n}^2) - 
 \frac{1}{s^2 \, m_c} \psi_{0,n+1} \psi_{0,n} \cos(\theta_{n+1} - \theta_n)
\right)
\eea
and in the London approximation the moduli $\psi_{0,n}$ are assumed to be constant and identical in every layer 
(i.e. $\psi_{0,n}(r) = \psi_{0}$) which results in
\beq
\label{free_energy_discrete_london}
F = s \psi_0^2 \int {\rm d}^2 r \left(
\sum_{n=1}^N \frac{1}{2m_{ab}} (\partial_\mu \theta_n)^2 + \sum_{n=1}^{N-1} \frac{1}{s^2 \, m_{c}} \left[1-\cos(\theta_{n+1} - \theta_n)\right]
\right)
\eeq
and recovers Eq.~\eq{free_energy_london_discrete} after expanding the cosine in Taylor series and keeping the quadratic terms only.
This is the London-type form of the Lawrence-Doniach model \cite{LaDo1971} where the interaction between the compact fields $\theta_n$ 
of various layers is represented by the so-called Josephson coupling.

\subsubsection{Layered GL theory -- Magnetic coupling}
\begin{figure}[ht]
\begin{center}
\begin{minipage}{14cm} 
\begin{center} 
\includegraphics[width=0.62\linewidth]{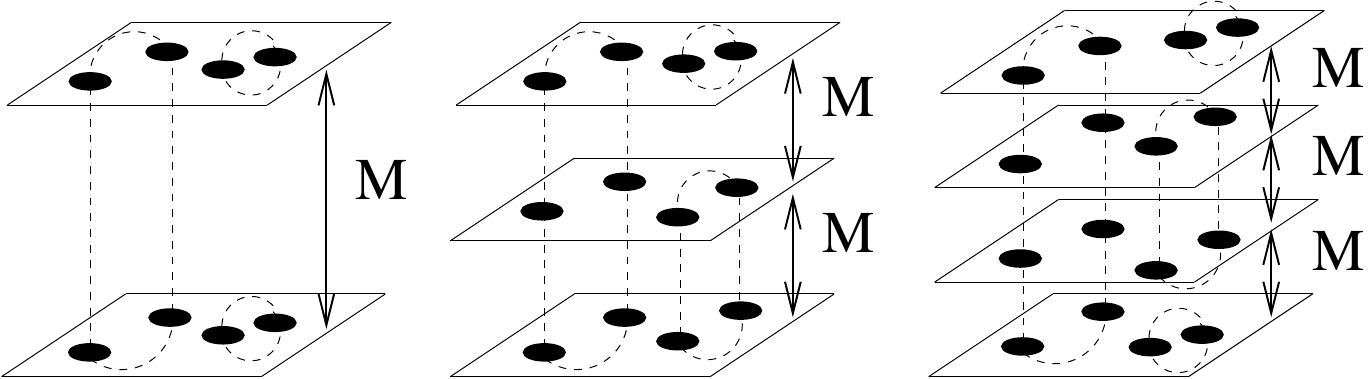}
\caption{
Schematic representation of the vortex properties of layered superconductors where the Josephson coupling vanishes 
$J \sim 1/m_c = 0$ and the vortices (antivortices) of each layers \cite{Cl1991,ClemPancake} are coupled by 
magnetic-type coupling \eq{free_energy_london_discrete_A}.
\label{fig3}}
\end{center}
\end{minipage}
\end{center}
\end{figure}

Let me now turn to the analysis of the GL free energy in the presence of electromagnetic fields \cite{Pu1993,ClemPancake,CoGeBl2005}.
The London-type approximation of \eq{free_energy_2} in case of a non-vanishing vector potential $A$ reads as,
\bea
\label{free_energy_london_A}
F = \frac{\psi_0^2}{2 m_\star}  \int {\rm d}^3 r  (\partial_\mu \theta - e_\star A)^2 
\eea
with a compact field $\theta$. Strong anisotropy can be taken into account by discretising \eq{free_energy_london_A}
in one spatial dimension,
\begin{equation}
\frac{1}{m_c} \partial_z {\theta}(x,y,z)\to \frac{1}{m_c} \frac{\theta(x,y,z+s)-\theta(x,y,z)}{s}, 
\hskip 1cm
\int dz \to \sum_{z=1}^N s,
\end{equation}
where $1/m_c$ is the Josephson coupling between the layers ($m_c$ is the effective mass) which vanishes in the limit of infinite 
anisotropy ($m_c = \infty$) and leads to
%
%
%
\bea
\label{free_energy_london_discrete_A}
F = s \psi_0^2 \int {\rm d}^2 r  \left(
\sum_{n=1}^N  \frac{1}{2 m_{ab}} (\partial_\mu \theta_n - e_\star A)^2 
\right)
\eea
where the coupling between the layers is mediated by the vector potential $A$ which represents a magnetic-type coupling
between the vortices (antivortices) of each layers, see \fig{fig3}.
%
%
The vortex dynamics of the magnetically coupled model \eq{free_energy_london_discrete_A} depends on the number of 
layers (similarly to the Josephson coupled case). For $N=1$ Eq.~\eq{free_energy_london_discrete_A} reads as
\bea
\label{free_energy_london_d2_A}
F = \frac{\psi_0^2}{2 m_\star}  \int {\rm d}^2 r  (\partial_\mu \theta - e_\star A)^2 
\eea
which is known to describe a real two-dimensional superconductor, i.e., charged superfluid. Due to the presence of the 
electromagnetic field, no KTB type phase transition is observed. For finite number of layers $1<N<\infty$, the screening 
effect of $A$ is partial and a model undergoes a KTB phase transition where the transition temperature depends on the number 
of layers. For $N=\infty$ the effect of the electromagnetic field can be neglected, thus \eq{free_energy_london_discrete_A}
recovers \eq{free_energy_london_d2}.

In order to show how the layered GL theory with Josephson and magnetic couplings is related to various sine-Gordon type 
scalar field theories one has to determine the so-called gases of topological excitations which is my goal in the upcoming 
subsections.

\subsection{Models in $d=2$ dimensions}

\subsubsection{Uncharged superfluid}
My starting point is the partition function of the 2d--SG model which reads as ($\hbar=1$)
\begin{equation}  
\label{2dsg}
{Z}_{\mathrm{2d-SG}} =  
{\mathcal N} \int {\mathcal D} [\varphi] 
\exp\left[- \int {\rm d}^2 r \, \left( \frac12\, (\partial_{\mu} \varphi)^2 + u \cos(\beta \, \varphi)  \right)
\right]
\end{equation}
where $\varphi \in [-\infty,\infty]$ is a one-component scalar field,  $u$ is a fundamental Fourier amplitude, and $\beta$ is a 
dimensionless frequency. The partition function \eq{2dsg} can be identically rewritten as the partition function of the equivalent 
gas of topological excitations using the following steps  \cite{cg_sg_mapping}. One expands the periodic piece of the partition 
function \eq{2dsg} in a Taylor series and use the identity, $\cos(\beta \varphi) = [\exp{(i \beta \varphi)} + \exp{(-i \beta \varphi)}]/2$,
\beq
\exp\left[\int {\rm d}^2 r  \,\, u \cos(\beta \varphi)\right] = 
\sum_{\nu_+,\nu_- =0}^\infty  \frac{(u/2)^{\nu_+}(u/2)^{\nu_-}}{(\nu_+)! (\nu_-)!} 
 \left(\prod_{j=1}^{\nu_{+} + \nu_{-}} \int {\rm d}^2 r_j \right)
\exp\left[ i \rho_j \beta \varphi(r_j) \right],
\eeq
where we introduced the integer valued topological charges $\rho_j  = \pm 1$ which fulfil the neutrality condition
$\sum_{j=1}^{\nu_+ + \nu_-} \rho_j = 0$. This leads to the intermediate result, 
\begin{align} 
\label{step1} 
{Z} = {\mathcal N} \sum_{\nu_+,\nu_- =0}^\infty  \frac{(u/2)^{\nu_+}(u/2)^{\nu_-}}{(\nu_+)! (\nu_-)!}  
\left(\prod_{j=1}^{\nu_{+} + \nu_{-}} \int {\rm d}^2 r_j \right) \int {\mathcal D}[\varphi]
\exp{\left[-\int\!\! {\rm d}^2 r \left( \frac{1}{2}  \varphi \, (-\partial^2) \varphi + i \, \beta \, {\rho} \, \varphi \right) \right]}, 
\end{align} 
where $\partial^2 \equiv \partial_\mu \partial_\mu$ and  ${\rho}(r) = - \rho_j \delta(r - r_j)$.
I have thus placed the $(\nu_+ + \nu_-)$ vortices onto a two-dimensional plane (single layer). The Gaussian 
integration in Eq.~\eq{step1} can now be performed easily, and the inversion of $-\partial^2$ can be accomplished by going to 
momentum space. Via a subsequent back-transformation to coordinate space and using $\sum_{i,j} = 2 \sum_{i<j}$
I finally arrive at the result 
\begin{align}  
\label{2dgte}
{Z}_{\mathrm{2d-SG}} =  \sum_{\nu_+,\nu_- =0}^\infty  \frac{(u/2)^{\nu_+}(u/2)^{\nu_-}}{(\nu_+)! (\nu_-)!}  
\left(\prod_{j=1}^{\nu_{+} + \nu_{-}} \int {\rm d}^2 r_j \right) 
\exp{\left[\frac{\beta^2}{(2\pi)} \sum_{j < k=1}^{\nu_+ + \nu_-} \rho_{j} \rho_{k}  \ln{\left(\frac{r_{jk}}{a}\right)} \right]} \,,
\nonumber
\end{align}
which is equivalent to the two-dimensional Coulomb gas (2d-CG) 
\begin{eqnarray}
\label{2dcg}
{Z}_{\mathrm{2d-CG}} =
\sum_{\nu_+,\nu_- =0}^\infty  \frac{(z_+)^{\nu_+}(z_-)^{\nu_-}}{(\nu_+)! (\nu_-)!}  
\left(\prod_{j=1}^{\nu_{+} + \nu_{-}} \int {\rm d}^2 r_j \right) 
\exp{\left[\frac{1}{k_{\rm B} T} 
\sum_{j < k=1}^{\nu_+ + \nu_-} \rho_{j} \rho_{k}  \ln{\left(\frac{r_{jk}}{a}\right)}
\right]},
\end{eqnarray}
where $\rho_\alpha = \pm 1$ is the charge of the $j$th particle, and require the neutrality $z_+ = z_- = z$ is the dimensionful fugacity, 
$k_{\rm B}$ is the Boltzmann constant, $T$ is the temperature and $a$ stands for the lattice spacing which serves as a short-distance cutoff. 
The interaction potential between two charges depends on their relative distance ($r_{i j} = \vert \vec{r}_{i} - \vec{r}_{j}\vert$). 
The frequency parameter $\beta^2$ of the 2d--SG model can be identified as the inverse of the temperature of the equivalent Coulomb gas, 
$\beta^2 \equiv 2\pi/(k_{\rm B} T)$ and the Fourier amplitude plays the role of the fugacity, $u/2\sim z$. The above procedure could be 
repeated in any dimension, therefore the equivalency between the SG and CG models holds for arbitrary dimensions as well. 

It is generally assumed that the 2d--SG model belongs to the universality class of the two-dimensional classical XY spin-model \cite{savit}
which is given by the partition function
\begin{equation}
\label{2dxy}
{Z}_{\mathrm{2d-XY}} = \int \cd{\mb{S}} \,
\delta ( \mb{S}^{\;2} -1)\,
\exp\left[ - \frac{1}{k_{\rm B} T}
\sum_{<x,y>} (-J) \, \mb{S}_x\cdot \mb{S}_y \right]\,,
\end{equation}
where the classical spin $\mb{S}$ is a unit-vector in the two-dimensional internal space; $\sum_{<x,y>}$ stands for the sum over pairs 
of nearest neighbour lattice sites. Representing the classical unit spin vector by an angle $\mb{S}_x \equiv (\cos(\theta_x),\sin(\theta_x))$ 
the partition function of the 2D--XY model can be written as
\begin{equation}
\label{2dgl}
{Z}_{\mathrm{2d-XY}} = 
\int {\mathcal D} [\theta] 
\exp\left[\frac{J}{k_{\rm B} T}
\sum_{<x,y>} \, \cos\left(\theta_x - \theta_y  \right)
\right]
\approx {\cal N}\int {\mathcal D} [\theta] 
\exp\left[- \int {\rm d}^2 r \, 
\left( \frac{J}{2 k_{\rm B}T}\, (\partial_{\mu} \theta)^2 
\right)
\right]\,,
\end{equation}
where the cosine is Taylor-expanded and the quadratic term generates $(\partial_{\mu} \theta)^2$ in the continuum limit and the higher 
order derivatives are neglected. This approximation works for the symmetry broken phase.  The field-independent term has been built 
in the normalization constant $\cal N$. Thus, Eq.\eq{2dgl} is found to be the corresponding field theory of the XY spin model.  
Let me note, however, that the Hubbard-Strotonovich transformation is used to map the XY spin model onto an $O(2)$ symmetric 
$\varphi^4$ field theory exactly \cite{Aizenman_xy_ising,amplitude_fluct}, i.e, it is equivalent with a complex scalar theory where density 
fluctuations are taken into account which is not discussed here. 

The structure of Eq.\eq{2dgl} is similar to Eq.\eq{2dsg} but there is an important difference, namely $\theta \in [0,2\pi]$ is 
a compact variable. In case of the 2d--XY model, the compact nature of the field generates the topological excitations of the theory, 
which are the point-like vortices. In case of the 2d--SG model, the periodic self-interaction is responsible for the existence of 
the topological defects which are solitons. 

Let me note, the partition function \eq{2dgl} is equivalent to the GL model \eq{free_energy_london_d2} which describes a 2d 
superconducting film in the absence of electromagnetic fields taken in the London-type approximation (with $J\equiv \psi_0^2/m_{\rm ab}$). 
It is used to describe the vortex dynamics of an uncharged superfluid. Moreover, the 2d--XY model can also be mapped onto the 2d--CG.
To show this the field variable is rewritten 
\bea
\theta(r) = \theta_{v}(r) + \theta_{\mr{sw}}(r)
\eea
in terms of vortex ($\theta_{v}$) and spin-wave ($\theta_{\mr{sw}}$) terms with the following properties
\bea
\int_V \partial_\mu \partial^\mu \theta_{v}  = \int_{\partial V} \partial_\mu \theta_{v}  = 2\pi \sum_i q_i, 
\hskip 1cm
\int_V \partial_\mu \partial^\mu \theta_{\mr{sw}} =  \int_{\partial V} \partial_\mu \theta_{\mr{sw}} = 0,
\eea
where the integrals are independent of the two-dimensional volume ($V$) and its surface ($\partial V$) which is a closed contour in $d=2$. The
integer valued variable $q_i$ is the so-called vortex charge (vorticity or winding number). Based on the analogy to electrostatic (where $\theta_v$ 
plays the role of the scalar electric potential in $d=2$) it is easy to show that 
\bea
\partial_\mu \partial^\mu \theta_{v}(r) = 2\pi \rho,
\hskip 1cm
\rho = \sum_{i} q_i \delta(r - r_i) \hskip 0.5cm \to \hskip 0.5cm 
\theta_{v}(r) = \sum_i q_i \ln\left(\frac{r-r_i}{a}\right).
\eea
The action for the continuous XY model can be rewritten in three terms
\bea
S =  - \frac{J}{2 k_{\rm B}T} \left[ \int {\rm d}^2 r (\partial_\mu \theta_{v})^2 + \int {\rm d}^2 r  (\partial_\mu \theta_{\mr{sw}})^2 
+  2\int {\rm d}^2 r (\partial_\mu \theta_{v}) (\partial_\mu \theta_{\mr{sw}}) \right]
\eea
in which the last term is zero. If one neglect the second term (i.e. the spin-wave fluctuation) than the partition function of the model 
form a Coulomb gas.

Therefore, the continuous version of the 2d--XY (without spin-wave fluctuation) and the 2d--SG model are dual to each other. Indeed, the 
two models can be mapped onto each other by a suitable duality relation based on the Gaussian integration which inverts the coupling of the 
derivative term ($\beta^2 \sim J/T$).

\subsubsection{Charged superfluid}
Let me repeat the previous calculation for the two-dimensional massive sine-Gordon (2d--MSG) model 
\begin{equation}  
\label{2dmsg}
{Z}_{\mathrm{2d-MSG}} =  
{\mathcal N} \int {\mathcal D} [\varphi] 
\exp\left[- \int {\rm d}^2 r \, \left( \frac12\, (\partial_{\mu} \varphi)^2  + \hf M^2 \varphi^2 + u \cos(\beta \, \varphi)  \right)
\right].
\end{equation}
The partition function \eq{2dmsg} can be identically rewritten as the partition function of the equivalent gas of topological excitations 
\begin{align}  
\label{2dmgte}
{Z}_{\mathrm{2d-MSG}} =  
\sum_{\nu_+,\nu_- =0}^\infty  \frac{(u/2)^{\nu_+}(u/2)^{\nu_-}}{(\nu_+)! (\nu_-)!}  
\left(\prod_{j=1}^{\nu_{+} + \nu_{-}} \int {\rm d}^2 r_j \right) 
\exp{\left[-\beta^2 \sum_{j < k=1}^{\nu_+ + \nu_-} \rho_{j} \rho_{k}  A_{jk} \right]}  \,, 
\end{align}
where the interaction potential between the vortices reads as \cite{layered_megnetic_supercond},
\begin{align} 
A_{\alpha \, \gamma} = \frac{1}{2\pi} \left[K_0\left(\frac{r_{\alpha \gamma}}{\lambda_{\rm eff}}\right) - K_0\left(\frac{a}{\lambda_{\rm eff}}\right)\right] 
= \left\{ \begin{array}{cc}  
-\frac{1}{2\pi} \ln\left(\frac{r_{\alpha \gamma}}{a}\right) &  
\quad (r_{\alpha \gamma} \ll \lambda_{\rm eff}) \\[2ex] 
\frac{1}{2\pi} \ln\left(\frac{\lambda_{\rm eff}}{a}\right) & 
\quad (r_{\alpha \gamma} \gg \lambda_{\rm eff}) 
\end{array} \right. 
\end{align} 
with $r_{\alpha \gamma} = \vert \vec{r}_{\alpha} - \vec{r}_{\gamma}\vert$ and $K_0(r)$ stands for the modified Bessel function of 
the  second kind, $a$ is the lattice spacing which serves as an UV cutoff and an effective screening length $\lambda_{\rm eff}$ is 
introduced \cite{PiVa2000,BlEtAl1994,ReEtAl1996} which is related inversely to the mass  $\lambda^{-1}_{\rm eff} = M$. The relation 
$K_0(r) = -\ln(r) + \ln 2 -\gamma_{\rm E} + {\cal O}(r)$ has been used in the derivation of the asymptotic short- and  long-range forms 
and only the leading logarithmic terms are indicated ($\gamma_{\rm E} = 0.577216\dots$ is Euler's constant). Thus, the 2d-MSG 
model is equivalent to the 2d Yukawa gas \cite{PiVa2000} and to the so-called 2d frustrated XY model which is identical to 
Eq.~\eq{free_energy_london_d2_A} and responsible for the description of the vortex dynamics for a real superconducting film 
(charged superfluid) \cite{Pe1964,dG1966}.

\subsection{Models in $d=3$ dimensions}
The partition function of the three-dimensional sine--Gordon (3d--SG) model is
\begin{equation}  
\label{3dsg}
{Z}_{\mathrm{3d-SG}} =  
{\mathcal N} \int {\mathcal D} [\varphi] 
\exp\left[- \int {\rm d}^3 r \, 
\left( \frac12\, (\partial_{\mu} \varphi)^2 + u \cos(\beta \, \varphi)  \right)
 \right]
\end{equation}
where $\varphi \in [-\infty,\infty]$ is a one-component scalar field, $(\partial_{\mu}\varphi)^2 \equiv\sum_{\mu=1}^3 (\partial_{\mu}\varphi)^2$.
The partition function of the equivalent gas of topological excitations reads as 
\begin{equation}  
\label{3dgte}
{Z}_{\mathrm{3d-SG}} =  
\sum_{\nu_+,\nu_- =0}^\infty  \frac{(u/2)^{\nu_+}(u/2)^{\nu_-}}{(\nu_+)! (\nu_-)!}  
\left(\prod_{j=1}^{\nu_{+} + \nu_{-}} \int {\rm d}^3 r_j \right) 
\exp{\left[\frac{\beta^2}{2(\Omega_3)} \sum_{j < k=1}^{\nu_+ + \nu_-} 
\sigma(r_j) \,\, 
\frac{1}{r_{j k}} \,\, 
\sigma(r_k)  
\right]} \,,
\nonumber
\end{equation}
where $\Omega_3$ is the three-dimensional solid angle. Since the equivalence of the sine--Gordon field theory and the Coulomb gas 
holds in arbitrary dimensions, the partition function \eq{3dgte} is equivalent to the partition function of the 3d-CG  
\begin{eqnarray}
\label{3dcg}
{Z}_{\mathrm{3d-CG}} =
\sum_{\nu_+,\nu_- =0}^\infty  \frac{(z_+)^{\nu_+}(z_-)^{\nu_-}}{(\nu_+)! (\nu_-)!}  
\left(\prod_{j=1}^{\nu_{+} + \nu_{-}} \int {\rm d}^3 r_j \right) 
\exp{\left[\frac{1}{2 k_{\rm B} T} 
\sum_{j < k=1}^{\nu_+ + \nu_-} 
\sigma(r_j) \,\, 
\frac{1}{r_{j k}} \,\, 
\sigma(r_k)  
\right]}
\end{eqnarray}
where $\sigma_\alpha = \pm 1$,  $z$ is the dimensionful fugacity, $T$ is the 
dimensionful temperature and the interaction potential between two point-like charges depends on their relative distance 
($r_{\alpha\beta} = \vert \vec{r}_{\alpha} - \vec{r}_{\gamma}\vert$). The dimensionful frequency parameter $\beta^2$ of the 3d--SG model 
can be identified as the inverse of the dimensionful temperature of the equivalent 3d--CG, $\beta^2 \equiv \Omega_3 /(k_{\rm B} T)$ and 
again the Fourier amplitude plays the role of the fugacity, $u/2\sim z$.

The 2d--SG and the 2d--XY model belong to the same universality class, however, this is not necessary true for the 3d counterparts 
since the topological defects of the XY model are point-like objects in $d=2$ but $d-1$ surfaces in higher dimensions, e.g. vortex lines 
(or loops) in three dimensions. The partition function of the 3d--XY model taken  in the continuum limit reads as
\begin{align}
\label{3dxy}
{Z}_{\mathrm{3d-XY}} &= 
\int {\mathcal D} [\theta] 
\exp\left[\frac{J}{k_{\rm B} T}
\sum_{<x,y>} \, \cos\left(\theta_x - \theta_y  \right)
\right]
\nn &\approx {\cal N}\int {\mathcal D} [\theta] 
\exp\left[- \int {\rm d}^3 r \, 
\left( \frac{J}{2 k_{\rm B}T}\, (\partial_{\mu} \theta)^2 
\right)
\right]\,,
\end{align}
where $\theta \in [0,2\pi]$. Let us note, Eq.\eq{3dxy} is equivalent to the 3d GL theory of superconductivity 
\cite{Gi1952,BlEtAl1994,ChDuGu1995,RESCALE} taken in the London-type approximation in the absence of electromagnetic 
fields \eq{free_energy_london}. The partition function of the corresponding gas of topological excitations (vortex-loop gas) is 
\cite{savit,iso3DVLG,Pi1995prb}
\begin{align}
\label{3vlg}
{Z}_{\mathrm{3d-VLG}} =&
\sum_{\nu_+,\nu_- =0}^\infty  \frac{1}{(\nu_+)! (\nu_-)!}  
\left(\prod_{L=1}^{\nu_{+} + \nu_{-}} \int d^3 r_{L} \,\,  z^{(L)} \right)
\nn &\exp{\left[\frac{J \pi}{2 k_{\rm B} T} 
\sum_{L,L'} \sum_{\alpha,\gamma}
j_{\mu}^{(L)}(r_{\alpha}) \,\,\, 
U(r_{\alpha \gamma}) \,\,\,
j_{\mu}^{(L')}(r_{\gamma})   
\right]}
\end{align}
where the interaction potential is $U(r_{\alpha \gamma}) \approx 1/r_{\alpha \gamma}$ asymptotically. Here the topological excitations 
are vortex lines (currents) and Eq.\eq{3vlg} can be considered as a Biot-Savart law for these ``topological currents'' $j_{\mu}(r)$. Although 
the asymptotic form of the interaction potentials are the same for the 3d--CG and for the 3d--VLG models, the topological defects are 
different, consequently, the 3d--SG and 3d--XY models belong to different universality classes.

It has been argued that the field theory equivalent to the 3d--XY model is a QED-type Abelian model which has the following partition 
function (see Eq.(3.11) of \cite{savit})
\begin{eqnarray}
\label{3qed}
{Z}  = {\cal N}
\sum_{j_{\mu}} \int {\cal D}[A_{\mu,l}]
\exp{\left[\sum_{\mu,\nu,l}
-\frac12 \frac{k_{\rm B} T}{J} 
F_{\mu \nu,l} \, F_{\mu \nu, l} 
+ i 2 \pi j_{\mu,l} A_{\mu,l}   
\right]}.
\end{eqnarray}
with integer-valued currents $j_{\mu}$ and $F_{\mu \nu,l} = \partial_{\mu} A_{\nu,l} - \partial_{\nu} A_{\mu,l}$. 
The above QED-type quantum field theory is not a sine--Gordon type scalar model. Therefore, one should conclude that the 
3d--SG and the 3d--XY are not the dual theory of each other.

\subsection{Layered models}
Let me discuss the layered sine--Gordon (LSG) model \eq{lsg} with two different couplings between the layers (i.e. different mass matrices
couple the field components). The LSG model with a Josephson-type mass matrix \eq{j-lsg} has been constructed from the 3d--SG 
model by a suitable discretization of the derivative term in one direction. The LSG model with a magnetic-type mass matrix \eq{m-lsg}
interpolates between the massive and massless SG models (for $N=1$ layer the LSG model is equivalent to the massive SG and for 
$N\to \infty$ it becomes the massless SG). Let me note that LSG models with Josephson and magnetic couplings have the same form 
for $N=2$ which is my starting point. The partition function of the $2$-layer LSG model reads as \cite{layered_josephson_supercond},
\begin{align}
\label{LSG}
{Z}_{\mathrm{2-LSG}} =  
{\mathcal N} \int {\mathcal D} [\varphi] 
\exp\left[\int {\rm d}^2 r \, 
\left(\frac12 \sum_{n=1}^{2}  (\partial_{\mu} \varphi_n)^2 
+ \frac12  J (\varphi_{2} -\varphi_1)^2 
+ \sum_{n=1}^2 u \cos(\beta\varphi_n)  
\right)
\right]
\end{align}
where $\varphi\in [-\infty,\infty]$. The LSG model with Josephson type coupling has been proposed as a candidate model for the 
description of the vortex properties of layered superconductors \cite{PiVa1992,PiVaBa1992} (in the presence of Josephson coupling). 
In order to be able to decide whether this statement is correct or not let me study he partition function of the equivalent gas of topological 
excitations of the 2-LSG model which reads as \cite{layered_josephson_supercond}
\begin{eqnarray}
\label{lsggte}
{Z}_{\mathrm{2-LSG}} &=& {\mathcal N}\,
\sum_{\nu_+,\nu_- =0}^\infty  \frac{(u/2)^{\nu_+}(u/2)^{\nu_-}}{(\nu_+)! (\nu_-)!}  
\left(\prod_{j=1}^{\nu_{+} + \nu_{-}} \int {\rm d}^2 r_j \right) \nn
&&\exp\left[-\frac{\beta^2}{2} 
\sum_{j < k=1}^{\nu_+ + \nu_-} 
\sigma_{j} \, \sigma_{k}   
\left\{ \delta_{n_{j}n_{k}} 
A(r_{j k}) +
(1 - \delta_{n_{j}n_{k}}) \,
B(r_{j k}) \right\}
\right] 
\end{eqnarray}
where the asymptotic forms of the in-plane ($A$) and inter-plane ($B$) interaction potentials are \cite{layered_josephson_supercond}
\begin{subequations}
\label{intpot_limits}
\begin{eqnarray}
\label{intpot_intra_short}
A(r_{\alpha \gamma} \ll \lambda_{\mathrm{eff}}) \, &\sim& \, -\frac{1}{2\pi} \,
\ln\left(\frac{r_{\alpha \gamma}}{a}\right),
\\
\label{intpot_intra_long}
A(r_{\alpha \gamma} \gg \lambda_{\mathrm{eff}}) \, &\sim& \, -\frac{1}{2\pi} \,
\left( \frac{1}{2} \, \ln\left(\frac{r_{\alpha \gamma}}{\lambda_{\mathrm{eff}}}\right)
+\, \ln\left(\frac{\lambda_{\mathrm{eff}}}{a}\right) + 
\frac12 \, \ln(2) - \frac12\, \gamma_{\rm E} \right),
\\
\label{intpot_inter_short}
B(r_{\alpha \gamma} \ll \lambda_{\mathrm{eff}}) \, &\sim& \, 0,
\\
\label{intpot_inter_long}
B(r_{\alpha \gamma} \gg \lambda_{\mathrm{eff}}) \, &\sim& \, -\frac{1}{2\pi} \,
\left( \frac{1}{2} \, \ln\left(\frac{r_{\alpha \gamma}}{\lambda_{\mathrm{eff}}}\right)
+ \frac12 \, \ln(2) - \frac12\, \gamma_{\rm E} \right),
\end{eqnarray}
\end{subequations}
where $\lambda_{\mathrm{eff}} = 1/\sqrt{2J}$ and $a$ is the short-distance UV cutoff. If one extends the partition function \eq{lsggte} 
for $N>2$ then the magnetic and the Josephson type cases become different. For example, the LSG model \eq{lsg} with 
magnetic type mass matrix \eq{m-lsg} (for arbitrary number of layers) is equivalent to the layered GL theory with magnetic coupling 
\eq{free_energy_london_discrete_A}, the layered Yukawa gas (extension of \eq{lsggte} for arbitrary numbers of layers with magnetic
interaction), and the so-called layered frustrated XY model where the frequency $\beta^2$ is related inversely to the temperature.
On the contrary, the LSG model \eq{lsg} with Josephson type mass matrix \eq{j-lsg} is equivalent to the layered version of 3d-CG.

Let me turn to the layered version of the 3d--XY model. The partition function of the layered XY (LXY) model in continuum limit reads as 
\begin{equation}
\label{lxy}
{Z}_{\mathrm{LXY}} = 
{\cal N}\int {\mathcal D} [\theta] 
\exp\left[- \int {\rm d}^2 r \, \left(\sum_{n=1}^2 {\frac12} 
J_{\parallel} \, [(\partial_x \theta_{n})^2 + (\partial_y \theta_{n})^2]
+  J_{\perp} [1-\cos(\theta_{2} - \theta_{1})] \right)
\right],
\end{equation}
where $\theta_n \in [0,2\pi]$ is considered as a continuous variable in the xy-plane but discrete in the perpendicular direction. The 
partition function \eq{lxy} is equivalent to the layered GL model in the absence of electromagnetic fields and in the London limit 
\eq{free_energy_discrete_london}. After Taylor-expanding the cosine in \eq{lxy} and keeping only the quadratic term, the partition 
function of the LXY model reduces to
\begin{equation}
\label{lxy2}
{Z}_{\mathrm{LXY}} \approx
{\cal N}\int {\mathcal D} [\theta] 
\exp\left[- \int {\rm d}^2 r \, \left(\sum_{n=1}^2 {\frac12} 
J_{\parallel} \, [(\partial_x \theta_{n})^2 + (\partial_y \theta_{n})^2]
+ \frac12 J_{\perp} (\theta_{2} - \theta_{1})^2 \right)
\right].
\end{equation}
The decisive question is whether the LXY and the LSG model (with Josephson type interlayer coupling) belong to the same universality class. 
On the one hand, one can argue that they should do so since the layered models consist of 2d--XY and 2d--SG structures which coupled by 
a similar quadratic term and the 2d models are dual to each other. On the other hand, one can argue that this conjecture is wrong because 
in the continuum limit ($N\to \infty$), the layered models become the discretised version of the corresponding 3d models which belong to different 
universality classes. In order to answer this question one can compare the equivalent gases of topological excitations. The partition function of the 
gas of topological excitation corresponds to the LXY model \cite{Pi1995prb} has been constructed and reads as (see also Eq.(1) of \cite{pierson}) 
\begin{equation}
\label{lvg}
{Z}_{\mathrm{LXY}} = \sum_{\nu =0}^{\infty} \frac{z^{2\nu}}{(\nu !)^2} 
\sum_{n_1=1}^2 \int {\rm d}^2 r_1 
\, \dots \,  \sum_{n_{2\nu}=1}^2 \int {\rm d}^2 r_{2\nu} \,
\sum_{\scriptstyle \sigma_1, \dots, \sigma_{\nu}}
\exp\left(-\frac{1}{2k_{\rm B} T} \, \sum_{\alpha \neq \beta} 
\sigma_\alpha \, \sigma_\beta \, V(r_{\alpha\beta}, \,n_{\alpha\beta}) 
\right),
\end{equation}
where $\sigma_\alpha = \pm 1$ is the charge of the $\alpha$th vortex, $a$ stands for the lattice spacing and the interaction 
potential $V$ between two vortices depends on their relative distance $r_{\alpha\beta}$ within the two-dimensional planes 
($r_{\alpha\beta} = \vert \vec{r}_{\alpha} - \vec{r}_{\beta}\vert$) and on the distance $n_{\alpha\beta}$ across the planes
($n_{\alpha\beta} = \vert n_\alpha -n_\beta \vert$), where $n_\alpha$ is the layer in which the $\alpha$th vortex is located. 
If one neglects interactions between vortices separated by more than one layer this results in intra- and interlayer interaction 
potentials which have commonly accepted short- and long-range asymptotic forms given by (see, Eqs.~(2) and (3) of \cite{pierson}) 
\begin{subequations}
\label{int_pot}
\begin{eqnarray}
\label{int_pot_intra}
V(r_{\alpha\beta}, \, n_{\alpha\beta}=0) &=& 
- \ln\left( \frac{r_{\alpha\beta}}{a} \right) -
\sqrt{\lambda} \,\, \frac{r_{\alpha\beta} - a}{a},
\\[2ex]
\label{int_pot_inter}
V(r_{\alpha\beta}, \, n_{\alpha\beta}=1) &=& 
b \, \sqrt{\lambda} \,\, \frac{r_{\alpha\beta}}{a}\,,
\end{eqnarray}
\end{subequations}
with a coupling $\lambda \sim a^2 J_{\perp}/J_{\parallel}$ where $b$ is a constant of order unity. The intralayer interaction between the 
vortices is logarithmic for short distances, as in the case of the usual 2d--CG, but linear for large distances. The interlayer interaction is always 
linear and similar to the long-range intralayer interaction but with an opposite sign. Within a layer, vortices of opposite charge attract, whereas 
the positive prefactor of the linear term in the interlayer interaction implies the formation of vortex stacks of same charges.

Therefore, one should conclude that the following models, the LSG with Josephson interlayer coupling \eq{j-lsg} and the LXY \eq{lxy2} model 
(which is equivalent to the layered GL with Josephson coupling \eq{free_energy_london_discrete}) belong to different universality classes, 
since the asymptotic behavior of the interaction potentials of  Eq.\eq{lsggte} and of Eq.\eq{lvg} are different, logarithmic for the LSG and linear 
for the LXY model. Thus, the assumption that the LSG model \eq{lsg} with Josephson type mass matrix \eq{j-lsg} is suitable for the description 
of the vortex dynamics of layered superconductors with Josephson interlayer coupling is rather questionable. A brief summary of equivalent
models for the Josephson coupled case is shown in \tab{tab1}.
\begin{table}[htb]
\begin{center}
\begin{minipage}{15cm}
\begin{center}
	\footnotesize
\begin{center}
\begin{tabular}{|c||c|c|c|c|c|c|c|}
\hline
&&&&&&&\cr
$N=\infty$ \,\, $\Rightarrow$ & 3d-CG \eq{3dcg} & = & 3d-SG \eq{3dsg} &$\neq$ &  3d-GL \eq{free_energy_london} & $\approx$ & 3d-XY \eq{3dxy}  \cr
&&&&&&&\cr
\hline
&&&&&&&\cr
$1<N<\infty$  $\Rightarrow$ & layered CG & = & \makecell{Josephson-\\LSG \eq{j-lsg}} & $\begin{array}{c} ? \\  \neq \end{array}$ & \makecell{Josephson \\ layered GL
\eq{free_energy_london_discrete}} & $\approx$ & layered XY \eq{lxy2} \cr
&&&&&&&\cr
\hline
&&&&&&&\cr
$N=1$ \,\, $\Rightarrow$ & 2d-CG \eq{2dcg} & = & 2d-SG \eq{2dsg} & = &  2d uncharged GL \eq{free_energy_london_d2}& $\approx$ &  2d-XY  \eq{2dgl} \cr
&&&&&&&\cr
\hline
\end{tabular}
\end{center}
\caption{\label{tab1} Equivalent models for the Josephson type interlayer coupling. 
}
\end{center}
\end{minipage}
\end{center}
\end{table}

Let me turn the attention to magnetically coupled layered modes. 
The interaction potentials \eq{intpot_limits} have the same asymptotic behavior as the vortices of magnetically coupled superconducting 
layers \cite{BlEtAl1994,BuFe1990,KoVi1991,Cl1991} [for the intralayer and interlayer interactions see Eqs. (86) and (89) of Ref. \cite{Cl1991}, 
under the substitution $\Lambda_D = \Lambda_s/N$]. This observation shows that the LSG model \eq{lsg} with magnetic type mass matrix \eq{m-lsg} 
is suitable to describe the vortex dynamics in magnetically coupled layered systems where no Josephson but magnetic interlayer interaction 
is assumed between vortices of neighbouring layers. A few remarks are now in order.  
(i) In the general N-layer case, the prefactor $(N-1)/N$ appearing in the intralayer interaction (for $N=2$ it is $\hf$ in \eq{intpot_intra_long}) 
indicates the existence of vortices with fractional flux.
(ii) For the case $N=1$, there exists no interlayer interaction, and the intralayer potential is logarithmic for small distances and vanishes for large 
distances. Consequently, there are always free, non-interacting vortices  in the model which push the KTB transition temperature to zero.  
The LSG model \eq{m-lsg} for a single layer reduces to the 2d-MSG model where the periodicity in the internal space is broken and the 
KTB transition is absent.  
(ii) In the bulk limit $N\to\infty$, the effective screening length and the interlayer interaction disappear ($\lambda_{\rm eff}\to 0$,  
$B_{\alpha \gamma}\to 0$), and the intralayer potential has a logarithmic behaviour with full flux, thus the LSG model \eq{m-lsg}
predicts the same behaviour as that of the pure 2d-SG model with $T^{(\infty)}_{\rm KTB} = T^{\star}_{\rm KTB}$.  
A brief summary of equivalent models for the magnetically coupled case is shown in \tab{tab2}.
\begin{table}[htb]
\begin{center}
\begin{minipage}{15cm}
\begin{center}
	\footnotesize
\begin{center}
\begin{tabular}{|c||c|c|c|c|c|c|c|}
\hline
&&&&&&&\cr
$N=\infty$ \,\, $\Rightarrow$ & 2d-CG \eq{2dcg} & = & 2d-SG \eq{2dsg} & = &  2d-GL \eq{free_energy_london_d2}  & $\approx$ &  2d-XY \eq{2dgl} \cr
&&&&&&&\cr
\hline
&&&&&&&\cr
$1<N<\infty$  $\Rightarrow$ & layered YG & = & \makecell{magnetic-\\LSG \eq{m-lsg}} & = & \makecell{magnetic \\layered GL \eq{free_energy_london_discrete_A}}
& $\approx$ & \makecell{layered \\ frustrated XY} \cr 
&&&&&&&\cr
\hline
&&&&&&&\cr
$N=1$ \,\, $\Rightarrow$ & 2d-YG \eq{2dmgte} & = & 2d-MSG \eq{2dmsg} & = &  2d charged GL \eq{free_energy_london_d2_A} & $\approx$ & 2d frustrated XY \cr
&&&&&&&\cr
\hline
\end{tabular}
\end{center}
\caption{\label{tab2} Equivalent models for the magnetic type interlayer coupling. 
}
\end{center}
\end{minipage}
\end{center}
\end{table}
One of the goals of this lecture note is to show how one can determine the phase structure of these 2d, 3d, and layered models in the framework of FRG.
A typical example for such FRG study is presented  in Ref.~\cite{prl_coupled_xy} where the effect of a linear tunneling coupling between two-dimensional 
systems, each separately exhibiting the topological (KTB) transition is studied. It was found that in the uncoupled limit, there are two phases: one where 
the one-body correlation functions are algebraically decaying and the other with exponential decay. When the linear coupling is turned on, a third 
KTB-paired phase emerges, in which one-body correlations are exponentially decaying, while two-body correlation functions exhibit power-law decay. 
In Ref.~\cite{prl_coupled_xy} numerical simulations in the paradigmatic case of two coupled XY models at finite temperature was performed, finding 
evidences that for any finite value of the interlayer coupling, the KTB-paired phase is present. The complete picture of the phase diagram using the FRG 
approach was presented in Ref.~\cite{prl_coupled_xy}. 

The vortex dominated properties of high transition temperature superconductors can be verified by several experimental techniques as an
example one can mention the so called electrical transport measurement method which can be used to investigate the length-scale dependence 
and critical behaviour of vortices in layered systems.

\subsection{The $O(2)$ model}
In this short subsection I show the connection between the $O(2)$ scalar theory and the previously discussed two-dimensional 
models \cite{amplitude_fluct}. The Lagrangian of the $O(2)$ model reads as 
\bea
\label{o2}
{\cal L} = \hf (\partial_\mu \underline\varphi)^2 + \hf g_2 \underline\varphi^2 + \frac{1}{4!} g_4 \underline\varphi^4 + ... \,,
\hskip 1cm \underline\varphi = (\varphi_1, \varphi_2)
\eea
where the two real scalar fields ($\varphi_1, \varphi_2$) can be rewritten as a single complex one
\bea
\phi = \varphi_1 + i \varphi_2, \hskip 0.2cm \phi^\star = \varphi_1 - i \varphi_2 \hskip 0.5cm \to \hskip 0.5cm 
{\cal L} = \hf (\partial_\mu \phi) (\partial^\mu \phi^\star) + \hf g_2 (\phi \phi^\star) + \frac{1}{4!} g_4 (\phi \phi^\star)^2 + ...
\eea
and the complex field can be parametrized by an amplitude ($\rho$) and a phase ($\theta$)
\bea
\label{o2_rho_theta}
\phi = \sqrt{\rho} e^{i\theta}, \hskip 0.2cm \phi^\star = \sqrt{\rho} e^{-i\theta} \hskip 0.5cm \to \hskip 0.5cm 
{\cal L} = \frac{1}{8\rho} (\partial_\mu \rho)^2 + \hf \rho (\partial_\mu \theta)^2 + \hf g_2 \rho + \frac{1}{4!} g_4 \rho^2 + ...
\eea
which is identical to \eq{free_energy_2} using the notation $\psi_0 \equiv \sqrt{\rho}$. Important to note that the angle 
$\theta$ is a compact field, so, the integration measure should be chosen properly in the path integral of the model.
The Lagrangian \eq{o2_rho_theta} can also be derived by using the identification $\varphi_1 = \sqrt{\rho} \cos(\theta)$,
$\varphi_2 = \sqrt{\rho} \sin(\theta)$ in \eq{o2}. In summary, neglecting the amplitude fluctuations, the original definition of the 
$O(2)$ model reduces to 
\bea
\label{no_amplitude}
\partial_\mu \rho = 0 \hskip 0.5cm  \to \hskip 0.5cm {\cal L} = \hf \rho (\partial_\mu \theta)^2.
\eea
Thus, in the absence of amplitude fluctuations, the two-dimensional $O(2)$ theory is 
equivalent to the uncharged 2d-GL theory taken in the London limit, i.e., Eq.~\eq{free_energy_london_d2} which is assumed to be in the 
universality class of the sine-Gordon, XY and Coulomb-gas models in $d=2$ dimensions. The effect of amplitude fluctuations on the 
phase structure could depend on the dimensionality.

\newpage

\plainsection{Sine-Gordon models in high energy physics}
\label{sec_sg_in_high_energy}
So far, the application of SG type models is considered in low dimensions (mostly in $d=2$). In this section
I mention possible situations where periodic scalar fields can play a role in $d=4$ dimensions. These cases
can be associated to a particular energy (or length) scale such as (i) the transplanckian physics of the early 
Universe above the Planck scale, (ii) physics of large extra dimensions, (iii) axion physics, (iv) the cosmic 
inflation at the GUT scale, (v) the Higgs physics at the Electroweak scale. In these cases, scalar fields 
naturally appear which opens the door for possible applications of sine-Gordon type models.

\subsection{Asymptotically Safe Quantum Gravity}
The quantum field theory of gravity, i.e., Quantum Einstein Gravity (QEG) is perturbatively 
non-renormalizable. It requires infinitely many unknown parameters to be set by experiment.  
A possible solution to perform renormalization is the use of a nonperturbative treatment. 
Indeed, nonperturbative renormalizability, which is also referred to as Asymptotic Safety (AS), 
provides us with a nontrivial high energy, i.e., ultraviolet (UV) fixed point of the RG flow. 
The RG flow leads to a finite number of UV-attractive couplings; so, it is sufficient to perform 
only a finite number of measurements. In other words, it controls the UV behavior of the 
dimensionless couplings. They do not need to be small or tend to zero in the UV limit but tend 
to finite values at the nontrivial UV fixed point. It was shown in \cite{reuter} that for the simplest 
truncation of QEG which is the Einstein--Hilbert action, such a nontrivial fixed point is indeed 
present. Up to the present, many different lecture notes have already confirmed that the AS scenario 
is possible, for a recent review, I refer to~\cite{reuter_saueressig}. For applications to 
cosmology, one consults Ref.~\cite{bonanno_saueressig,alessia}, and for applications to 
black-hole physics and instructive explicit functional RG computations, I refer to 
\cite{cosmo_qeg,quadratic_gravity,qeg1,qeg2,qeg3,qeg4,qeg5,qeg6,qeg7,qeg8,qegIR,matter_matters}.

Although, scalar fields play no direct role in AS gravity but the field independent term does 
and this term has great importance in cosmic inflation, too, where I discuss possible 
application of periodic scalar models. Therefore, it is useful to summarise the cornerstones 
of AS gravity which can be done in the framework of the Einstein-Hilbert truncation of the 
effective average action
\begin{equation}
\label{EH}
\Gamma_k = \frac{1}{16\pi G_k} \int d^4 x \sqrt{-g} (R - 2\Lambda_k) 
\end{equation}
where $g$ is the determinant of the metric tensor, $R$ is the Ricci scalar and the scale-dependent 
parameters are the cosmological constant $\Lambda_k$ and the Newton coupling $G_k$. The 
scale-dependence is analyzed in terms of dimensionless couplings, $\lambda_k \equiv \Lambda_k k^{-2}$, 
$g_k \equiv G_k k^2$ with the help of the $\beta$-functions, see for example \cite{bonanno_saueressig}
\begin{equation}
k \partial_k g_k = \beta_g, \hskip 1cm k \partial_k \lambda_k = \beta_\lambda
\end{equation}
which are calculated by the so called Litim regulator (specified later in the following sections)
\begin{equation}
\beta_g = (2 + \eta_N) g_k, \hskip 1cm \beta_\lambda = (\eta_N -2) \lambda_k 
+ \frac{g_k}{12\pi} \left[ \frac{30}{1-2\lambda_k} -24 - \frac{5}{1-2\lambda_k} \eta_N \right]
\end{equation}
where the anomalous dimension of Newton's constant $\eta_N = G_k^{-1} k\partial_k G_k$ 
is given by
\begin{equation}
\eta_N = \frac{g_k B_1}{1 - g_k B_2}
\end{equation}
where
\begin{equation}
B_1 = \frac{1}{3\pi}\left[ \frac{5}{1-2\lambda_k}  -\frac{9}{(1-2\lambda_k)^2}  - 7 \right] , 
\hskip 1cm B_2 = - \frac{1}{12\pi}\left[ \frac{5}{1-2\lambda_k}  -\frac{6}{(1-2\lambda_k)^2} \right].
\end{equation}

The $\beta$-functions contain the information on fixed points $g_\star$ and $\lambda_\star$ 
of the RG flow where the beta functions vanish simultaneously. They give rise to two fixed 
points: the Gaussian (G) UV fixed point situated at $(g_\star, \lambda_\star) = (0,0)$ and
the non-Gaussian (NG) UV fixed point located at $(g_\star, \lambda_\star) = (0.707,0.193)$.
In addition one can discuss the existence of the IR convexity fixed point.
The existence of the non-Gaussian UV fixed point can solve important problems of quantum 
gravity. In order to find cosmological applications the running RG cutoff $k$ is identified with a 
typical length scale of the system \cite{cosmo_qeg}. There are several types of cutoff identifications 
\cite{cosmo_qeg}, for example, $k \sim t^{-1}$ where $t$ is the cosmic time or $k \sim H(t)$ where 
$H(t)$ is the Hubble parameter or $k \sim T$ where $T$ is the temperature of the cosmic plasma. 
The idea is to use RG running to connect the physics
of various energy scales. For example, one should find the NG fixed point above the Planck 
scale $k \gg m_p =  2.4 \times 10^{27}$ eV, cosmic inflation takes place below the Planck
scale $k = k_{\rm{inf}} = 10^{22}$ eV, the well-known value of Newton's constant is fixed
by laboratory experiments $G_k = G = 6.67 \times 10^{-57}$ eV$^{-1}$  at low-energies 
$k = k_{\rm{lab}} = 10^{-5}$ eV and finally one should mention the accelerated expansion 
of the Universe at present which requires $\Lambda_k = \Lambda = 4 \times 10^{-66}$ eV$^2$
at the scale $k = k_{\rm{Hub}} = 10^{-33}$ eV. The nonperturbative RG (using various 
extension of the Einstein-Hilbert truncation, see for example \cite{quadratic_gravity}) is 
capable to build up connection between these scales and cover many orders of magnitude 
in change of couplings, like the Newton and the cosmological constants. 

If one would like to extend the Einstein-Hilbert \eq{EH} truncation of the effective average action,
one possible way is to incorporate matter fields where the simplest choice is the scalar field. 
Let me consider the following gravity-scalar model 
\begin{eqnarray}
\label{scalar_gravity}
\Gamma_k[\phi] =   \int d^4 x \, \sqrt{-g} \, \left[ \frac{1}{16\pi G_k} R
-\hf g^{\mu\nu} \partial_\mu \phi \, \partial_\nu \phi - V_k(\phi) \right] \,,
\end{eqnarray}
where the scalar potential is usually expanded in terms of the field. If this expansion is terminated 
at the quadratic order, it has the following form \cite{subtractions}
\begin{eqnarray}
\label{scalar_gravity_pot}
V_k(\phi) = V_k(0) + \hf M_k^2 \phi^2,
\hskip 1cm
V_k(0) \equiv \frac{2 \Lambda_k}{16\pi G_k} \,,
\end{eqnarray}
which is one of the simplest scenarios when a single real scalar field is coupled to gravity.  
For a detailed study of scalar fields coupled to asymptotically safe quantum gravity see for 
example \cite{scalar_gravity}. The fixed points of the RG flow for a scalar field in curved 
space with non-minimal coupling is discussed in \cite{scalar_gravity_fixed_points}
where the RG equation for the scalar potential in the so-called Local Potential Approximation 
of the Wetterich RG equation with the Litim cutoff reads as
\begin{eqnarray}
\label{potential_rg_equiation}
k\partial_k V_k(\phi) = \mu_d k^d \frac{k^2}{k^2 + \partial^2_\phi V_k(\phi)} \,,
\end{eqnarray}
with $\mu_d = 1/[(4\pi)^{d/2} \Gamma(d/2+1)]$.  The existence of the Gaussian
(G) and non-Gaussian (NG) fixed points and the RG flow of the full 
(dimensionless) potential is discussed, for example, in
Refs.~\cite{scalar_gravity} and \cite{scalar_gravity_fixed_points} but no
$\beta$ function is given for the field-independent term.

Let me discuss the RG flow of of the cosmological constant in 
the absence of quantum gravity effects, but take into account the RG equation 
\eq{potential_rg_equiation} for the scalar potential \eq{scalar_gravity_pot}.
I use the relation $\tilde V_k(0) \equiv \frac{2 \lambda_k}{16\pi g_k}$ which
connects dimensionless couplings and gives \cite{subtractions}
\begin{equation}
k\partial_k \lambda_k = 8\pi \left( g_k k \partial_k \tilde V_k(0) 
+ \tilde V_k(0) k\partial_k g_k\right)
\end{equation}
In the absence of quantum gravity effects, i.e., assuming a scale-independent 
dimensionful Newton's constant, $G_k = G$, the anomalous dimension vanishes 
because $\eta_N = G^{-1} \, k\partial_k G =0$, and one finds $k \partial_k g_k = 2 g_k$ 
which results in a trivial RG scaling $g_k \sim k^{2}$. The RG flow equation for the 
dimensionless field-independent term obtained from \eq{potential_rg_equiation}
reads as
\begin{equation}
k \partial_k \tilde V_k(0) = \frac{1}{32 \pi^2} \left(\frac{1}{1+\tilde M^2_k} \right) 
- 4 \tilde V_k(0)
\end{equation}
which can be used to obtain the RG flow equation for the dimensionless cosmological constant \cite{subtractions},
\begin{equation}
\label{flow_cosmo}
k \partial_k \lambda_k = \frac{1}{4 \pi} g_k \left(\frac{1}{1+\tilde M^2_k} \right) 
- 2\lambda_k. 
\end{equation}
In this approximation, $g_k$ has a trivial scaling, $g_k \sim k^2$, it tends to infinity in the 
UV limit. The UV scaling of the dimensionless mass term is $\tilde M^2_k \sim k^{-2}$, so, 
it tends to zero in the UV limit. Although the UV Gaussian fixed point formally exists, 
it cannot be reached because the corresponding $\beta$-function diverges in the UV limit, 
$g_k\left(\frac{1}{1+\tilde M^2_k} \right) \to \infty$ if $k\to \infty$. Thus, it is a relevant question 
to ask \cite{subtractions} whether one can apply additional subtraction terms in order to restore 
the Gaussian fixed point in \eq{flow_cosmo}.

\subsection{Periodic Effective Branon Action}
In the framework of models of large extra dimensions, in particular in the so-called Brane 
World Scenario (BWS), elementary particles except for the graviton are localized on 
(3+1)-dimensional branes. Although experimental tests from the Large Hadron Collider 
severely constrain theories of large extra dimensions, the BWS served as one of the simplest 
extensions of the Standard Model. The brane fluctuations of the BWS in a 5th dimensional bulk 
lead to a low energy effective four-dimensional theory, where branons (representing quanta of 
the brane fluctuations) are described by a scalar field living on a flat brane, thus, possible
applications of periodic scalar models can be discussed. For references on branon studies 
see e.g., \cite{Kugo,Bando,Dobado,Cembranos,branon_stabilization,Burnier,branon_dressing}. 

In order to show the construction of an effective description of brane fluctuations, let me start 
with a general setup where a single brane model in large extra dimensions is considered \cite{nondiff}. 
The four-dimensional space-time is embedded in the $D=4+N$ dimensional bulk space.  
In what follows, the brane coordinates are denoted with the indices $\mu,\nu$ and the bulk 
coordinates with $M,N$. In this general framework the coordinates parametrizing 
the points of the bulk are denoted by $X^M=(x^\mu,y^m)$ and the position of the brane in
the bulk is given by $X^M=(x^\mu,Y^m(x))$, so thus $y^m = Y^m(x)$. Let me now switch back
to the simplest case, i.e., for $N=1$ and consider a 5-dimensional Universe with generic 
coordinates $X^M=(x^\mu,y)$, where $x$ are the coordinates on the brane, which is defined 
by the equation $y=Y(x)$. Motivated by scenarios involving confinement on the brane, let me 
consider the following block-diagonal bulk metric \cite{nondiff},
\begin{equation}
g_{MN}=\left(\begin{array}{cc}e^{2\sigma(y)}\eta_{\mu\nu}&0\\0&-1\end{array}\right),
\end{equation}
with the Randall-Sundrum warp factor, $\sigma(y)$ which is assumed to be even in $y$.
If the brane is centered on a Randall-Sundrum warp factor, a typical choice is the absolute 
value function which is non-differentiable \cite{nondiff}, or the differentiable quadratic one \cite{branon_stabilization},
\begin{equation}
\sigma(y)= -a |y|, \hskip 1cm 
\sigma(y)= -\frac{M^2}{2} y^2,
\end{equation}
where $a$ and $M^2$ are constants. Here I suggest SG and MSG type Randall-Sundrum warp factors,
\begin{equation}
\label{sigma}
\sigma(y)=  -u \cos(y), \hskip 1cm
\sigma(y)=  -\frac{M^2}{2} y^2 - u \cos(y).
\end{equation}
The induced metric $h_{\mu\nu}$ on the brane is 
\begin{equation}
\label{induced}
h_{\mu\nu}(x)=\partial_\mu X^M\partial_\nu X^N g_{MN}(X)=e^{2\sigma(Y)}\eta_{\mu\nu}-\partial_\mu Y\partial_\nu Y,
\nonumber
\end{equation}
and, if $f^4$ is the brane tension, the brane action is then
\begin{eqnarray}
S_{brane} =-f^4\int d^4x\sqrt{-h} = -f^4\int d^4x~e^{4\sigma(Y)}
\left( 1-\frac{1}{2}e^{-2\sigma(Y)}\eta^{\mu\nu}\partial_\mu Y\partial_\nu Y
+\cdots\right), \nonumber
\end{eqnarray}
where dots represent higher orders in derivatives of $Y$, which will be disregarded in the framework 
of the gradient expansion. The dynamical variable is the canonically normalized branon field $\phi=f^2Y$, 
with mass dimension 1, and the classical brane ground state is $Y=0$. The resulting effective action for 
branons is then 
\begin{equation}
S_{branon}=\int d^4x\left( \frac{e^{2\sigma(\phi)}}{2}\partial^\mu\phi\partial_\mu\phi-f^4e^{4\sigma(\phi)}\right).
\end{equation}
For the details of the derivation see \cite{branon_stabilization}. If one takes the choice of the 
absolute value function for the Randall-Sundrum warp factor then the Liouville-type terms in the 
potential and in the wave function renormalization depend on the absolute value of the scalar field, 
i.e., it is non-differentiable. Thus, it is a natural question to ask whether the non-analitycal behavior 
of the potential conflicts with its quantisation and renormalization \cite{nondiff}.

The Randall-Sundrum warp factor with an SG type choice results in a periodic, and with an MSG type 
one leads to a polynomial scalar field theory. However, in the latter case if the mass term and the 
Fourier amplitude are small, the exponential of the Liouville term can be expanded in Taylor 
series and keeping the linear term only, one finds an MSG type scalar model. This motivates the 
use of SG and MSG type models in gravity-scalar systems \eq{scalar_gravity}, thus the field-dependent 
part of the potential in \eq{scalar_gravity_pot} can be replaced by SG and MSG type models.

\subsection{Periodic Axion potential}
My next example for applications of sine-Gordon type scalar field theory in higher dimensions is related to the  so called axion. Constraints
from symmetry and renormalizability on the standard model QCD action allows to extend it by a CP violating term. However, experimental
data do not favour such an extension although the standard model Lagrangian is not CP symmetric, so, QCD could be CP violating as well.
Peccei and Quinn proposed a mechanism and introduced a new hypothetical scalar field with $U(1)$ symmetry in order to build up a CP 
conserving theory from a model with massive fermions coupled to a non-Abelian gauge field \cite{axion}. The axion appears as a phase of a 
Goldstone mode for a complex scalar $\Phi$ with a vacuum expectation value $<\Phi> = f e^{i\theta}$ which corresponds to the spontaneous break 
down of the $U(1)$ symmetry at the scale $f$. Integrating over the QCD degrees of freedom one arrives at the following effective action
\begin{gather}
S = \int d^4 x \left(\frac{f^2}{2} \partial_\mu \theta \partial^\mu \theta + u [1-\cos(\theta)]\right) 
= \int d^4 x \left(\frac{1}{2} \partial_\mu \phi \partial^\mu \phi + u [1-\cos(\beta \phi)]\right), 
\nn \phi = f \theta, \hskip 0.5cm  \beta = 1/f 
\end{gather}
where a periodic potential appears naturally and the rescaling of the field has been done by using the assumption that $f$ is independent
of the spacetime. Thus, axion physics motivates further the use of periodic scalar models in gravity-scalar systems \eq{scalar_gravity}.
In addition, it was shown in Ref.~\cite{axion_flattening} that the axion potential flattens out under RG transformations which were taken 
in the Local Potential Approximation. It is, however, important to clarify whether the axion potential flattens out if the RG study 
is performed beyond the Local Potential Approximation \cite{d_dim_cg_sg}.

\subsection{Periodic inflationary potential}
Another possible application of the higher dimensional periodic, i.e. sine-Gordon type scalar field theory 
is inflationary cosmology \cite{d_dim_cg_sg,sg_higgs_inflation,rg_inflation}. 
The standard model of cosmology explains the exponentially fast expansion
\cite{inflation,density-fluct,slow-roll} of the early Universe, and describes the observed accelerated 
expansion of the Universe at present \cite{accelerated_expansion_today_1,accelerated_expansion_today_2}.

As a first step, let me discuss the latter case, i.e., the accelerated expansion of the Universe at present.
While, in ordinary particle physics, a constant, field-independent term of the potential carries no physical 
meaning, it has great importance in the case of gravity as it was shown in \eq{EH}. For example, 
in order to describe the observed accelerated expansion of the Universe at present a possible solution is the 
inclusion of a constant term into the Einstein-Hilbert action \eq{EH}. In this case Einstein's equation reads as 
(in the absence of matter),
\begin{equation}
\label{einstein_eq2}
G_{\mu\nu} = R_{\mu\nu}-\hf R g_{\mu\nu} = - \Lambda g_{\mu\nu}
\end{equation}
where $R$ is the scalar curvature and $\Lambda$ is the cosmological constant which is assumed to be related 
to dark energy \cite{dark_energy_1,dark_energy_2,dark_energy_3,dark_energy_4,dark_energy_5} and is 
expected to cause the accelerated expansion of the universe observed today. Indeed, one can use the
Friedmann--Lema\^{\i}tre--Robertson--Walker (FLRW, see Ref.~\cite{FLRW_1,FLRW_2,FLRW_3,FLRW_4,baumann}) 
metric (in our units, the speed of light is $c \equiv 1$ and $\hbar \equiv 1$),
\beq
g_{\mu\nu} = \mr{diag}(-1,a^2,a^2,a^2),
\hskip1cm a=a(t), \hskip1cm 
g^{\mu\nu}= \mr{diag}(-1,a^{-2},a^{-2},a^{-2}),
\eeq
where the scale factor $a(t)$ of the expanding homogeneous and isotropic Universe can be calculated 
which results in an exponentially fast expansion. Indeed, substituting the FLRW metric into the Einstein 
equation \eq{einstein_eq2} and assuming a flat Universe, one finds the Friedmann equation which results 
in an exponentially fast expansion 
\begin{align}
\left(\frac{\dot a}{a} \right)^2 - \frac{\Lambda}{3} = 0 \hskip 0.2cm \implies \hskip 0.2cm
a(t) \sim \exp(\sqrt{\Lambda/3} \, t).
\end{align}

Exponential expansion of the early universe can be explained by cosmic inflation, a theory which is 
developed to explain major issues such as the origin of the large-scale structure, the flatness of the 
universe, the horizon problem, the absence of magnetic monopoles and in general properties of Cosmic Microwave 
Background Radiation (CMBR) \cite{inflation}.  A very comprehensively studied work hypothesis is that a 
hypothetical scalar field, i.e., the inflaton particle, is responsible for inflation which is caused by the 
slow-roll motion starting from a metastable false vacuum towards the real vacuum \cite{slow-roll}. 
Indeed, the key observation is that scalar fields can mimic the equation of state for negative pressure, 
thus they represent an excellent model for inflation. Various types of scalar potentials have been proposed 
in inflationary cosmology. Let me consider the simplest of these scenarios which is provided by the slow-roll 
single-field models with minimal kinetic terms \cite{baumann,encyc,lyth_2} which is the action \eq{scalar_gravity} 
discussed for gravity-scalar systems, 
\begin{equation}
\label{EH_and_matter}
S = \int d^4x \sqrt{-g} \left[\frac{1}{16\pi G} R +{\cal L}_\phi \right], \hskip 1cm
{\cal L}_\phi=-\hf g^{\mu\nu} \partial_\mu \phi \, \partial_\nu \phi -V(\phi) \,,
\end{equation}
and I assume an expanding homogeneous and isotropic Universe (with flat curvature), so, one can rely 
on the FLRW metric, $\sqrt{-g}=\sqrt{-\det(g_{\mu\nu})}=a^3$ and the time-dependence of the scalar factor 
$a(t)$ is given by the Einstein equation
\beq
\label{einstein_eq}
G_{\mu\nu}= R_{\mu\nu}-\hf R g_{\mu\nu}=8\pi G T_{\mu\nu}
\eeq
where the stress energy tensor is calculated from the matter (scalar) fields and reads as
\bea
\label{stessen}
T_{\mu\nu} &=& - \frac{2}{\sqrt{-g}} \frac{\delta(\sqrt{-g} {\cal L}_\phi)}{\delta g^{\mu\nu}}= \partial_\mu \phi \partial_\nu \phi +g_{\mu\nu} {\cal L}_\phi,
\nn T^\mu_\nu &=&  \mr{diag}(-\rho,p,p,p), \hskip 1.5cm 
T_{\mu \nu} = g_{\mu \alpha} T^{\alpha}_ {\nu} = \mr{diag}(\rho,a^2 p,a^2 p,a^2 p) \,,
\nn
T_{00} &=& \rho = \hf \dot \phi^2+\hf \frac{1}{a^2}(\nabla \phi)^2+V,  \hskip 1cm 
T_{ii} = a^2 p = a^2\left( \hf \dot \phi^2 - \frac{1}{6} \frac{1}{a^2}  (\nabla \phi)^2 -V  \right)
\eea
Substituting the FLRW metric and the stress-energy tensor into the Einstein equations gives only two 
independent equations, the Friedmann and the Raychaudhuri equations, 
\begin{align}
H^2=\left(\frac{\dot a}{a} \right)^2 = \frac{8\pi G \rho}{3} \hskip 0.5cm  (\mr{Friedman}), \hskip 1cm
\frac{\ddot a}{a} = -\frac{8\pi G}{6}(\rho+3p) \hskip 0.5cm  (\mr{Raychaudhuri}) 
\end{align}
where the Hubble constant $H$ is introduced. Now I turn to the discussion of the solutions of the 
Friedmann equation (in case of flat curvature). Let's assume that $\rho\sim a^{-n}$. This is equivalent 
with an assumption that the equation of state is $p=\omega \rho$.  Let me first discuss the case of 
negative pressure, $p = -\rho$ which results in exponential expansion
\begin{gather}
n=0, \omega=-1 \hskip 0.5cm \implies \hskip 0.5cm
\rho \sim a^0=\text{const}
\implies \nn H^2=\frac{8\pi G}{3}\rho=\text{const} 
\implies \dot a=H a \implies  a \sim \exp{(Ht)}.
\end{gather}
Although the cosmological constant and the special equation of state ($\rho=-p$) both results in the same rate of 
expansion but the former cannot be used for inflation since it has to end. Thus, one has to rely on the special 
equation of state ($\rho=-p$) which can be obtained for the scalar field under some conditions. If these conditions
are fulfilled one finds exponential inflation. If these conditions are not fulfilled the inflation is over.

Let me discuss these requirements. The first observation is that over inflation the field can be considered 
to be homogeneous ($\nabla \phi/a = 0$). Than the relation between the density and pressure reads
\beq
\label{c1}
\omega=\frac{p}{\rho}=\frac{\hf \dot \phi^2-V}{\hf \dot \phi^2+V}
\hskip 0.5cm {\mr{if}}  \hskip 0.5cm \hf \dot \phi^2 \ll V \implies \omega=-1.
\eeq
There is another condition which is coming from the "slow roll" inflation which assures a prolonged inflation
\beq
\label{c2}
\vert \ddot\phi \vert \ll \vert 3H\dot\phi \vert.
\eeq
These condition can be written as
\beq
\label{epsilon_eta}
\epsilon\equiv \hf \frac{1}{8\pi G} \frac{{V'}^2}{V^2} \ll 1, \hskip 1.0cm
\eta \equiv \frac{1}{8\pi G}  \frac{V''}{V}  \ll 1
\eeq
Thus, if $\epsilon(\phi_f) \approx 1$ or $\eta(\phi_f) \approx 1$ then the inflation ends. Further constraints coming from experimental 
data can be drawn by using the formal solution of the Friedman equation and the so-called e-fold number which has to be in the 
range $N = 50 - 60$,
\beq
a(t)=\exp \left\{ \int_{t_0}^{t} dt' H(t') \right\},
\hskip 0.5cm
N=\text{ln} \frac{a(t_f)}{a(t_i)} = -8\pi G \int_{\phi_i}^{\phi_f} d\phi  \frac{V}{V'}
\nonumber
\eeq
which is needed in order to let the Universe to expand by a factor of at least $10^{26} \approx e^{60}$ during inflation.

\begin{figure}[ht] 
\begin{center} 
\begin{minipage}{14cm}
\begin{center}
\includegraphics[width=0.62\linewidth]{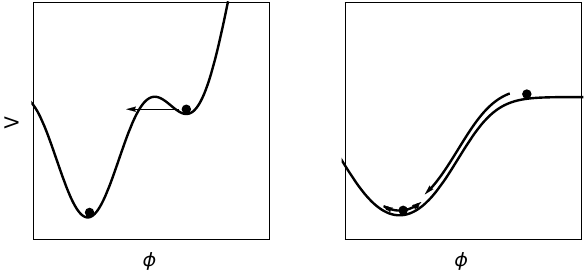}
\caption{
Inflation from false vacuum (left) and by slow-roll (right) 
where oscillations of the field produce reheating
\label{fig4}}
\end{center}
\end{minipage}
\end{center}
\end{figure}

At this stage it is useful to overview very briefly the inflationary mechanism. The original idea of Alan Guth 
for inflation was based on the existence of a relatively stable false vacuum which can be long-lived or metastable 
(see Ref.~\cite{inflation}).  The system moves to the true vacuum through a bubble nucleation caused by instanton 
effects via quantum tunneling; this induces inflation. However, this old scenario for inflation (see~\fig{fig4})
suffers from problems. 
%
%
For example, it is required to heat up the Universe after the inflationary period and it is not clear 
how to define a proper reheating mechanism.  In order to produce the present observable Universe, exponential 
expansion should continue long enough to eliminate magnetic monopoles, but then bubbles become very rare
and in addition, they never merge.  This generates two major problems: {\em (i)} the decay process is never complete, 
{\em (ii)} radiation cannot be generated by collisions between bubble walls (which was the proposed mechanism
for radiation). A possible solution for problems of bubble nucleations is provided by a scenario proposed in 
Ref.~\cite{slow-roll}, where the ground state starts from a metastable position and rolls down very slowly to the 
true minimum (see~\fig{fig4}).  Thus, inflation  is thought to be caused by a scalar field rolling down a 
potential energy hill instead of tunneling out of a false vacuum.  The inflation is over when the hill becomes steeper than its height.
Although this, in particular, solves the problem of formulating a ``graceful exit'' from the inflation period but
leaves the initial condition problem to be addressed. It is a natural question to ask whether the RG evolution of the
potential (which can be identified as the time evolution of the Universe) can solve the initial value problem \cite{rg_inflation}.

Various types of inflationary potentials can be considered and the goal is always to determine $\epsilon$, $\eta$ and $N$. 
In order to compare them by measured data one has to study the temperature fluctuations of the cosmic microwave 
background radiation (CMBR). These fluctuations are the relic of the physical properties of the universe at the inflationary
period after which the universe has to be reheated and the quantum fluctuations (of the scalar field and of the metric) 
should be the seeds for structure formation. Fluctuations can be described by the power spectrum $P_g(k)$ which 
has the following definition for a generic quantity $g(x,t)$ 
\beq
g(x,t)= \int \frac{d^3k}{(2\pi)^{3/2}} e^{ikx} g_k(t), \hskip0.5cm
\langle g_{k_1}^*, g_{k_2} \rangle = \delta^{(3)} (k_1-k_2) \frac{2\pi^2}{k^3} P_g(k), \hskip0.5cm
\langle g^2(x,t) \rangle = \int \frac{dk}{k} P_g(k)
\eeq
which finds application to describe scalar ($P_s$) and tensor ($P_T$) fluctuations. The power spectra (both for the scalar 
and the tensor cases) is expanded around a chosen pivot scale ($k_\star$),
\bea
\frac{P(k)}{P_0} = a_0 + a_1 \ln\left(\frac{k}{k_\star} \right) + \frac{a_2}{2}  \ln^2\left(\frac{k}{k_\star} \right) + ...
\eea
where the coefficients can be expressed by the slow-roll parameters, e.g., for the scalar case $a^{(s)}_1 = -2 \epsilon_1 -\epsilon_2$
where $\epsilon_0 = H_{\mr{ini}}/H$ and $\epsilon_{n+1} = d \ln \vert \epsilon_n \vert/dN$ which gives $\epsilon_1 = \epsilon$,
$\epsilon_2 = 4 \epsilon - 2\eta$ and results in $a^{(s)}_1 = 2 \eta - 6 \epsilon$. The scale dependence of the power spectra 
$P_s \propto k^{n_s -1}$ and $P_T \propto k^{n_T -1}$ can be described by spectral indices $n_s$ and $n_T$. Thus one can define 
the spectral index $n_s$ for scalar fluctuations and in addition the ratio $r$ of tensor and scalar fluctuations in the following way
\beq
n_s-1 = \frac{d \text{ln} P_s}{d\text{ln}k}\vert_{k=k_\star} = a^{(s)}_1, \hskip 1cm
\boxed{n_s-1\approx 2\eta -6\epsilon}, \hskip 1cm  
r\equiv \frac{P_T}{P_s}, \hskip 1cm
\boxed{r\approx 16 \epsilon}
\eeq
where $P_s$ is the scalar and  $P_T$ is the tensor power spectrum. The spectral index ($n_s$) and the ratio ($r$) can be related
to each other and can be determined by experimental data.

\subsubsection{Quadratic Inflation}

The simplest example for inflationary potential is the so-called Chaotic (monomial) or in other words, the 
quadratic, large field inflationary (LFI) scalar potential, $V(\phi) = \hf m^2 \phi^2$. Its most general form is
\beq
V=\lambda m_p^{4-\alpha} \phi^\alpha, \hskip 1cm
m_p = \frac{1}{\sqrt{8\pi G}}  \approx 2.4 \times 10^{18} {\mr{GeV}}
\eeq
where $m_p$ is the (reduced) Planck mass. Calculating $\epsilon$, $\eta$ and $N$ parameters one finds
\begin{align}
\epsilon=&\hf m_p^2 \left( \frac{V'}{V} \right)^2
= \hf m_p^2 \left( \frac{ \lambda \alpha m_p^{4-\alpha} \phi^{\alpha-1}}{\lambda m_p^{4-\alpha} \phi^\alpha} \right)^2
=\frac{m_p^2}{2} \frac{\alpha^2}{\phi^2}
\\
\eta=& m_p^2 \frac{V''}{V}
=m_p^2 \left( \frac{\lambda \alpha (\alpha-1) m_p^{4-\alpha} \phi^{\alpha-2} }{\lambda m_p^{4-\alpha} \phi^\alpha} \right)
=m_p^2 \frac{\alpha(\alpha-1)}{\phi^2} 
\\
\label{Nmonomial}
N=&-\frac{1}{m_p^2} \int_{\phi_i}^{\phi_f} d\phi \frac{V}{V'}
=-\frac{1}{m_p^2} \int_{\phi_i}^{\phi_f} d\phi \frac{\phi}{\alpha}
=\frac{1}{2 \alpha m_p^2} (\phi_i^2-\phi_f^2) = 50 - 60
\end{align}
Inflation ends when $\epsilon\approx1$ or $\eta\approx1$ therefore one has to choose 
\beq
\phi_f=\alpha m_p  \implies \epsilon=\hf \hskip0.5cm \eta=\frac{\alpha-1}{\alpha}, 
\hskip 1cm
\phi_i=\sqrt{2\alpha m_p^2 N +\phi_f^2}\approx \sqrt{2\alpha N} m_p 
\eeq
where at the last approximation we used that $\phi_i \gg \phi_f$. Let me determine the spectral index and the ratio for 
the quadratic case ($\alpha = 2$) where $\phi_i = \sqrt{4 N} m_p$,
\beq
\label{n_r_quadratic}
n_s -1 \approx 2\eta(\phi_i) - 6\epsilon(\phi_i) = \frac{4m_p^2}{\phi_i^2} -\frac{12 m_p^2}{\phi_i^2} = - \frac{2}{N}, \hskip 0.5cm
r \approx \frac{32 m_p^2}{\phi_i^2} = \frac{8}{N} 
\hskip 0.3cm \implies \hskip 0.3cm \boxed{(n_s -1) + \frac{r}{4} = 0}
\eeq
where the latter relation is independent of N, valid up to order $(1/N)$ and can be compared to measured data.

\subsubsection{Natural Inflation}
I will show that recent Planck data excludes the LFI or more general, the monomial inflationary potentials
which have a single minimum. One can add more minima through higher-order powers of the form $\phi^{2n}$.  
In this logic, one can explore a periodic potential of a form having infinitely many minima, which is known as the
Natural Inflation (NI) or pseudo-Nambu-Goldstone boson model, i.e., the sine-Gordon scalar theory,
\beq
\label{NI_model}
V_{\rm NI}(\phi) = u\left[1- \cos(\beta \phi)\right]  \hskip 0.5cm  \mr{or} \hskip 0.5cm 
V_{\rm NI}(\phi) = u\left[\cos(\beta \phi)-1\right]
\eeq
where $u$, $\beta$ are dimensionful parameters. It has also been proposed and studied as a viable inflationary scenario 
\cite{nat_infl_1,nat_infl_2,nat_infl_3} and to construct a convenient scalar sector by incorporating the periodic scalar axion 
potential too~\cite{d_dim_cg_sg}. I will show that the NI potential is able to produce agreement with PLANCK 
results~\cite{planck_1,planck_2,planck_3} on the thermal fluctuations of the CMBR with a better agreement than the 
simplest LFI potential.

\begin{figure}[t!] 
\begin{center}
\begin{minipage}{14cm}
\begin{center}
\includegraphics[width=0.6\linewidth]{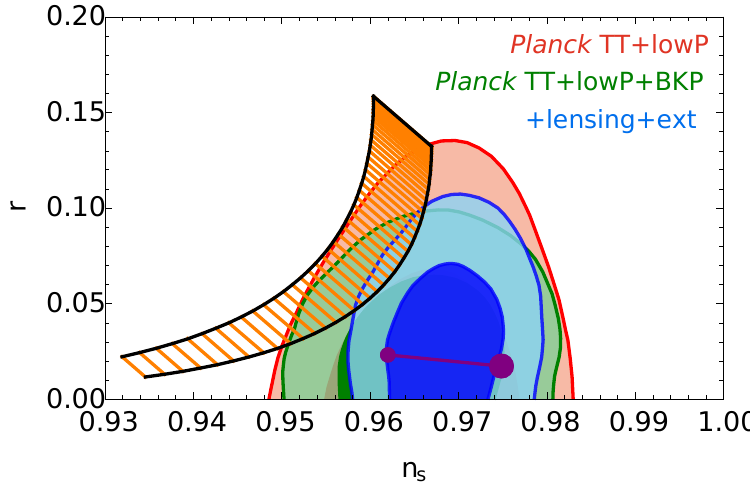}
\caption{\label{fig5} 
CMBR parameters, i.e., scalar tilt $n_s$ and tensor-to-scalar ratio $r$ derived {\em (i)} for the Large Field Inflation 
(i.e., quadratic type) model \eq{n_r_quadratic} (black line segment) {\em (ii)} for the Natural Inflation (i.e. SG type) 
model \eq{NI_model} for various frequencies (orange line segments) and {\em (iii)} for the Massive Natural Inflation 
(i.e., MSG type) model \eq{MSG1} with fixed ratio $\tilde u/\tilde M^2 \sim 1/(0.22)^2$ and fixed frequency 
$\tilde\beta \sim 0.3$ (purple line segment).
The starting and end points of each line segments are calculated for $N=50$ and $N=60$, respectively.
Predictions (line segments) are compared to results of the Planck mission \cite{planck_1,planck_2,planck_3} 
where dark color regions stand for 95\% CL and light color regions correspond to 68\% CL. The figure clearly
shows that the quadratic inflationary potential -- which gives the same prediction as the first, black line segment 
of the SG model -- is excluded, the SG type one is almost excluded but the predictions
of the MSG type inflationary model are in perfect agreement with the Planck data.
}
\end{center}
\end{minipage}
\end{center}
\end{figure}

In $d=4$ dimensions the scalar field carries a dimension, $\phi = k^{(d-2)/2} \tilde \phi$ where $\tilde \phi$ is dimensionless 
and $k$ is an arbitrarily chosen momentum scale convenient to take at the planck mass $k = m_p$. Thus, the corresponding 
dimensionless parameters are $\beta = m_p^{-1} \tilde \beta$ and $u = m_p^{4} \tilde u$. Calculating $\epsilon$, $\eta$ 
and $N$ parameters one finds \cite{d_dim_cg_sg}
\begin{align}
\epsilon=&\frac{m_p^2}{2} \left( \frac{V'}{V} \right)^2
=\frac{m_p^2}{2} \left( \frac{u \beta \sin(\beta \phi)}{u\left[1- \cos(\beta \phi)\right]}  \right)^2
=\frac{m_p^2 \beta^2}{2} \frac{\sin^2(\beta\phi)}{[1-\cos(\beta\phi)]^2} 
= \frac{\tilde\beta^2}{2} \cot^2\left(\frac{ \tilde\beta \tilde\phi}{2} \right),
\\
\eta=&  m_p^2 \frac{V''}{V}
=m_p^2 \frac{u\beta^2 \cos(\beta \phi)}{u\left[1- \cos(\beta \phi)\right]}
=m_p^2 \beta^2 \frac{\cos(\beta \phi)}{1-\cos(\beta \phi)}
=  \tilde \beta^2 \frac{\cos(\tilde \beta \tilde \phi)}{1-\cos(\tilde \beta \tilde \phi)}
= \frac{\tilde\beta^2}{2} \frac{\cos(\tilde\beta \tilde\phi)}{\sin^2 \left( \frac{ \tilde\beta \tilde\phi}{2} \right)},
\\
\label{Nsg}
N=&- \frac{1}{m_p^2} \int_{\phi_i}^{\phi_f} d\phi \frac{V}{V'}
=-\int_{\phi_i}^{\phi_f} d\phi \frac{u\left[1- \cos(\beta \phi)\right]}{m_p^2 u \beta \sin(\beta \phi)}
= \int_{\tilde \beta \tilde \phi_f}^{\tilde \beta \tilde \phi_i} d(\tilde \beta \tilde \phi) \frac{1}{\tilde \beta^2} \frac{1-\cos(\tilde \beta \tilde \phi)}{\sin(\tilde \beta \tilde \phi)}
\nn =& -\frac{2}{\tilde \beta^2}  \log \cos\left(\frac{\tilde \beta \tilde \phi}{2}\right) \Big|^{\tilde \phi_i}_{\tilde \phi_f}
\end{align}
which imply the relations
\begin{align}
n_s-1& \approx \tilde\beta^2 \left[1-2 \sin^{-2} \left(\frac{\tilde\beta \tilde\phi}{2}\right) \right], \hskip 0.5cm
r \approx 8 \tilde\beta^2 \cot^2\left(\frac{\tilde\beta \tilde\phi}{2}\right)  \hskip 0.3cm  \implies   \hskip 0.3cm
\boxed{(n_s -1) + \frac{r}{4}  = -\tilde \beta^2}
\end{align}
where the last equation can be compared to the that of the quadratic potential \eq{n_r_quadratic}. Precise measurements 
on $n_s$ and $r$ can be used to distinguish between the two scenarios or in other words to put constraints on the 
dimensionless frequency $\tilde \beta$, see \fig{fig5} taken from \cite{sg_higgs_inflation}. Indeed, the figure clearly shows that 
the quadratic inflationary potential is excluded and there is an optimal choice for the frequency, $\tilde \beta = 0.15$, of the periodic 
inflationary model which gives the best agreement with the observed Planck data.
%
%
%

\subsubsection{Massive Natural Inflation}
Let me extend the Natural Inflation, i.e., the periodic (SG type) potential in such a way that:
{\em (i)} the potential has definite lower bounds,
{\em (ii)} the model has $Z_2$ symmetry, and
{\em (iii)} the model has more than one
non-degenerate minima, separated in energy by a tunable amount \cite{sg_higgs_inflation}. The construction of the 
potential is based on the MSG model where a term sinusoidal in the field is added to the standard quadratic mass term; 
this potential has already received significant attention in statistical field theory \cite{sg2,msg_lpa_2,msg_beyond_lpa}.
I denote my proposal as the Massive Natural Inflation (MNI) model and I consider the following variants of the 
model \cite{sg_higgs_inflation}, 
\begin{eqnarray}
\label{MSG1}
&V_{{\rm MNI}_1}(\phi)& = \hf M^2 \phi^2 + u\left[1- \cos(\beta \phi)\right], \\ 
\label{MSG2}
&V_{{\rm MNI}_2}(\phi)& = \hf M^2 \phi^2 + u\left[\cos(\beta \phi) -1\right], \\
\label{MSG3}
&V_{{\rm MNI}_3}(\phi)& = \hf M^2 \phi^2 + u\left[\cos(\beta \phi) -1\right] - V_0 \,,
\end{eqnarray}
where the second version differs from the first only by the sign of the $u$. The third version has an additional constant 
$V_0$ to keep the minima of the potential at zero. In general, the three variants of the MNI model require different 
slow-roll analysis. Indeed, an essential difference between the MSG variants~\eq{MSG1} and~\eq{MSG2} is 
the position of the global minima. For the model~\eq{MSG1}, the potential has a global minimum at zero, while 
for~\eq{MSG2}, it has two degenerate global minima, and a local maximum at zero. Therefore, the position of the expectation 
value of the field ($\phi_f$) after the inflation, and other results of the slow-roll analysis, are also different for the two variants.

I here focus on the first variant of the MNI model, given in Eq.~\eq{MSG1}. Using dimensionless quantities 
($\tilde \beta$, $\tilde u$, $\tilde \phi$) where the dimension is taken off by the Planck mass, i.e., $k=m_p$, the 
parameters $\epsilon$, $\eta$ and $N$ can be expressed as follows for the first version of the MNI model \cite{sg_higgs_inflation},
\begin{align}
\epsilon &= \hf \left( \frac{\frac{\tilde{u}}{\tilde{M}^2} 
\tilde{\beta} \sin(\tilde{\beta} \tilde{\phi})+ \tilde{\phi}}{ \frac{\tilde{u}}{\tilde{M}^2} 
\left[1- \cos(\tilde{\beta} \tilde{\phi})\right]+ \hf \tilde{\phi}^2 }  \right)^2, \nn
\eta &= \frac{ \frac{\tilde{u}}{\tilde{M}^2} \tilde{\beta}^2 
\cos(\tilde{\beta} \tilde{\phi})+1}{ \frac{\tilde{u}}{\tilde{M}^2} 
\left[1- \cos(\tilde{\beta} \tilde{\phi})\right]+ \hf \tilde{\phi}^2 }, \nn
N &= -\int_{\tilde{\phi}_i}^{\tilde{\phi}_f} d\tilde{\phi} \frac{ \frac{\tilde{u}}{\tilde{M}^2} 
\left[1- \cos(\tilde{\beta} \tilde{\phi})\right]+ \hf \tilde{\phi}^2}{\frac{\tilde{u}}{\tilde{M}^2} 
\tilde{\beta} \sin(\tilde{\beta} \tilde{\phi}) + \tilde{\phi}} \,.
\end{align}
One finds similar results for the other two variants of the MNI model. These quantities only depend on the equally 
dimensionless ratio $\tilde{u}/\tilde{M}^2$ and the dimensionless frequency $\tilde{\beta}$. If the mass term is negligible 
compared to the periodic one, then one obtains back the natural inflation (i.e., sine-Gordon) model. In the limit of a 
negligible periodic term (compared to the mass), one obtains the quadratic monomial inflationary model. 

Let me first compare results obtained from NI (SG type) and MNI (MSG type) models. As shown in~\fig{fig5}, the 
MNI model provides much more reliable results. Moreover, the ratio $\tilde{u}/\tilde{M}^2$ and the frequency 
$\tilde{\beta}$ can be fixed by choosing the best fit to observations (see~\fig{fig5}). 

For small values of the frequency, numerical results give $\tilde{u}/\tilde{M}^2 \approx 1/(0.22)^2$, $\tilde{\beta} \approx 0.3$ 
and $r \approx 0.05$ so, in this case, the scale of inflation, $k_{\mr{inf}} = 1.5 \times 10^{16}$\,GeV, is around the GUT scale.

For large values of the frequency, one can find agreement with the Planck data but in this case the tensor-to-scalar ratio $r$
is very small, so, the scale of inflation is smaller than the GUT scale. For example, for $\tilde{\beta} \sim 30$, one obtains 
$k_{\mr{inf}} = 2.5 \times 10^{13}$\,GeV. In the following I do not use these "large frequency slow-roll" results except in 
Section IX where the visual representation of the so called "RG running induced inflation" is done for the MSG model 
with $\tilde{\beta} \sim 30$.
 
The potential is determined by the slow-roll conditions up to an overall multiplicative factor, but this factor is fixed by 
the absolute normalisation. According to Eq.~(23) of Ref.~\cite{lyth_2} and Eq.~(218) of Ref.~\cite{baumann}, the 
normalisation condition is 
\begin{equation}
\label{norm_gut}
V(\phi_i) \equiv \frac{r}{0.01} (10^{16} \, \text{GeV})^4 \,.
\end{equation}
The tensor-to-scalar ratio $r$ is given by the slow-roll parameters which are fixed at the scale of inflation ($k_{\rm{inf}}$),
according to remarks preceding Eq.~(218) of Ref.~\cite{baumann}. Thus, the scale of inflation is given by the following 
relation
\begin{equation}
\label{Vcond}
V(\phi_i) \equiv k_{\rm{inf}}^4 \,,
\qquad
k_{\rm{inf}} = \left(\frac{r}{0.01}\right)^{\frac{1}{4}} 10^{16} \,\, {\rm GeV},
\end{equation}
which entirely fixes the inflationary potential including the constant term. Therefore, the field-independent term is fixed at 
the scale of inflation, too. Important to note that if the tensor-to-scalar ratio is small but not too small ($r \approx 0.01$)
the scale of inflation can be commensurate with the GUT scale, i.e., $k_{\rm{inf}} \sim k_{\rm GUT} = 2 \times 10^{16} \text{GeV}$.

The results of this subsection have several important consequences. It was shown that the simplest possible quadratic 
inflationary model, i.e., the LFI potential \eq{n_r_quadratic} is excluded by Planck data as a viable scenario for inflation.
It was also shown that SG model, i.e., the NI potential \eq{NI_model} gives a moderately good agreement with the Planck data 
if the frequency is chosen to be small, i.e., $\tilde \beta = 0.15$. It turned out, that the MSG model, more precisely, the 
MNI potential \eq{MSG1} and their variants, \eq{MSG2} and \eq{MSG3} serve as excellent inflationary potentials. The 
slow-roll analysis fixes the ratio $\tilde u/\tilde M^2 \approx 1/(0.22)^2$ and the frequency $\tilde \beta \approx 0.3$. The 
potential is determined by the slow-roll conditions up to an overall multiplicative factor, but this factor is fixed by the absolute 
normalisation, \eq{Vcond}. Thus, the theoretical predictions obtained from the MSG model are in an excellent agreement 
with observations and one can use the results of the slow-roll study in order to fix all parameters of the MSG model at the 
scale of inflation. Therefore, one can argue that the scalar sector of the gravity-scalar system \eq{scalar_gravity} has to be
chosen to be equal to an SG or which is even better, an MSG type model because then the scalar part can be used to
initiate inflation. In addition, as I argued, SG and MSG type models can also be used as effective branon potentials,
so, the hypothetical branon particle can be identified with the inflaton. Both are represented by scalar fields. The recent 
detection of the Higgs boson renewed research activity where the inflaton is identified with the Higgs field. Thus, it is a
natural question to ask whether the MSG type branon-inflaton model  can serve as an UV completion of the usual quartic 
Higgs potential. If the answer is affirmative, it is also important to clarify whether one can use RG methods (either perturbative 
or non-perturbative ones) to connect the parameters of the same MSG type theory at various energy scales \cite{sg_higgs_inflation}.
Thus, as a final step of this section, I will briefly overview possible application of the SG and MSG type models for Higgs physics.

\subsection{Periodic Higgs potential}

There is a strong interest to find a link between the scalar fields of the Higgs and inflationary physics 
\cite{higgs_inflation_2_1,higgs_inflation_2_2,higgs_inflation_2_3,higgs_inflation_2_4,higgs_inflation_1_2,%
higgs_inflation_1_1,higgs_inflation_1_3,higgs_inflation_1_4,higgs_inflation_1_7,higgs_inflation_1_6,higgs_inflation_1_5}. 
The Standard Model (SM) 
Higgs field is an SU(2) complex scalar doublet with four real components, and the underlying symmetry of the 
electroweak sector is $SU(2)_L \times U(1)_Y$, thus, the SM Higgs Lagrangian reads as
\begin{equation}
\label{sm_higgs}
{\cal L} = (D_\mu \phi)^\star (D^\mu \phi) - V(\phi) - \frac{1}{2} \Tr \, ({F}_{\mu\nu} {F}^{\mu\nu}) 
\end{equation}
with 
\begin{equation}
V = \mu^2 \phi^\star \phi + \lambda (\phi^\star \phi)^2
\end{equation}
and 
\begin{equation}
D_\mu = \partial_\mu + i g {\bf T} \cdot {\bf W}_\mu +i g' y_j B_\mu, 
\end{equation}
where the vacuum expectation of the Higgs field is either at zero field for $\mu^2>0$ or at 
$\sqrt{\phi^\star \phi} = \sqrt{-\mu^2/(2\lambda)} = v/\sqrt{2}$ for $\mu^2<0$ with $v = 246$ GeV known 
from low-energy experiments. The field can be parametrized around its ground state, where the unitary 
phase can be dropped by choosing an appropriate gauge.  
As a consequence of the Brout-Englert-Higgs mechanism \cite{englert_brout,higgs}, three degrees of freedom 
of the Higgs scalar field (out of the four) mix with weak gauge bosons. The remaining degree of freedom 
becomes the Higgs boson discovered at CERN's Large Hadron Collider \cite{ATLAS,CMS}. The complete 
Lagrangian for the Higgs sector of the SM with the single real scalar field $h$ reads
\begin{align}
\label{higgs}
{\cal L} = \hf \partial_\mu h \partial^\mu h - \hf M^2_h h^2 - \frac{M^2_h}{2v} h^3 - \frac{M^2_h}{8v^2} h^4 
+ \left(M^2_W W^+_\mu W^{-\,\mu} + \hf M^2_Z Z_\mu Z^\mu \right) \left(1+2\frac{h}{v}+\frac{h^2}{v^2}\right),
\end{align}
where $M_h = \sqrt{-2\mu^2} = \sqrt{2\lambda v^2}$. The measured value for the Higgs mass 
$M_h = 125.6 \, \mr{GeV}$ implies $\lambda = 0.13$. Incidentally, I note that the latter value is close to 
the predicted value based on an assumption of the absence of new physics between the Fermi and Planck 
scales and the asymptotic safety of gravity \cite{shapo_wett}. 

Extrapolating the SM of particle physics up to very high energies leads to an interpretation of the Higgs boson 
as the inflaton. Therefore, the most ``economical'' choice would be to use the same scalar field for Higgs and 
inflationary physics. The action can be defined either in the Jordan frame in which some function of the scalar 
field multiplies the Ricci scalar $R$, or in the Einstein frame in which the Ricci scalar is not multiplied by a 
scalar field~\cite{jordan_einstein}. To perform the slow-roll study, the action is usually rewritten in the Einstein 
frame and it takes the form for the case of minimal coupling to gravity,
\bea
\label{einstein_frame_higgs}
S = \int d^4x \sqrt{-g} \left[\dfrac{m_p^2 R}{2} - \hf g^{\mu\nu} \, \partial_\mu \phi \, \partial_\nu \phi - V(\phi) \right],
\hskip 0.5cm
V \equiv \dfrac{\lambda}{4} \left(\phi^2 - v^2\right)^2 = \dfrac{M^2_h}{8 v^2} \left(\phi^2 - v^2\right)^2,
\eea
where the metric tensor being denoted by $g^{\mu\nu}$, $ \sqrt{-g}  \equiv  \sqrt{-{\rm det} \, g}$
while $\phi \equiv h$ and $V$ is the quartic-type double-well scalar potential of \eq{higgs},
\begin{equation}
\label{higgs_xi0}
V(\phi) = \frac{\lambda}{4} v^4 - \hf \lambda v^2 \phi^2 + \frac{\lambda}{4} \phi^4 \,.
\end{equation}
where the field variable is shifted as $h \to h+v$. 

Another proposal to build up the scalar sector is the Higgs inflation from false vacuum with minimal coupling 
to gravity where the SM Higgs potential is extended and assumed to develop a second (or more) minimum 
\cite{higgs_inflation_2_1,higgs_inflation_2_2,higgs_inflation_2_3,higgs_inflation_2_4}. The difficulty 
is to achieve an exit from the inflationary phase: one may introduce new fields, but then the attractive 
minimality of the model would be lost. 

Another possible drawback of the Higgs-inflaton potential to its applicability is that the measured 
Higgs mass is close to the lower limit, $126$ GeV, ensuring absolute vacuum stability within the SM 
\cite{NNLO_stability}. However, it was also shown \cite{bezrukov_rubio_shapo} that traditional Higgs 
inflation can be possible within a minimalistic framework even if the SM vacuum is not completely stable. 
Various polynomial Higgs potentials have been studied by functional RG \cite{higgs_frg_1,higgs_frg_2} 
and reported no stability problems. 

Let me try to consider the previously introduced MNI (Massive Natural Inflation) model which is an MSG type 
scalar theory and I used three variants, \eq{MSG1}, \eq{MSG2} and \eq{MSG3}.  All versions of the MNI 
model can be written in a general form
\begin{equation}
\label{MNI}
V_{\rm MNI}(\phi) =   V_0 + \hf M^2 \phi^2 + u \cos(\beta \phi), 
\end{equation}
which contains two adjustable parameters (the ratio $u/M^2$ and the frequency $\beta$) and a normalization 
(the field-independent terms has been fixed by me). The Taylor expansion of the MNI model \eq{MNI} recovers 
the SM Higgs potential \eq{higgs_xi0} up to quartic terms and the parameters can be related \cite{sg_higgs_inflation},
\begin{equation}
V_{\rm MNI} \approx V_0 + \hf (M^2 - u\beta^2) \phi^2 + \frac{1}{24} u \beta^4 \phi^4 + 
{\mathcal O}(\phi^6) \,,
\label{def_14}
\end{equation}
so that
\begin{equation}
\label{msg_expand}
\lambda v^2 \equiv (u\beta^2 - M^2), \hskip 0.4cm \lambda \equiv \frac{1}{6} u \beta^4. 
\end{equation}
Thus the MNI model (\ref{MNI}) can be considered as an UV extension of the SM Higgs potential.  The measurable 
quantities are related to the parameters of the model according to the following relations \cite{sg_higgs_inflation},
\beq
\label{msg_higgs_params}
M_h \equiv M \sqrt{2\left(\frac{u\beta^2}{M^2} - 1\right)}, \hskip 0.4cm 
v \equiv \frac{1}{\beta} \sqrt{\frac{6 (u\beta^2/M^2 - 1)}{u\beta^2/M^2}}.
\eeq
Their low-energy/IR values are given at the electroweak scale by
\beq
\label{IR_higgs}
M_{h,\mr{IR}} = 125 \,\, \mr{GeV}, \hskip 0.5cm v_{\mr{IR}} = 245 \,\, \mr{GeV} \,,
\eeq
at the scale $k_{\mr{IR}} \sim 250 {\mr{GeV}}$.

Let me note that the Higgs mass and vacuum expectation value (VeV) defined by \eq{msg_higgs_params} can 
be calculated also at the 
cosmological scales. For example, the slow-roll study produces values for the Higgs mass which serves as a 
high-energy/UV scale. In the previous subsection I discussed that for small frequencies (small $\beta$) one 
finds the following slow-roll results for the MNI potential, \cite{sg_higgs_inflation},
\beq
\label{bestparam}
 \frac{\tilde{u} \tilde{\beta}^2}{\tilde{M}^2} 
 \approx \frac{0.3^2}{0.22^2}>1 \,.
\eeq
which, together with the normalization condition leads to the following  numerical values for the 
dimensionless and dimensionful parameters,
\begin{subequations}
\begin{eqnarray}
\label{small_beta}
\tilde{M} &\approx& 5.92 \times 10^{-6} \, \Rightarrow \,
M \approx 1.42 \times 10^{13} \, \rm{GeV}\,,  \\
\tilde{u}&\approx& 7.24 \times 10^{-10}  \, \Rightarrow \,
u \approx 2.4 \times 10^{64} \, \rm{GeV}^4\,, \\
\tilde{\beta} &\approx& 0.3  \hskip 0.2cm \Rightarrow \hskip 0.2cm
\beta \approx 1.25 \times 10^{-19} \, \rm{GeV}^{-1} \,.
\end{eqnarray}
\end{subequations}
which results in 
\begin{subequations}
\begin{align}
\label{UV_higgs}
M_{h,\mr{UV}} \sim 10^{15} \, \mr{GeV} 
\end{align}
\end{subequations}
at the scale $k_{\mr{UV}} \sim 10^{15} {\mr{GeV}}$ which needs to be scaled down (by orders of magnitude) to its 
measured value at the electroweak scale \eq{IR_higgs}. In this lecture note I will show how to do this in the framework
of the FRG method.

\newpage

%
%

\plainsection{Functional RG -- Wegner-Houghton and Polchinski equations}
\label{sec_wh_polch}
To describe an arbitrary physical system at a certain observational (i.e., energy) scale one has to find the {\it relevant} (important) interactions,
and degrees of freedom of the system at this energy.  If we change the scale, new interactions could become relevant. This is a 
consequence of the fact, that the description of a physical system strongly depends on the observational scale. For example, at the 
macroscopic length scale we can use the Newton equation to evaluate the motion of a macroscopic physical system. At the microscopic 
length scale, e.g. at the atomic one, the atoms inside the system are the relevant degrees of freedom, and new interactions become 
important therefore one has to use e.g. the Schr\"odinger equation in order to describe the components of that system. It is important, 
that usually the relevant interactions and degrees of freedom of a system at a certain energy scale are relatively independent of what 
is the behavior of the system at lower or at higher energy scales. Therefore, instead of using a kind of theory which contains all the 
interactions that could be relevant in any length scale, one can use a chain of effective theories valid in different energy domains. 
Generally, during the renormalization one relates a low-energy effective theory to a model defined at the high-energy scale. In order 
to obtain the low-energy effective theory, a possible method is the usage of the renormalization group (RG) transformations, which 
relate the effective theories at different energy scales.

\subsection{Scale invariance and the Wilson-Kadanoff blocking}
Since the cornerstone of the RG method is scale invariance, let me first discuss it in details. In the thermodynamic limit, the statistical 
systems are determined by their thermodynamic potential $\Phi$. The absolute minima of $\Phi$ corresponds to the state of equilibrium 
of the system. The thermodynamic potential is a continuous function of the parameters of the system (e.g. $\Phi=\Phi(T,p)$  with the 
temperature $T$, the pressure $p$). Therefore, if $\Phi_1$ and $\Phi_2$ are the thermodynamic potentials of the two different phases 
of the model, the following relation holds
\begin{equation} 
\Phi_1(T,p) = \Phi_2(T,p).
\end{equation} 
This implies that the curve $p=p(T)$ on the (p -- T) plane separates the two phases of the model. Crossing this separator $p(T)$ 
the system undergoes a phase transition. Due to the theorem of Ehrenfest, the phase transitions can be classified according to the partial 
derivatives of the thermodynamic potential $\Phi$. The phase transition is of the first, second, third etc. order if the first, second, third etc, 
partial derivatives of $\Phi$ are discontinuous, respectively. 

It is argued that in case of second order phase transitions various physical quantities (e.g. heat capacity, susceptibility etc.) have  
an asymptotic scaling behavior near the phase transition point $T_c$. They are power-law functions of the reduced temperature 
$t=(T-T_c)/T_c$ and the external field $h$. This is the critical behavior. The correlation function $G(r)$, the correlation length $\xi$ and
the order parameter $\Delta$ have also critical scaling behavior near $T_c$. This asymptotic scaling behavior can be found in physically 
different systems. The exponents of the power-law functions (the critical exponents) can be different in various models but there
are relations between these exponents (scaling laws) which are found to be universal. One can classify the models into different universality 
classes according to their critical exponents. Systems belonging to the same universality class, have the same critical exponents.

\begin{figure}[ht] 
\begin{center} 
\begin{minipage}{14cm}
\begin{center}
\includegraphics[width=0.52\linewidth]{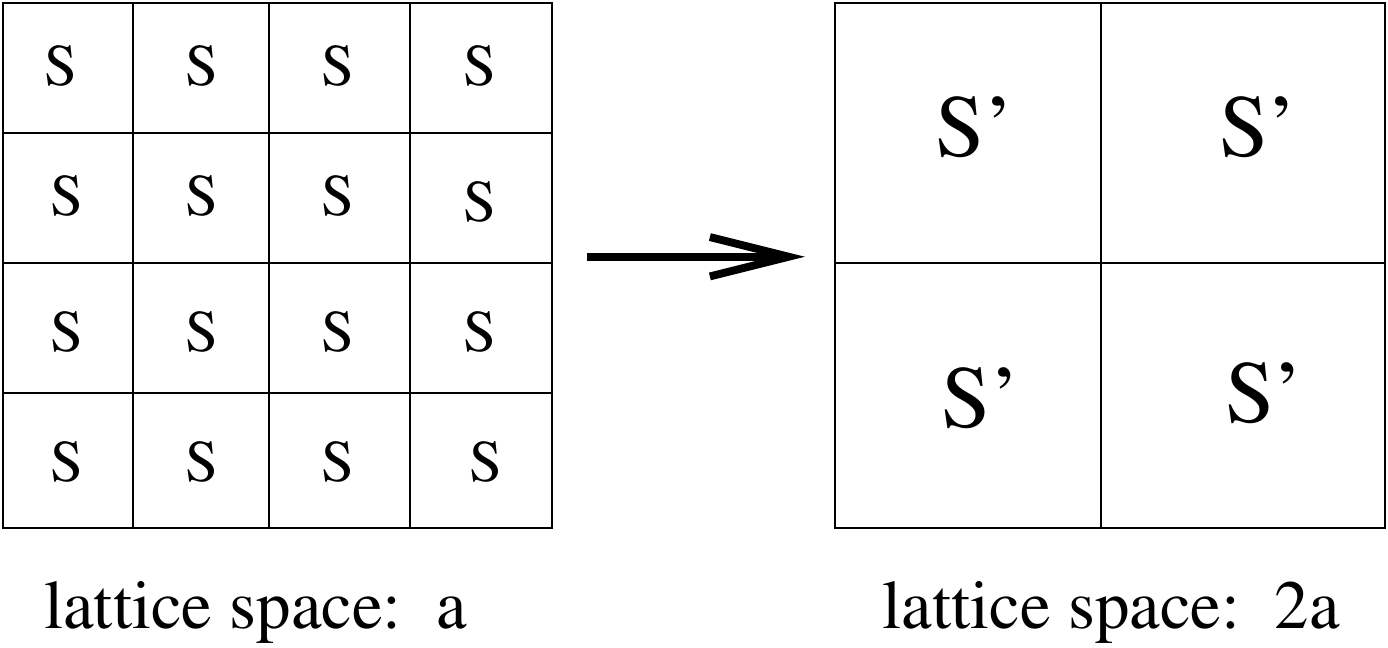}
\caption{
Schematic picture of the Kadanoff-Wilson blocking \cite{kadanoff}. In one blocking step, the lattice size of the original system is rescaled
$a' = b \, a$ where in the figure $b=2$ has been used.
\label{fig6}}
\end{center}
\end{minipage}
\end{center}
\end{figure}

What is the physical reason for the critical behavior? The answer is  scale invariance. The systems at their phase transition points
are scale invariant. Changing the observational scale (e.g. changing the lattice site $a \to a' $), the functional form of the 
thermodynamic potential of the model remains unchanged:
\begin{equation}
\label{invterm}
\Phi'(t', h') = \Phi(t', h'), 
\end{equation}
where $\Phi$ and  $\Phi'$ are the thermodynamic potentials of the original and the rescaled systems, respectively. Both of them 
depends on the rescaled reduced temperature $t'$ and the rescaled external field $h'$. Therefore, the functional form of the partition 
function of the model remains unchanged. One can find the analogy to QFT where the generating functional is invariant under changing the 
observational scale (moving the momentum cut-off). Due to scale invariance \eq{invterm}, the thermodynamic potential is a homogeneous 
function of the reduced temperature $t$ and the external field $h$,
\begin{equation}
\label{hom}
\Phi(\lambda^{a_t} t, \lambda^{a_h} h) = \lambda \Phi(t, h),
\end{equation}
where $a_t$, $a_h$ and $\lambda$ are given. This relation can be understood by the Wilson-Kadanoff blocking construction \cite{kadanoff}.
Let me consider a classical spin system on the lattice. In one blocking step, the lattice size of the original system is rescaled
$a' = b \, a$, see \fig{fig6}.
%
%

In the blocked system, one can define a block of spins with the new lattice size $a'$, which contains $b^d$ lattice points of 
the original system. In every block the spins of the original system are replaced by the 'average' of the spins. Every physical quantity
is rescaled according to the new lattice size. Since the thermodynamic potential is an extensive quantity, $\Phi'$ of one block, 
is equal to the original $\Phi$ multiplied with the number of the lattice points in the block, 
\begin{equation}
\label{scale-hom}
\Phi'(t', h') = b^d \, \Phi(t, h).
\end{equation}
Due to scale invariance close to the scale invariant fixed point,
the following relations hold for the blocked reduced temperature and the blocked external field  
\begin{equation}
\label{relations-t-h}
t'= b^{a_t d} t, \hskip 1cm   h'= b^{a_h d} h.
\end{equation}
Inserting Eq. \eq{relations-t-h} into the \eq{scale-hom}, the homogenity \eq{hom} of the thermodynamic potential is obtained
(with $\lambda = b^d$).

The homogenity of the thermodynamic potential \eq{hom} implies critical scaling properties. The critical exponents can be derived
from the relation \eq{hom} by derivation with respect to the external field or the reduced temperature. For example, the critical exponent
$\delta$ is obtained in a following way. The equation \eq{hom} is differentiated with respect to the external field $h$ 
\begin{equation}
\label{crit-expdef}
\frac{\partial \Phi(\lambda^{a_t} t, \lambda^{a_h} h)}{\partial h}  
= \lambda^{a_h} \Delta(\lambda^{a_t} t, \lambda^{a_h} h) 
= \lambda  \Delta(t, h),
\end{equation}
where $\Delta(t, h)\equiv \partial \Phi(t,h)/\partial h$ is the order parameter of the phase transition. 
Since $\lambda$ is arbitrary, it can be defined via $1 = \lambda^{a_h} h$. Introducing $\lambda = h^{-1/a_h}$ into the equation \eq{crit-expdef} 
and setting $t=0$, the equation reduces to
\begin{equation} 
\label{final} 
\Delta(0, 1) h^{(1-a_h)/a_h} = \Delta(0, h) 
\end{equation}
where $\Delta(0, 1)$ is constant. The critical exponent $\delta$ is obtained from \eq{final} $\delta = a_h/(1-a_h)$.  In this manner, 
other critical exponents can be derived from the relation \eq{hom} which explains the relations between the critical exponents, 
since they can depend on $a_t$, and $a_h$ only. Therefore, I conclude the discussion of phase transitions with the
important statement, that the scale invariance of the thermodynamic potential implies the critical behavior of the systems near their 
phase transition point.

\subsection{RG transformation}
During the application of the RG transformations, the degrees of freedom which are responsible for the high-energy 
(microscopic) behavior of the system are integrated out and their impact are taken into account by influencing the scaling of the 
parameters (coupling constants) of the system. 

Let me first consider a schematic interpretation of the RG transformation. A system near the phase transition point is scale invariant,
thus in the framework of Kadanoff blocking construction \cite{kadanoff}, its partition function is assumed to be invariant under a blocking step
\bea
Z\equiv Tr \exp[-\beta J_a \sum S_i S_j ] = 
Tr' \exp[-\beta J_{2a} \sum S'_i S'_j ]  \nonumber
\eea
where $\beta \equiv 1/(k_b T)$ is the inverse temperature.
What happens if the system is far from the transition point or if it does not undergo any phase transitions? In this case new 
interaction terms are generated by the blocking step and the functional form of the partition function is not preserved
\bea
H_a = J_a \sum S_i S_j \hskip 0.2cm \to \hskip 0.2cm 
H_{2a} = J_{2a} \sum S'_i S'_j + G_{2a} \sum S'_i S'_j S'_k . 
\nonumber
\eea
The solution for this problem is Wilson's idea \cite{wilson}: let us start with a general ansatz which contains all the interaction terms
generated by the blocking transformations
\bea
H_a = J_a \sum S_i S_j + G_{a} \sum S_i S_j S_k, \hskip 1cm
G_a = 0 \nonumber
\eea
then the functional form is preserved 
\begin{eqnarray}
H_a = J_a \sum S_i S_j + G_a \sum S_i S_j S_k \nonumber \\
H_{2a} = J_{2a} \sum S'_i S'_j + G_{2a} \sum S'_i S'_j S'_k \nonumber \\
H_{3a} = J_{3a} \sum S''_i S''_j + G_{3a} \sum S''_i S''_j S''_k \nonumber 
\end{eqnarray}
and one can read off RG flow equations for the couplings
\begin{equation}
\frac{d}{da} J(a) = f_1(J,G,a), \hskip 1cm  \frac{d}{da} G(a) = f_2(J,G,a).
\nonumber
\end{equation}
The solution of the RG flow equations provides us with the scaling of the coupling constants of the theory \cite{wilson}.

\begin{figure}[ht] 
\begin{center} 
\begin{minipage}{14cm}
\begin{center}
\includegraphics[width=0.52\linewidth]{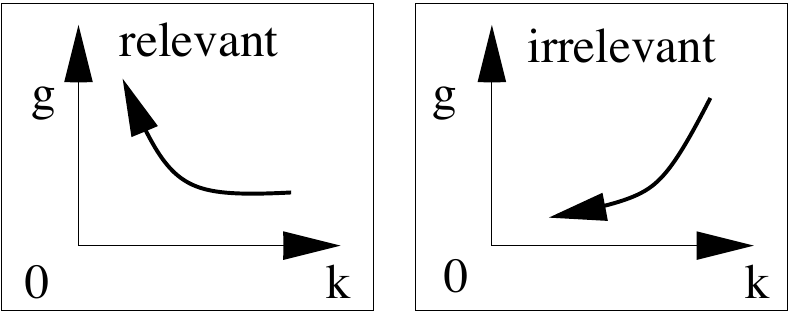}
\caption{
Changing the scale parameter of the RG transformation (e.g. decreasing the momentum scale $k$) around the fixed point, 
the relevant (irrelevant) coupling constant is increasing (decreasing).
\label{fig7}}
\end{center}
\end{minipage}
\end{center}
\end{figure}

Let me consider a blocking in the momentum space where the scale parameter is a running momentum cut-off, $k\sim 1/a$.
The fixed-point of the RG transformation (${\cal R}_k$) is defined as 
\begin{equation}
{\cal R}_k (H^*) = H^*
\end{equation}
where $H^*$ is the (strictly speaking dimensionless) fixed-point Hamiltonian of the system. Around $H^*$, one can classify 
the coupling constants of the model in the 
following way. Using the assumption that the RG transformation ${\cal R}_k$ is an  analytical function of the coupling constants of the 
theory, one can expand the transformation ${\cal R}_k$ around the fixed-point Hamiltonian $H^*$. Considering the action of ${\cal R}_k$ 
on the Hamiltonian $H = H^* + \epsilon O$ with $\epsilon$ infinitesimal,
\begin{equation}
{\cal R}_k (H^* + \epsilon O) = {\cal R}_k (H^*) + \epsilon {L}_k (O) = H^* + \epsilon {L}_k (O)
\end{equation}
the linearized RG transformation ${L}_k$ is defined around the fixed-point $H^*$. Then one has to find the eigenvectors 
(scaling operators) $O_i$ of the linearized RG transformation ${L}_k$,
\begin{equation}
{L}_k (O_i) = \lambda_i(k) \, O_i
\end{equation}
with the eigenvalues $\lambda_i(k)$ depending on the parameter $k$ of the RG transformation (e.g. in case of differential RG 
transformation performed in momentum space, $k$ is the momentum cut-off). The Hamiltonian of the model can be written
\begin{equation}
H = H^* + \sum_i g_{i,0} O_i
\end{equation}
with the coupling constants $g_i$. The eigenvalues $\lambda_i(k)$ are the power-law function of the scale parameter of the RG 
transformation,
\begin{equation}
\lambda_i(k) = k^{y_i}.
\end{equation}
Then performing the RG transformation on the Hamiltonian of the system,
\begin{equation}
{\cal R}_k (H(g_{i,0}))  = {\cal R}_k (H^* + \sum_i g_{i,0} O_i) = H^* + \sum_i g_{i,0} k^{y_i} O_i,
\end{equation}
the RG equation for the coupling constants $g_i$ is obtained:
\begin{equation}
g_i(k) = g_{i,0} \, k^{y_i} .
\end{equation}
Around the fixed point, the exponents $y_i$ determine the scaling of the coupling constants. There are relevant, irrelevant or marginal scaling 
operators (coupling constants) corresponding to negative, positive or zero exponent of the eigenvalues, see \fig{fig7}.
%
%

It is possible to perform the renormalization group transformations in the coordinate or equivalently in the momentum space. In this 
chapter I discuss the RG transformations in the momentum space based on Wilson's RG approach, where the scale parameter of the 
RG transformation is the moving momentum cut-off $k$. During the differential RG transformation the momentum cut-off $k$ is 
decreased with infinitesimal steps from the UV cut-off $\Lambda$ towards $k=0$ and the high-frequency quantum fluctuations of the field 
($\phi_p,\hskip 0.2cm p>k$) are integrated out in every infinitesimal steps. The infinitesimal changes of the cut-off $k$ provide infinitesimal
changes of the action, that is, infinitesimal changes of the coupling constants.

Changing the scale parameter, which implies moving the momentum cut-off $k$ to the IR (low-energy) limit, the relevant coupling constants 
increase, the irrelevant coupling constants decrease. Since the coupling of the irrelevant scaling operators go to zero in the IR limit, 
they do not play any role in the low-energy behavior of the theory. Therefore, theories  which are originally defined at an UV scale in a 
different way, but differ from each other only in irrelevant interactions, should have the same low-energy effective theory. This is called 
universality. The irrelevant interaction terms do not influence the critical behavior of the system. Therefore, theories belonging to the same 
universality class have the same critical exponents, they differs from each other only up to irrelevant terms. 

In the framework of the usual, perturbative renormalization the theories which contain irrelevant interactions cannot be considered consistently,
since the irrelevant coupling constants increase towards the high energies, and the corresponding vertices $V$ have positive canonical 
dimensions $\delta(V)>0$, so that the UV momentum cut-off cannot be removed to infinity. In this classification the irrelevant interactions 
corresponds to non-renormalizable theories. On the other hand, the irrelevant interactions are unimportant, because due to universality they 
do not influence the low-energy effective theory of the model. Therefore, the view was held for a long time that renormalizable theories describe 
the real physical world containing only relevant and marginal interactions.

\begin{figure}[ht] 
\begin{center} 
\begin{minipage}{14cm}
\begin{center}
\includegraphics[width=0.38\linewidth]{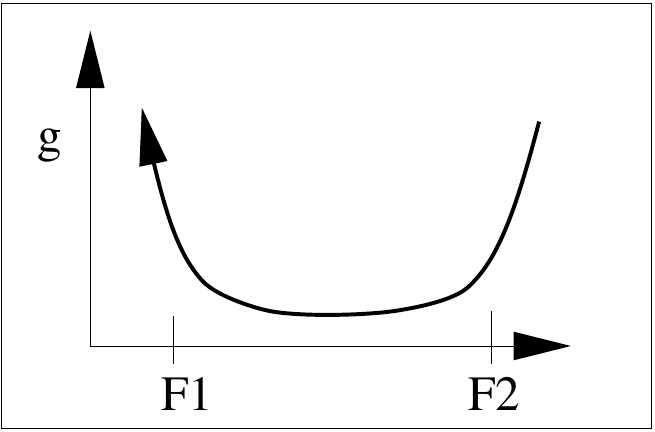}
\caption{
Decreasing the momentum scale $k$ it may happen that the irrelevant coupling constants near the fixed-point $F2$  become relevant 
around another fixed-point $F1$.
\label{fig8}}
\end{center}
\end{minipage}
\end{center}
\end{figure}

Universality may be lost, however if there is more than one fixed point in the theory \cite{polonyi}. In this case, around every different fixed points 
one may find different classifications of the coupling constants into relevant, irrelevant or marginal coupling constants \cite{polonyi}. 
It can happen that an irrelevant interaction at a high energy fixed point becomes relevant at a low energy fixed-point \fig{fig8}. 

If there is no universality, the irrelevant interactions at the UV fixed-point may become important at low energy, so one has to use a 
renormalization method which can follow the scaling of the irrelevant coupling constants, as well. 
%
%
The RG method has several advantages.
(i) It is one of the most important features of the RG method that it can handle models which contain irrelevant interactions. 
(ii) The RG method provides a scheme for summing up all the quantum contributions non-perturbatively. 
(iii) It has a differential formulation. 
In the next subsections, I discuss two possible functional RG methods, the Wegner--Houghton \cite{wh} and the Polchinski \cite{polch} 
equations which are based on Wilson's RG approach \cite{wilson} applied in the momentum space.

\subsection{Gradient expansion}
The functional RG method is applied in momentum space with sharp cut-off to the one-component scalar field theory, in order to 
obtain the scale dependence of the couplings. It is generally assumed that the blocked action $S_k[\phi]$ contains only local interactions, 
and that it can be expanded in the gradient of the field \cite{BeTeWe2002,De2007}
\begin{equation}
\label{grad}
S_k[\phi]= \int {\mathrm d}^{d} x \left[ \,V_k (\phi) + {1\over 2} 
Z_k(\phi) \, \, (\partial_{\mu} \phi) (\partial^{\mu} \phi) + 
Y_k(\phi) \, \, ((\partial_{\mu} \phi) (\partial^{\mu} \phi))^2 + 
... \right].
\end{equation}
where the leading order term of the gradient expansion is called the Local Potential Approximation (LPA) and the wavefunction  
renormalization is taken into account beyond LPA. Let us note, LPA' denotes the case when the field dependence of the wavefunction  
renormalization is neglected, i.e., $Z_k(\phi) = z(k)$.

\subsection{Wegner--Houghton RG equation}
In the framework of Wilson's renormalization group \cite{wilson} approach the differential RG transformations are realized via a blocking 
construction \cite{kadanoff}, the successive elimination of the degrees of freedom which lie above the running ultraviolet momentum cut-off $k$. 
Consequently, the effective theory defined with the action $S_k[\phi]$ contains quantum fluctuations whose frequencies are smaller than the 
momentum cut-off $k$. The separation of the modes of the field according to their length scale is not a gauge invariant method, 
therefore the gauge symmetry is lost during the blocking. One possible solution for this problem could be the usage of the smooth 
cut-off, where the higher frequency modes of the field are suppressed partially, but not eliminated.

\subsubsection{Exact Wegner--Houghton RG equation}
The generating functional $Z$, expressed in terms of  the action $S_k[\phi]$ defined at the momentum cut-off $k$, reads as follows
\begin{equation}
\label{generationZ}
Z = \left(\prod_{\vert q\vert<k} \int {\mathrm d}\Phi_q \right) \exp\left[-\frac{1}{\hbar} S_k[\Phi_q]\right].  
\end{equation}
The action $S_k[\Phi_q]$ depends on the field decomposed in Fourier series, contains modes $\phi_q$ with momenta less than the moving 
momentum cut-off $q < k$. Applying an infinitesimal RG transformation, the field is expanded in Fourier series and separated into a slow and 
a fast fluctuating part, which obey low-frequency and high-frequency Fourier modes, respectively,
\begin{equation}
\Phi(x) = \phi(x) + {\tilde\phi(x)} = \sum_{\vert q\vert < k-\Delta k} \phi_q e^{iqx} + \sum_{k-\Delta k <\vert q\vert < k} {\tilde\phi_q} e^{iqx}.
\end{equation}
Then the momentum cut-off $k$ is moved to $k-\Delta k$, and the high-frequency fluctuations of the field are integrated out in the 
momentum space. On the one hand, the expression \eq{generationZ} can be rewritten
\begin{equation}
Z = \left(\prod_{\vert q\vert <k-\Delta k } \int {\mathrm d}\phi_q \right) \left(\prod_{k-\Delta k<\vert q\vert <k} 
\int {\mathrm d}{\tilde\phi_q} \right) \exp\left[-\frac{1}{\hbar} S_k[\Phi_q]\right].
\end{equation}
On the other hand, requiring the invariance of the generating functional $Z$:
\bea
Z = \left(\prod_{\vert q\vert <k-\Delta k } \int {\mathrm d}\phi_q \right) \exp\left[-\frac{1}{\hbar} S_{k-\Delta k}[\phi_q]\right],
\eea
one can read off the transformation for the blocked action when the cut-off is moved from the UV cut-off $k$ to $k-\Delta k$,
\begin{equation} 
\label{path}
\exp\left[-\frac{1}{\hbar} S_{k-\Delta k}[\phi]\right] = \int \cd{\tilde\phi} \hskip 0.2cm \exp\left[-\frac{1}{\hbar} S_{k}[\phi+\tilde\phi]\right], 
\end{equation}
where the field variables $\phi$ and ${\tilde\phi}$ contain Fourier components with momenta $\vert p\vert <k-\Delta k$, and 
$k-\Delta k< \vert p\vert <k$, respectively. In every infinitesimal step, the path integration in Eq. (\ref{path}) is evaluated with the 
help of the saddle point approximation. There are two cases. The action has a saddle point either at ${\tilde\phi}=0$ (any constant 
saddle point can be transformed to zero by a constant shift of the field variable), or at ${\tilde\phi}={\tilde\phi_{cl}}\neq 0$. 
In both cases, I keep only the linear and the quadratic terms, in the Taylor expansion at the saddle point therefore one can perform 
the Gaussian integration. The expansion around a general saddle point ${\tilde\phi_{cl}}$ reads:
\bea
S_k[\phi+{\tilde\phi_{cl}}+{\tilde\phi'}] = \,\, S_k[\phi+{\tilde\phi_{cl}}] + \sum_{k-\Delta k<\vert p\vert <k} F_p \,{\tilde\phi_{p}'} 
+ \,{1\over 2} \sum_{k-\Delta k<\vert p\vert <k} {\tilde\phi_{p}'}\, K_{p,-p} \,{\tilde\phi_{-p}'}\, + \,\ord{{\tilde\phi}^{\prime 3}}
\eea
with the saddle point equations
\begin{equation}
\label{speq}
F_p={{\delta S_k[\phi+{\tilde\phi_{cl}}]} \over\delta\phi_{p}}=0, \hskip 1cm
K_{p,-p}={{\delta^2 S_k[\phi+{\tilde\phi_{cl}}]}\over{\delta{\phi_p}}{\delta{\phi_{-p}}}}.
\end{equation}
Then one can evaluate the Gaussian integral in \eq{path} and the result is
\begin{equation}
\label{exp_preWH}
\exp\left[-\frac{1}{\hbar} S_{k-\Delta k}[\phi+{\tilde\phi_{cl}}]\right] = \left(\det K_{p,-p}[\phi+{\tilde\phi_{cl}}]\right)^{-1/2}
\, \exp\left[-\frac{1}{\hbar} S_{k}[\phi+{\tilde\phi_{cl}}]\right].
\end{equation}
After taking the logarithm of both sides of \eq{exp_preWH} and using the identity $\ln \det(K)= \Tr \ln(K)$, it becomes
\begin{eqnarray}
\label{preWH}
-\frac{1}{\hbar} S_{k-\Delta k}[\phi+{\tilde\phi_{cl}}] = - \frac{1}{\hbar} S_{k}[\phi+{\tilde\phi_{cl}}] -\hf \Tr \ln(K_{p,-p}[\phi+{\tilde\phi_{cl}}]) + \ord{\hbar^2}.
\end{eqnarray}
If $\Delta k$ is infinitesimal, the trace in Eq.~\eq{preWH} can be written as $\Tr =  k^{d-1} \Delta k (2\pi)^{-d} \int {\mathrm d} \omega$ 
where  $\int {\mathrm d} \omega$ is the integral over the solid angle in dimension d. Thus, the second term on the r.h.s. of \eq{preWH} is $\ord{\Delta k}$
and one can see that the higher-loop contributions neglected in \eq{preWH} can give only $\ord{\Delta k^2}$ contributions for the 
blocked action. Therefore taking the limit $\Delta k\to 0$ the equation \eq{preWH} becomes an exact, integro-differential equation for the 
blocked action, which contains all the loop contributions. This is called the Wegner--Houghton renormalization group equation \cite{wh}
\begin{equation}
\label{WH1}
k\partial_k S_{k}[\phi+{\tilde\phi_{cl}}]
= -{k^{d}\over2} \int {{\mathrm d} \omega\over (2\pi)^d}  
\, \hbar \, \ln(K_{p,-p}[\phi+{\tilde\phi_{cl}}]),
\end{equation}
where ${\tilde\phi_{cl}}={\tilde\phi_{cl}[\phi]}$ as the functional of the background field $\phi$ is given by 
${{\delta S_k[\phi+{\tilde\phi_{cl}}]}/\delta\phi_{p}}=0$. 
If the saddle point is trivial ${\tilde\phi_{cl}}=0$, then the Wegner--Houghton RG equation \cite{wh} reduces to
\begin{equation}
\label{WH2}
\boxed{k\partial_k S_{k}[\phi] = - {k^{d}\over2} \hbar \int {{\mathrm d} \omega\over (2\pi)^d} \ln\left(\frac{\delta^2 S_k[\phi]}{\delta\phi \delta\phi}\right).} 
\hskip 0.5cm \Leftrightarrow \hskip 0.5cm
\boxed{\partial_k S_{k}[\phi] = - {\hbar\over2} \, \Tr \, \ln\left(\frac{\delta^2 S_k[\phi]}{\delta\phi \delta\phi} \right)}.
\end{equation}
When the saddle point is non-trivial ${\tilde\phi_{cl}}\neq 0$, then the inverse propagator 
$K_{p,p'}={{\delta^2 S_k[\phi+{\tilde\phi_{cl}}]}/{\delta{\phi_p}}{\delta{\phi_{-p}}}}$ has at least one negative eigenvalue. The system 
becomes unstable against developing an inhomogeneous classical field configuration  ${\tilde\phi_{cl}}$, and the equation \eq{WH2} 
loses its validity. In this case, one should expand the action $S_k[\phi+{\tilde\phi}]$ around its true saddle point ${\tilde\phi_{cl}}$,
and one arrives at the system of equations \eq{speq} and \eq{WH1}. This is, however, of small practical use. Instead, the non-trivial 
saddle point can be determined by minimizing the action in Eq. (\ref{path}) directly \cite{polonyi,tree_FRG}
\begin{equation}
\label{tree1}
S_{k-\Delta k}[\phi]
= \min_{{\tilde\phi_{cl}}} \left[S_{k}[\phi+{\tilde\phi_{cl}}]\right].
\end{equation}
For this one has to restrict the search of the minimum to a subspace of functions, e. g. to plane-wave like saddle points. In order to follow 
the evaluation of the action one can use the RG equation \eq{WH2} until the eigenvalues of $K_{p,p'}$ are positive, $k_{\mathrm c}[\phi]<k$. 
If $k<k_{\mathrm c}[\phi]$ then one should use the tree-level blocking relation \eq{tree1}, see \cite{polonyi}. When the saddle point becomes 
non-trivial, the argument of the logarithm in equation \eq{WH2} becomes zero, which determines the critical scale $k_{\mathrm c}$ implicitly. 
The computation of the higher-order quantum corrections is difficult since the propagator is non-diagonal in momentum space when the saddle 
point differs from zero.

\subsubsection{Wegner--Houghton RG equation and the loop expansion}
The solution of equation \eq{WH2} is the scale dependent blocked action $S_k[\phi]$, which tends to the full quantum effective action 
$\Gamma_{\mathrm {eff}}[\phi]$ in the limit $k \to 0$, i.e. $S_{k\to 0}[\phi] = \Gamma_{\mathrm {eff}}[\phi]$. One can read off the 1-loop 
contribution from \eq{WH2} using the independent mode approximation where the $k$-dependence of the action is ignored 
\cite{pawlowski_litim}
\bea
\frac{\delta^2 S_k[\phi]}{\delta\phi \delta\phi}  \hskip 0.5cm  \Rightarrow \hskip 0.5cm   \frac{\delta^2 S_\Lambda[\phi]}{\delta\phi \delta\phi}
\eea
inside the argument of the logarithm
\begin{equation}
\label{WH-1loop}
\partial_k S_{k}[\phi] = -{k^{d-1}\over2} \hbar \int {{\mathrm d} \omega\over (2\pi)^d} \ln\left(\frac{\delta^2 S_\Lambda[\phi]}{\delta\phi \delta\phi} \right)
\end{equation}
where the action $S_{\Lambda}[\phi]$ is scale-independent. One can compare equation \eq{WH-1loop} with the perturbative form of the 
effective action up to one-loop order, which reads as follows
\bea
\label{effpot}
\Gamma_{\mathrm {eff}} = \Gamma_0 + \hbar \Gamma_1 + \hbar^2 \Gamma_2 + \ord{\hbar^3},
\eea
with the tree-level action $\Gamma_0 = S_{\Lambda}[\phi]$ and with the 1-loop correction
\begin{equation}
\label{effpot1-loop}
\Gamma_1 = \hf \int \frac{d^d p}{(2\pi)^d} \ln\left(\frac{\delta^2 S_\Lambda[\phi]}{\delta\phi \delta\phi} \right) 
\end{equation}
Integrating out both sides of equation \eq{WH-1loop} with respect to $k$ between zero and $\Lambda$, one finds  Eqs.~\eq{effpot} and \eq{effpot1-loop}. 
In this sense, the Wegner-Houghton RG equation \eq{WH2} can be understood as a 1-loop improved RG equation \cite{pawlowski_litim}. 

It is interesting to consider the case when one integrates both sides of equation \eq{WH-1loop} with respect to $k$ between $k-\Delta k$ and 
$\Lambda$. In this case the result is a one-loop expression at the scale $k-\Delta k$ which can be substituted back into the logarithm of 
\eq{WH-1loop} and the momentum integration can be performed again between $k-2 \Delta k$ and $k-\Delta k$. The new result is 
$\ord{\hbar^2}$. Repeating this procedure and keeping $\Delta k/k$ to be a small number it is obvious that infinitely many RG steps are
required to reach $k \to 0$ \cite{polonyi}. Therefore, the exactness of the Wegner-Houghton RG equation \eq{WH2} is just the 
consequence of these infinitely many RG steps required for the IR limit, see \cite{polonyi}.

\subsubsection{Wegner--Houghton RG equation and the gradient expansion}
In the LPA one uses the leading order expression for the action in the gradient expansion \eq{grad},
\begin{equation}
\label{lopo}
S_k= \int {\mathrm d}^{d} x \hskip 0.2cm 
\left[\hf \,\, (\partial_{\mu}\phi) (\partial^{\mu}\phi) +  V_k(\phi)\right],
\end{equation}
and the Wegner--Houghton equation \eq{WH2} reduces to a differential equation for the scale dependent potential $V_k(\phi_0)$ and 
($\phi(x)=\phi_0$ with $\phi_0 =$ constant).
\begin{equation}
\label{WH}
\boxed{
k\partial_k V_k(\phi_0)= \, -k^d \hbar \, \alpha_d \,  \ln\left(\frac{k^2+\partial^2_{\phi_0}V_k(\phi_0)}{k^2}\right)
},
\end{equation}
with $\alpha_d ={1\over2}\Omega_d(2\pi)^{-d}$, and the solid angle $\Omega_d$ in dimension $d$. Let us note that the equation \eq{WH} 
is exact in that sense that it contains all the quantum corrections. 

There are dimensionful quantities in equation \eq{WH}. In order to look for fixed-point solutions of \eq{WH} or to follow the scaling of an 
arbitrary potential one should remove the trivial scaling of the  dimensionful coupling constants and rewrite  equation \eq{WH}. Therefore, 
one has to introduce dimensionless quantities via the following reparametrization
\begin{equation}
\label{rescaling}
{\tilde\phi} = k^{-{d-2\over2}}\phi, \hskip 1.5cm 
{\tilde x_{\mu}} = k x_{\mu},
\end{equation}
with the changes in the derivate of the potential with respect to the field
\begin{equation}
V_k(\phi)=k^d {\tilde V_k({\tilde\phi})}, \hskip 1.5cm 
\partial^2_{\phi} V_k(\phi) = k^d k^{-(d-2)} \partial^2_{\tilde\phi} 
\tilde V_k({\tilde\phi}).
\end{equation}
One can rewrite equation \eq{WH} for dimensionless quantities
\begin{equation}
\label{WHdim}
\boxed{
\left(d - \frac{d-2}{2} {\tilde\phi_0} \partial_{\tilde\phi_0}  
+ k\partial_k \right) 
{\tilde V_k({\tilde\phi_0})}= \,- \hbar \, \alpha_d \,  
\ln\left(1 +\partial^2_{\tilde\phi_0} 
{\tilde V_k({\tilde\phi_0})}\right)
}.
\end{equation}
Notice that in dimension $d=2$ the field has no trivial scale dependence, therefore the second term on the left-hand side of \eq{WHdim} 
does not appear in the dimensionless equation. it is useful to reduce the dimensionless equation \eq{WHdim} for dimension $d=2$ 
\begin{equation}
\label{WHdim2}
(2 + k\partial_k) 
{\tilde V_k({\tilde\phi_0})}= \,- \hbar \, \alpha_2 \,  
\ln\left(1 +\partial^2_{\tilde\phi_0} 
{\tilde V_k({\tilde\phi_0})}\right)
\end{equation}
with $\alpha_2 = (4\pi)^{-1}$. Notice that the argument of the logarithm in \eq{WH} or in \eq{WHdim} must be non-negative for the 
expansion made around a stable saddle point.  If the argument changes sign at a critical value $k_{\mathrm c}>0$, given by 
$k_{\mathrm c}^2 = -\partial^2_{\phi} V_{k_{\mathrm c}}(\phi_0)$  then the Wegner--Houghton equation \eq{WH} loses its validity for 
$k<k_{\mathrm c}$. The saddle point becomes non-zero and the tree-level blocking relation (\ref{tree1}) has to be used. Restricting 
the search for the minimum to  plane waves propagating in a given direction $n_{\mu}$ we find from Eq. (\ref{tree1})
\begin{equation}
\label{treeLO}
V_{k-\Delta k}(\phi_0) 
= \min_{\rho} \left[k^2 \rho^2 + {1\over 2} \int_{-1}^{1} 
{\mathrm d} u \hskip 0.2cm V_{k}(\phi_0 + 2\rho \cos(\pi u)) \right],   
\end{equation}
where $\rho$ is the amplitude of the plane wave.  


In order to clarify the supposed role of the wavefunction  renormalization ($Z_k(\phi)$) 
I let the next-to-leading term in the gradient expansion to evolve, but neglect its field dependence 
(that is using the ansatz $Z_k(\phi) = z(k)$)
\begin{equation}
\label{NLOaction}
S_k=\int {\mathrm d}^d x \left[z(k) \, {1\over2} \, (\partial_{\mu} \phi) (\partial^{\mu} \phi) + V_k(\phi)\right].
\end{equation}
Inserting  $\phi(x)=\phi_0 +\epsilon (x)$ with $\phi_0=$ const. and $\epsilon(x)$ infinitesimal inhomogeneous (therefore, $\epsilon(x)$ 
depends on the space-time) into both sides of Eq. \eq{WH1}, expanding them in powers of $\epsilon(x)$, and keeping the terms up to 
the second order, the Wegner--Houghton equation can be reduced to \cite{wh_z}
\begin{eqnarray}
\label{momentum}
k\partial_k V_k(\phi_0) &=& -k^d \hbar \, \alpha \, \ln \left({z(k) k^2 + 
{\partial^2_{\phi_0}V_k(\phi_0)}\over k^2} \right), \nn
k\partial_k z(k) &=& k^d \hbar \, \alpha \, [\partial^3_{\phi_0}V_k(\phi_0)]^2 
\left[{4 \, [z(k)]^2 \, k^2\over d \,\, {A}^4} - {z(k) \over{A}^3}\right],
\end{eqnarray}
with ${A} = (z(k) k^2 + \partial^2_{\phi_0}V_k(\phi_0))$. 
The last equation should hold only up to $\ord{\phi_0^0}$ since the ansatz for the action contains only the field independent wavefunction 
renormalization. Equation \eq{momentum} can be rewritten for dimensionless coupling constants \cite{wh_z}
\begin{eqnarray}
\label{momentumdim}
\left( d - \frac{d-2}{2} {\tilde\phi_0} \partial_{\tilde\phi_0}  
+ k\partial_k \right) 
{\tilde V_k({\tilde\phi_0})} &=& -\hbar \, \alpha \, \ln \left(z(k) + 
\partial^2_{\tilde\phi_0}{\tilde V_k({\tilde\phi_0})}\right), \nn
k\partial_k z(k) &=& \hbar \, \alpha \, 
[\partial^3_{\tilde\phi_0}{\tilde V_k({\tilde\phi_0})}]^2 
\left[{4 \, [z(k)]^2 \over d \,\, {\tilde A}^4} 
- {z(k) \over{\tilde A}^3}\right],
\end{eqnarray}
with ${\tilde A} = (z(k) + \partial^2_{\tilde\phi_0}\tilde V_k({\tilde\phi_0}))$.

Unfortunately the gradient expansion contradicts the usage of the sharp momentum cut-off. The higher order terms in the gradient 
expansion which correspond to the higher derivatives of the field, cannot be considered consistently due to the sharp momentum 
cut-off used in the Wegner--Houghton RG method \cite{polonyi}. Therefore it is not possible to obtain reliable RG equations for 
the field dependent wavefunction  renormalization in the framework of the Wegner--Houghton method. One possibility to avoid the 
problems with the gradient expansion is the usage of a smooth cut-off. In order to consider the renormalization of $Z_k(\phi)$, in the 
next subsection, I discuss Polchinski's renormalization group method \cite{polch} which realizes the RG transformations in successive 
infinitesimal steps in momentum space using a smooth cut-off function.

\subsection{Polchinski RG equation}
In Polchinski's renormalization group method \cite{polch} the realization of the differential RG transformations is based on a non-linear 
generalization of the blocking procedure using a smooth momentum cut-off. In the infinitesimal blocking step, the field variable $\Phi(x)$ 
is split into an IR (slow oscillating) and an UV (fast oscillating) part, but both fields contain low- and high-frequency modes due to the 
smoothness of the cut-off. The propagator for the IR component is suppressed by a properly chosen regulator function $K(p^2/k^2)$ at 
high frequency above the moving momentum scale $k$. The introduction of the regulator function generates infinitely many vertices with 
higher derivatives of the field. But these vertices are considered irrelevant and their flow is completely neglected (because the regulator 
function is not evolved under the RG transformations). One of the most important advantages of  Polchinski's RG method is the usage of 
the smooth momentum cut-off which does not contradict with the gradient expansion. Therefore it is possible to consider the evolution of 
the field dependent wavefunction renormalization ($Z_k(\phi)$). In order to determine Polchinski's RG equation for the one-component 
scalar field theory, one can follow the method explained in Ref. \cite{polonyi}. Here, I do not discuss the details.

Let me write the partition function for the scalar field $\Phi$ at the scale $k$ in the following form
\begin{equation}
\label{interpart}
Z = \int \cd{\Phi} \hskip 0.2cm \exp\left[- \hbar S_k [\Phi]\right]
= \int \cd{\Phi} \hskip 0.2cm  
\exp\left[-{1\over 2\hbar }\,\Phi \, G_k^{-1} \, \Phi 
- \hbar \, S_k^I [\Phi]\right],
\end{equation}
where the blocked action is split into an interaction part: $S_k^I[\phi]$ and a quadratic part: 
$\hf \Phi \, G_k^{-1} \, \Phi=(2\pi)^{-d}\int {\mathrm d}^d p \, \hf \Phi_{-p} \, G_k^{-1}(p^2) \, \Phi_p$ containing the regularized inverse propagator 
$G_k^{-1}(p^2)=p^2 K^{-1}(p^2/k^2)$. The regulator function $K(z)$ suppresses the high-frequency modes ($|p| \gg k$) and keeps the low-frequency 
ones ($|p|\ll k$) unchanged due to the limiting behaviors $K(z) \to 0$ for $z \gg 1$ and $K(z) \to 1$ for $z\ll 1$, respectively. Using the above definition, 
one can derive the Polchinski RG equation for the complete action \cite{polch,polonyi,polch_rg_sg}
\bea
\label{polchinski2}
\boxed{
\partial_k S_{k}[\phi] \,= \, {1\over2} \, 
\int \frac{{\mathrm d}^d p}{(2\pi)^d} \,\, \partial_k G_k(p^2) \, 
\left[{\delta S_{k}[\phi]\over\delta\phi_{-p}} \, 
{\delta S_{k}[\phi]\over\delta\phi_p } - \hbar \, 
{\delta^2 S_{k}[\phi]\over \delta\phi_{-p}\delta\phi_p } 
- 2 \, \phi_p  \, G_k^{-1}(p^2) \, 
{\delta S_{k}[\phi]\over\delta\phi_p } \right]
}
\eea
which is valid for arbitrary one-component scalar field theory. 

In LPA one uses the leading order expression for the action in the gradient expansion, that means the wavefunction  renormalization 
is set to one $Z_k(\phi)=1$ and the field is set to a constant field: $\phi(x)=\phi_0$. Then the Polchinski equation reduces to a differential 
equation for the scale-dependent potential $V_k(\phi_0)$ \cite{polonyi,polch_rg_sg}
\begin{equation}
\label{polcLO}
\boxed{
k\partial_k V_k(\phi_0) = \hbar V^{(2)}_k(\phi_0)
\left(\int \frac{{\mathrm d}^d p}{(2\pi)^d} \, K'(p^2/k^2) \right) 
-[V^{(1)}_k(\phi_0)]^2 K'_0 
}
\end{equation}
with  $K'=\partial_{p^2} K(p^2/k^2)$ and the derivatives of the potential $V_{k}^{(n)}(\phi_0)=\partial^{n}_{\phi_0} V_k(\phi_0)$. 
Equation \eq{polcLO} can be rewritten in terms of dimensionless quantities \cite{comellas,ball}
\begin{equation}
\label{polcLOdim}
\boxed{
\left(d - \frac{d-2}{2} {\tilde\phi_0} \partial_{\tilde\phi_0}  
+ k\partial_k\right) {\tilde V_k({\tilde\phi_0})} = 
\hbar {\tilde V^{(2)}_k({\tilde\phi_0})} 
\left(\int \frac{{\mathrm d}^d {\tilde p}}{(2\pi)^d} \, 
K'({\tilde p}^2)\right) 
- [{\tilde V^{(1)}_k({\tilde\phi_0})}]^2 K'_0,
}
\end{equation}
with the dimensionless potential ${\tilde V_k({\tilde\phi_0})}$, dimensionless smooth regulator function 
$K'({\tilde p}^2)= \partial_{{\tilde p}^2} K({\tilde p}^2)$ and the dimensionless momentum ${\tilde p}^2 = p^2/k^2$.

The Polchinski RG equation in LPA can be rewritten by the redefinition of the field and the potential in such a way that the
smooth regulator function does not appear explicitly in the equation. However, beyond LPA it is not possible and one has
to specify the specific form for the regulator in order to obtain quantitative predictions. Moreover, beyond LPA the Polchinski
RG equation has difficulties in producing reliable results for a periodic scalar field theory \cite{polch_rg_sg}, thus, I do not 
discuss it beyond LPA.

\newpage

\plainsection{Functional RG -- Wetterich equation}
\label{sec_wett}
Scale-invariance is the key issue behind Wilson's RG approach \cite{wilson} where the successive elimination of degrees of freedom 
is realised by a Kadanoff blocking construction \cite{kadanoff} in the momentum space. The Wegner-Houghton \cite{wh} and the 
Polchinski \cite{polch} RG equations were the first direct implementations of Wilson's RG idea which are exact equations, i.e., they 
provide us a framework to perform the renormalization non-perturbatively but valid for functionals thus systematic approximations are 
required to find their solutions. The gradient (derivative) expansion is one of the commonly used approximation schemes and LPA stands 
for the leading order term. The Wegner-Houghton \eq{WH2} and the Polchinski \eq{polchinski2} equations are realised by a sharp and 
a smooth momentum cutoff, respectively. Both has advantages and disadvantages: the sharp momentum cutoff is well defined but 
confronts to the gradient expansion (beyond LPA); the smooth cutoff can be used at any order of the gradient expansion but the flow 
equations depend on the particular choice of the cutoff function and (in some cases) it produces unphysical results beyond LPA. 
In this section I derive the modern form of RG equations, i.e, the Wetterich \cite{wett,Mo1994} RG equation and show that it can be 
considered as a kind of unified RG equation in a sense that by an appropriate choice of the so called regulator function it recovers 
the Wegner-Houghton \cite{wh} and the Polcinski \cite{polch} RG equations (at least in LPA).

\subsection{The Wetterich RG equation}
Instead of going through the standard derivation of the Wetterich RG equation \cite{wett,Mo1994} discussed in the literature in details, 
here I choose a different rout based on the idea of the improved 1-loop expression. (In the previous section it was shown that the 
Wegner-Houghton equation can be considered as a 1-loop improved equation.) In other words, it is illustrative to discuss its connection 
to the effective action, which has the following form at the one-loop level, \cite{pawlowski_litim}
\begin{eqnarray}
\label{effective_loop}
\Gamma_{\mathrm {eff}}[\varphi] = 
S_\Lambda[\varphi] + \frac{\hbar}{2} \int \frac{d^d p}{(2\pi)^d} 
\ln\left[ S^{(2)}_\Lambda[\varphi] \right]  + \ord{\hbar^2},
\end{eqnarray}
where $S_\Lambda$ is the classical (bare) action. A Pauli-Villars approach is used to regularise the momentum integral which can be 
divergent at its upper (UV) and lower (IR) bounds. This can be achieved by adding a momentum dependent mass term 
$\hf \int R_k(p) \varphi^2$ to the bare action, and introduce a scale-dependent action
\begin{eqnarray}
\label{scale_effective}
\Gamma_k[\varphi] \equiv  S_\Lambda[\varphi] + \frac{\hbar}{2} \int  \frac{d^d p}{(2\pi)^d} 
\ln\left[R_k(p) + S^{(2)}_\Lambda[\varphi] \right] \,,
\end{eqnarray}
which recovers the effective action (at one-loop) in the IR limit if the regulator  function $R_k(p)$ fulfils the requirements, 
$R_{k\to 0}( p) = 0$, $R_k(p\to 0) > 0$ [see Eqs.~(13)---(15) of Ref.~\cite{Gi2006}]. The latter condition is important
to avoid IR divergences. However, one canonically also imposes the condition
\begin{equation}
\label{regulator}
R_{k\to \Lambda}(p) = \infty
\end{equation}
(see Ref.~\cite{Gi2006}), and thus, in the UV limit, the scale-dependent action  reproduces the classical (bare) action only up 
to a field-independent, constant term. If one can differentiate Eq.~\eq{scale_effective} with respect to the running 
scale $k$ (and multiplies both sides by $k$), then one finds
\begin{eqnarray}
k\partial_k \Gamma_k[\varphi] = 
\frac{\hbar}{2} \int  \frac{d^d p}{(2\pi)^d} 
\frac{k \partial_k R_k(p)}{R_k(p) + S^{(2)}_\Lambda[\varphi]} \,,
\end{eqnarray}
which recovers the ``exact'' Wetterich RG equation \cite{wett} up to the replacement $S^{(2)}_\Lambda \to \Gamma^{(2)}_k$,
\bea
\label{erg}
k \, \partial_k \Gamma_k[\varphi] = \frac{\hbar}{2} \int \frac{d^d p}{(2\pi)^d} \,\frac{k \, \partial_k R_k(p)}{R_k(p) + \Gamma^{(2)}_k[\varphi]}, 
\hskip 0.3cm \to \hskip 0.3cm
\boxed{
k \, \partial_k \Gamma_k[\varphi] = \frac{\hbar}{2} \Tr \left( \frac{k \, \partial_k R_k(p)}{R_k(p) + \Gamma^{(2)}_k[\varphi]}\right), 
}
\eea
which is called the Wetterich RG equation \cite{wett,Mo1994} derived for the one component scalar field theory where $k$ is the RG scale, 
$\Gamma_k[\varphi]$ is the running effective action with its Hessian $\Gamma^{(2)}_k[\varphi]$, and $R_k(p)$ is the regulator function.

Let me come back to various limits of the scale-dependent action
\Eq{scale_effective}. It recovers the effective action in the limit $k \to 0$
and the bare action for $k \to \Lambda$, up to a field-independent but 
$k$-dependent term, which I will denote as $V_k(0)$ for reasons which will
become obvious immediately,
\begin{equation}
\label{GammaK2}
\Gamma_{k\to \Lambda}[\varphi] = \Gamma_\Lambda[\varphi] = 
S_\Lambda[\varphi] + {\rm const.} =
S_\Lambda[\varphi] + \int d^d x \, V_{k \to \Lambda}(0) \,.
\end{equation}
This clearly signals that the formulation of the RG evolution of the constant,
field-independent term $V_k(0)$ requires special care within the
nonperturbative approach implied by the Wetterich equation (see also 
Sec.~2.3 of Ref.~\cite{Gi2006}).  Moreover, if one implements the condition $R_{k\to
\Lambda}(p) = \infty$ on the regulator, then it turns out that in many cases,
the ``constant term'' $V_k(0) $ in Eq.~\eqref{GammaK2}, actually is given by a
divergent integral.

Therefore, the constant term $V_k(0) $ needs a special treatment in the
framework of the nonperturbative RG method.  In the following sections, I will
consider cases where $V_k(0)$ can naturally be identified with the
zeroth-order term (in $\varphi$) obtained from the scale-dependent potential
$V_k(\varphi)$.  One might argue that, for many purposes, the precise form of the
function $V_k(0)$ is physically irrelevant as it constitutes a
field-independent constant.  However, there are special cases where the RG
evolution of a constant (field-independent) part of the potential has physical
meaning. For example, if one aims at a determination of the free energy in a
flat background or of the cosmological constant in a general non-flat
background, then the problem of unambiguously determining $V_k(0)$ has to be
seriously considered.

\subsection{Optimization and regulator functions}
\begin{figure}[ht] 
\begin{center} 
\begin{minipage}{14cm}
\begin{center}
\includegraphics[width=0.38\linewidth]{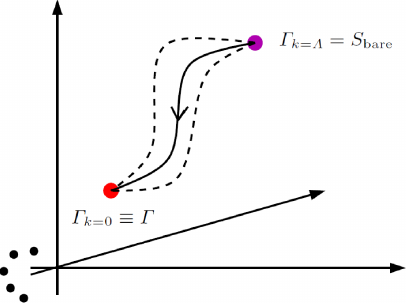}
\caption{
Exact RG flow in the parameter space for the effective action which depends on the particular choice of the regulator. The initial 
and final values of the running effective action are regulator independent \cite{pawlowski_litim,opt_gen,opt_reg_func}.
\label{fig9}}
\end{center}
\end{minipage}
\end{center}
\end{figure}

The physical results obtained by the exact RG equation are independent of the particular choice of the regulator 
\cite{pawlowski_litim,opt_gen,opt_reg_func} which means that the UV and IR limits of the scale-dependent effective action 
is well-defined, i.e., $\Gamma_{k\to 0} = \Gamma_{\mathrm {eff}}$ and $\Gamma_{k\to \Lambda} = S_\Lambda$. This is 
guaranteed by the properties of the regulator function. The RG flow in the parameter space depends on the actual choice 
of the regulator but the initial and final value does not, see \fig{fig9}.
%
%

The RG equation constitutes a functional partial differential equation and it is therefore not possible to indicate general solutions. Hence, 
approximations are required. One of the commonly used systematic approximations is the truncated gradient expansion,
\beq
\label{deriv_gamma}
\Gamma_k [\varphi] = \int d^d x \left[V_k(\varphi)  + Z_k(\varphi) \hf (\partial_{\mu} \varphi)^2 + ... \right].
\eeq 
The solution of the RG equations sometimes requires further approximations, e.g., the Taylor or Fourier series of the potential 
$V_k(\varphi)$ in terms of the field variable  (with a truncation $N_{\rm cut}$)
\begin{align}
V_{k}(\varphi) = \sum_{n=1}^{N_{\rm cut}} \, \frac{g_{2n}(k)}{(2n)!} \, \varphi^{2n}, \hskip 2cm
V_{k}(\varphi) = \sum_{n=1}^{N_{\rm cut}} \, u_{n}(k) \, \cos(n \beta \varphi),
\end{align}
where the scale-dependence is encoded in the coupling constants $g_{2n}(k)$ or $u_{n}(k)$.

The necessity of approximations implies that the RG flow depends on the choice of the regulator function, i.e., on the renormalization scheme. 
In principle, therefore, physical results could become scheme-dependent. Therefore, a general issue  is the comparison of results obtained by various 
RG schemes \cite{opt_rg,litim_o(n),Pa2007,Ro2012,Mo2005,minimal_sens,msg_beyond_lpa,sg2,css,opt_gen,opt_reg_func,qanharmonic,AlPo2001}.

\subsubsection{Optimization}
In order to increase the predicting power of the RG method, an optimization of the scheme-dependence is required. A rather general 
optimization procedure (Litim--Pawlowski method) \cite{opt_rg,Pa2007} leads to Litim's regulator \cite{opt_rg}  which is a function of 
class $C^{0}$ with compact support thus it is a continuous function and it has a finite range but it is not differentiable. 
In typical cases, it agrees well with experimental data, and furthermore, the corresponding RG equation can be mapped onto the Polchinski 
RG at least in the leading order of the gradient expansion \cite{Mo2005}. Its disadvantage is that it is non-differentiable and thus incompatible with 
the gradient expansion, thus, beyond LPA a solution to the general criterion for optimization has to meet the necessary condition of differentiability 
to the given order \cite{Ro2012,Mo2005,opt_rg,Pa2007}.

When using the Litim--Pawlowski optimization, the optimal choice for the parameters of the regulator functions can be determined in such a 
way to provides us the most favorable convergence of the amplitude expansion. Among the regulators, Litim's optimized one is seen to lead 
to the fastest convergence of the amplitude expansion. Here and in the following sections of this lecture note, the ``optimum'' parameters are always 
to be understood in terms of the additional approximations employed in the optimization process, e.g., the LPA. The caveat is that parameters 
which are determined  as optimal within a specific, leading-order approximation to the RG flow, are implicitly assumed to approximate the 
optimum parameters within different and more detailed approximation schemes. Without this assumption, or a variation of this assumption, the 
determination of ``optimum'' parameters within any approximation to the RG flow would not be meaningful. I adopt the implicit assumption 
and proceed accordingly. The most general definition of an ``optimized RG flow'' would otherwise encompass the ``shortest'' RG trajectory in 
theory space, where ``short'' trajectories are quantified in terms of criteria for the gap in the flow equation.  This sense of 
optimization is independent of any approximation scheme. 

Another optimization scenario is based on the principle of minimal sensitivity (PMS) and discussed in \cite{minimal_sens}, where the optimal 
parameters of a given regulator are chosen such as to make the physical quantities as insensitive as possible to any conceivable changes of 
the parameters entering the regulator. Its advantage is that it can be used at any order of the gradient expansion, its disadvantage is that 
regulators of different functional form cannot easily be compared to each other based on the PMS alone. 

Solution for the above problems of differentiability (in case of the  Litim--Pawlowski optimization) and comparability (in case of the PMS
method) could be the so called compactly supported smooth (CSS) regulator \cite{css}. This is a function of class $C^{\infty}$ with compact 
support which encompasses all major types of regulator functions discussed so far in the literature, in appropriate limits. Thus, it can be used 
to compare various regulator functions to each other in the framework of the PMS optimization method. Moreover, it is a smooth, infinitely 
differentiable function, and it has a compact support (it is non-zero only in a finite range). Therefore, it can be applied to consider the 
"Litim limit" at any order of the gradient expansion.

\subsubsection{Regulator functions}
A large variety of regulator functions has already been discussed in the literature by introducing its dimensionless form
\bea
R_k( p) = p^2 r(y),
\hskip 0.5cm
y=p^2/k^2
\eea
where $r(y)$ is dimensionless. For example, one of the simplest regulator function is the sharp-cutoff regulator
\beq
\label{sharp}
r_{\mr{sharp}}(y) = \frac{1}{\theta(y-1)} -1
\eeq 
where $\theta(y)$ is the Heaviside step function. The sharp-cutoff regulator has the advantage that the momentum integral in \eq{erg} 
can be performed analytically in the LPA. The corresponding RG equation is the Wegner-Houghton \cite{wh} RG. Its disadvantage is 
that it confronts to the derivative expansion, i.e. higher order terms (beyond LPA) cannot be evaluated unambiguously. 

The compatibility with the derivative expansion can be fulfilled by e.g. using an exponential type regulator function \cite{wett}
\begin{equation}
\label{exp}
r_{\mr{exp}}(y) = \frac{a}{\exp\left(c_2 y^b \right) -1}
\end{equation} 
Within the LPA, a favorable choice for the parameters has been determined as $a=1$, $c_2 =\ln(2)$ and $b=1.44$, based on 
the Litim--Pawlowski method. Their disadvantage is that no analytic form can be derived for RG equations neither in LPA 
nor beyond. Thus, the momentum integral in \eq{erg} has to be performed numerically, and consequently, the dependence of 
the results on the upper bound of the numerical integration has to be considered.

The momentum integral of Eq.~\eq{erg} can be performed analytically using the power-law type regulator  \cite{Mo1994}
\begin{equation}
\label{pow}
r_{\mr{pow}}(y) = \frac{a}{y^b } \,,
\end{equation} 
at least for $b=1$ and $b=2$ in LPA. Again $a=1$ and $b=2$ are the optimal choices. The power-law regulator is compatible with the 
derivative expansion (for any $b\geq 1$) but its disadvantage is that it is not ultraviolet (UV) safe for $b=1$ (at least not in all dimensions). 
One has to note that analyticity is lost beyond LPA. Therefore, similarly to the exponential type regulators, the dependence of the results on 
the upper bound of the numerical integration has to be considered.

Problems related to UV safety and the upper bound of the momentum integral can be handled by the (general) optimized regulator 
function \cite{opt_rg}
\begin{equation}
\label{opt_gen}
r_{\mr{opt}}^{\mr{gen}}(y) = a \left(\frac{1}{y^b} -1\right) \Theta(1-y^b)
\end{equation} 
which is a continuous (but not differentiable) function with compact support [the Heaviside step function is denoted as $\Theta(y)$]. 
The parameters $b=1$ and $a=1$ are obtained as a result of the Litim--Pawlowski optimization method in LPA.
Furthermore, the momentum integral can be performed analytically in all dimensions in LPA and also if the wave function renormalization 
is included. Moreover, it was also shown that in LPA, the optimized regulator and the Polchinski RG equation provides us the best results 
(closest to the exact ones) for the critical exponents of the O$(N)$ symmetric scalar field theory in $d=3$ dimensions \cite{litim_o(n)}.
This equivalence between the optimized and the Polchinski flows in LPA is the consequence of the fact that the optimized functional RG 
can be mapped by a suitable Legendre transformation to the Polchinski one in LPA \cite{Mo2005} but this mapping does not hold beyond LPA. 
It was also shown that the regulator \eq{opt_gen} is a simple solution of the general criterion for optimization in LPA. Although, the regulator 
\eq{opt_gen} is a continuous function but it is not differentiable and it was shown that it does not support the derivative expansion beyond 
second order. Indeed, it was argued that optimization has to meet the necessary condition of differentiability.

The so called CSS (Compactly Supported Smooth) regulator \cite{css} with exponential norm is defined as
\begin{align}
\label{css_norm}
\boxed{
r_{\mr{css}}^{\mr{norm}}(y) = \frac{\exp[\ln(2) c]-1}{\exp\left[\frac{\ln(2) c y^{b}}{1 -h y^{b}}\right] -1}  \Theta(1-h y^b) 
= \; \frac{2^c -1}{2^{\frac{c \, y^{b}}{1 -h y^{b}}} -1} \, \Theta(1-h y^b),
}
\end{align}
which has the following limits
\begin{subequations}
\label{css_norm_limits}
\begin{align}
\label{css_norm_litim}
\lim_{c\to 0,h\to 1} r_{\mr{css}}^{\mr{norm}} = & \;
\left(\frac{1}{y^b} -1\right) \Theta(1-y^b), \\
\label{css_norm_power}
\lim_{c\to 0, h \to 0} r_{\mr{css}}^{\mr{norm}} = & \;
\frac{1}{y^b}, \\ 
\label{css_norm_exp}
\lim_{c \to 1, h \to 0} r_{\mr{css}}^{\mr{norm}} = & \;
\frac{1}{\exp[\ln(2) y^b]-1}.
\end{align}
\end{subequations}
Its advantage is that the form~\eq{css_norm} reproduces all the major types of regulators 
with optimal parameters thus various regulators can be compared to each other in the PMS optimiziation method and the
CSS regulator is a smooth, infinitely differentiable function (with a compact support), thus, it can be applied to consider the 
"Litim limit" at any order of the gradient expansion.

\subsection{Wetterich RG Equation and the gradient expansion}

\subsubsection{Leading order (LPA)}
In the following I set $\hbar =1$ and take the leading order expression for the action in the gradient expansion \eq{deriv_gamma},
\begin{equation}
\label{lopo_eff}
\Gamma_k[\varphi]= \int {\mathrm d}^{d} x \hskip 0.1cm \left[\hf \,\, (\partial_{\mu}\varphi)^2 +  V_k(\varphi)\right].
\end{equation}
Than, the Wetterich equation \eq{erg} reduces to a differential equation for the scale dependent potential $V_k(\varphi)$  
(for a constant field configuration $\varphi(x) = \varphi$)
\bea
\label{lpa_erg_pre}
\boxed{
k \partial_k {V_k(\varphi)} =  \hf \int_{-\infty}^{\infty}  \frac{d^d p}{(2\pi)^d} \, \frac{k\partial_k R_k}{R_k + p^2 + V''_k}
},
\eea 
with $V''_k = \partial^2_\varphi V_k$ which can be further simplified as
\bea
\label{lpa_erg}
k \partial_k {V_k(\varphi)} =  - \alpha_d k^d \int_{0}^{\infty}  dy  \, \frac{r' \, \, y^{\frac{d}{2}+1}}{[1+r] \, y \, + \frac{V''_k}{k^2}}\,,
\eea 
with $\alpha_d = \Omega_d/(2(2\pi)^d)$ where $\Omega_d = 2 \pi^{d/2}/\Gamma(d/2)$ and $r(y)$ is the dimensionless regulator with $y=p^2/k^2$
while $r' = dr/dy$. The corresponding dimensionless form reads
\bea
\label{lpa_erg_dimless}
\boxed{
\left(d-\frac{d-2}{2} \tilde \varphi \partial_{\tilde\varphi} + k \partial_k \right) \tilde V_k(\tilde\varphi) =  
- \alpha_d  \int_{0}^{\infty}  dy  \, \frac{r' \, \, y^{\frac{d}{2}+1}}{[1+r] \, y \, + \tilde V''_k}
} \,.
\eea 
which is valid for the scale-dependent dimensionless potential with arbitrary regulator functions. The integral in Eq.~\eq{lpa_erg_dimless} is 
usually performed numerically, however, analytic forms are available for a few types of regulators in arbitrary dimensions,
\bea
\label{lpa_erg_sharp}
r_{\mr{sharp}}(y): \hskip 1cm  
\left(d-\frac{d-2}{2} \tilde \varphi \partial_{\tilde\varphi} + k \partial_k \right) \tilde V_k(\tilde\varphi) &=&  
- \alpha_d \ln\left(1+ \tilde V''_k(\tilde\varphi) \right), \\
\label{lpa_erg_opt}
r_{\mr{opt}}^{\mr{gen}}(y), a=1, b=1: \hskip 1cm  
\left(d-\frac{d-2}{2} \tilde \varphi \partial_{\tilde\varphi} + k \partial_k \right) \tilde V_k(\tilde\varphi) &=&  
\alpha_d \frac{2}{d} \frac{1}{1+\tilde V''_k(\tilde\varphi)}.
\eea 
Further examples are for dimensions $d=2$ (since the field is dimensionless one can write $\tilde\varphi = \varphi$)
\begin{align}
\label{lpa_erg_b1}
 \makecell{\mr{d=2}, r_{\mr{pow}}(y), \\ a=1, b=1}: \hskip 0.5cm  
\left(2 + k \partial_k \right) \tilde V_k(\varphi) &=  - \alpha_2 \ln\left(1+ \tilde V''_k(\varphi) \right), \\
\label{lpa_erg_b2}
 \makecell{\mr{d=2}, r_{\mr{pow}}(y), \\ a=1, b=2}: \hskip 0.5cm
\left(2 + k \partial_k \right) \tilde V_k(\varphi) &=  - \frac{2\alpha_2 }{\sqrt{[\tilde V''_k(\varphi)]^2 - 4}}
\ln\left( \frac{\vert \tilde V''_k(\varphi) - \sqrt{[\tilde V''_k(\varphi)]^2 - 4}\vert}{\vert \tilde V''_k(\varphi) + \sqrt{[\tilde V''_k(\varphi)]^2 - 4}\vert} \right), \\
\label{lpa_erg_opt_gen}
 \makecell {\mr{d=2}, r_{\mr{opt}}^{\mr{gen}}(y), \\ a\neq 1, b=1}: \hskip 0.5cm  
\left(2 + k \partial_k \right) \tilde V_k(\varphi) &=  - \alpha_2 \frac{a}{a-1} \ln \left(\frac{1+\tilde V''_k(\varphi)}{a+\tilde V''_k(\varphi)} \right)
\end{align}
where the latter stands for the generalised optimised regulator \eq{opt_gen} which tends to the sharp one \eq{sharp}, thus, Eq.~\eq{lpa_erg_opt_gen}
recovers Eq.~\eq{lpa_erg_sharp} for $d=2$ in the limit $a\to \infty$ (after neglecting a field independent term on the right hand side). This property of
the sharp cutoff limit holds in arbitrary dimensions. The RG equation \eq{lpa_erg_b1} obtained by the power-law regulator with $b=1$ (with the 
so-called mass cutoff) is derived by introducing an upper limit $\Lambda^2/k^2$ in the integration which sent to infinity after performing the
integral while dropping a field independent term. Notice, that the RG equation \eq{lpa_erg_sharp} is identical to the Wegner-Houghton equation 
\eq{WHdim}, and for $d=2$ they are equivalent to Eq.~\eq{lpa_erg_b1}. Let us note that Eq.~\eq{lpa_erg_opt} can be mapped onto the
Polchinski equation \eq{polcLOdim} via an appropriate Legendre transformation \cite{Mo2005}, thus, it is expected to produce the same results in LPA.
 
In order to be able to perform the FRG study of layered sine-Gordon models introduced in previous sections, one has to generalise the
RG equation for multi-component scalar fields. Let me chose the sharp cutoff form of the Wetterich equation \eq{lpa_erg_sharp} which is
identical to the Wegner-Houghton equation \eq{WHdim} and to the mass cutoff RG equation \eq{lpa_erg_b1} (for $d=2$) and reads as
\begin{equation}
\label{multi_lpa_erg_sharp}
\left(d-\frac{d-2}{2} \tilde {\underline\varphi} \partial_{\tilde{\underline\varphi}} + k \partial_k \right) \,\, \tilde V_k (\tilde{\underline\varphi}) = 
- \alpha_d \ln \left[ {\mr{det}} \left(\delta_{ij} + \tilde V_k^{ij}(\tilde{\underline\varphi}) \right) \right],
\end{equation}
where $\tilde V_k^{ij}(\tilde{\underline\varphi})$ denotes the second derivatives of the potential with respect to $\tilde\varphi_i$, $\tilde \varphi_j$. 
For dimensions $d=2$ it has the form 
\begin{equation}
\label{multi_lpa_erg_sharp_2d}
\left(2+ k \partial_k \right) \,\, \tilde V_k ({\underline\varphi}) = 
- \frac{1}{4\pi} \ln \left[ {\mr{det}} \left(\delta_{ij} + \tilde V_k^{ij}({\underline\varphi}) \right) \right],
\end{equation}
where the multi-component field ${\underline\varphi}$ has no dimensions, thus, the tilde superscript is omitted. Similarly the RG equation for 
the multi-component field in $d=2$ dimensions by means of the optimised cutoff reads as
\begin{equation}
\label{multi_lpa_erg_opt_2d}
\left(2+ k \partial_k \right) \,\, \tilde V_k ({\underline\varphi}) = 
\frac{1}{4\pi} \Tr \frac{1}{\left(\delta_{ij} + \tilde V_k^{ij}({\underline\varphi}) \right)} \,\, .
\end{equation}
%

\subsubsection{Next-to-leading order (LPA')}
In order to include the field independent wavefunction  renormalization I let the next-to-leading term in the gradient 
expansion evolve which is know as the LPA',
\beq
\label{eaans_dimful}
\Gamma_k[\varphi] = \int d^d x  \left[\hf z_k (\partial_\mu{\varphi})^2 + V_k({\varphi}) \right],
\eeq
where the local potential stands for SG type models. For example, if this is the pure SG model one can use the
approximation where the potential contains a single Fourier mode only $V_k(\varphi) = u_k \cos(\beta \varphi)$
where the Fourier amplitude $u_k$ and the field independent wavefunction renormalization $z_k$ depend on 
the RG scale $k$. 

If one considers periodic interactions, the Wetterich equation \eq{erg} reduces to the following coupled differential
equations for the scale dependent (periodic) potential $V_k$ and the field-independent wavefunction renormalization $z_k$,
\begin{align}
\label{ea_v}
&k\partial_k V_k = \hf  \int \frac{d^d p}{(2\pi)^d}  {\cal D}_k \, k\partial_k R_k,\\
\label{ea_z}
&k\partial_k z_k = \left(\frac{\beta}{2\pi} \int_{0}^{2\pi/\beta} d\varphi\right) (V_k''')^2 \int \frac{d^d p}{(2\pi)^d} {\cal D}_k^2 \, k\partial_k R_k 
\left(\frac{2}{d}\frac{\partial^2{\cal D}_k}{\partial p^2\partial p^2}p^2 +\frac{\partial{\cal D}_k}{\partial p^2} \right),
\end{align}
with ${\cal D}_k = (z_k p^2 + R_k + V''_k)^{-1}$ where $V''_k \equiv \partial^2_\varphi V_k$ and $V'''_k \equiv \partial^3_\varphi V_k$. 
Since the l.h.s of \eq{ea_z} is independent of the field, a projection onto the field-independent subspace has been introduced on 
the r.h.s of  \eq{ea_z}. The scale $k$ covers the momentum interval from the high-energy/ultraviolet (UV) cutoff $\Lambda$ to zero. 

In this lecture note I am interested in the FRG study of SG type models with periodic self-interactions where the ansatz for 
the effective action in LPA and in LPA' reads as,
\bea
&\mr{LPA:}& \hskip 1cm
\Gamma_k = \int d^d x \left[\hf (\partial_\mu\varphi)^2 + \sum_n^{\infty} u_n(k) \cos(n \beta \varphi)\right].
\nn
\label{nlo_eff_dimless}
&\mr{LPA':}& \hskip 1cm
\Gamma_k = \int d^d x \left[\hf z_k (\partial_\mu \varphi_x)^2 + \sum_n^{\infty} u_n(k) \cos(n \beta \varphi)\right].
\eea
The dimensionful frequency $\beta$, is scale independent, i.e., it remains constant over the RG flow because the RG 
transformation retains the periodicity of the dimensionful model with an unchanged period length. Thus, $\beta$ is a free 
parameter of the model which can be chosen arbitrarily. Since the dimensionful frequency is scale-independent, it is 
convenient to merge it with the scale-dependent wave function renormalization $z_k$ which can be done by rescaling
the field as $\theta = \beta \varphi$ where $\theta$ is dimensionless. Thus, it can be shown that actually, one finds only two 
independent couplings at LPA' level, too. In the very last section of the lecture note, RG equations corresponding to this 
rescaling and the appropriate choice for the regulator function beyond LPA are discussed.

Indeed, the regulator function beyond LPA should be given by the inclusion (multiplicative approach) or the exclusion 
(additive approach) of the field independent wavefunction renormalization $z_k$. Important to note, that the additive 
approach requires the use of the power-law regulator function. Of course, the phase structure should be independent 
whether one uses the multiplicative or additive approaches.

\subsection{Periodicity and the FRG equation}
The challenge in developing an RG method for the periodic scalar field theory is that the essential symmetry of the theory, namely the 
periodicity, should not be violated during the RG transformations. Indeed, one of the important general properties of the renormalization 
group methods is that they retain the symmetries of the action. Therefore, if the bare action $S_{\Lambda}(\phi)$ defined at the UV cut-off 
$\Lambda$ has the symmetry under the transformation
\begin{equation}
\label{symm}
S_{\Lambda} \to S_{\Lambda}, \hskip 1cm \mr{for} \hskip 0.5cm \varphi(x) \to \varphi(x)+\Delta
\end{equation}
then, the blocked (effective) action $\Gamma_k(\varphi)$ which is the solution of the RG equations must be periodic with the same length 
of period $\Delta$. In the local-potential approximation the blocked action reduces to the blocked potential $V_k(\varphi)$ which is tending 
to the effective potential $V_{\mathrm {eff}}(\varphi)$ in the limit $k\to 0$. If the bare action is invariant under the symmetry transformation 
\eq{symm}, then the effective potential should be periodic with the same length of period $\Delta$. 

Let me show that FRG equations preserve periodicity \cite{sg1}. The demonstration is for the Wegner-Houghton case but can be 
generalised for any RG equations. It is actually obvious that the blocking, the transformation \cite{sg1}
\begin{equation} 
\label{WH per}
kV_{k-\Delta k}(\varphi)= kV_k(\varphi)+\left[k^d\alpha_d \ln \left(z(k) k^2+\partial^2_{\varphi} V_k(\varphi)\right)\right]\Delta k
\end{equation}
preserves the periodicity of the potential if the wavefunction renormalization $z(k)$ is independent of the field. Therefore, one can 
look for solutions of the Wegner--Houghton equation obtained in the LPA among periodic functions, if the initial condition for the action 
contains a periodic self-interaction at the UV cut-off $\Lambda$. The inclusion of the field independent wavefunction  renormalization does 
not change the situation, since it is independent of the field.

\subsection{Differentiability and the FRG equation}
Previously, the various forms of the Branon effective potential has been discussed where the simplest case was a 
non-differentiable function, i.e., $V(\varphi) \equiv V(|\varphi|)$. It is illustrative to show that the FRG equations
are not sensitive to the case when the potential is non-differentiable in a single point \cite{nondiff}. To demonstrate 
this, let me consider the Wetterich FRG equation in LPA which reduces to a differential equation for the scale 
dependent potential $V_k(\phi)$  
\bea
k \partial_k {V_k(\phi)} 
=  \hf \int_{-\infty}^{\infty}  \frac{d^d p}{(2\pi)^d} ~ \frac{k\partial_k R_k}{R_k + p^2 + V''_k}~,
\eea 
where $V''_k = \partial^2_\phi V_k$. An important comment is the following: the latter equation depends only on the 
second field derivative of the running potential, which allows to consider the singularity $|\phi|$. Indeed, 
\bea
\frac{\partial}{\partial\phi}\Big(V_k(|\phi|)\Big)&=&\mbox{sign}(\phi)V_k'(|\phi|)\\
\frac{\partial^2}{\partial\phi^2}\Big(V_k(|\phi|)\Big)&=&V_k''(|\phi|)~,\nonumber
\eea
and the equation \eq{lpa_erg_pre} is not sensitive to the absolute value of the field \cite{nondiff}.
An alternative argument is based on the regularisation 
\beq
V_{\mr{reg},k}(\phi)\equiv V_k\big(\sqrt{r^2+\phi^2}~\big)~,
\eeq
from which one can note that
\beq
\lim_{r\to0}V_{\mr{reg},k}''(\phi)=V_k''(|\phi|)~.
\eeq
Let me demonstrate this general feature on a specific example. I consider the second derivative of the regularised 
and original dimensionful exponential potentials
\bea
\label{def_exp_dimful}
V_{\mr{EXP}} (\phi) &=& - u_k \exp(- a \vert \phi \vert) \nn
V_{\mr{EXP,reg}} (\phi) &=& - u_k \exp(- a \sqrt{r^2 + \phi^2})
\eea
where the scale dependence is encoded in the amplitude $u_k$. Important to note that the dimensionful parameter $a$ 
is scale-independent in LPA since in this case the wavefunction renormalization $z$ is kept constant and by an appropriate 
rescaling of the field $\phi' \to a \phi$ these two couplings can be related to each other $z = 1/a^2$. The second derivative 
of the regularised potential can be taken in the limit $r\to 0$ 
\begin{align}
&V''_{\mr{EXP,reg}} (\phi) =
-  u_k  \frac{a^2 \phi^2 \sqrt{r^2 + \phi^2} - r^2}{(r^2 + \phi^2)^{3/2}} \exp(- a \sqrt{r^2 + \phi^2}) \nn
&\lim_{r\to 0} V''_{\mr{EXP,reg}} (\phi) = -u_k a^2  \exp(- a \vert \phi \vert),
\end{align}
which is equivalent to the second derivative of the original non-analytic potential. This indicates that the functional RG equation 
\eq{lpa_erg} is not sensitive to the non-analytic nature of the potential \cite{nondiff}.

\newpage

\plainsection{Linearised FRG equation in the single Fourier mode approximation in LPA}
\label{sec_lin}
Before going into the details of the solution of the exact FRG equation, in this section I take the linearised form (around the Gaussian 
fixed point) of RG equations obtained in the LPA level which is the most "drastic" approximation and reads as \cite{nondiff}
\bea
\label{lpa_lin_d}
\left(d- \frac{d-2}{2} \tilde\varphi \partial_{\tilde\varphi} +k\partial_k \right) {\tilde V}_k(\tilde\varphi) 
= - \alpha_d  \,\, C \,\,  {\tilde V''}_k(\tilde\varphi)  + \ord{\tilde V''^2_k},
\eea
where the constant $C$ is usually regulator-dependent except for $d=2$ where $C=1$ for any choice of the regulator function $r(y)$. 
For example, the Litim regulator gives $C=2/d$, so it depends on the dimension $d$ but the sharp-cutoff gives $C=1$ in arbitrary dimension. 
Since I would like to apply it to sine-Gordon type models (SG, MSG, LSG, ShG and to the two interpolation cases, the Shine-Gordon and 
the SnG models) which have important physical realization in $d=2$ dimensions, it is convenient to write out the two-dimensional linearised 
RG equation \cite{sg1}
\bea
\label{lpa_lin}
(2+k\partial_k) {\tilde V}_k(\varphi) = - \frac{1}{4\pi} {\tilde V''}_k(\varphi)  + \ord{\tilde V''^2_k}
\eea
where the field carries no dimension thus $\tilde \varphi = \varphi$. Similarly, the linearised RG equation for the multi-component 
field can be written \cite{msg_lpa_2} 
\begin{equation}
\label{lpa_lin_multi}
\left(2 + k\partial_k \right) {\tilde V_k({\underline\varphi})} = \,- \frac{1}{4\pi} \sum_{n=1}^N {\tilde V^{nn}_k({\underline\varphi})}+ \ord{[\tilde V_k^{nn}]^2}.
\end{equation}
However, if apart from the periodic self-interaction, a non-periodic term is present in the action, i.e. an explicit mass or mass-matrix 
appears then it is more reliable if one linearises the RG equation \eq{multi_lpa_erg_sharp_2d} in the periodic piece of the blocked 
potential. This is the so-called, mass-corrected linearised RG equation which depends on the choice of the regulator function. In order 
to demonstrate this, an explicit form is given for the simplest case, the MSG model \eq{msg}, where the dimensionless potential 
$\tilde V_k = \frac{1}{2} \tilde M^2_k \varphi^2 + \tilde U_k(\varphi)$ contains a periodic piece $\tilde U_k(\varphi)$ and the RG equation
is written for the mass-cutoff regulator in $d=2$ dimensions \cite{msg_lpa_2,layered_sg_frg_4,layered_sg_frg_2,layered_sg_frg_3} 
\begin{align}
\label{lpa_lin_masscorr}
(2+k\partial_k) {\tilde V}_k(\varphi)  &= - \frac{1}{4\pi} \log(1+ \tilde V''_k(\varphi)) = - \frac{1}{4\pi} \log(1+ {\tilde M_k}^2 + \tilde U''_k(\varphi)) 
\nn 
& \approx - \frac{1}{4\pi} \left[\log(1+{\tilde M_k}^2) + \frac{\tilde U''_k(\varphi)}{1+ {\tilde M_k}^2} \right] + \ord{[\tilde U''_k}]^2 \nn
\Longrightarrow \hskip0.5cm & (2+k\partial_k) {\tilde U}_k(\varphi)  \approx - \frac{1}{4\pi} \frac{\tilde U''_k(\varphi)}{1+ {\tilde M_k}^2}, \hskip 0.5cm
(2+k\partial_k) \tilde M^2_k = 0
\end{align}
where the field independent term $\log(1+{\tilde M_k}^2)$ is dropped and the original FRG equation is split into two separate equations
where latter gives a trivial scaling for the dimensionless mass (thus the dimensionful mass remains unchanged over the flow). Please 
observe that the right hand side of the RG equation (both the original and the approximated) is {\em periodic}, so, the non-periodic 
term of the left hand side must vanish which results in a trivial scaling for the mass. It can be generalised for the N-component case
 \cite{layered_josephson_supercond,layered_megnetic_supercond,layered_sg_frg_2,layered_sg_frg_3,msg_lpa_2,layered_sg_frg_4}
\begin{equation}
\label{lpa_lin_multi_masscorr}
(2 + k \, \partial_k) {\tilde U}_k({\underline\varphi}) = -  \frac{1}{4\pi} \, \,  \frac{F_1(\tilde U_k)}{C} + \ord{[\tilde U_k^{nn}]^2}, \hskip 0.5cm
(2+k\partial_k) {\underline {\underline {\tilde M}}}^{2}(k) = 0
\end{equation}
where the periodic piece is ${\tilde U}_k({\underline\varphi}) = \sum_{n=1}^N {\tilde u_n}(k) \, \cos(\beta \, \varphi_n)$, so the full potential
reads $\tilde V_k = \frac{1}{2} {\underline \varphi}\,\, {\underline {\underline {\tilde M}}}^{2}(k) \, {\underline \varphi}^{T} + {\tilde U}_k({\underline\varphi})$ 
and $C$ and $F_1(\tilde U_k)$ stand for the constant and linear pieces of the determinant $\det[\delta_{ij} + {\tilde V}^{ij}_k] \approx C + F_1(\tilde U_k)$.
The mass-corrected linearised RG equation \eq{lpa_lin_multi_masscorr} depends on the choice of the regulator function.

\subsection{The Ising model}
Let us first consider the linearised RG flow for the Ising model by substituting  
\beq
\label{def_ising}
\tilde V_{\mr{Ising}} (\varphi) = \sum_{n=1}^{\mr{N_{CUT}}} \frac{\tilde g_{2n} (k)}{(2n)!} \varphi^{2n},
\eeq
into Eq.~\eq{lpa_lin}. Then one can read off the RG flow equations for the scale dependent dimensionless couplings $\tilde g_{2n}(k)$. 
For any finite $\mr{N_{CUT}}$, the linearised FRG equation does not preserve the functional form of the bare theory \eq{def_ising}, i.e., the 
l.h.s of \eq{lpa_lin} contains polynomial terms $\phi^{2n}$ of order $n=\mr{N_{CUT}}$ but the r.h.s of \eq{lpa_lin} has terms of order 
$n<\mr{N_{CUT}}$. Thus, I conclude that the linearised RG is not sufficient to signal a second (finite) order phase transition.

\subsection{The SG model}
\begin{figure}[ht] 
\begin{center} 
\begin{minipage}{14cm}
\begin{center}
\includegraphics[width=0.5\linewidth]{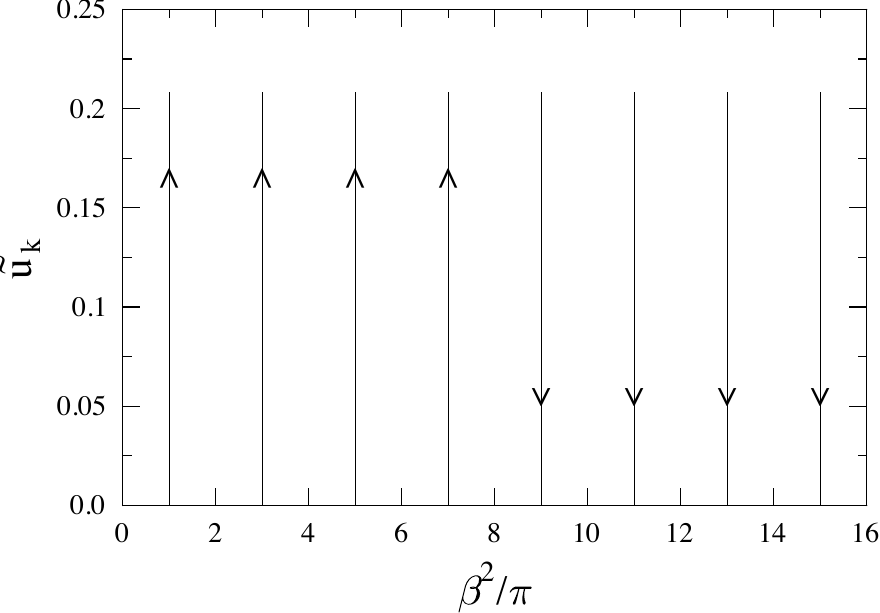}
\caption{
Linearised RG flow obtained in LPA for the SG model in $d=2$ dimensions.
\label{fig10}}
\end{center}
\end{minipage}
\end{center}
\end{figure}

The situation is different for the SG model where the potential is defined by (for the sake of simplicity keeping only the fundamental 
Fourier mode)
\beq
\label{def_sg}
\tilde V_{\mr{SG}} (\varphi) = \tilde u_k \cos(\beta \varphi)
\eeq
where the dimensionless Fourier amplitude carries the scale-dependence since in LPA the frequency $\beta$ does not depend on the 
running momentum cutoff $k$. The linearised FRG equations \eq{lpa_lin} and \eq{lpa_lin_d} preserve the functional form of 
the bare potential (no higher harmonics are generated). Considering the $d=2$ case one finds \cite{sg1}
\bea
\label{lin_sg}
(2+k\partial_k)\tilde u_k\cos(\beta\varphi) =  \frac{1}{4\pi} \beta^2\tilde u_k\cos(\beta\varphi)
\eea
and the RG flow equation for the Fourier amplitude reads \cite{sg1}
\bea
\label{lin_sg2}
k\partial_k\tilde u_k = \tilde u_k \left(-2+\frac{1}{4\pi}\beta^2 \right)
\eea
exhibiting the solution \cite{sg1}
\begin{equation}
\label{sg_linsol} 
{\tilde u}_k = {\tilde u}_\Lambda  \left(\frac{k}{\Lambda}\right)^{-2 + \frac{\beta^2}{4\pi}} 
\hskip 0.5cm \to \hskip 0.5 cm \beta_c^2 = 8\pi
\end{equation}
where ${\tilde u}_\Lambda$ is the initial (bare) value of the Fourier amplitude at the high energy ultra-violet (UV) cutoff $\Lambda$.
Eq.~\eq{sg_linsol} determines the critical frequency $\beta_c^2 = 8\pi$ where the model undergoes a KTB-type phase transition, 
see \fig{fig10}. The coupling $\tilde u$ is irrelevant (decreasing) for $\beta^2>\beta^2_{c}$ and relevant (increasing) for $\beta^2<\beta^2_{c}$.
%
%
It is important to note that even if the bare theory of the SG model contains higher harmonics, the linearised FRG equation 
\eq{lpa_lin} reduces to decoupled flow equations for the Fourier amplitudes of various modes.

\begin{figure}[ht] 
\begin{center} 
\begin{minipage}{14cm}
\begin{center}
\includegraphics[width=0.50\linewidth]{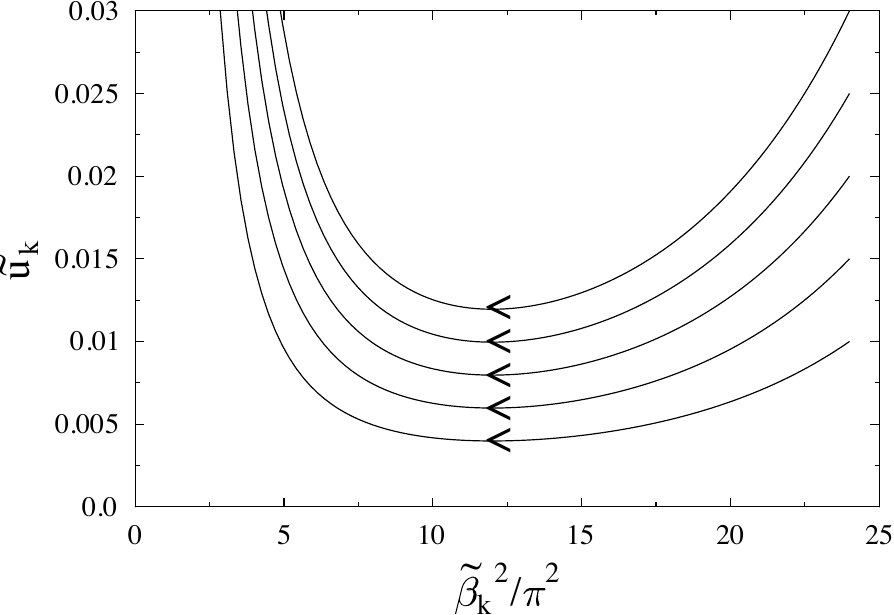}
\caption{
Linearised RG flow obtained in LPA for the SG model in $d=3$ dimensions.
\label{fig11}}
\end{center}
\end{minipage}
\end{center}
\end{figure}

Let me consider now the $d\neq 2$ case where the linearised RG equation (for the sharp cutoff with $C=1$) reads as \cite{sg4}
\bea
\label{lin_sg_d}
\left(d - \frac{d-2}{2} \tilde\varphi \partial_{\tilde\varphi}  + k\partial_k \right) \tilde u_k\cos(\tilde \beta_k \tilde \varphi)
= \alpha_d \tilde \beta_k^2 \tilde u_k\cos(\tilde \beta_k \tilde \varphi)
\eea
where a scale-dependent (dimensionless) frequency $\tilde \beta_k$ should be introduced in order to keep the argument in the cos term dimensionless
for the dimensionful potential. Thus, one expects a trivial scaling for the frequency, i.e., $\tilde \beta_k \sim k^{(d-2)/2}$. The RG flow equations for the 
periodic part and the non-periodic part are separated and read as  \cite{sg4}
\bea
\label{lin_sg_d_sol}
k\partial_k\tilde u_k = \tilde u_k \left(-d+\alpha_d \tilde \beta_k^2 \right), \hskip 1cm k\partial_k \tilde \beta_k =  \frac{d-2}{2}  \tilde \beta_k
\hskip 0.5cm \to \hskip 0.5 cm   \tilde \beta^2_k =  \tilde \beta^2_\Lambda \left(\frac{k}{\Lambda}\right)^{d-2}
\eea
where the second RG flow equation gives back exactly the trivial scaling for the dimensionless frequency. It is illustrative to show the solution
of the flow equation \eq{lin_sg_d_sol}, see Eq.(27) of \cite{sg4},
\begin{eqnarray}
\label{3dsg_sol}
{\tilde u}_k = {\tilde u}_\Lambda  \left(\frac{k}{\Lambda}\right)^{-d} 
\exp \biggl\{ \frac{\alpha_d \tilde \beta^2_\Lambda}{d-2} \biggl[ \biggl(\frac{k}{\Lambda}\biggr)^{d-2} - 1 \biggr] \biggr\}
\end{eqnarray}
where $\tilde \beta_\Lambda$ and ${\tilde u}_\Lambda$ are the bare values of the couplings. Since the dimensionless frequency 
becomes scale-dependent, the solution of the flow equation for the Fourier amplitude changes compared to the $d=2$ case. If 
$d > 2$, then in the IR limit, when $k\to 0$, the coupling constant $\tilde u(k)$ always becomes a relevant parameter ($\tilde u\to \infty$) 
independently of $\tilde \beta^2$, see \fig{fig11}.
%
%
 Therefore, the 3D-SG model has only a single phase within the LPA, {\em no} KTB transition is observed.

\subsection{The MSG and LSG models}
The dimensionless potential of the LSG model (considered as a generalised form of the MSG model with magnetic type interlayer coupling)
is defined by the following potential \cite{layered_megnetic_supercond}
\beq
\label{def_lsg}
\tilde V_{\mr{LSG}} (\varphi) = \frac{1}{2} {\underline \varphi}\,\, {\underline {\underline {\tilde M}}}^{2}(k) \, {\underline \varphi}^{T}
+ {\tilde U}_k({\underline\varphi}), \hskip 0.5cm 
{\tilde U}_k({\underline\varphi}) = \sum_{n=1}^N {\tilde u_n}(k) \, \cos(\beta \, \varphi_n)
\eeq
Regarding the LSG model one has two options. The ansatz (\ref{def_lsg}) can be inserted (i) either into the linearised RG 
equation \eq{lpa_lin_multi}, (ii) or into the mass-corrected linearised RG equation \eq{lpa_lin_multi_masscorr}. The  scaling 
laws obtained by \eq{lpa_lin_multi} valid at the asymptotically large UV scales $(k \sim \Lambda)$, and being independent 
of the interlayer coupling (i.e. mass terms) predicting exactly the same phase structure as that of the massless 2D-SG model 
with $\beta_c^2 = 8\pi$. The simplest way to go beyond the linearized approximation and to improve the extrapolating power 
of the UV scaling laws towards the IR regime, is to take corrections into account of the order ${\cal O}( J/k^2)$ or 
${\cal O}( G/k^2)$, which results in the mass-corrected linearised RG scaling laws derived for the M-LSG \eq{m-lsg} and 
J-LSG \eq{j-lsg} models. This is achieved by using the equation \eq{lpa_lin_multi_masscorr} for the multi-component case 
which provides the trivial scaling for the mass matrix, i.e., for dimensionless interlayer couplings 
\cite{layered_josephson_supercond,layered_megnetic_supercond,layered_sg_frg_1,layered_sg_frg_2,layered_sg_frg_3,msg_lpa_2,layered_sg_frg_4}
\begin{equation}
\tilde J_k = k^{-2} J, \hskip 0.5cm \tilde G_k = k^{-2} G,
\end{equation} 
where the corresponding dimensionful parameters $J$, $G$ remain constant during the blocking.

\subsubsection{The J-LSG model}
\begin{figure}[ht] 
\begin{center} 
\begin{minipage}{14cm}
\begin{center}
\includegraphics[width=0.4\linewidth]{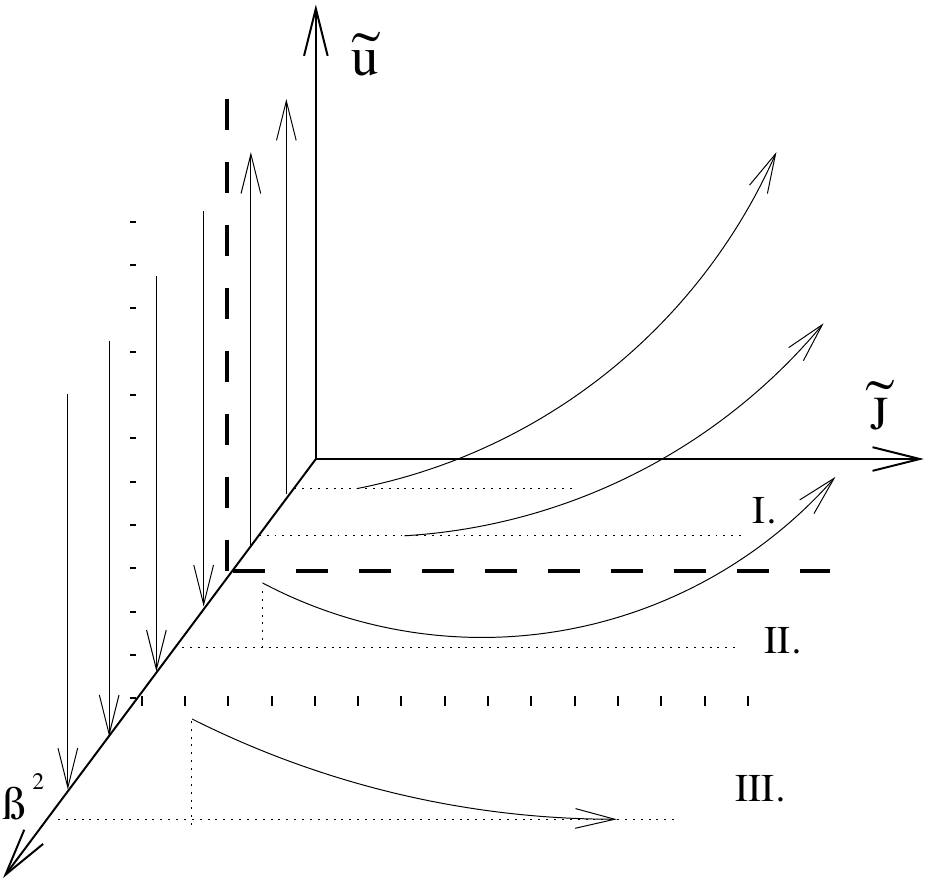}
\caption{
Schematic RG trajectories of the J-LSG model with $N=2$ layers \cite{layered_sg_frg_2}. 
The critical frequency $\beta^2_{c} =16\pi$ is denoted by
the dotted line which separates the two phases. The coupling $\tilde u$ is irrelevant for $\beta^2>16\pi$ and relevant for 
$\beta^2< 16\pi$ in the IR limit. The dashes line stands for $\beta^2 = 8\pi$ which is the critical frequency of the massless 
2D-SG model. The coupling $\tilde u$ is irrelevant for $\beta^2> 8 \pi$ and relevant for $\beta^2< 8\pi$ in the UV limit.
\label{fig12}}
\end{center}
\end{minipage}
\end{center}
\end{figure}

\begin{figure}[ht] 
\begin{center} 
\begin{minipage}{14cm}
\begin{center}
\includegraphics[width=0.55\linewidth]{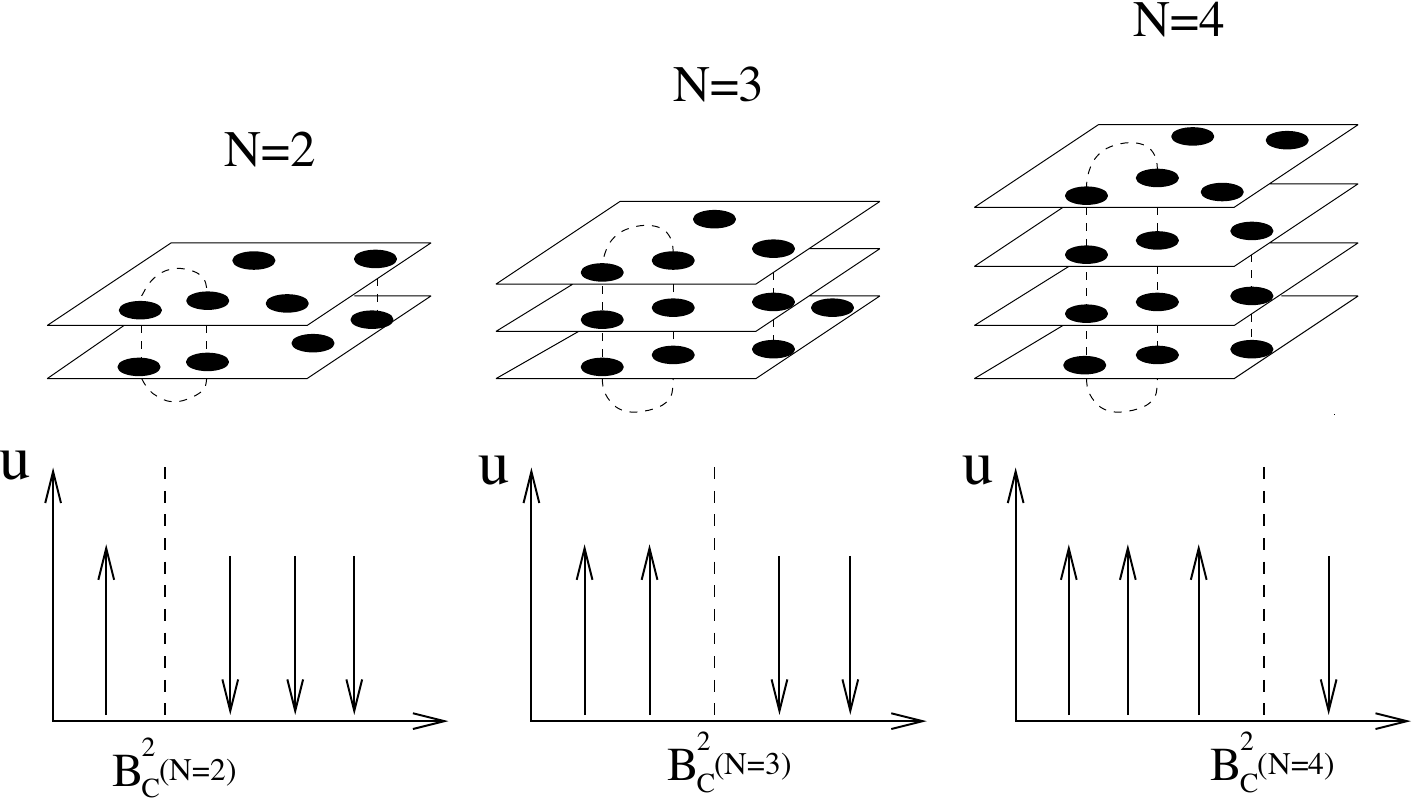}
\caption{
Schematic RG trajectories of the J-LSG model with $N=2,3,4$ layers in the plane $(B^2\equiv\beta^2,u\equiv \tilde u_{k})$ and the shift 
of the critical value $B_c^2(N) \equiv \beta^2_c (N) = 8 N\pi$ \cite{layered_sg_frg_4}. Each layer corresponds to an SG model which 
are coupled by the coupling $J$. The solid discs represent the topological excitation of the layered system.
\label{fig13}}
\end{center}
\end{minipage}
\end{center}
\end{figure}

Let me first determine the mass-corrected linearised RG scaling laws for the J-LSG model \eq{j-lsg} for $N=2$. 
In this case the two layers are assumed to be equivalent, so, the Fourier amplitudes are the same ($\tilde u_1 \equiv \tilde u_2$) and the 
solution of Eq.~\eq{lpa_lin_multi_masscorr} reads \cite{msg_lpa_2,layered_josephson_supercond,layered_sg_frg_2}
\begin{equation}
\label{N2}
{\tilde u}_k =  {\tilde u}_\Lambda \left(\frac{k}{\Lambda}\right)^{\frac{\beta^2}{8 \pi} - 2}
\left(\frac{k^2 + 2J}{\Lambda^2 + 2J}\right)^{\frac{\beta^2}{16\pi}}  \hskip 0.5cm \to \hskip 0.5cm \beta_c^2 = 16\pi
\end{equation}
with the initial value ${\tilde u}_\Lambda$ at the UV cutoff $k = \Lambda$. From the extrapolation of the scaling law Eq.~(\ref{N2}) to the 
IR limit, one can read off the critical values $\beta^2_{c} =16\pi$, for $N=2$ (because when $k\to 0$ the second term becomes constant 
and the critical value is determined by the first term of \eq{N2}). The coupling $\tilde u$ is irrelevant for $\beta^2>\beta^2_{c}$ and relevant for 
$\beta^2<\beta^2_{c}$, see the schematic flow diagram \fig{fig12}. 
%
%
The general expressions for the critical frequency and the corresponding critical temperature read  \cite{msg_lpa_2,layered_josephson_supercond}
\begin{equation}
\label{laydep_j}
\beta^2_{c} (N) = 8 \pi N, 
\hskip 0.2cm \to \hskip 0.2cm
T^{(N)}_{\rm{J-LSG}} = \frac{2\pi}{\beta_c^2 (N)} = 
T^{\star}_{\rm{KTB}} \frac{1}{N}.
\end{equation}
The presence of the coupling $J$ between the layers modifies the critical parameter $\beta^2_c$ of the J-LSG model as 
compared to the massless 2D-SG model, see \fig{fig13}. 
%
%
This important modification can only be deduced if one goes beyond the linearized (i.e. dilute gas) approximation, e.g. by the usage of the 
mass-corrected linearised RG scaling laws.

\subsubsection{The M-LSG model}
\begin{figure}[ht] 
\begin{center} 
\begin{minipage}{14cm}
\begin{center}
\includegraphics[width=0.55\linewidth]{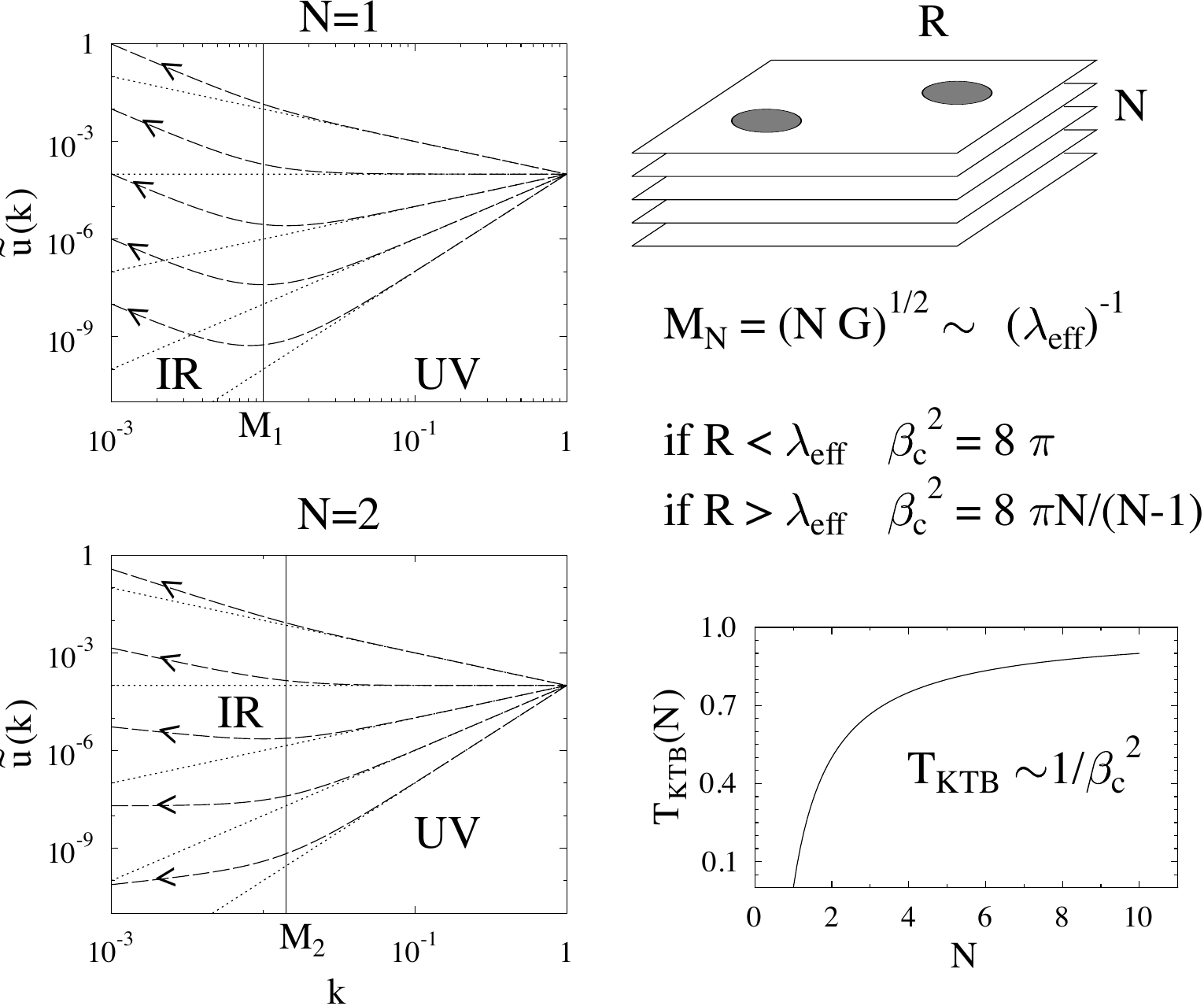}
\caption{
RG trajectories of the M-LSG model with $N=1,2$ layers \cite{layered_megnetic_supercond}. The shift of the critical value is 
given by $\beta^2_c (N) = \frac{8\pi N}{N-1}$. Each layer corresponds to an SG model which are coupled by the coupling $G$. 
The solid discs represent the topological excitation of the layered system. The UV and IR scaling are separated by the mass 
term $M_N = \lambda^{-1}_{\rm eff}$ which serves as an effective length scale for the corresponding layered superconductor 
where the vortices of different layers are coupled magnetically. The critical temperature $T_{\mr{KTB}}$ depends on the number 
of layers (N) if the system size (R) is larger than this effective screening length.
\label{fig14}}
\end{center}
\end{minipage}
\end{center}
\end{figure}

\begin{figure}[ht] 
\begin{center} 
\begin{minipage}{14cm}
\begin{center}
\includegraphics[width=0.45\linewidth]{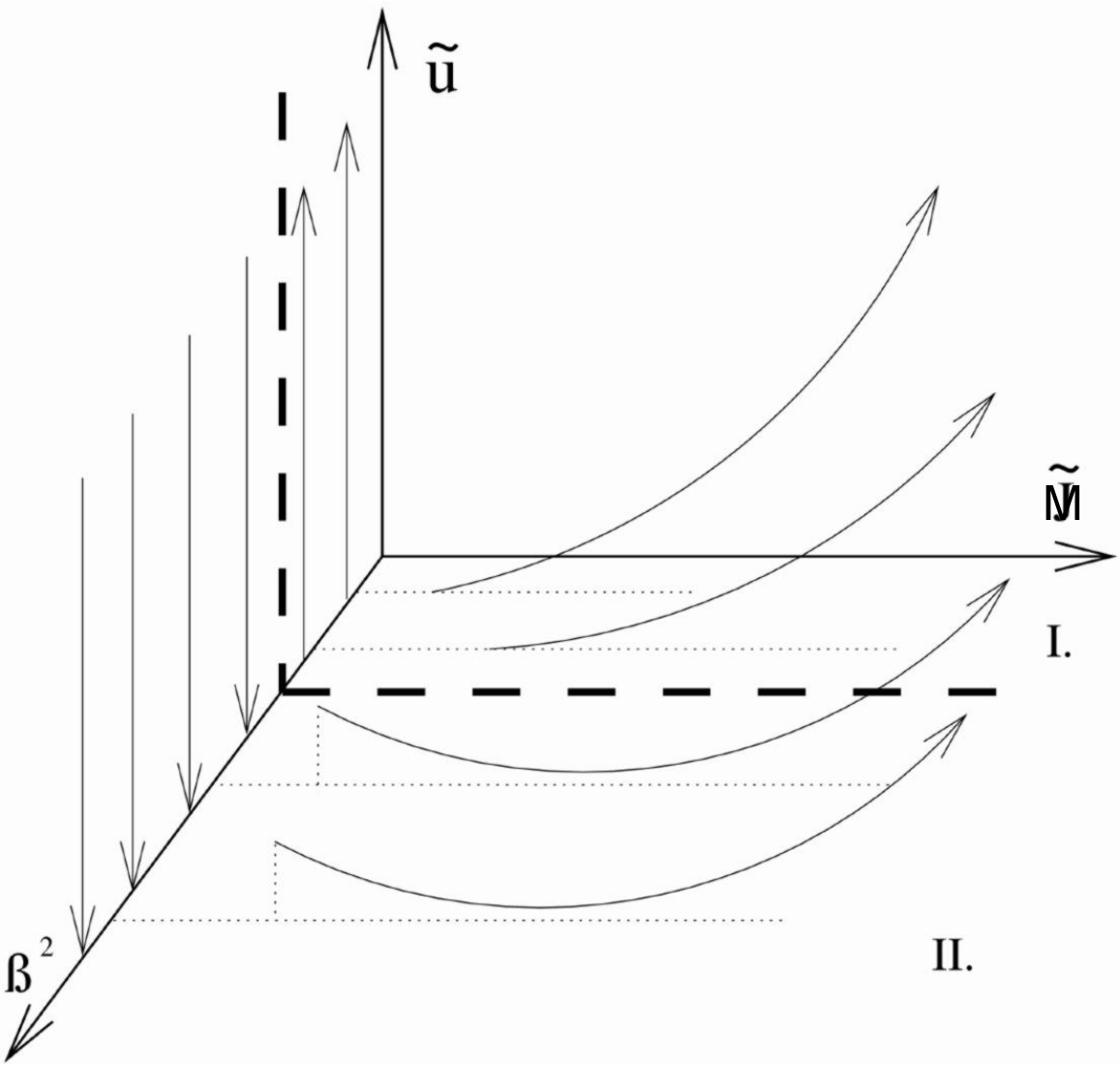}
\caption{
RG trajectories of the M-LSG model with $N=1$ layer, i.e. the MSG model which has an explicit mass term ($\tilde J \equiv \tilde M^2$) 
in addition to the periodic part \cite{layered_sg_frg_2}. Due to the presence of the explicit mass, the Fourier amplitude $\tilde u_k$ 
always increases in the IR limit independently of the choice of the initial value for the frequency $\beta$. This results in {\em no} KTB 
phase transition (i.e. $\beta^2_c = \infty$). 
\label{fig15}}
\end{center}
\end{minipage}
\end{center}
\end{figure}

\begin{figure}[ht] 
\begin{center} 
\begin{minipage}{14cm}
\begin{center}
\includegraphics[width=0.45\linewidth]{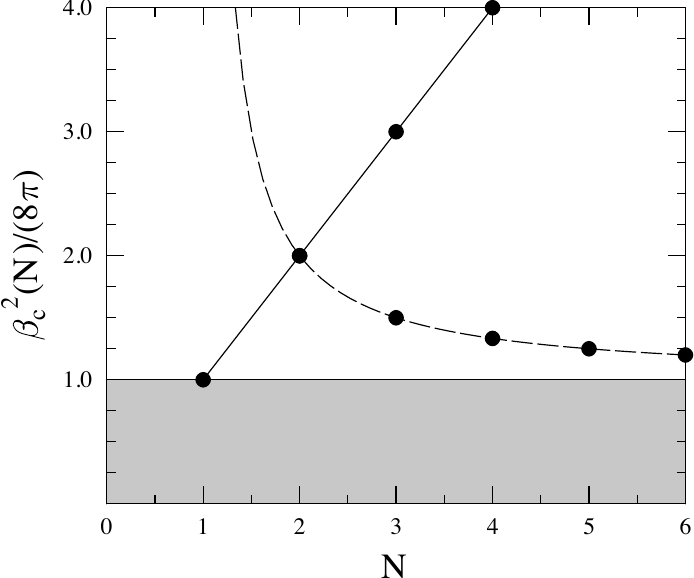}
\caption{
The  critical frequency $\beta_c^2(N)$ versus the layer-number $N$ is shown for the J-LSG  (solid line) and  the M-LSG (dashed line) models, 
respectively. The critical frequencies lie outside of the shaded area, irrespectively of $N$.
\label{fig16}}
\end{center}
\end{minipage}
\end{center}
\end{figure}

Similar consideration can be done for the M-LSG model \eq{m-lsg} which has real application for the vortex dynamics of magnetically 
coupled layered superconductors. Since the layers are assumed to be equivalent for the M-LSG model, the RG flow equations for the 
Fourier amplitudes (i.e. fugacities) of different layers should be the same (${\tilde u}_n(k) \equiv {\tilde u}_k$) and the solution can be obtained 
analytically \cite{msg_lpa_2,layered_megnetic_supercond}
\begin{equation}
{\tilde u}_k =  {\tilde u}_\Lambda \left(\frac{k}{\Lambda}\right)^{\frac{(N-1) \beta^2}{N 4 \pi} - 2}
\left(\frac{k^2 + N G}{\Lambda^2 + N G}\right)^{\frac{\beta^2}{N 8\pi}} \hskip 0.5cm \to \hskip 0.5cm \beta_c^2 = \frac{8\pi N}{N-1}
\end{equation}
where ${\tilde u}_\Lambda$ is the initial value for the fugacity at the UV cutoff $\Lambda$ and $G$, $\beta^2$ are scale-independent 
parameters. The critical frequency and the corresponding critical temperature which separates the two phases of the model can be read 
directly  \cite{msg_lpa_2,layered_megnetic_supercond}
\begin{equation}
\label{laydep_m}
\beta^2_{c}(N) = \frac{8\pi N}{N-1}, 
\hskip 0.1cm \to \hskip 0.1cm
T^{(N)}_{\rm{M-LSG}} = \frac{2\pi}{\beta_c^2 (N)} = 
T^{\star}_{\rm{KTB}} \frac{N-1}{N}.
\end{equation}
In \fig{fig14}, I show the UV (linearised RG) and the IR (mass-corrected linearised RG) scaling of the coupling $\tilde u_k$ where 
the panels to the left contains RG running of $\tilde u_k$ for various initial values of $\beta_c^2$. The mass-corrected scaling appears
below the mass scale $k<M_N = \sqrt{N G}$. 
%
%
For $N\to\infty$ the M-LSG behaves like a massless 2D-SG model with the critical frequency $\beta_c^2 = 8\pi$.
For $N = 1$ the M-LSG models reduces to the MSG model which is known to have {\em no} KTB phase transitions, see \fig{fig15}. 
%
%
This is signalled by the layer-dependence of the critical frequency of the KTB transition of the M-LSG model since $\beta_c^2 (N=1) = \infty$.  
The layer number dependence of the critical frequencies of the J-LSG and M-LSG models are summarised in \fig{fig16}.
%
%

Finally let me consider the co-called rotated LSG model \eq{rot_lsg} where $O(N)$ rotations are performed which diagonalise 
the mass matrices \eq{rot_mass_matrix} both for the J-LSG and M-LSG cases \cite{layered_sg_frg_4,msg_lpa_2,layered_sg_frg_3}. 
The rotated models do not have interlayer interactions via the mass matrix (since it is diagonal) but they do have in the periodic parts, 
see Eq.~\eq{rot_per_N=2} for $N=2$, and Eqs.~\eq{rot_J-per}, \eq{rot_M-per} for $N=3$. Depending on the number of the non-trivial 
mass eigenvalues, some of the rotated fields have explicit mass terms (massive modes) and the other ones are massless, SG-type 
fields. At low energies, below the mass-scale the quantum fluctuations are suppressed by the mass terms producing a trivial scaling 
for the massive modes, so, the massive modes can be considered perturbatively and they do not influence the phase structure of 
the rotated models. At the lowest order of the perturbation theory, all the massive modes are set to be equal to zero. In this case the 
effective potential for the rotated J-LSG model reads as  \cite{layered_sg_frg_4,msg_lpa_2,layered_sg_frg_3},
\begin{equation}
\label{rot_j_pot}
{\tilde V}_{\rm{J-rot}}(\alpha_1) = 
\sum_{\sigma_1} {\tilde w}_{\sigma_1}
\exp{\left[i \, \sigma_1 \, b_1 \, \alpha_1\right]}, \hskip 2cm
b_1^2 = \frac{\beta^2}{N},
\end{equation}
and for the M-LSG model the effective potential is \cite{layered_sg_frg_4,msg_lpa_2,layered_sg_frg_3}
\begin{equation}
\label{rot_m_pot}
{\tilde V}_{\rm{M-rot}}(\alpha_2, ...,\alpha_N) = 
\sum_{\sigma_2, ..., \sigma_N} {\tilde w}_{\sigma_2, ...,\sigma_N}
\prod_{n=2}^N \exp{\left[i \, \sigma_n \, b_n \, \alpha_n\right]}, \hskip 2cm
b_{n>1}^2 = \frac{\beta^2}{(n(n-1))}.
\end{equation}
One can consider the remaining massless SG fields in order to determine the phases of the layered 
system (with $\sigma_n =\pm 1$) which can be done by using the simple linearised form of the FRG equation
\begin{equation}
\left(2 + k\partial_k \right) {\tilde V_k(\alpha_1, ...,\alpha_N)} \approx \,- \frac{1}{4\pi} \sum_{n=1}^N {\tilde V^{nn}_k(\alpha_1, ...,\alpha_N)},
\end{equation}
with ${\tilde V}_k^{nn} = \partial_{\alpha_n}^2 {\tilde V}_k$ which leads to the linearized flow 
equations \cite{layered_sg_frg_4,msg_lpa_2,layered_sg_frg_3}
\begin{equation}
(2 + k \partial_k) {\tilde w}_{\rm J}(k) = 
\frac{b_1^2}{4\pi} {\tilde w}_{\rm J}(k),
\hskip 1cm 
(2 + k \partial_k) {\tilde w}_{\rm M}(k) = 
\frac{1}{4\pi} \left(\sum_{n=2}^N \, b_n^2 \right)
\, {\tilde w}_{\rm M}(k),
\end{equation}
exhibiting the solutions \cite{layered_sg_frg_4,msg_lpa_2,layered_sg_frg_3}
\begin{equation}
{\tilde w}_{J}(k) = {\tilde w}_{J}(\Lambda)   
\left({k\over\Lambda}\right)^{-2 + \frac{\beta^2}{N(4\pi)}},
\hskip 1cm 
{\tilde w}_{M}(k) = {\tilde w}_{M}(\Lambda)   
\left({k\over\Lambda}\right)^{-2 + \frac{(N-1)\beta^2}{N(4\pi)}}
\end{equation}
where ${\tilde w}_{J}(\Lambda)$ and ${\tilde w}_{M}(\Lambda)$ are the initial values for the Fourier amplitudes at the high energy 
UV cutoff $\Lambda$. The solutions determine the critical value of the frequency parameter which separates the two phases of the LSG-type 
models and the corresponding critical temperatures are \cite{layered_sg_frg_4,msg_lpa_2,layered_sg_frg_3}
\begin{equation}
\label{laydep}
T_{\rm{J-LSG}}^{(N)} = T_{\rm{KTB}}^{\star} \frac{1}{N},
\hskip 1cm
T_{\rm{M-LSG}}^{(N)} = T_{\rm{KTB}}^{\star} \frac{N-1}{N}.
\end{equation}
which results in the same layer-dependent critical frequency as obtained for the above analysis.

\subsection{The ShG model}
By using the replacement $\beta \to i \beta$  in Eq.~\eq{def_sg} one finds the potential for the ShG model 
\beq
\label{def_shg}
\tilde V_{\mr{ShG}} (\phi) = \tilde u_k\cos(i\beta\varphi) = \tilde u_k \cosh(\beta \phi)
\eeq
which is inserted into \eq{lpa_lin} preserving again the functional form of the bare potential \cite{sng_shg_criticality},
\bea
\label{lin_shg}
(2+k\partial_k)\tilde u_k\cosh(\beta\varphi) =  - \frac{1}{4\pi} \beta^2\tilde u_k\cosh(\beta\varphi)
\eea
and the RG flow equation and the solution for the Fourier amplitude reads \cite{sng_shg_criticality}
\bea
\label{lin_shg2}
k\partial_k\tilde u_k = \tilde u_k \left(-2-\frac{1}{4\pi}\beta^2 \right) \hskip 0.5cm \to \hskip 0.5 cm
\tilde u_k = \tilde u_{\Lambda} \left(\frac{k}{\Lambda}\right)^{-2-\frac{\beta^2}{4\pi}}
\eea
which shows that in case of $\beta^2=8\pi$ the exponent does not change sign, hence, the ShG model has {\em no} KTB-type phase transition. 
In other words, the linearised FRG of the ShG model can be derived from the the SG model by using the replacement $\beta \to i \beta$ 
which results in a sign change of $\beta^2$ and no KTB-type phase transition.

\subsection{The Shine-Gordon model}
Let me now study the first class of interpolating models, i.e. the dimensionless Shine-Gordon potential
\bea
\label{def_shine}
\tilde V_{\mr{Shine}}(\phi) =  \frac{\tilde u_k}{2} \left(\cos[(\beta_1 + i \beta_2)\phi]  + \cos[(\beta_1 - i \beta_2)\phi] \right) 
= \tilde u_k \cos(\beta_1\phi) \cosh(\beta_2 \phi), 
\eea
where $\beta_1$ and $\beta_2$ are real value frequencies. Inserting \eq{def_shine} into \eq{lpa_lin} 
one finds  \cite{sng_shg_criticality}
\begin{align}
\label{lin_shine}
(2+k\partial_k)\tilde u_k \cos(\beta_1\phi) \cosh(\beta_2 \phi) = &
\frac{1}{4\pi} \tilde u_k \left[(\beta_1^2-\beta_2^2)  \cos(\beta_1\phi) \cosh(\beta_2 \phi) \right.
\nn & \hskip1cm \left.  +  2 \beta_1 \beta_2  \sin(\beta_1\phi) \sinh(\beta_2 \phi)   \right]
\end{align}
which indicates that the functional form of the bare potential is not preserved similarly to the Ising model. One may try 
adding a $\sin(\beta_1\phi) \sinh(\beta_2 \phi)$ to to bare action \eq{def_shine} and then the second derivative of the 
potential has the same form  \cite{sng_shg_criticality}, 
\bea
\label{shine_2}
\tilde V_{\mr{Shine}} &=& \tilde u_k \left[ \cos(\beta_1\phi) \cosh(\beta_2 \phi) + \sin(\beta_1\phi) \sinh(\beta_2 \phi) \right] \nn
\tilde V''_{\mr{Shine}} &=& -\tilde u_k \left[(\beta^2_1 - \beta^2_2 - 2\beta_1 \beta_2) \cos(\beta_1\phi) \cosh(\beta_2 \phi) + 
 (\beta^2_1 - \beta^2_2 + 2\beta_1 \beta_2) \sin(\beta_1\phi) \sinh(\beta_2 \phi) \right] 
\nonumber
\eea
however, the pre-factors of the $\cos(\beta_1\phi) \cosh(\beta_2 \phi)$ and $\sin(\beta_1\phi) \sinh(\beta_2 \phi)$ are different which 
requires the introduction of different amplitudes $\tilde u_1(k)$, $\tilde u_2(k)$ for each of these terms. Thus, the functional form of the 
bare model has not been preserved by the linearised FRG equation (opposite to the SG and ShG models) and one cannot read off a 
single flow equation for the coupling $\tilde u_k$ unless one of the frequency is set to be zero, i.e. in the two limiting cases. This signals 
no KTB-type phase transition for the Shine-Gordon model if $\beta_2 \neq 0$  \cite{sng_shg_criticality}.

\subsection{The SnG model}
\begin{figure}[ht] 
\begin{center} 
\begin{minipage}{14cm}
\begin{center}
\includegraphics[width=0.5\linewidth]{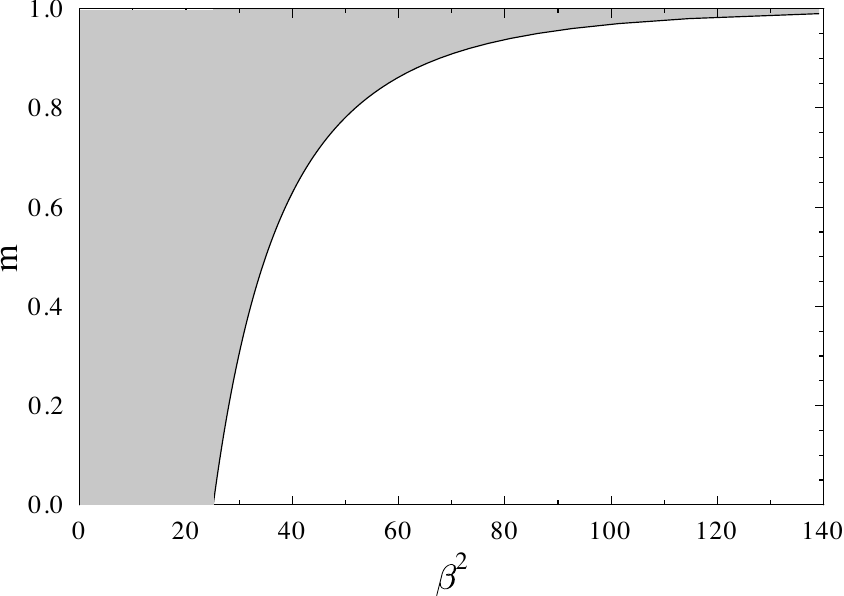}
\caption{
\label{fig17}
Phase structure of the SnG model in the $m, \beta^2$ plane based on Eq.~\eq{sn_crit} 
indicates a KTB-type phase transition where the grey area stands for the massive (ionised)
phase  \cite{sng_shg_criticality}.} 
\end{center}
\end{minipage}
\end{center}
\end{figure}

The second class of interpolating theories are represented by the SnG model which is written in terms of Jacobi functions and its 
dimensionless bare potential reads \cite{sng_shg_criticality},
\bea
\label{def_sn}
\tilde V_{\mr{SnG}}(\phi) = \tilde A_k \, \mr{cd}(\beta \phi, m) \, \mr{nd}(\beta \phi, m), 
\eea
where the amplitude $\tilde A_k$ is scale-dependent and by using the properties of the Jacobi functions 
$\mr{cd}(u,m) = \mr{cn}(u,m)/\mr{dn}(u,m)$ and $\mr{nd}(u,m) = 1/\mr{dn}(u,m)$ it can also be written as  \cite{sng_shg_criticality}
\bea
\label{def_sn2}
\tilde V_{\mr{SnG}}(\phi) = \tilde A_k \, \mr{cn}(\beta \phi, m) \, [\mr{nd}(\beta \phi, m)]^2.
\eea
Inserting Eq.~\eq{def_sn} or Eq.~\eq{def_sn2} into the linearised FRG equation \eq{lpa_lin} one observes that the functional form is not 
preserved since the second derivatives of the potential has the following form  \cite{sng_shg_criticality}
\bea
\tilde V''_{\mr{SnG}}(\phi) =  \beta^2  \tilde A_k  \frac{\mr{cn}(\beta \phi, m)}{\mr{dn}(\beta \phi, m)^4} \left( 6(m-1) + (5-4m) \, \mr{dn}(\beta \phi, m)^2
\right). \nonumber
\eea
However, it is important to note that \eq{def_sn} is a periodic function, so, it can be expanded in Fourier (Lambert) series (see the corresponding section)
which results in  \cite{sng_shg_criticality}
\bea
\label{def_sn3}
\tilde V_{\mr{SnG}}(\phi) =  \sum_{n=1}^\infty \tilde u_n(k) \cos(n\,b\, \phi), \hskip 1cm
b  = \frac{\beta}{{}_2F_1\left(\hf,\hf,1,m\right)}.
\eea
Inserting \eq{def_sn3} into the linearised FRG equation \eq{lpa_lin} one can derive a set of uncoupled differential 
equations for the Fourier modes \cite{sng_shg_criticality},
\bea
\label{lin_sn}
k\partial_k\tilde u_n(k) = \tilde u_n(k) \left(-2+\frac{1}{4\pi} n^2 b^2 \right).
\eea
Similarly to the SG model the critical frequency corresponds to the fundamental mode, i.e., for $n=1$ where one finds $b_c^2 = 8\pi$ and the 
higher harmonics do not modify it. Thus, one can read the m-dependence of the original frequency 
\bea
\label{sn_crit}
\beta_c^2(m) = 8\pi \, \left[{}_2F_1\left(\hf,\hf,1,m\right)\right]^2
\eea
which clearly signals the  existence of a KTB-type phase transition if $m \neq 1$. In the limit $m\to 1$ the original frequency blows up thus the 
system is always in the, so called massive (ionised) phase, see \fig{fig17}, where the fundamental 
Fourier amplitude is increasing in the IR limit.
%
%
Thus, in the $m=1$ case the SnG model reduces to the ShG model which has no KTB-type phase transition.

\subsection{Non-differentiable potentials}
\begin{figure}[t]
\begin{center}
\begin{minipage}{14cm}
\begin{center}
\includegraphics[scale=0.3]{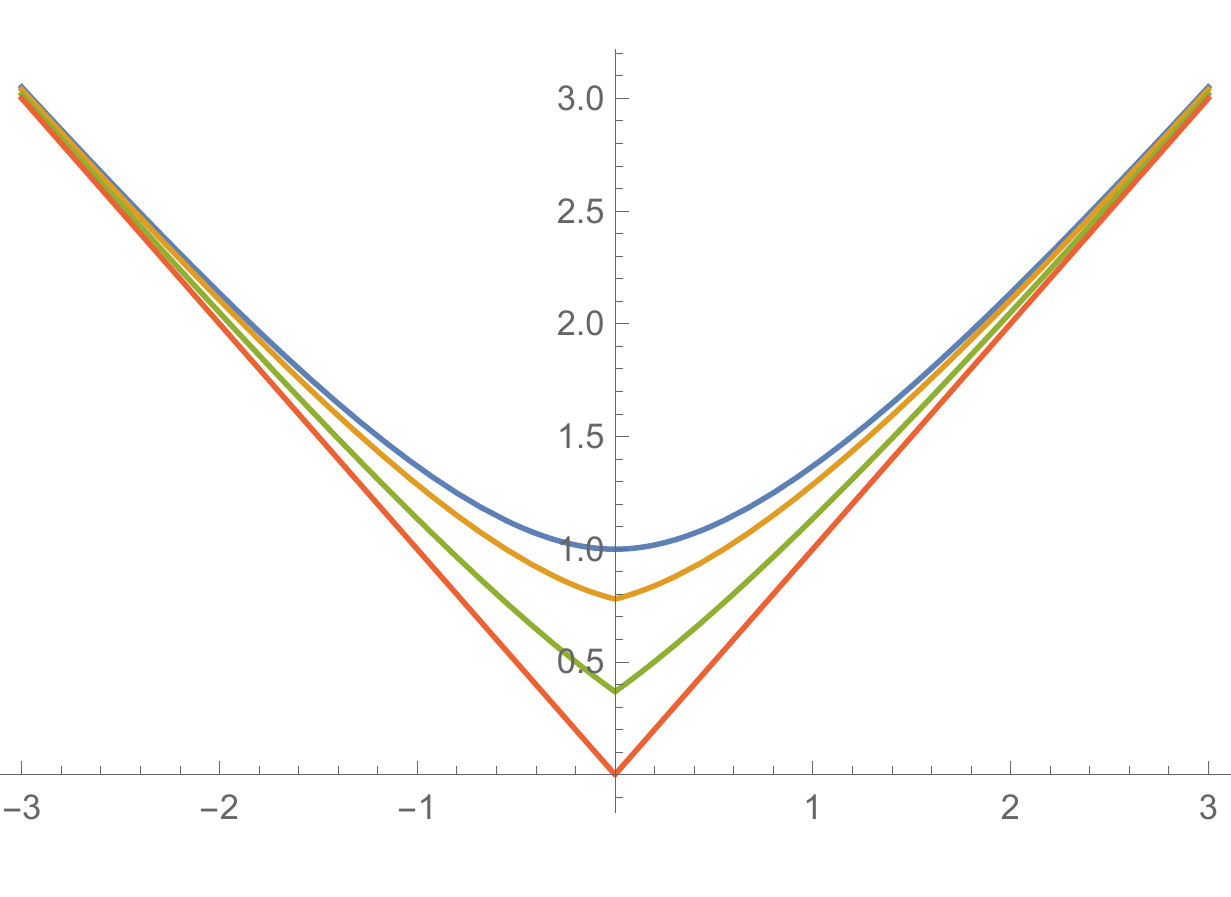}
\caption{Quantum corrections turn the singularity into a smooth IR potential ($d=4$): the V-shaped bare potential corresponds to $k=\infty$ 
and the smooth Wilsonian effective potential to $k=0$. The intermediate running potentials correspond to 
finite values of $k$. Note that the latter potentials are not differentiable, and only the deep IR effective potential is differentiable.}
\label{Fig:nondiff}
\end{center}
\end{minipage}
\end{center}
\end{figure}

As a final step, I give here a simple illustration of how quantum fluctuations smoothen a non-differentiable microscopic (bare) 
potential and leads to a differentiable Wilsonian effective potential \cite{nondiff}. I start with the bare non-differentiable potential
\beq
\label{nondiffpot}
V_\infty(\phi)=\mu^{d/2+1}|\phi|~,
\eeq
where $\mu>0$ is the only bare parameter of the model. Let me use the following ansatz for the running (blocked) potential \cite{nondiff}
\beq
\label{ansatz}
V_k(\phi)= \mu^{d/2 +1}|\phi|+u_k\exp(-|\phi|/\mu^{(d-2)/2})~,
\eeq
where $u_k$ is to be determined and $c_k$ corresponds to a redefinition of the origin of energies, for each value of $k$. 
Plugging the ansatz in the dimensionful  form of the linearised FRG equation  \eq{lpa_lin_d} with $C=2/d$ one finds,
\beq
k\partial_k V_k= - \frac{2\alpha_d}{d} k^{d-2} V_k''
\hskip 0.5cm \to  \hskip 0.5cm
k \partial_k u_k = -\frac{2\alpha_d}{d}\left(\frac{k}{\mu}\right)^{d-2} u_k~.
\eeq
In $d>2$ dimensions the solution of the latter equation reads
\beq
u_k=A\exp\left(-\frac{2\alpha_d(k/\mu)^{d-2}}{d(d-2)}\right)~,
\eeq
and the constant $A$ can be determined by imposing the IR potential $V_{k=0}(\phi)$ to be differentiable and minimum at $\phi=0$,
\beq
V'_{k=0}(0)=\pm\left(\mu^{d/2+1}-\frac{A}{\mu^{d/2-1}}\right)=0~,
\eeq
where the sign $\pm$ depends on which side of 0 the derivative is taken from. Hence the running average effective potential is
\bea
\label{runningpot}
V_k(\phi) = \mu^{d/2+1}|\phi| +\mu^d\exp\left(-\frac{2\alpha_d(k/\mu)^{d-2}}{d(d-2)}-\frac{|\phi|}{\mu^{d/2-1}}\right)~,
\eea
and indeed corresponds to what is expected - see Fig.(\ref{Fig:nondiff}) for the case $d=4$:
(i) the ultraviolet limit $k\to\infty$ reproduces the bare potential; (ii) the IR limit $k\to0$ leads to a differentiable effective potential
\cite{nondiff}.
%
%
The summary of the results of this section is the following. It was shown that FRG equations taken at the level of the most "drastic" 
approximation, (i.e., linearised flow equations in LPA) are able to determine the KTB-type phase transitions of SG-type models 
providing also the exact value of the critical frequency but they are unable to determine whether the model undergoes an Ising-type
phase transition or not.

\newpage

\plainsection{Exact FRG equation in the single Fourier mode approximation in LPA}
\label{sec_ncut1}
In this section I discuss the FRG equations obtained in LPA for SG and MSG models which contains a single Fourier mode only.
Thus, I use the ansatz for the running dimensionful (and dimensionless) potential for the SG model
\beq
\label{ansatz_sg}
\mr{SG:} \hskip 1cm 
V_k(\varphi) = u_k \cos(\beta \varphi),
\hskip 1cm 
\tilde V_k(\tilde \varphi) = \tilde u_k \cos(\tilde \beta_k \tilde \varphi),
\eeq
where the dimensionful frequency $\beta$ is scale-independent. Similarly, the running dimensionful (and dimensionless) potential 
of the MSG model reads as
\beq
\label{ansatz_msg}
\mr{MSG:} \hskip 1cm 
V_k(\varphi) = \frac{1}{2} M^2 \varphi^2 + u_k \cos(\beta \varphi),,
\hskip 1cm 
\tilde V_k(\tilde \varphi) = \frac{1}{2} \tilde M_k^2 \tilde \varphi^2  +  \tilde u_k \cos(\tilde \beta_k \tilde \varphi),
\eeq
where the dimensionful frequency $\beta$ and the dimensionful mass $M^2$ are scale-independent.
In LPA the wave-function renormalization is set equal to constant, i.e. $Z_k \equiv 1$ and the Wetterich FRG 
equation reduces to the partial differential equation for the dimensionful \eq{lpa_erg_pre} and the dimensionless
\eq{lpa_erg_dimless} potentials. By inserting the ansatz for the SG \eq{ansatz_sg} and MSG \eq{ansatz_msg} 
models into the FRG equation which splits into two parts, one finds the non-periodic part which results in a 
trivial scaling for the mass and the frequency \cite{rg_inflation},
\begin{gather}
\left(d-(d-2)+k\partial_k\right) \tilde M^2_k = 0 \hskip 0.2cm \to \hskip 0.2cm (2+ k\partial_k) \tilde M^2_k = 0 \hskip 0.2cm \to \hskip 0.2cm 
\tilde M^2_k = \tilde M^2_\Lambda  \left(\frac{k}{\Lambda}\right)^{-2} \hskip 0.2cm \to \hskip 0.2cm M^2 = {\mr{const}}, \nn
\nn
\left(-\frac{d-2}{2} + k\partial_k\right) \tilde \beta_k = 0 \hskip 0.1cm \to \hskip 0.1cm \left(\frac{2-d}{2} + k\partial_k\right) \tilde \beta_k = 0 
\hskip 0.1cm \to \hskip 0.1cm \tilde \beta_k = \tilde \beta_\Lambda  \left(\frac{k}{\Lambda}\right)^{(d-2)/2}  \to \hskip 0.1cm 
\beta = {\mr{const}}, 
\end{gather}
and the (dimensionful) periodic part has been expanded in Fourier series and only the fundamental mode is kept,
\bea
\label{exact_u_lpa}
k\partial_k u_k = \int _p \frac{k\partial_k R_k}{\beta^2 u_k} \left(\frac{P-\sqrt{P^2-(\beta^2 u_k)^2}}{\sqrt{P^2-(\beta^2 u_k)^2}}\right),
\eea
where for the SG model one finds $P = p^2+R_k$ \cite{sg2,sg4} and for the MSG model $P = p^2+ M^2 +R_k$ \cite{rg_inflation,msg_lpa_2} 
and $\int_p = \int dp \, p^{d-1} \Omega_d/(2\pi)^d$  with the d-dimensional solid angle $\Omega_d$.

\subsection{The Ising model}
\label{sec_ncut1_ising}
Before the detailed study of the SG and MSG models let me first discuss very briefly the Ising model where apart from the trivial 
mass term $M^2 \varphi^2/2$, a quartic $g_4 \varphi^4/4!$ self-interaction is taken into account. The FRG equations are taken in 
the LPA level for the sharp cutoff (which gives identical results in $d=2$ with the power-law regulator with $b=1$), for the 
dimensionless couplings, $\tilde M_k^2$ and $\tilde g_{4,k}$, reading in $d=2$ and $d=4$ dimensions as \cite{perturb_nonperturb},
\begin{align}
\label{g1_g2_mass}
{\rm d=2:} \hskip 1cm &
k\partial_k \tilde M_k^2 = -2 \tilde M_k^2 - \frac{1}{4\pi} \frac{\tilde g_{4,k}}{(1+\tilde M_k^2)}, \hskip 0.3cm
\nn 
& k\partial_k \tilde g_{4,k} = -2 \tilde g_{4,k} +\frac{3}{4\pi} \frac{\tilde g_{4,k}^2}{(1+\tilde M_k^2)^2}. \\
{\rm d=4:} \hskip 1cm &
k\partial_k \tilde M_k^2 = -2 \tilde M_k^2 - \frac{1}{16\pi^2} \frac{\tilde g_{4,k}}{(1+\tilde M_k^2)}, 
\nn 
& k \partial_k g_{4,k} =  \frac{6}{32 \pi^2} \frac{g_{4,k}^2}{(1+\tilde M_k^2)^2} \approx \frac{3}{16 \pi^2} g^2_{4,k} + \ord{\tilde M_k^2,g_{4,k}^3}
\end{align}
The above equations have a trivial Gaussian and in $d=2$ a non-trivial (cutoff-dependent) Wilson-Fisher (WF) fixed point, 
where the latter indicates the existence of two phases \cite{perturb_nonperturb}. 

Please observe that $g_{4,k}$ is dimensionless in $d=4$ and the leading order term of its FRG flow equation reproduces 
the perturbative result \eq{g_prg}. Moreover, it is known that this leading order result is the same for all  types of regulators.
In general, the scheme-dependence of perturbative RG is connected to the regulator-dependence of FRG method, see 
\cite{frg_prg,frg_univesality,scheme_transform}. The universality of the FRG method is discussed in \cite{frg_univesality} 
and it was proven in \cite{scheme_transform} that the FRG flow equation admits a perturbative solution and a scheme 
transformation was given which was used to obtain the $\beta$ function of the FRG method with a special choice of the 
regulator function from the perturbative $\beta$ function obtained in the modified minimal subtraction scheme. The $\beta$ 
functions of the FRG approach are not universal because the FRG method is a mass-dependent scheme which manifests 
through the nontrivial coupling of mass. In other words, the explicit mass makes the relation between the FRG and 
perturbative RG $\beta$ functions nontrivial, i.e., if the quantum field theory has no explicit mass, this scheme transformation 
is simple and trivial. Thus, one expect identical results for the perturbative RG and FRG $\beta$ functions in $d=4$ 
dimensions for vanishing mass. In \cite{scheme_transform} it is argued that a similar relation exists for all regulator types.

\begin{figure}[ht] 
\begin{center}
\begin{minipage}{14cm}
\begin{center} 
\epsfig{file=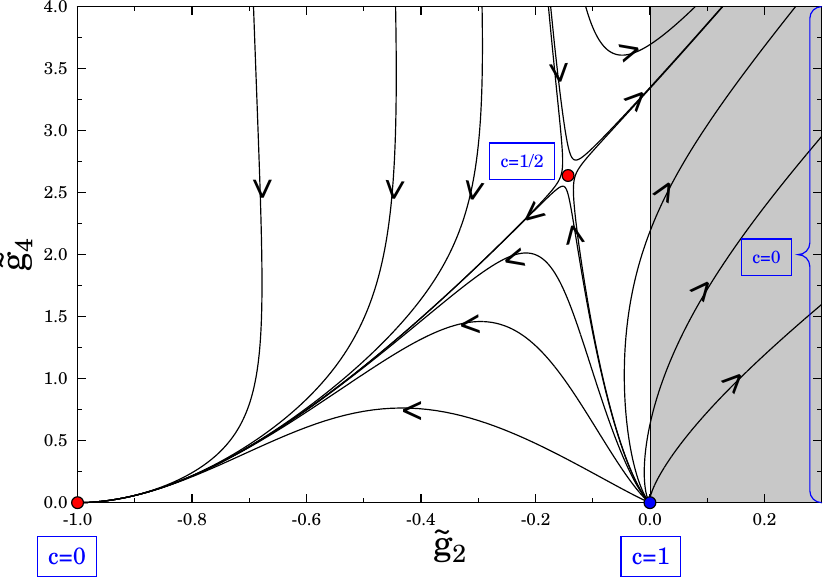,width=7.0 cm}
\caption{
\label{ising_fig}
Representation of the RG flow diagram of the Ising model in the $\tilde g_2 \equiv \tilde M^2$, $\tilde g_4$ plane 
\cite{c_func_npb}. The shaded area stands for initial conditions where $\tilde M^2 >0$ is positive which has important 
consequences on the FRG study of the ShG model.} 
\end{center}
\end{minipage}
\end{center}
\end{figure}

It is illustrative to recap known conformal properties of the Ising model in $d=2$, see e.g., \cite{c_func_npb}.
On \fig{ising_fig} I plot the RG flow diagram of the Ising model with central charges at its fixed points.
%
%
The $c$-function along the trajectory starting at the Gaussian and terminating at the WF fixed points is known to decrease by 
$\Delta c = 1/2$. However, if one considers the massive deformation of the Gaussian fixed point which is the case in the 
shaded area of \fig{ising_fig} then one finds $\Delta c = 1$ \cite{c_theorem,c_func}. 

It is also useful to consider what happens with the RG flow diagram and its fixed points if one include the constant, i.e., 
field-independent term into the FRG study of the Ising model \cite{subtractions}. As it was shown in Section IV, the inclusion 
of the constant term could be problematic. Although it does not modify the scaling of $\tilde M_k^2$ and $\tilde g_{4,k}$ but its 
RG flow equation suffers from the absence of the Gaussian fixed point. Indeed, in $d=4$ dimensions, for the optimised 
(i.e., Litim) cutoff the RG flow equation for the constant term $\tilde V_k(0)$ of the potential reads as \cite{subtractions},
\begin{equation}
k \partial_k \tilde V_k(0) = \frac{1}{32 \pi^2} \left(\frac{1}{1+\tilde M^2_k} \right) - 4 \tilde V_k(0)
\end{equation}
where the dimensionless coupling (i.e,, mass term) $\tilde M^2_k$ has a trivial scaling $\tilde M^2_k \sim k^{-2}$ if one neglects
the quartic coupling. Thus, the $\beta$-function $1/(1+\tilde M^2_k)$ tends to a non-vanishing constant in 
the UV limit, i.e., for $k\to \infty$. 

It has already been mentioned that, within the nonperturbative RG equations extra care is needed in the analysis of the 
field-independent terms. The essence of the problem of the RG scaling of the constant term is the (possible) absence of 
the Gaussian fixed point which, otherwise, is present, if the constant term is not considered. In other words, the 
$\beta$-function of the constant term should vanish if all couplings are set to zero. So, if the Gaussian fixed point is 
missing once the field-independent coupling is included, then one finds problematic UV divergences which requires a 
subtraction method. It was shown that such divergences occur for the quantum anharmonic oscillator \cite{Gi2006} for 
$d=1$ dimensions and if one considers it in higher dimensions one has to generalise the subtraction method for $d=4$ 
dimensions \cite{subtractions}.

As suggested by the above general considerations, I observe that a single subtraction, based on the replacement 
\begin{equation}
\label{keep}
k\partial_k V_k(0)
\mathop=
\frac{k^4}{32\pi^2}
\frac{k^2}{k^2+\partial_{\phi}^2 V_k(0)} \to 
\frac{k^4}{32\pi^2}
\left[ \frac{k^2}{k^2+\partial_{\phi}^2 V_k(0)} - 1 \right] \; \to \;
- \frac{k^2}{32 \pi^2} \, \partial_{\phi}^2 V_k(0) \,,
\qquad k \to \infty \,,
\end{equation}
leaves a quadratic term (in $k$) in the UV limit \cite{subtractions}. This subtraction term modifies the RG evolution 
of the cosmological constant. Thus, Eq.~\eq{flow_cosmo} is changed as \cite{subtractions},
\begin{equation}
\label{flow_cosmo_1_subtraction}
k \partial_k \lambda_k = \frac{1}{4 \pi} g_k \left(\frac{1}{1+\tilde M^2_k} -1 \right)
- 2\lambda_k,
\end{equation}
from which one observes that the corresponding $\beta$-function does not diverge in the UV limit but tends to a non-vanishing 
finite value, i.e., the expression $g_k \left(\frac{1}{1+\tilde M^2_k} -1 \right)$ approaches a negative constant, where one keeps in 
mind that $g_k \sim k^2$ and $\tilde M_k^2 \sim k^{-2}$ in the UV limit. Let me therefore investigate the doubly-subtracted RG 
evolution \cite{subtractions},
\begin{equation}
\label{RGV0sub}
k \partial_k V_k(0)
\mathop=
\frac{k^4}{32\pi^2}
\left( \frac{k^2}{k^2+\partial_{\phi}^2 V_k(0)} - 1 + 
\frac{\partial_{\phi}^2 V_k(0)}{k^2} \right) \,,
\qquad
k \to \infty \,,
\end{equation}
which leads to modification of the RG flow equation \eq{flow_cosmo} of the dimensionless cosmological constant \cite{subtractions},
\begin{equation}
\label{flow_cosmo_2_subtraction}
k \partial_k \lambda_k = \frac{1}{4 \pi} g_k 
\left(\frac{1}{1+\tilde M^2_k} -1 + \tilde M^2_k \right)
- 2\lambda_k,
\end{equation}
from which one observes that the $\beta$-function tends to zero in the UV limit, since we have the asymptotic behavior that 
$g_k \left(\frac{1}{1+\tilde M^2_k} -1 + \tilde M^2_k\right) \to 0$ if $k\to \infty$, where one keeps  in mind that $g_k \sim k^2$ and 
$\tilde M^2_k \sim k^{-2}$ in the UV limit. Thus, it was shown that the rampant divergent terms $k^2$ and $k^4$ which naturally 
appear in the FRG equation for $d=4$ dimensions for the scalar (matter) field (in the absence of the Gaussian fixed point) can be 
removed by a suitable subtraction method. These divergent terms are the consequence of the construction of FRG method and 
considered as unphysical.

\subsection{The SG model in $d=2$}
\begin{figure}[ht] 
\begin{center}
\begin{minipage}{14cm}
\begin{center}
\includegraphics[width=0.55\textwidth]{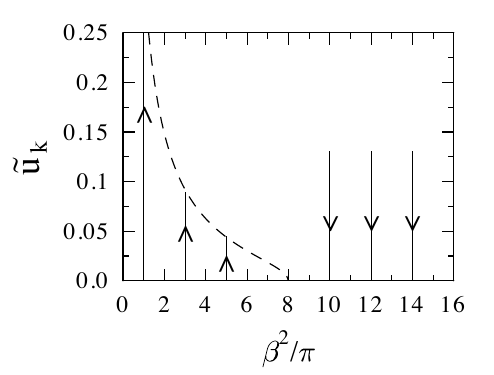}
\caption{
\label{fig_exact_u_lpa}
The figure shows the phase structure of the SG model obtained by the FRG equation using Litim's regulator 
in the scale-independent frequency case \cite{c_func_npb}. The two phases are separated by $\beta_c^2 =8\pi$. 
The dashed line shows the line of IR fixed points of the broken phase.} 
\end{center}
\end{minipage}
\end{center}
\end{figure}

In order to obtain the RG flow equation for the (dimensionless) Fourier amplitude $\tilde u_k$ of the SG model \eq{ansatz_sg}
one has to perform the momentum integral in \eq{exact_u_lpa} which can be done analytically for $d=2$ dimensions with a
specific choice of the regulator. Indeed,  in the mass cutoff case, i.e. for the power law regulator with $b=1$, one can derive 
the RG flow equation from \eq{exact_u_lpa} which reads as,
\bea
\label{wh_exact_u_lpa}
(2+ k \partial_k) \tilde u_k = \frac{1}{2\pi \beta^2 \tilde u_k} 
\left[1 - \sqrt{1-\beta^4 \tilde u^2_k} \right]
\eea
see \cite{c_func_npb} or Eq. (21) of \cite{msg_beyond_lpa} for vanishing mass. Similarly, using the optimized (Litim) regulator 
one finds
\bea
\label{litim_exact_u_lpa}
(2 + k \partial_k) \tilde u_k = \frac{1}{2\pi \beta^2 \tilde u_k} 
\left[\frac{1}{\sqrt{1-\beta^4 \tilde u^2_k}} -1 \right],
\eea
see \cite{c_func_npb} or Eq. (19) of \cite{msg_beyond_lpa} for vanishing mass.  Equations \eq{wh_exact_u_lpa} and 
\eq{litim_exact_u_lpa} 
have the same qualitative solution and both of them indicate the critical frequency, $\beta^2_c = 8\pi$ which is identical 
to that of obtained from the linearised RG flow. Thus, I can confirm that the linearised RG is sufficient to determine the 
exact value for the critical frequency of SG type models. In \fig{fig_exact_u_lpa} I show the phase structure obtained 
by solving \eq{litim_exact_u_lpa}. 
%
%
The RG trajectories of the exact RG flow are straight lines (similarly to the linearised RG flow) because in LPA the 
frequency parameter is scale independent. However, there is an important difference between the linearised and the 
exact RG flows. The exact RG equations,  \eq{wh_exact_u_lpa} and \eq{litim_exact_u_lpa} predict a line of IR fixed
points below the critical frequency. Indeed, above (below) the critical frequency $\beta^2_c = 8\pi$, the line of IR fixed 
points is at $\tilde u_{\mr{IR}} = 0$ ($\tilde u_{\mr{IR}} \neq 0$). For $\beta^2 < 8\pi$ the IR value for the Fourier 
amplitude depends on the particular value of $\beta^2$. The line of IR fixed points can be obtained by setting the
derivative of the Fourier amplitude to zero in the differential equations \eq{wh_exact_u_lpa} and \eq{litim_exact_u_lpa} 
which then reduce to simple algebraic equations which can be solved analytically.

\subsection{The MSG model in $d=2$}
\label{sec_ncut1_msg}
\begin{figure}[ht] 
\begin{center}
\begin{minipage}{14cm}
\begin{center} 
\epsfig{file=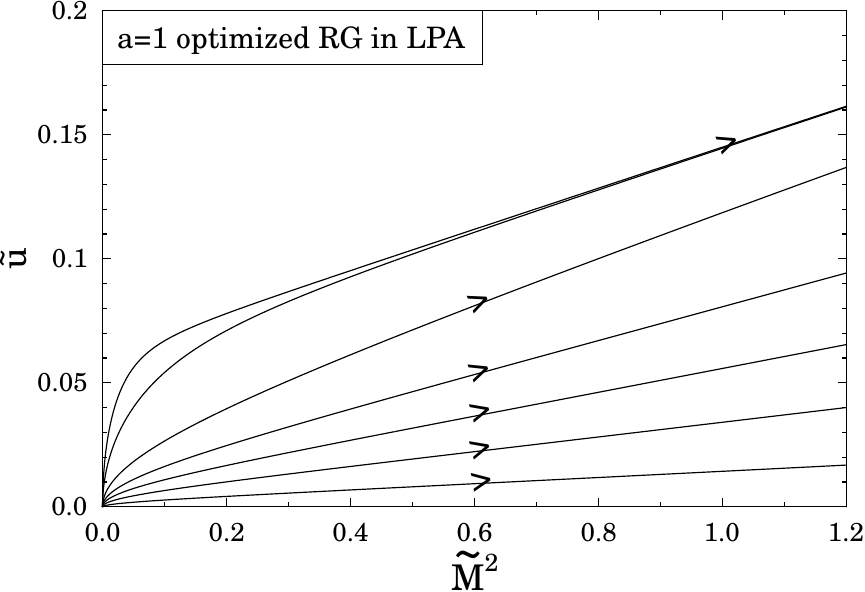,width=7.0 cm}
\caption{
\label{opt_phase}
Phase diagram of the MSG model for $\beta^2 =4\pi$ \cite{msg_beyond_lpa}. RG trajectories are obtained by the integration of 
Eq. \eq{optimized}. Since the so called, spinodal instability (SI) does not occur in the RG flow, the critical ratio of the MSG 
model can be determined, $[{\tilde u}/{\tilde M^2}]_c \approx 0.07957$. The arrows indicate the direction of the flow.
} 
\end{center}
\end{minipage}
\end{center}
\end{figure}

\begin{figure}[ht]
\begin{center}
\begin{minipage}{14cm}
\begin{center} 
\epsfig{file=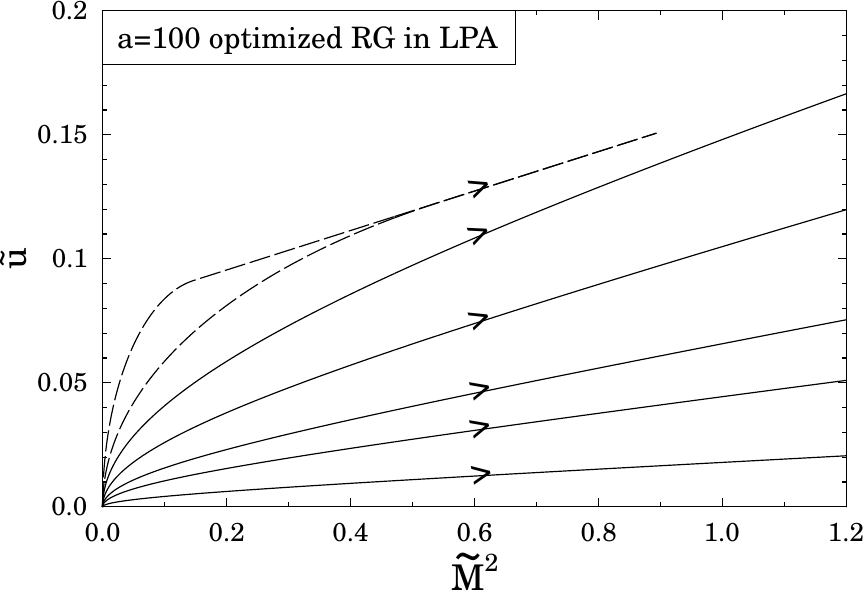,width=7.0 cm}
\caption{
\label{opt_a100}
Phase diagram of the MSG model for $\beta^2 =4\pi$ \cite{msg_beyond_lpa}. RG trajectories are obtained by the integration of 
Eq. \eq{opt_a} with $a=100$. The dashed lines correspond to RG trajectories where SI occurs in the RG flow, thus the critical 
ratio of the MSG model cannot be obtained. 
} 
\end{center}
\end{minipage}
\end{center}
\end{figure}

\begin{figure}[ht]
\begin{center}
\begin{minipage}{14cm} 
\begin{center} 
\epsfig{file=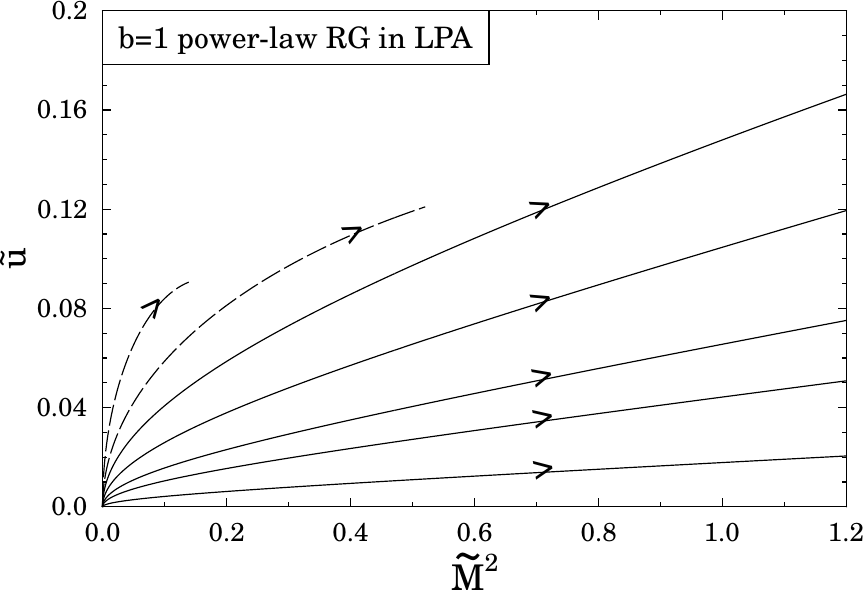,width=7.0 cm}
\caption{
\label{b1_lpa_phases}
Phase diagram of the MSG model for $\beta^2 =4\pi$ \cite{msg_beyond_lpa}. RG trajectories are obtained by the integration of 
Eq. \eq{b1_lpa}. The dashed lines correspond to RG trajectories where SI occurs in the RG flow, thus the critical ratio of the 
single-frequency MSG model cannot be obtained. 
}
\end{center}
\end{minipage} 
\end{center}
\end{figure}

As I argued, the MSG model has a $Z_2$ symmetry (just like the Ising model), therefore one expects two phases. 
Indeed, it was shown in \cite{dmrg_critical} that the Ising-type phase transition is controlled by the dimensionless quantity 
$u/M^2$ related to the critical ratio $(m/e)_c$ of QED$_2$ which separates the confining and the half-asymptotic phases 
of the fermionic model. The critical ratio $(m/e)_c = 0.31-0.33$ has been calculated by the density matrix RG method for 
the fermionic model which implies \cite{dmrg_critical}
\bea
\label{exact_ratio}
\left(\frac{u}{M^2}\right)_c  
=   \left(\frac{m}{e}\right)_c \frac{\exp{(\gamma)}}{2\sqrt{\pi}}
=   0.156 - 0.168.
\eea
One of my goals is to reproduce this critical ratio in the framework of the FRG method \cite{msg_beyond_lpa}. Let me first 
consider the RG flow obtained by the optimized (Litim) regulator function \eq{opt_gen} with $a=1$ in the LPA 
(i.e. $z=1/\beta^2=$constant) which reads as \cite{msg_beyond_lpa}
\bea
\label{optimized}
(2+ k \partial_k) \tu_k = - \frac{1}{2\pi\beta^2 \tu_k}
\left[1-\sqrt{\frac{(1+{\tilde{M}}_k^2)^2}{(1+{\tilde{M}}_k^2)^2 + \beta^4 \tu_k^2}}\right],
\hskip 1cm
(2+k\partial_k)  {\tilde{M}}_k^2 = 0.
\eea
In the broken symmetric phase, the RG trajectories merge into a single trajectory in the deep IR region which is characterized by 
the critical ratio $[\tu/\tilde M^2]_c \approx 0.07957$ (for $\beta^2 =4\pi$) and serves as an upper bound (see \fig{opt_phase}). 
%
%
The critical value obtained by Eq. \eq{optimized} is less than the exact result \eq{exact_ratio}, therefore it requires further improvement. 
Let me try to improve it by the optimized regulator \eq{opt_gen} with $a\neq 1$ which has the following form in LPA \cite{msg_beyond_lpa}
\begin{align}
\label{opt_a}
(2+ k \partial_k) \tu_k =& \frac{a}{(a-1)2\pi\tu_k \beta^2} \biggr[ (1+ {\tilde M^2}_k) - (a + {\tilde M^2}_k) 
\nn &  + \sqrt{(a+ {\tilde M^2}_k)^2 -\tu_k^2 \beta^4}  - \sqrt{(1+ {\tilde M_k^2})^2 -\tu_k^2 \beta^4} \biggl],
\nn
(2+k\partial_k)  {\tilde{M}}_k^2 =& 0.
\end{align}
However, for $a\neq 1$, the so called, spinodal instability (SI) appears in the RG flow in the broken symmetric phase, i.e. RG 
equations become singular in the IR limit and the RG flow stops at some finite scale (see the dashed lines in \fig{opt_a100}). 
Although RG trajectories start to converge into a single one in the broken phase the critical value of the single-frequency MSG model 
cannot be determined unambiguously. In other words, the convergence properties of the optimized RG is weakened for $a\neq 1$.  
%
%
Let me try to use other types of RG equations, for example the power-law type RG with $b=1$ in LPA which reads as \cite{msg_beyond_lpa}
\bea
\label{b1_lpa}
(2+ k \partial_k) \tu_k = \frac{(1+ {\tilde M^2}_k) - \sqrt{(1+ {\tilde M_k^2})^2 -\tu_k^2 \beta^4} }{2\pi \tu_k \beta^2},
\hskip 1cm
(2+k\partial_k)  {\tilde{M}}_k^2 = 0.
\eea
It is known that in the sharp limit, the optimized RG 
becomes identical to the power-law type RG with $b=1$, i.e. Eq. \eq{opt_a} reduces to Eq. \eq{b1_lpa} for $a\to \infty$. Thus, SI is 
expected in case of Eq. \eq{b1_lpa}.  Indeed, the numerical solution of \eq{b1_lpa} indicates the appearance of SI in the broken 
symmetric phase (see the dashed lines in \fig{b1_lpa_phases}). 
%
%

\begin{figure}[ht] 
\begin{center}
\begin{minipage}{14cm}
\begin{center} 
\epsfig{file=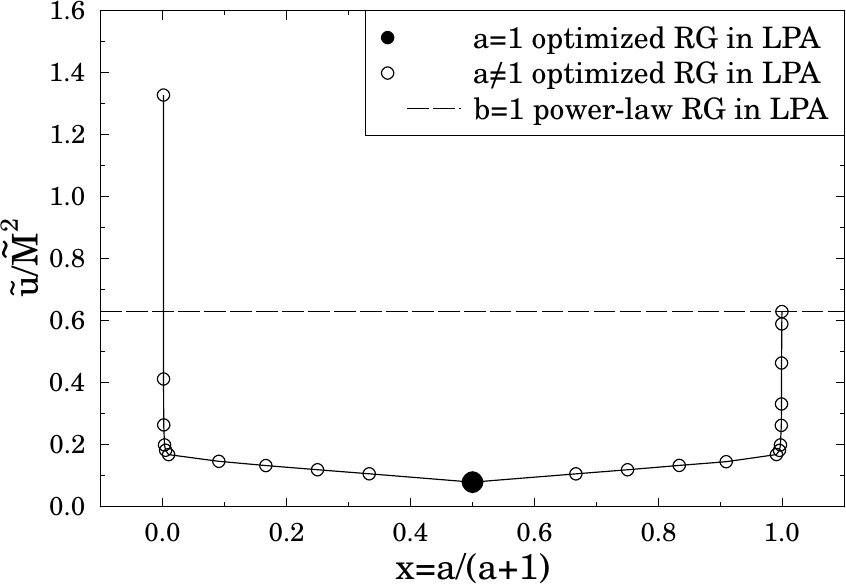,width=7.0 cm}
\caption{
\label{compare}
This figure shows how the IR value of the ratio $\tilde u/\tilde M^2$ obtained by the integration of RG Eqs.~\eq{optimized} and 
\eq{opt_a} depends on the parameter $a$ of the regulator function \cite{msg_beyond_lpa}. The same initial condition has been 
used for the numerical integration, $({\tilde u}(\Lambda)= 10^{-5}, {\tilde M^2}(\Lambda)=10^{-9})$. SI has occurred for $a\neq 1$, 
thus the RG flow stops at some finite scale where the ratio has been read off and plotted. It is possible to avoid SI but only for 
$a=1$. For $a\to \infty$ (i.e. $x\to 1$) the RG Eq.~\eq{opt_a} becomes identical to that was obtained by the power-law type 
regulator with $b=1$ \eq{b1_lpa}; consequently in this case the IR values of the ratio coincide.
} 
\end{center}
\end{minipage}
\end{center}
\end{figure}

It is also illustrative to compare the IR values of the ratio $\tu/\tilde M^2$ at the scale of SI given by the integration of optimized RG 
with various values for the parameter $a$ using the same UV initial condition (see \fig{compare}). This demonstrates that the best 
estimate for the critical ratio of the single-frequency MSG model, in the framework of the optimized RG can be achieved for $a=1$. 
My findings \cite{msg_beyond_lpa} are consistent to the feature of the optimized RG namely that it increases the convergence 
properties of the truncated flow. For example, similar result is shown in Fig.~12 of \cite{litim_o(n)} in the framework of the O(N) 
symmetric scalar theory in $d=3$ 
dimensions.
%
%

Since Eq.~\eq{optimized} has no singular behavior, the appearance of SI is expected to be the consequence of an inappropriate 
approximation, e.g. too drastic simplification of the functional subspace. Consequently, in order to obtain reliable results and 
to avoid SI in case of the MSG model one has to incorporate higher harmonics generated by RG equations which is discussed later.

\subsection{Optimisation of the regulator-dependence based on the MSG model}
\label{sec_regulator_optimisation}
The fact that the critical value of the MSG model which separates the two phases cannot be obtained for all type of regulators can be
used to optimise the regulator-dependence of the FRG equations \cite{css,css_msg_ising}. For example, in Ref.~\cite{css_msg_ising} 
the optimization of the regulator-dependence of functional RG equations in LPA has been done in the framework of the PMS method 
by using the CSS regulator \eq{css_norm}. The CSS regulator \eq{css_norm}, has a very general functional form and it reduces to all 
major type of regulator functions in appropriate limits \cite{css}. Due to its versatile functional form, the CSS regulator represents an 
excellent playground for the PMS method and allows to systematically investigate the optimization of the regulator within a rather wide 
class of regulators. 

The RG trajectories corresponding to the broken phase of the single-frequency MSG model where the reflection symmetry ($Z_2$) is 
broken spontaneously, merge into a single one in the IR limit, see \fig{opt_phase} and its slope defines the critical ratio. Thus, in the broken 
phase $\tilde u_k$ is a linear function of $\tilde M_k^2$ in the IR limit \cite{css_msg_ising},
\begin{eqnarray}
\label{linear}
\tilde u_{k} = a \,\, \tilde M_{k}^2 + b.
\end{eqnarray}
Both the ratio of the dimensionful coupling to the mass term, as well as the dimensionless equivalent tend to the constant
$[{\tilde u}_{k\to 0}/{\tilde M}_{k\to 0}^2] = [u_{k\to 0}/M_{k\to 0}^2] = a$ (since $\tilde u_{k}$ and $ \tilde M_{k}^2$ are increasing 
in the IR limit, their ratio tends to $a$ and the constant $b$ term can be neglected), and the slope is independent of the initial conditions 
(in the symmetric phase, the linear functional form \eq{linear} holds but the slope depends on the initial values). 

There is strong numerical evidence \cite{css_msg_ising} for a scheme-independent slope $a = 1/(4\pi)$, within the single 
Fourier-mode approximation. This means, the critical value in this approximation is
\begin{eqnarray}
\label{ratio_msg_crit}
\chi_c = \left[\frac{u}{M^2}\right]_c = \frac{1}{(4 \pi)} \approx 0.07957.  
\end{eqnarray}
In this case,the optimized regulator~\eq{opt_gen} with $b=1$ and $c = 0.01$ leads to a ratio $[u/M^2]_c = 0.07964$ closer 
to the analytic one but other regulators such as the power-law type regulator with $b=1$ run into a singularity and stop at some 
finite momentum scale, rendering the determination of the critical ratio impossible. Therefore, the use of the single Fourier mode 
approximation provides us with a tool to consider the convergence properties of the RG equations and to optimise the regulator 
functions \cite{css_msg_ising}. 

\begin{figure}[ht]
\begin{center}
\begin{minipage}{14cm} 
\begin{center} 
\epsfig{file=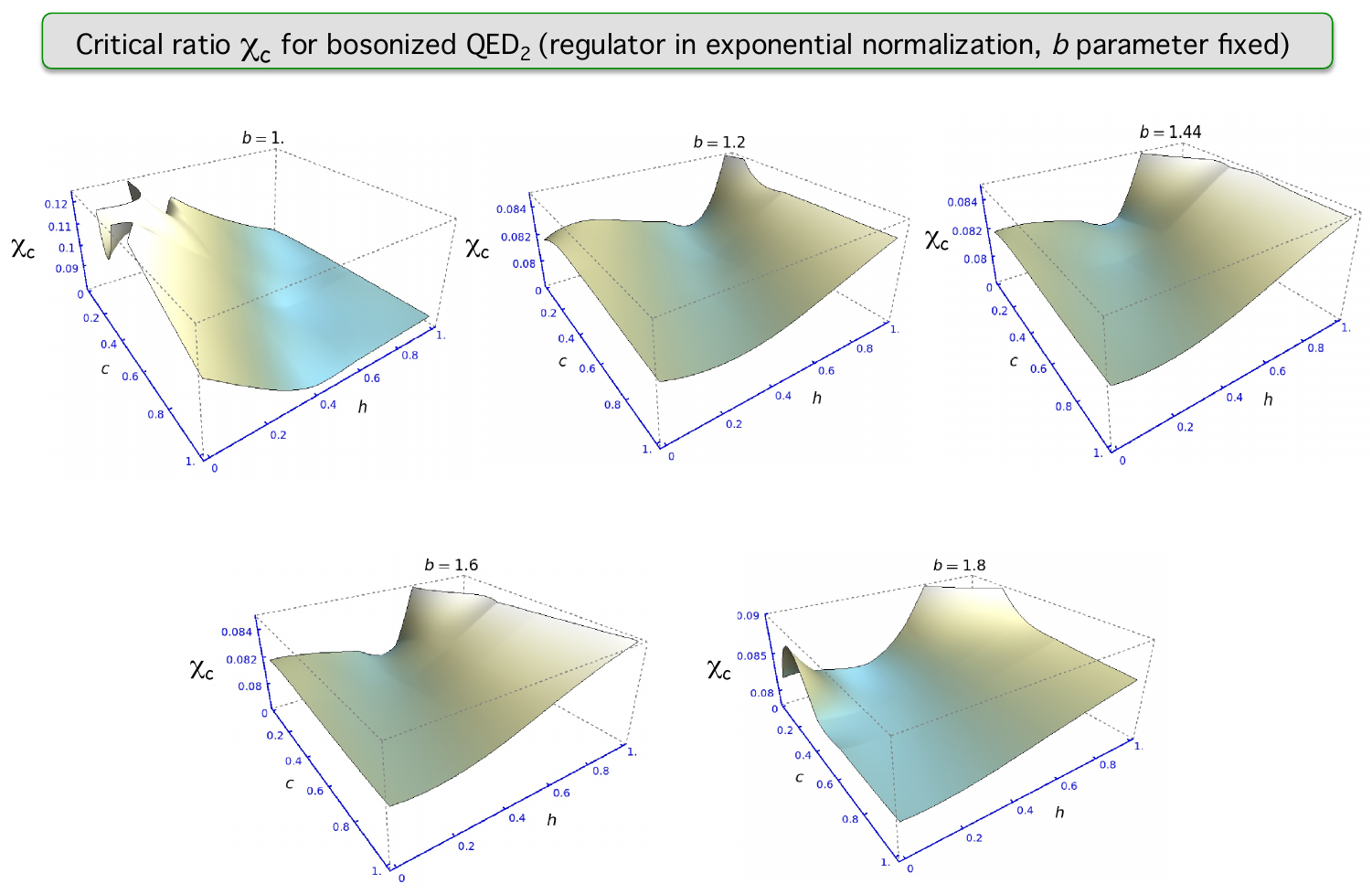,width=13.0cm}
\caption{\label{fig_opt_msg1}
I plot the critical ratio $\chi_c$ of bosonized QED$_2$, obtained by various parameters of the CSS regulator with 
exponential norm \cite{css_msg_ising}. The critical ratio $\chi_c$ is on the ordinate axis. Lower critical ratios indicate 
better regulators, with the optimum results being obtained for $b=1$, $c=0.001$ and $h=1$ (Litim limit of the CSS). 
} 
\end{center}
\end{minipage}
\end{center}
\end{figure}

\begin{figure}[ht]
\begin{center}
\begin{minipage}{14cm} 
\begin{center} 
\epsfig{file=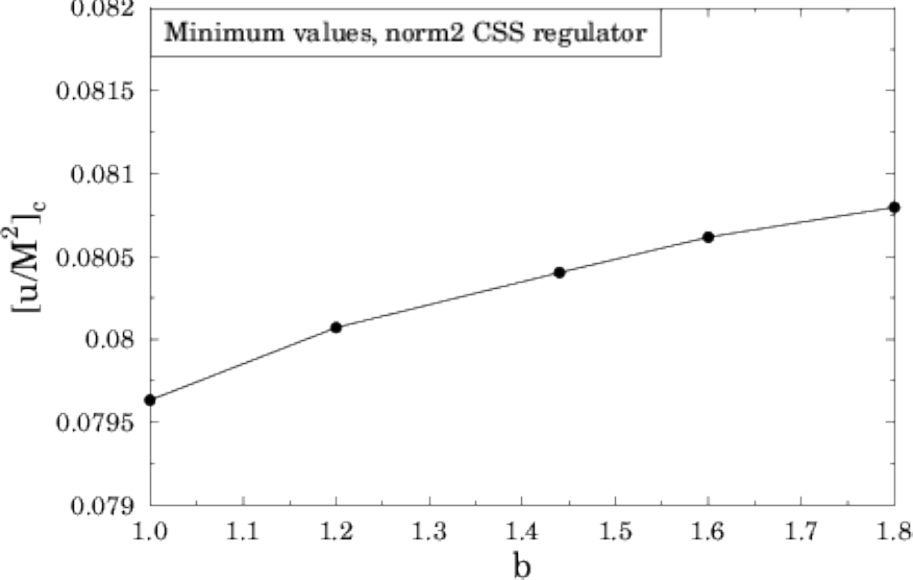,width=7.5cm}
\caption{\label{fig_opt_msg2}
Minimum values (with respect to $c$ and $h$ for fixed $b$) of the critical ratio obtained by the CSS regulator with exponential
norm are plotted for various values of the parameter $b$ \cite{css_msg_ising}. The most favorable results are obtained in the 
limit $b\to 1$, $c\to 0$ and $h \to 1$. Notably, the optimum critical ratio $[u/M^2]_c$ obtained for $b\to 1$ is lower than the 
``optimum'' value (with respect to a variation of $c$ and $h$) obtained for $b = 1.44$.
} 
\end{center}
\end{minipage}
\end{center}
\end{figure}

Indeed, the convergence properties of the RG equation depend on the regulator chosen. The RG evolution stops at some finite scale 
$k_{\rm f}\neq 0$ and the ratio $[u_{k\to k_{\rm f}}/M_{k\to k_{\rm f}}^2]$ becomes scheme-dependent, where the optimization can 
be performed. This strategy is used to select the optimized regulator according to its convergence properties. The goal is  to find the 
optimal set of parameters $b$, $h$, $c$ of the CSS regulator \eq{css_norm}. In \fig{fig_opt_msg1}, the critical ratio obtained by the 
CSS with exponential norm \eq{css_norm} is shown as a function of $b$, $h$ and $c$.  
%
%
The one closest to the analytic formula \eq{ratio_msg_crit}, is obtained for $b=1$, $c=0.001$ and $h=1$. This is the Litim limit of the 
CSS regulator.  In \fig{fig_opt_msg2}, I plot the minimum values for the critical ratio obtained at every subgraph of \fig{fig_opt_msg1} 
i.e., keeping $b$ fixed, and thus the dependence of each minimum on the parameter $b$ can be read off, confirming once more 
the nature of the optimized regulator.  
%
%
Again, this demonstrates that Litim's limit ($b\to 1$, $c\to 0$ and $h=1$) leads to the optimum result \cite{css_msg_ising}.

\subsection{The MSG model in $d>2$}
\label{sec_ncut1_msg_d}
\begin{figure}[ht]
\begin{center}
\begin{minipage}{14cm} 
\begin{center} 
\epsfig{file=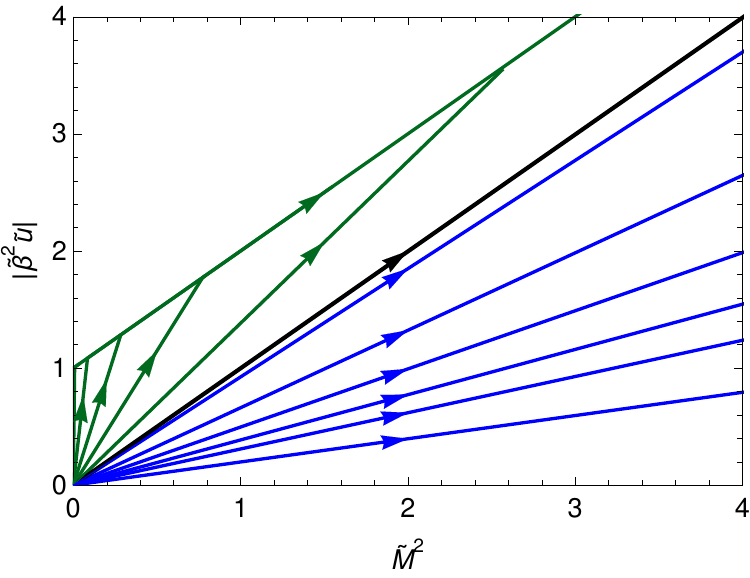,width=7.0cm}
\caption{\label{msg_flow_d4}
Flow of the MNI (i.e. MSG) model showing two phases separated by a black line with a unit slope \cite{sg_higgs_inflation}.
The blue lines corresponds to the symmetric phase, while the green lines correspond to the SSB phase.
} 
\end{center}
\end{minipage}
\end{center}
\end{figure}

Finally, let me discuss the FRG study of the MSG model in $d=4$ dimensions (or in general in higher dimensions) 
\cite{sg_higgs_inflation,rg_inflation}. 
Similarly to the $d=2$ case, one finds two phases in higher dimensions \cite{sg_higgs_inflation,rg_inflation}, 
controlled by the dimensionless quantity $\tilde{u}_k \tilde{\beta}_k^2/\tilde{M}_k^2$, which tends to a constant 
in the IR limit. In the ($Z_2$) symmetric phase the magnitude of this constant is arbitrary (and depends on the initial 
conditions), but always smaller than one, i.e., $\lim_{k\to 0} \vert \tilde{u}_k \tilde{\beta}_k^2/\tilde{M}_k^2 \vert <1$ 
(see the blue lines of \fig{msg_flow_d4}). 

In the spontaneously broken (SSB) phase, the IR value of the magnitude of the ratio is exactly one 
\cite{sg_higgs_inflation} (independently of the initial values) which serves as an upper bound, see green lines 
of \fig{msg_flow_d4}. The black line separates the two phases. 
%
%
In other words, trajectories in the SSB phase (green lines) merge into a master trajectory (green line 
parallel to the black one) of \fig{msg_flow_d4} which implies \cite{sg_higgs_inflation},
\beq
\label{scaling}
\bar{u}_k \tilde{\beta}_k^2  = 1 + \tilde{M}_k^2 \,,
\hskip 0.5cm \to \hskip 0.5cm 
\frac{\bar{u}_k \tilde{\beta}_k^2}{\tilde{M}_k^2} -1 = \frac{1}{\tilde{M}_k^2} =  \frac{k^2}{M^2_{\mr{UV}}}.
\eeq
%
%
%
This scaling relation is valid when the running is determined by the master trajectory which, apart from the very 
beginning of the running, is always the case in the SSB phase. Under these assumptions, Eq.~(\ref{scaling}) can 
be used to determine the IR value of the Higgs mass and VeV from the UV initial conditions (\ref{UV_higgs}) and 
compared to the known results of (\ref{IR_higgs}). Indeed by substituting (\ref{scaling}) into (\ref{msg_higgs_params}) 
and assuming running parameters $\tilde{u}_k \tilde{\beta}_k^2/\tilde{M}_k^2 = u_k \beta^2/M^2$, one gets 
\cite{sg_higgs_inflation}
\begin{gather}
M_{h}(k) = M_{\mr{UV}} \sqrt{2\left(\frac{\tilde{u}_k \tilde{\beta}_k^2}{\tilde{M}_k^2} -1\right)}
\nn \mr{and \,\, from \,\, Eq. (\ref{scaling}):}  \hskip 0.4cm
M_h(k)= M_{\mr{UV}} \, \sqrt{2} \, \sqrt{\frac{k^2}{M_{\mr UV}^2}}= \sqrt{2} \,  \cancel{M_{\mr{UV}}} \frac{k}{\cancel{M_{\mr{UV}}}} = \sqrt{2} k, 
\end{gather}
where the cancellation of the UV mass has been made evident.  
%
%
\begin{figure}[ht]
\begin{center}
\begin{minipage}{14cm} 
\begin{center} 
\epsfig{file=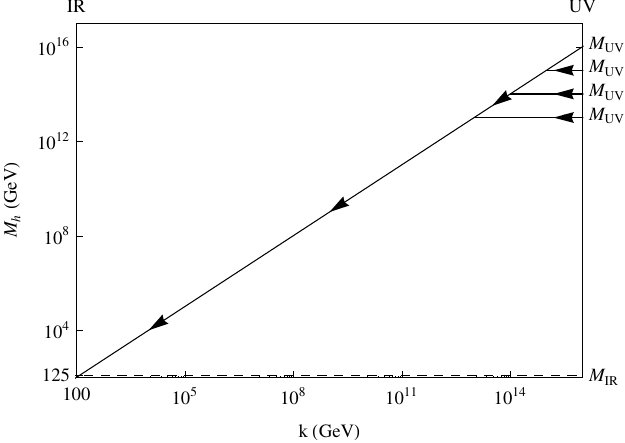,width=7.5cm}
\caption{\label{msg_higgs_mass}
Flow of the Higgs mass from the cosmological (UV) scale to the electroweak (IR) scale obtained from the 
study of the MNI model \cite{sg_higgs_inflation}. The trajectories merge into a single line showing UV insensitivity.
} 
\end{center}
\end{minipage}
\end{center}
\end{figure}
Since $k_{\mr{IR}}$~=~250~GeV,  it provides the required IR value for the Higgs mass \eq{IR_higgs}, at least 
the same order, in accordance with measurements. Furthermore, the IR values for the Higgs mass becomes 
independent of the UV initial parameter (see \fig{msg_higgs_mass}).

I showed that the Massive Natural Inflation (MNI) model which is an MSG type scalar theory serves as 
a viable model for cosmic inflation \cite{sg_higgs_inflation,rg_inflation}. By using PLANCK data, one can fix 
the parameters of the model at the scale of inflation which is around the GUT scale. It was shown that the value 
for the parameters chosen at the cosmological scale does not influence the results at the  electroweak scale. 
By using the MNI model one can complete the theory towards low energies producing the correct 
order-of-magnitude for the Higgs mass  \cite{sg_higgs_inflation}.

\newpage

\plainsection{Exact FRG equation with higher harmonics in LPA}
\label{sec_higher_harmonics_frg_lpa}
In this section I discuss the FRG equations obtained in LPA for a general periodic (SG type) model where the running 
dimensionful (and dimensionless) potential contains higher harmonics \cite{sg1,sg2,sg3}
\beq
\label{ansatz_generalized_sg}
\mr{SG:} \hskip 1cm 
V_k(\varphi) = \sum_{n=1}^{\infty} u_n(k) \cos(n \beta \varphi),
\hskip 1cm 
\tilde V_k(\tilde \varphi) = \sum_{n=1}^{\infty} \tilde u_n(k) \cos(n \tilde \beta_k \tilde \varphi),
\eeq
and the dimensionful frequency $\beta$ is scale-independent. Similarly, I consider a general periodic model with a mass term,
i.e., the general MSG type model where the running dimensionful (and dimensionless) potential contains higher harmonics
\cite{sg2,sg3}
\bea
\label{ansatz_generalized_msg}
\mr{MSG:} \hskip 1cm 
V_k(\varphi) &=& \frac{1}{2} M^2 \varphi^2 + U_k(\varphi), \hskip 0.5cm  
U_k(\varphi) = \sum_{n=1}^{\infty} u_n(k) \cos(n\beta \varphi),
\nn
\tilde V_k(\tilde \varphi) &=& \frac{1}{2} \tilde M_k^2 \tilde \varphi^2  +  \tilde U_k(\tilde\varphi), \hskip 0.5cm  
\tilde U_k(\tilde\varphi) = \sum_{n=1}^{\infty} \tilde u_n(k) \cos(n\tilde \beta_k \tilde \varphi),
\eea
and again the dimensionful frequency $\beta$ and the dimensionful mass $M^2$ are scale-independent.

\subsection{Dimensionful potential and the convexity}
Let me first show why the (dimensionful) effective potential should be convex \cite{pathintbook}. The effective action 
is the Legendre transformation of $W[J]$, which is  the generating functional for the connected Green-functions
\beq
\Gamma_{\rm{eff}}[\phi]=-W[J]+\int J \phi \, .
\eeq
If one fixes the field and the source to constant values (${\phi(x)=\phi_0}$, ${J(x)=J_0}$) in the space-time volume 
$\Omega$, then the effective action reduces to the effective potential as follows
\beq
\Gamma_{\rm{eff}}[\phi]=\Omega \, V_{\rm{eff}} (\phi_0) \, ,
\;\;\;
W[J]=\Omega w(J_0) \, .
\eeq
Using the relations of the Legendre transformation for the reduced functions
\beq
\phi_0=\frac{\delta w[J_0]}{\delta J_0} \, ,
\;\;\;
J_0=\frac{\delta V_{\rm{eff}}[\phi_0]}{\delta \phi_0} \, ,
\eeq
one obtains the following equation by differentiating the effective potential with respect to the field and the source by using the chain rule,
\beq
\label{Veffdpdj}
\left( \frac{\delta^2 V_{\rm{eff}} }{\delta \phi_0 \delta \phi_0}  \right)
\left( \frac{\delta^2 w                 }{\delta J_0    \delta J_0     }  \right)
=1.
\eeq
The second derivative of the generating functional of the connected Green functions with respect to the source term is the connected 
correlation function which should be positive. Thus, the convexity of the effective action comes from Eq. \eq{Veffdpdj}
\beq
\left( \frac{\delta^2 V_{\rm{eff}} }{\delta \phi_0 \delta \phi_0}  \right) \geq 0 \,.
\eeq
On one hand, the non-perturbative RG equation \eq{erg} should recover the full quantum effective action in the IR ($k\to 0$) limit. 
On the other hand, I have just shown that the effective action or more precisely the (dimensionful) effective potential should be convex. 
In the following I discuss the consequences for the SG and MSG models \cite{sg1,sg2,sg3}.

\subsubsection{Convexity of the SG model -- flattening of the dimensionful periodic potential}
\begin{figure}[ht]
\begin{center}
\begin{minipage}{14cm} 
\begin{center} 
\epsfig{file=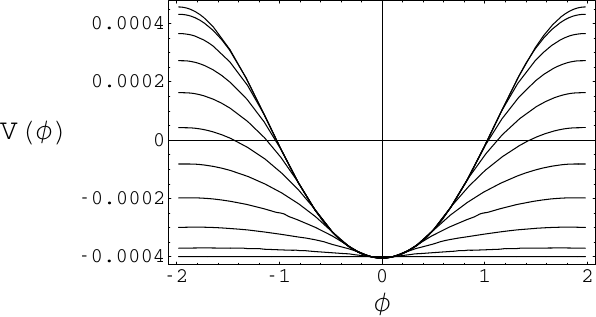,width=8.0 cm}
\caption{
\label{fig_flattening}
Flattening of the blocked dimensionful periodic potential under RG transformations in $d=2$ dimensions \cite{sg1}.
} 
\end{center}
\end{minipage}
\end{center}
\end{figure}

As it was shown previously, an important property of the effective potential is the convexity. The effective potential $V_{\mathrm {eff}}(\varphi)$ 
is convex even if the classical potential is non-convex. It was also argued that the effective potential should be periodic as well, if the bare 
theory is periodic. This conflict between convexity and periodicity can be resolved only in a trivial manner, namely if $V_{\mathrm {eff}}$ is 
a constant function, which is periodic and convex at the same time. Thus, I conclude, that for the periodic field theory, the convexity and 
periodicity are so strong constraints on the effective potential that it should be constant \cite{sg1}. Indeed, the FRG study of the SG model
confirms the flattening of the dimensionful potential, see \fig{fig_flattening} in $d=2$ \cite{sg1} and in $d>2$ \cite{sg4}, too. 
%
%
Let me note that this general statement (flattening of the SG potential in both phases) holds for the dimensionful potential, however, the 
dimensionless one can be used to distinguished between the phases of the periodic scalar field theory (which is known to have a 
non-trivial phase structure in $d=2$).

\subsubsection{Convexity of the MSG model -- RG running induced cosmic inflation}
Let me now study the convexity of the (dimensionful) MSG model in $d=4$ dimensions which has relevance for cosmic inflation 
\cite{rg_inflation}. As it was discussed previously, the simple mass term has no RG evolution at all, i.e., the dimensionful mass 
remains unchanged, so that the dimensionless mass has a trivial RG scaling. The MSG model has a non-trivial RG scaling because 
of the periodic term which evolves under RG transformation and in the low-energy, i.e., IR limit the MSG potential should tend to 
a convex one even if the potential in the high-energy, i.e., UV limit is non-convex. This result can be used to a possible mechanism 
for inflation which combines the "old" (inflation form false vacuum) and the "new" (slow-roll) scenarios for inflation \cite{rg_inflation}.

\begin{figure}[t!]
\begin{center} 
\begin{minipage}{14cm}
\begin{center}
\includegraphics[width=0.5\linewidth]{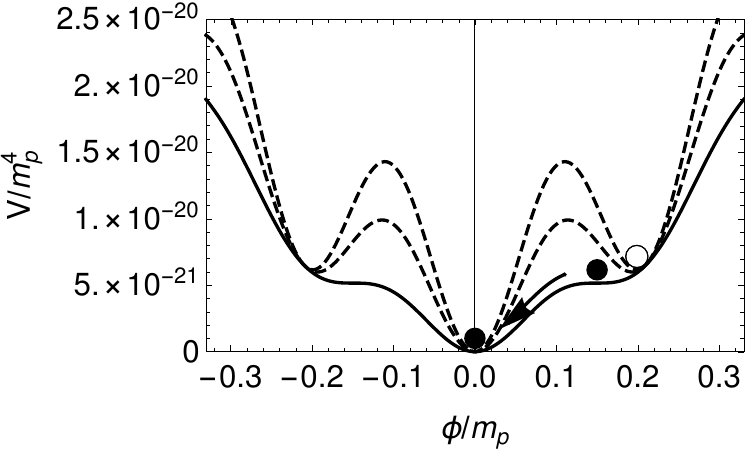}
\caption{\label{fig_rg_induced_infl_2d} 
Potential of the MSG model \eq{MSG1} at various RG scales \cite{rg_inflation}. The solid line stands for the potential at the scale 
of inflation. The values of the potential parameters have been calculated by the slow-roll study of the MSG model which yield the 
solid line that represents the potential over the whole inflationary period, where the VeV (full black circle) rolls down inducing 
inflation. The dashed lines correspond to UV values (pre-inflation), obtained by RG considerations.}
\end{center}
\end{minipage}
\end{center}
\end{figure}

The main idea behind the proposed method for RG running induced inflation \cite{rg_inflation} is the fact that any scalar potential 
should tend to a convex one during the RG flow. The RG evolution of the potential starts from a concave potential at high energies, 
(i.e., at the Planck scale) which ensures that the VeV can be trapped; it tends to a less concave one at lower energies (i.e. at the 
GUT scale) and releases the VeV to initiate inflation. RG running is expected to provide a sufficient change in the shape of the 
potential between the two scales. Indeed, in the RG-inspired model, the VeV is assumed to be trapped in a false vacuum in the 
pre-inflationary period at very high energies, and then, due to quantum fluctuations, as described by the RG, the effective potential 
is modified releasing the VeV and leading to the classical inflationary evolution at the scale of inflation, see \fig{fig_rg_induced_infl_2d}.
%
%

\begin{figure}[t!] 
\begin{center}
\begin{minipage}{14cm}
\begin{center}
\includegraphics[width=0.5\linewidth]{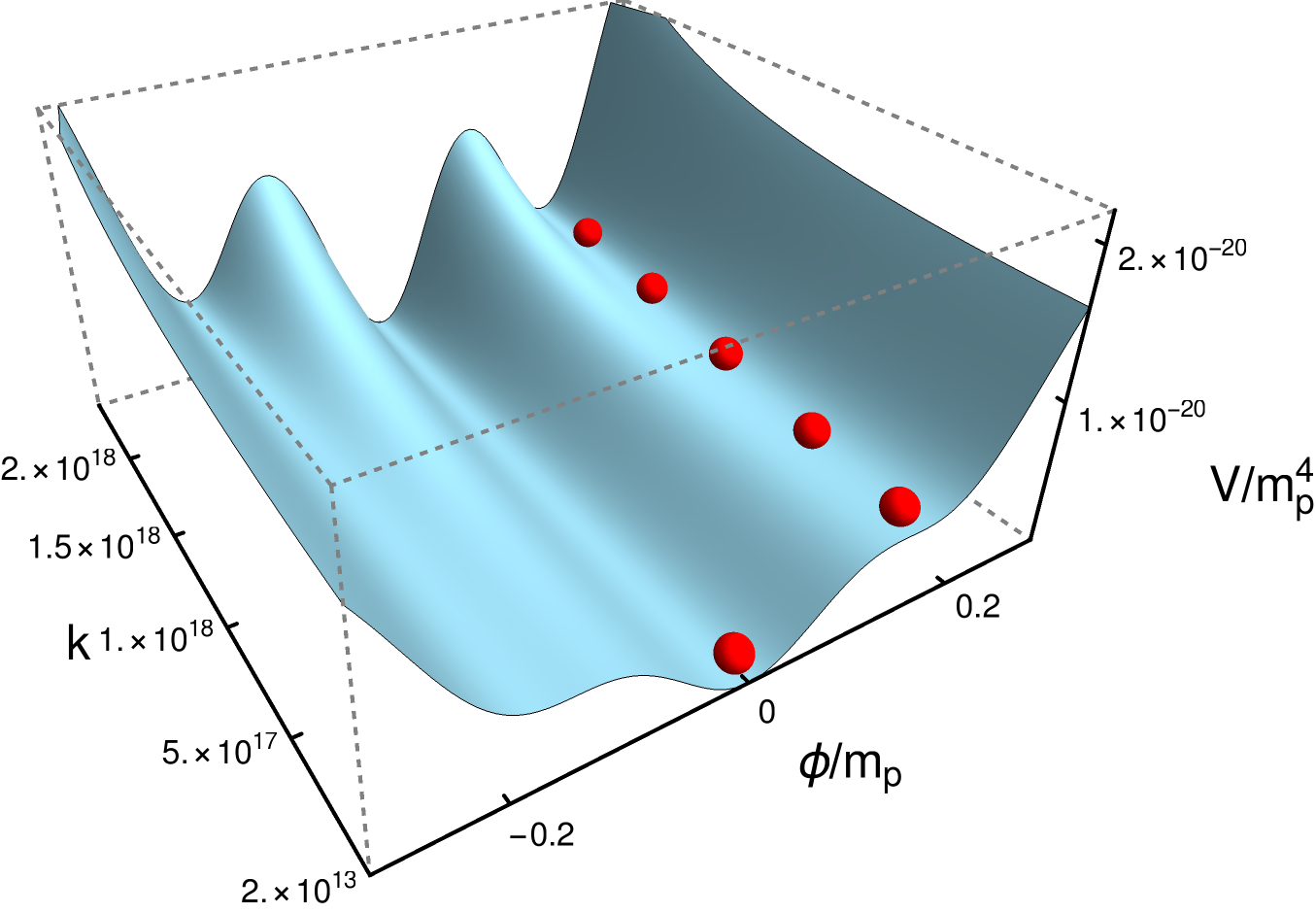}
\caption{\label{fig_rg_induced_infl_3d}
The RG scaling of the MSG potential is shown from the Planck scale towards the scale of inflation for the MSG potential 
\cite{rg_inflation}. The red ball denotes the VeV which is trapped in a false vacuum at the Planck scale and due to RG 
running it is released at the scale of inflation to roll down to the real ground state.}
\end{center}
\end{minipage}
\end{center}
\end{figure}

RG evolution forces the potential to tend a convex one which is valid for any potential, and so the MSG potential becomes shallow 
at the scale of inflation. At this stage, the VeV starts to roll down towards the real minimum, inducing inflation.  A 3D visual 
representation of the change is given in~\fig{fig_rg_induced_infl_3d}, where the change in the shape of the potential against 
the running RG scale $k$ is plotted for the MSG model \cite{rg_inflation}.
%
%

Here, I discussed the consequences of convexity on the dimensionful SG and MSG potentials. In the following I turn 
to the discussion of the dimensionless potentials and their RG running.

\subsection{Dimensionless potential and the symmetry broken phase} 
As I argued, convexity puts strong constraints on the dimensionful effective potential. Let me consider the FRG equation
(with various regulators) in LPA for $d=2$ dimensions and draw some general conclusions on the shape of the dimensionless
potential in the symmetry broken phase \cite{sg1,sg2,sg3}. Let me first discuss the Wetterich RG equation with sharp cutoff 
\eq{lpa_erg_sharp} which is identical to the Wegner--Houghton RG equation in LPA. If one differentiates it with respect to 
the field variable and multiply it with $1+\tilde V_k''$ one finds the following flow and fixed point equations \cite{sg2,sg3},
\beq\label{derwh} 
(2+k\partial_k)\tilde V'_k =  -\tilde V''_k(2+k\partial_k)\tilde V'_k-\frac1{4\pi}\tilde V'''_k,
\hskip 0.2cm \to \hskip 0.2cm
2\tilde V_\star +[ \tilde V_\star^\prime]^2 + \frac{1}{4\pi} \tilde V_\star^{\prime\prime}=c_1
\eeq 
with the arbitrary constant $c_1$. The fixed point equation is exhibiting the trivial solution $\tilde V_*=c_1/2$ (Gaussian fixed point) 
and \cite{sg2,sg3},
\begin{equation}
\label{whfppot}
\tilde V_\star = -\hf \phi^2 + c \phi + {\rm const}.
\end{equation} 
which can also be obtained as the solution of $1+\tilde V_k''$. The sharp cutoff scheme, i.e., the Wegner--Houghton RG 
equation can account for the spinodal instability (SI), which appears when the restoring force acting on the field fluctuations 
to be eliminated vanishes, $1+\tilde V''_k(\phi)=0$ at some finite scale $k_{\mr{SI}}$ and the resulting condensate generates 
tree-level contributions to the evolution equation. It was shown that the tree-level RG equation \eq{treeLO} leads to the local 
potential \eq{whfppot}, too. The appearance of the spinodal instability or more general, the IR fixed point solution \eq{whfppot} 
are signatures of the symmetry breaking, thus, one refers to \eq{whfppot} as the IR convexity fixed point \cite{sg1,sg2,sg3}.

%
%
%
%

As a next step, let me study the Wetterich RG equation \eq{lpa_erg_dimless} with the power-law cutoff which reads as
\beq
\label{power_effective_rg} 
(2+k \partial_k) {\tilde V}_k = - \frac{1}{4\pi}  \int_{0}^{\infty} \mathrm{d}y 
\frac{(-b) y^{-b} \, y}{y(1+y^{-b}) +{\tilde V''}_k}
\eeq 
with $y = p^2/k^2$. For arbitrary parameter value $b$, the propagator on the right hand side of Eq. \eq{power_effective_rg} 
may develop a pole at some scale $k_{\mr{SI}}$ and at some value of the field $\phi$  for which 
$\tilde V_k''(\phi) = -C(b) = - b/(b-1)^{(b-1)/b}$ holds, which signals the occurring of SI. The infrared singularity of the 
functional RG equation is supposed to be related to the convexity of the effective action for theories within a phase of 
spontaneous symmetry breaking. It was shown that in such a case one has to seek the local potential for $k<k_{\mr{SI}}$ 
by minimizing $\Gamma_k$ in the subspace of inhomogeneous (soliton like) field configurations and ends up with the 
result \cite{sg2,sg3},
\begin{equation}
\label{eaafppot}
\tilde V_\star = -\hf C(b)\phi^2 + c \phi + {\rm const}.
\end{equation}
which is again a parabolic shape fixed point solution. 

As a final step, let me study the Wetterich RG equation \eq{lpa_erg_dimless} with the Litim (optimised) cutoff  \eq{lpa_erg_opt}
which leads to the following fixed point equation and solution (after derivation with respect to the field and multiplication by 
$(1+\tilde V_k'')^2$), see \cite{sg2,sg3},
\beq
\label{litimfppot} 
(1+\tilde V_\star'')^2 2\tilde V'_\star + \frac1{4\pi}\tilde V'''_\star =0,
\hskip 0.2cm \to \hskip 0.2cm
\tilde V_\star = -\hf \phi^2 + c \phi + {\rm const}.
\eeq 
where the fixed point solution is identical to that of obtained for the sharp cutoff case \eq{whfppot}. 
Let me also note, that the IR convexity fixed point can be found for the symmetry broken phase of the $\phi^4$ model, 
see \fig{ising_fig}, where $\tilde g_4 =0$ and $\tilde g_2 = -1$.

\subsubsection{Dimensionless SG potential with higher harminics}
For the sake of completeness let me derive the RG flow equations for the Fourier amplitudes of the SG model 
with higher harmonics \eq{ansatz_generalized_sg}. The insertion of the ansatz \eq{ansatz_generalized_sg} into 
the mass cutoff RG \eqn{derwh} yields the RG flow equations \cite{sg1,sg2,sg3}
\beq\label{whtu} 
(2+k\partial_k)n\tu_n = \frac{\beta^2}{4\pi}n^3\tu_n  + \frac{\beta^2}{2}  \sum_{s=1}^\infty s A_{n,s} (2+k\partial_k) \tu_s, 
\eeq 
for the couplings $\tu_n$ where $A_{n,s}(k)=(n-s)^2\tu_{|n-s|}-(n+s)^2\tu_{n+s}$. \eqn{derwh} is valid unless SI arises. 
In the strong-coupling phase $\beta^2 > 8\pi$ no SI occurs, \eqn{whtu} holds at any scale and every Fourier amplitude 
is irrelevant. The dimensionless blocked potential becomes flat, i.e. all couplings $\tu_n$ vanish in the IR limit $k\to 0$. 
For  $\beta^2<8\pi$ the SI occurs in the RG flow when the propagator diverges, $k_\mr{SI}^2+V''_{k_\mr{SI}}(\phi)=0$
and one has to use the tree-level RG to obtain the IR effective potential \cite{sg1,sg2,sg3}.

As a final step, let me turn now to the  discussion of the Wetterich RG flow using the optimized (Litim) regulator.
The insertion of the ansatz \eq{ansatz_generalized_sg} into the mass cutoff RG  \eqn{litimfppot} yields 
the RG flow equations \cite{sg2,sg3}
\begin{eqnarray}
\label{litimtu} 
(2+k\partial_k) n \tu_n = \frac{\beta^2}{4\pi}n^3\tu_n  + \beta^2 \sum_{p=1}^\infty p A_{n,p} (2+k\partial_k)\tu_p 
- \frac{1}{4}\beta^4 \sum_{q=1}^\infty \sum_{p=1}^\infty p A_{n,q} A_{q,p} (2+k\partial_k) \tu_p 
\end{eqnarray}
for the Fourier amplitudes $\tu_n$ where $A_{i,j}=(i-j)^2 \tu_{|i-j|}+(i+j)^2 \tu_{i+j}$.
For $\beta^2<8\pi$ the numerical solution of the system \eq{litimtu} of the coupled flow equations exhibits the following 
features. Values for $\beta^2$ taken in the vicinity of the critical value $8\pi$ and restricting oneself to the first few Fourier 
amplitudes, one finds no SI in the IR region and the dimensionless Fourier amplitudes tend to a constant value.

\begin{figure}[ht]
\begin{center}
\begin{minipage}{14cm} 
\begin{center}
\includegraphics[width=7cm]{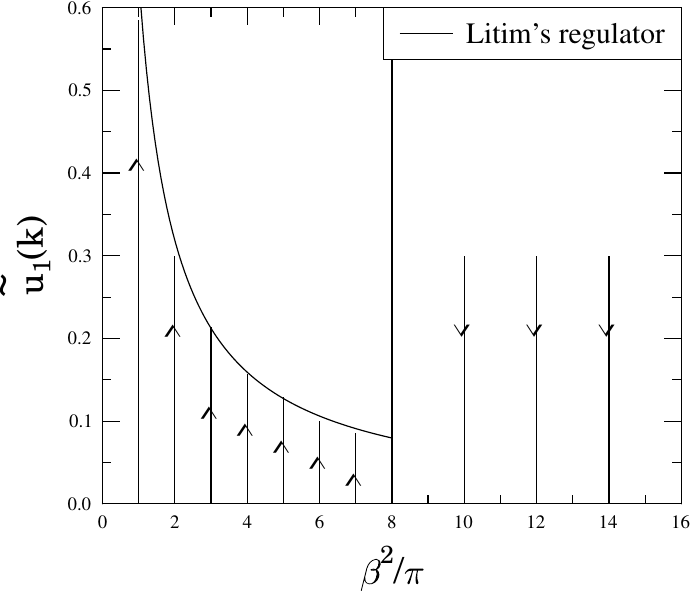} 
\caption{The phase structure of the periodic model obtained in LPA ($\beta^2$ is scale-independent) \cite{sg2}. 
The non-trivial IR fixed points for $\beta^2<8\pi$ are obtained by the Litim cutoff. The line of IR fixed points is given 
by the analytic expression $\tilde u_1(0) = 2/\beta^2$.
\label{sg_phases_lpa_wh_polch}} 
\end{center}
\end{minipage}
\end{center}
\end{figure}

Thus, it is important to consider the connection between the non-trivial dimensionless effective potential obtained by 
the direct integration of various RG flow equations and the general properties of the dimensionless effective potential 
found in the broken phase. In case of a $Z_2$ symmetry, the linear term vanishes in \eq{whfppot}, in \eq{eaafppot} and 
in \eq{litimfppot}. I drop the field-independent terms, too. For the sake of simplicity let me consider the case of the 
Litim cutoff \eq{litimfppot}. In this case, in the so called weak coupling phase of the periodic 
(SG type) model ($\beta^2<8\pi$) the dimensionless effective potential remains a non-vanishing periodic one (the line of 
non-trivial IR fixed points in \fig{sg_phases_lpa_wh_polch}), 
%
%
graphically obtained by setting forth along the $\phi$ axis the section of the parabola \cite{sg1,sg2}
\begin{align}
\label{effpotmol} 
\tilde V_{k\to 0}(\phi)  = \frac2{\beta^2} \sum_{n=1}^\infty \frac{(-1)^{n+1}}{n^2} \cos(n\beta\phi) = -\hf\phi^2,
\hskip 0.5cm \to \hskip 0.5cm
\tilde u_1(0) = \frac2{\beta^2}
\end{align}
with $\phi\in [-\pi/\beta,\pi/\beta]$ periodically \cite{sg1,sg2}. Each parabola section is the same parabola that one 
would find as the non-trivial fixed point of the polynomial theory. The periodic dimensionless effective potential is 
continuous, sectionally differentiable.

\subsubsection{Dimensionless MSG potential with higher harmonics}
It was shown that the FRG equation results in an inverse parabolic dimensionless potential in the symmetry broken phase.
Let us use this to calculate the critical value of the MSG model. In the broken phase, in the IR limit, the dimensionless potential 
of the MSG model \eq{ansatz_generalized_msg} can be written as \cite{sg2},
\beq
\tilde V_{k\to 0} = \hf \tilde M^2_{k\to 0} \phi^2 + \tilde U_{k\to 0}(\phi) \equiv - \hf \phi^2
\hskip 0.5cm \to \hskip 0.5cm
\tilde U_{k\to 0}(\phi) = -\hf (1+ \tilde M^2_{k\to 0}) \phi^2 
\eeq
where $\tilde U_{k\to 0}$ is periodic and contains higher harmonics, thus, one finds \cite{sg2}
\beq
\tilde U_{k\to 0}(\phi) = (1+ \tilde M^2_{k\to 0}) \frac{2}{\beta^2} \sum_{n=1}^\infty \frac{(-1)^{n+1}}{n^2} \cos(n\beta\phi) 
\hskip 0.5cm \to \hskip 0.5cm
\tilde u_1(k\to 0) = (1+ \tilde M^2_{k\to 0}) \frac{2}{\beta^2}
\eeq
which results in the following critical value \cite{sg2}
\beq
\label{crit_msg_higher_harmonics}
\left[\frac{\tilde u_1(k\to 0)}{\tilde M^2_{k\to 0}} \right]_c= \frac{1+\tilde M^2_{k\to 0}}{\tilde M^2_{k\to 0}} \frac{2}{\beta^2} = \frac{2}{\beta^2}
\hskip 0.5cm \to \hskip 0.5cm 
\left[\frac{u_1}{M^2} \right]_c = \frac{2}{4\pi} \approx 0.159155
\eeq
where we used the scaling relation of the explicit mass $\tilde M^2_{k} \sim k^{-2}$. This critical value is twice as 
large as the one obtained for the single-frequency approximation and closer to the known value of the critical ratio of the 
corresponding fermionic model. Important to note that the Wetterich RG equation with the Litim cutoff and with the mass 
cutoff (the power-law regulator with $b=1$ which is identical to the Wegner-Houghton RG in $d=2$) gives the same critical 
value \eq{crit_msg_higher_harmonics}. The Litim regulator has the best convergence properties, so it can be used to avoid 
the appearance of SI in the RG flow which happens when the propagator diverges, $k_\mr{SI}^2+V''_{k_\mr{SI}}(\phi)=0$ \cite{sg2}.

\subsection{Periodicity and the reflection symmetry}
Up to now I considered the SG model (either with or without higher harmonics) which has two discrete symmetries,
the periodicity ($\phi \to \phi + 2\pi/\beta$) and the reflection ($\phi \to -\phi$) symmetry. In order to study the interplay of 
these two symmetries in the framework the FRG method let me start to consider the following very general periodic theory, 
i.e., the multi-frequency sine-Gordon (MFSG) model \cite{DeMu1998,FGN,BaEtAl2000,BaEtAl2001,MuRiSo,multi_sg,TaWa2006},
see \cite{sg3}
\beq
\label{very_general_sg}
{\cal S}_{\rm MFSG} = \int \mathrm{d}^2 x
\left[
\frac{1}{2} \partial_{\mu}\phi \partial^{\mu}\phi
- \sum_{i}^{n} \mu_{i} \cos(\beta_{i} \phi + \delta_{i}) 
\right]
\eeq
which contains $n$ cosine terms where $\phi$ is a real scalar field, $\beta_{i}\in\mathbb{R}$ are the frequencies, 
$\beta_{i}\ne\beta_{j}$ if $i\ne j$, $\mu_{i}$ are the coupling constants (of dimension mass$^{2}$ at the classical level) 
and $\delta_{i}\in\mathbb{R}$ are the phases in the terms of the potential. Two cases can be distinguished according to 
the periodicity properties of the model. The first one is the rational case, when the potential is a trigonometric function: 
the ratios of the frequencies $\beta_{i}$ are rational and consequently, the potential is periodic. Let the period of the 
potential be $2\pi/\beta$ in this case. The other case is the irrational one, when the potential is not periodic \cite{sg3}. 

If the target space of the field $\phi$ is compactified: $\phi \equiv\phi+2k \beta \pi,$ where $k\in\mathbb{N}$ is 
arbitrary, the MFSG model is called the $k$-folded multi-frequency SG model \cite{BaEtAl2000}. It was shown by 
semiclassical (mean-field/Landau-Ginzburg) analysis  \cite{DeMu1998} and by means of form factor perturbation 
and truncated conformal space approaches  \cite{DeMu1998,BaEtAl2001,multi_sg,TaWa2006} that (first and second 
order) phase transitions occur in the compact MFSG model as the coupling constants are tuned appropriately 
(assuming that $n>1$). Consequently, it represents an excellent toy model to study the influence of the compactness 
on the phase structure and the low-energy behavior of the model. Here, I restrict the attention to the rational, 
non-compact case \cite{sg3}.

As a rule, the solution of the RG equations is sought for in a restricted functional subspace. Since the RG equations 
retain the symmetries of the bare action, the functional subspace should be chosen keeping the symmetries of the bare 
action unbroken. Furthermore, even this -- generally infinite dimensional -- subspace is reduced to a finite dimensional 
one by the truncation of the appropriate series expansion of the blocked potential. The truncated Fourier expanded form 
can be a straightforward approximation for scalar models with periodicity in internal space \cite{sg3}.

Let me now turn to the symmetries of MFSG models if the ratios of the frequencies are rational. Then the bare potential 
is periodic in the internal space, let its period be $2\pi/\beta$, and one has to look for the solution of the RG equations 
among the periodic functions with such a period. The bare potential may have however further symmetries as well. 
For example, the MFSG models can exhibit a reflection symmetry besides periodicity. Three cases can be distinguished \cite{sg3}.


\begin{itemize}
\item 
Let us suppose that the bare potential of the MFSG model contains a single cosine mode with $\delta_1 =0$
\beq 
\label{barecos}
\tilde V_{\Lambda}(\phi) = \tilde\mu_1 \, \cos\left(\beta \,\phi\right). 
\eeq 
In this case the model has a discrete reflection symmetry ($\phi \to -\phi$), which is preserved by the FRG equations. Since 
the RG transformations generate higher harmonics, one is inclined to look for the solution in its Fourier decomposed form 
\beq 
\label{cos} 
\tilde V_{k}(\phi) = \sum_{n=0}^N \, \,  
{\tilde u}_{n}(k) \, \cos\left(n \, \beta \,\phi\right), 
\eeq 
exhibiting periodicity in the internal space. The dimensionless couplings are represented by the Fourier amplitudes 
$\tilde u_{n}(k)$ (with $\tilde u_{1}(k=\Lambda) = \tilde\mu_1$) and the `frequency' $\beta$ is a scale-independent, 
dimensionless parameter in the LPA. 
\item
If the bare potential of the MFSG model contains a single sine mode (i.e. $\delta_1 = 3\pi/2$)
\beq 
\label{baresin}
\tilde V_{\Lambda}(\phi) = \tilde\mu_1 \, \sin\left(\beta \,\phi\right),
\eeq 
the model has another discrete $Z_2$ symmetry ($\phi \to -\pi/\beta -\phi$) which is preserved by the RG equations. 
The potential is antisymmetric but the RG equations are not, consequently, one has to look for the solution of the RG 
equations as
\begin{align}
\label{sin} 
\tilde V_{k}(\phi) = \sum_{n=0}^N  \left[
{\tilde u}_{2n}(k) \cos\left(2n \beta \phi\right) 
+ {\tilde v}_{2n+1}(k) \sin\left((2n+1) \beta \phi\right)
\right] 
\end{align}
with the dimensionless Fourier amplitudes $\tilde u_{2n}(k)$ and $\tilde v_{2n+1}(k)$ (and $\tilde v_{1}(k=\Lambda) = \tilde\mu_1$).
\item
Finally, if the bare potential of the MFSG model contains both cosine and sine modes  (i.e.  $\delta_1=0$ and  $\delta_2 = 3\pi/2$)
\begin{align}
\label{barecossin}
\tilde V_{\Lambda}(\phi) = \tilde\mu_1 \, \cos\left(\beta \,\phi\right) 
+ \tilde\mu_2 \, \sin\left(\beta \,\phi\right),
\end{align}
the model has no $Z_2$ symmetry, consequently, all the Fourier modes are generated during the RG flow and the solution has the 
general form 
\begin{align}
\label{cossin} 
\tilde V_{k}(\phi) = \sum_{n=0}^N  \left[
{\tilde u}_{n}(k) \cos\left(n \beta \phi\right) 
+ {\tilde v}_{n}(k) \sin\left(n \beta \phi\right)
\right],
\end{align}
with the dimensionless Fourier amplitudes $\tilde u_{n}(k)$ and $\tilde v_{n}(k)$ (and $\tilde u_{1}(k=\Lambda) = \tilde\mu_1$,
$\tilde v_{1}(k=\Lambda) = \tilde \mu_2$).
\end{itemize}


Since Eq.\eq{cossin} represents the blocked potential for the most general  MFSG model with rational frequency ratios, let me 
further discuss  that case. Inserting the ansatz \eq{cossin} into the derivative form of the Wetterich RG equation with mass cutoff
\eq{derwh} (which is identical to the sharp cutoff, i.e, the Wegner--Houghton RG equation in $d=2$ dimensions) one can read off 
flow equations for the Fourier amplitudes, i.e. for the scale-dependent dimensionless couplings $\tilde u_n(k)$, $\tilde v_n(k)$ 
which read as \cite{sg3}
\begin{eqnarray}
\label{whrg1} 
&(2+k\partial_k)n\tilde u_n = \frac{\beta^2}{4\pi}n^3 \tilde u_n + 
\frac{\beta^2}{2}  \sum_{s=1}^N 
\left(s A^{(1)}_{n,s} (2+k\partial_k) \tilde u_s 
+ s A^{(4)}_{n,s} (2+k\partial_k) \tilde v_s
\right),
\\
\label{whrg2}
&(2+k\partial_k)n\tilde v_n = \frac{\beta^2}{4\pi}n^3 \tilde v_n  - 
\frac{\beta^2}{2}  \sum_{s=1}^N 
\left(s A^{(2)}_{n,s} (2+k\partial_k) \tilde u_s 
+ s A^{(3)}_{n,s} (2+k\partial_k) \tilde v_s
\right),
\end{eqnarray}
where 
\begin{align}
A^{(1)}_{n,s}(k) &= (n-s)^2\tilde u_{|n-s|}-(n+s)^2\tilde u_{n+s} \Theta(n+s\leq N),
\nn
A^{(2)}_{n,s}(k) &=  {\rm sgn}(s-n) \,\,\, (n-s)^2\tilde v_{|n-s|} + (n+s)^2 \tilde v_{n+s} \Theta(n+s\leq N),
\nn
A^{(3)}_{n,s}(k) &= - (n-s)^2\tilde v_{|n-s|} - (n+s)^2\tilde v_{n+s} \Theta(n+s\leq N),
\nn
A^{(4)}_{n,s}(k) &=  {\rm sgn}(s-n) \,\,\, (n-s)^2\tilde v_{|n-s|} - (n+s)^2 \tilde v_{n+s} \Theta(n+s\leq N),
\nonumber
\end{align}
with ${\rm sgn}(x) = 1$ if $x>0$ and ${\rm sgn}(x) = -1$ if $x<0$, and $\Theta(n\leq N) = 1$ if $n \leq N$ and 
$\Theta(n\leq N) = 0$ if $n > N$. Let me note that \eqn{derwh} and, consequently, \eqn{whrg1},
\eqn{whrg2} are valid unless SI arises \cite{sg3}.

\begin{figure}[ht]
\begin{center}
\begin{minipage}{14cm} 
\begin{center}
\includegraphics[width=7cm]{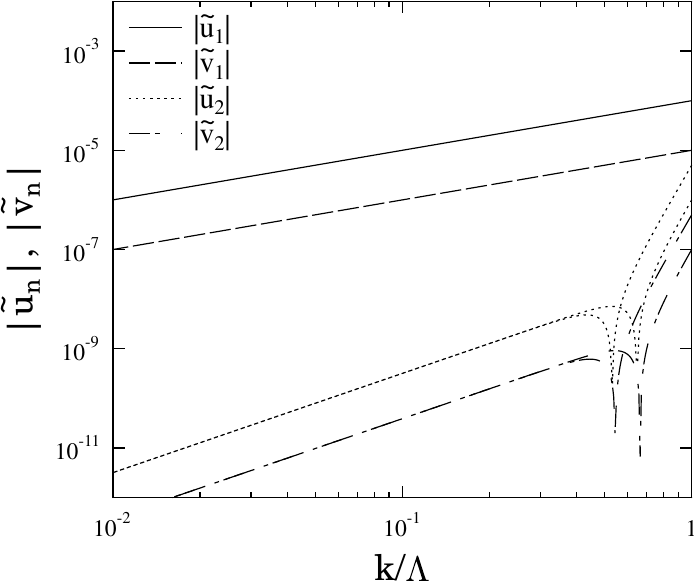} 
\caption{
\label{wh12pi}
The scaling of the first few Fourier amplitudes of the MFSG model is obtained by the Wetterich RG equation with mass cutoff,
i.e., by solving  Eqs. \eq{whrg1}, \eq{whrg2} numerically for $\beta^2 =12\pi$ with various initial conditions for the higher 
harmonics \cite{sg3}. The peaks in the scaling of $\tilde u_2(k)$ and $\tilde v_2(k)$ indicate the change of their sign during the RG flow.
}
\end{center}
\end{minipage}
\end{center} 
\end{figure}

Let me consider the IR effective theory of the MFSG model in the framework of the Wetterich RG equation with mass cutoff,
i.e., by solving  Eqs. \eq{whrg1},  \eq{whrg2} numerically. For $\beta^2 >8\pi$, the Fourier amplitudes are irrelevant in the limit 
$k\to 0$, independently of the initial conditions, see \fig{wh12pi} \cite{sg3}. 
%
%
The numerical solution provides the IR scaling of the model which is determined by two independent parameters 
($\tilde u_1(\Lambda)$, $\tilde v_1(\Lambda)$), if the bare action has no $Z_2$ symmetry and depends on a single 
parameter (either $\tilde u_1(\Lambda)$ or $\tilde v_1(\Lambda)$) in case of a $Z_2$ symmetric bare action, and it 
is independent of the initial conditions of the higher harmonics, see \fig{wh12pi}. 

\begin{figure}[ht]
\begin{center}
\begin{minipage}{14cm} 
\begin{center}
\includegraphics[width=7.5cm]{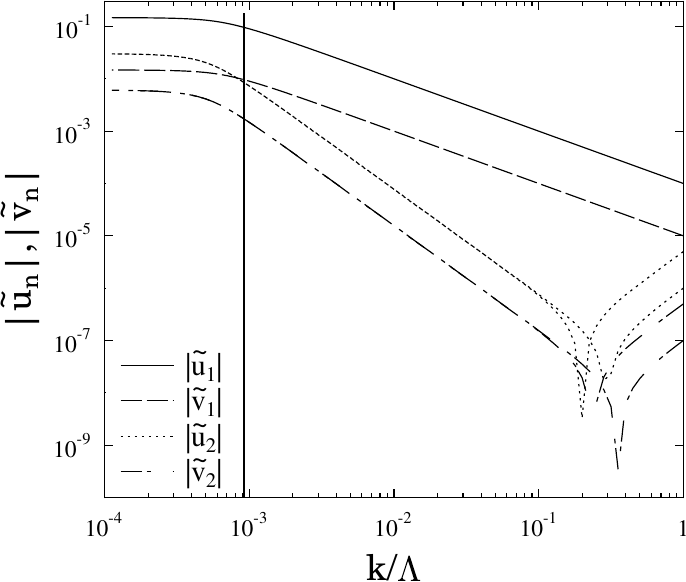} 
\caption{
\label{wh4pi}
The scaling of the first few Fourier amplitudes of the MFSG model is obtained for $\beta^2 =4\pi$ \cite{sg3} by solving 
numerically either Eqs. \eq{whrg1}, \eq{whrg2} or Eq. \eq{derwh}. In the latter case, the partial differential equation \eq{derwh} 
is solved by a computer algebraic code and then the solution is expanded in Fourier series. The vertical line indicates 
the momentum scale of SI ($k_{\rm SI}$) where Eqs. \eq{whrg1}, \eq{whrg2} lose their validity. Above this scale, $k_{\rm SI}<k$, 
the results obtained by Eqs. \eq{whrg1}, \eq{whrg2} and by Eq. \eq{derwh} coincide. Below the scale of SI, $k<k_{\rm SI}$, the 
scaling of the Fourier amplitudes is determined by the direct integration of Eq. \eq{derwh}.
} 
\end{center}
\end{minipage}
\end{center}
\end{figure}

For $\beta^2 <8\pi$, the IR scaling behavior turns all the Fourier amplitudes into relevant coupling constants, consequently, 
an SI could appear in the RG flow. Indeed, in \fig{wh4pi} the scaling of the coupling constants of the MFSG model is 
presented for $\beta^2 = 4\pi$ and the vertical line shows the appearance of SI. 
%
%

Beyond the momentum scale $k_{\rm SI}$, the RG equation loses its validity and one has to use the tree-level RG equation 
\eq{treeLO} which leads to the IR effective potential \eq{whfppot} in the deep IR limit ($k\to 0$). In order to preserve 
periodicity, the IR effective potential of the MFSG model has a parabola-shape for $\phi\in [-\pi/\beta,\pi/\beta]$ and such 
parabola sections are repeated along the $\phi$ axis \cite{sg3}. Let me analyze the sensitivity of the IR effective theory on 
the UV initial conditions. In case of a reflection symmetry $\phi \to -\phi$, the linear term vanishes in \eq{whfppot}, i.e. $c=0$, 
and the potential is superuniversal, i.e. independent of  any initial conditions. If the bare action has another type of reflection 
symmetry $\phi \to -\phi -\pi/\beta$, then the constant in \eq{whfppot} is non-zero but fixed, i.e. $c= -\pi/(2\beta)$, consequently, 
the IR potential is again superuniversal. If the bare action of the MFSG model has no $Z_2$ symmetry then the deep IR behavior 
depends on a single parameter $c$ \cite{sg3}.

Let me consider the IR scaling of the MFSG model by solving the Wetterich RG equation with mass cutoff \eq{derwh} (which is 
identical to the sharp cutoff, i.e., the Wegner--Houghton RG equation in $d=2$ dimensions) by a computer algebraic code. The 
solution found is expanded in Fourier series in order to compare the results to those obtained by Eqs. \eq{whrg1}, \eq{whrg2}. 
For $\beta^2=4\pi$ the scalings of the first few Fourier amplitudes are plotted in \fig{wh4pi}. There is a quantitative agreement 
between the results obtained by Eq.\eq{derwh} and Eqs. \eq{whrg1}, \eq{whrg2} in the UV and IR scaling regimes. However, 
the important difference is that no SI is found in the RG flow when Eq.\eq{derwh} is solved directly. This indicates that SI occurs 
in the RG approach as an artifact due to the truncated Fourier-expansion applied to the almost degenerate blocked action of the 
MFSG model, at least  for $\beta^2 = 4\pi$ \cite{sg3}. 

The IR effective potential of the MFSG model was found to be different above and below $\beta^2_c = 8\pi$. For $\beta^2> 8\pi$, 
the deep IR behavior of the MFSG model with $Z_2$ symmetry (i.e. $\phi \to -\phi$ or $\phi \to -\pi/\beta -\phi$) depends on the 
UV initial condition for either the fundamental cosine or the fundamental sine mode, respectively, and for $\beta^2 < 8\pi$ it is 
superuniversal, i.e. independent of any initial conditions. If the MFSG model has no $Z_2$ symmetry, for $\beta^2> 8\pi$ the 
IR effective potential depends on the UV initial conditions both for the fundamental cosine and sine modes (i.e. it depends on 
two independent parameters) and for $\beta^2 < 8\pi$ it is universal \cite{sg3}, i.e. depends on only a single parameter, namely 
the ratio $\tilde u_1(\Lambda)/\tilde v_1(\Lambda)$ \cite{sg3}.

\newpage

\plainsection{Exact FRG equation in the single Fourier mode approximation beyond LPA}
\label{sec_beyond_lpa}
In this section I apply the FRG method for SG type models beyond LPA 
\cite{d_dim_cg_sg,wh_z,polch_rg_sg,msg_beyond_lpa,c_func_npb,sng_shg_criticality,opt_d1_ssb,perturb_nonperturb}. 
It was shown in \cite{polch_rg_sg} that the Polchinski RG equation in LPA' is not suitable to recover the known dilute gas 
RG equations obtained for the 2D Coulomb-gas (CG) which is equivalent to the 2D-SG model. Similarly, the 
Wegner-Houghton RG equation is also problematic beyond LPA: although flow equations can be obtained at LPA' 
\cite{wh_z} but it confronts with the gradient expansion, so, it is not a good choice beyond LPA. Thus, I use the 
Wetterich RG equation in this section.

\subsection{The SG model in arbitrary dimension}
\label{sec_ncut1_sg_beyond_lpa}
Let me first discuss the SG model. In order to solve the FRG equation in LPA', I consider the following ansatz for the SG 
model \cite{d_dim_cg_sg}
\beq
\label{eaans_dimful_2}
\Gamma_k[\varphi] = \int d^d x  \left[\hf z_k (\partial_\mu{\varphi})^2 + V_k({\varphi}) \right], 
\hskip 0.3cm V_k(\varphi) = u_k \cos(\beta \varphi)
\eeq
where the local potential contains a single Fourier mode. The FRG equations at LPA' level have been discussed previously
and they are given by Eq.~\eq{eaans_dimful}. Inserting the ansatz \eq{eaans_dimful_2} into Eqs. \eq{ea_v}, \eq{ea_z}, flow 
equations for the dimensionful couplings can be derived \cite{d_dim_cg_sg}
\bea
\label{exact_u}
k\partial_k u_k &=&
\int _p \frac{k\partial_k R_k}{\beta^2 u_k}
\left(\frac{P-\sqrt{P^2-(\beta^2 u_k)^2}}{\sqrt{P^2-(\beta^2 u_k)^2}}\right),\\
\label{exact_z}
k\partial_k z_k &=& \int_p \frac{\beta^2 \, k\partial_k R_k}{2}
\biggl[
\frac{-(\beta^2 u_k)^2P(\partial_{p^2}P+\frac{2}{d}p^2\partial_{p^2}^2P)}
{[P^2-(\beta^2u_k)^2]^{5/2}} 
+\frac{(\beta^2 u_k)^2 p^2 (\partial_{p^2}P)^2(4P^2+(\beta^2 u_k)^2)}
{d \, [P^2-(\beta^2 u_k)^2]^{7/2}}
\biggr] ,
\eea
where $P = z_k p^2+R_k$ and $\int_p = \int dp \, p^{d-1} \Omega_d/(2\pi)^d$  with the d-dimensional solid angle 
$\Omega_d$. Since the dimensionful frequency is scale-independent, it is convenient to merge it with the scale-dependent 
wave function renormalization $z_k$. Thus, I introduce $\hat z_k = z_k/\beta^2$, $\hat R_k = R_k/\beta^2$ and 
$\hat P =  P/\beta^2 = \hat z_k p^2+ \hat R_k$ and the RG flow equations \eq{exact_u} and \eq{exact_z} can be 
written as \cite{d_dim_cg_sg},
\bea
\label{exact_u_rescaled}
k\partial_k u_k &=&
\int _p \frac{k\partial_k \hat R_k}{u_k}
\left(\frac{\hat P-\sqrt{\hat P^2-u_k^2}}{\sqrt{\hat P^2-u_k^2}}\right),\\
\label{exact_z_rescaled}
k\partial_k \hat z_k &=& \int_p \frac{k\partial_k \hat R_k}{2}
\biggl[
\frac{-u_k^2 \hat P(\partial_{p^2} \hat P+\frac{2}{d}p^2\partial_{p^2}^2 \hat P)}
{[\hat P^2-u_k^2]^{5/2}} 
+\frac{u_k^2 p^2 (\partial_{p^2} \hat P)^2(4 \hat P^2+u_k^2)}
{d \, [\hat P^2- u_k^2]^{7/2}}
\biggr] ,
\eea
Before I further study the RG flow equations, I show that they can be derived by using the rescaled version of the 
original action for the SG model \cite{d_dim_cg_sg},
\beq
\label{eaans_dimless}
\Gamma_k[\theta] = \int d^d x  \left[\hf \hat{z}_k (\partial_\mu{\theta}_x)^2 +  u_k \cos(\theta_x) \right], 
\eeq
where the rescaled (dimensionless) field $\theta = \beta \varphi$ is introduced. Let me note, that the field carries a 
dimension for $d\neq 2$ thus the frequency of the SG model \eq{sg} becomes a dimensionful parameter for $d\neq 2$, 
i.e.,  $\beta^2 = k^{2-d} \tilde\beta_k^2$ where $\tilde \beta_k$ is dimensionless, so the rescaled wavefunction renormalization
has a dimension of $k^{d-2}$, i.e., $\hat z_k = \tilde z_k k^{d-2}$. The corresponding FRG equation reads as \cite{d_dim_cg_sg}
\beq
\label{feveq_dimless}
k\partial_k \Gamma_{k}[\theta]  =  \hf \mr{Tr}  \left[\frac{k\partial_k R_k}{R_k+\beta^2 \delta^2_{\theta} \Gamma_k[\theta]}\right]
=  \hf \mr{Tr}  \left[\frac{k\partial_k \hat R_k}{\hat R_k + \delta^2_{\theta} \Gamma_k[\theta]}\right]
\eeq
where the rescaled regulator function $\hat R_k = R_k/\beta^2$ has been used. Inserting the ansatz \eq{eaans_dimless} 
into Eqs.~\eq{feveq_dimless}, the RG flow equations \eq{exact_u_rescaled} and \eq{exact_z_rescaled} can be obtained
Thus, equations \eq{exact_u_rescaled} and \eq{exact_z_rescaled} are derived in two different ways. 

Momentum integrals have to be performed numerically, except the linearized form of Eqs.~\eq{exact_u_rescaled}, \eq{exact_z_rescaled} 
around the Gaussian fixed point where analytical results are available. This requires a special choice for the regulator function $R_k$
such as the power-law \cite{Mo1994} or the Litim-type \cite{opt_rg} ones. In general, the regulator function beyond LPA should be given 
by the inclusion (multiplicative approach) or the exclusion (additive approach) of the field independent wavefunction renormalization $z_k$,
\beq
\label{regulator_multiplicative_additive}
{\rm multiplicative:} \hskip 0.5cm R_k(p) = z_k \, p^2 \, r(p^2/k^2),
\hskip 1.0cm {\rm additive:} \hskip 0.5cm R_k(p) = p^2 \, r(p^2/k^2),
\eeq
In the multiplicative approach, the rescaled 
regulator $\hat R_k$ contains the rescaled wavefunction renormalization $\hat z_k$. In the additive approach, the frequency 
can be absorbed by the overall multiplicative constant of the rescaled regulator or can be chosen arbitrarily since it is a 
scale-independent free parameter of the model. Important to note, that the additive approach requires the use of the 
power-law regulator function. 

The phase structure should be independent whether one uses the multiplicative or additive approaches for the definition of the 
regulator and of its parameters such as $b$. Regarding the regulator-dependence I note that the linearised RG flow equations 
can always be obtained analytically for the power-law type regulator. The full RG flow (with higher harmonics) requires a 
numerical treatment anyway (even for the Litim-type regulator) and produces us a complete picture of the phase diagram.

Analytic solutions are always available for the power-law type regulator if one considers the approximated flow equation 
where the exact RG equation \eq{exact_u_rescaled} and \eq{exact_z_rescaled} are expanded in Taylor series with respect 
to $u_k$ around zero where the dimensionless couplings ${\tilde u}_k = k^{-d} u_k$, and ${\tilde z}_k = k^{2-d} \hat z_k$ are 
introduced. In the additive approach the leading order flow equations have the following forms for $d=1$ dimension \cite{d_dim_cg_sg}
\bea
\label{lin_d1_u}
(1+k \partial_k) {\tilde u}_k &=& \frac{1}{4 b \sin(\frac{\pi}{2b})} {\tilde z}^{\frac{1}{2b}-1}_k  {\tilde u}_k + \ord{{\tilde u}^2_k}, 
\\
\label{lin_d1_z}
(-1+k \partial_k) {\tilde z}_k &=& - \frac{c_1(b)}{4\pi}  {\tilde z}^{\frac{5}{2b}-2}_k {\tilde u}^2_k + \ord{{\tilde u}^3_k},
\eea
with $c_1(b) = \frac{5\pi(55+4b(5b-18))}{48 b^2 \sin[5\pi/(2b)]}$. Eqs.~\eq{lin_d1_u}, \eq{lin_d1_z} have a non-trivial fixed point at 
${\tilde z}_{\star} = [4 b \sin(\pi/(2b)]^{2b/(1-2b)}$, ${\tilde u}_{\star}^2 = (4\pi/c_1) {\tilde z}_{\star}^{3-5/(2b)}$. 
For $d=2$, leading order RG flow equations are \cite{d_dim_cg_sg}
\bea
\label{lin_d2_u}
(2+k \partial_k) {\tilde u}_k &=& \frac{1}{4 \pi} {\tilde z}^{-1}_k {\tilde u}_k + \ord{{\tilde u}^2_k} \\
\label{lin_d2_z}
k \partial_k {\tilde z}_k &=& - \frac{c_2(b)}{8\pi}  {\tilde z}^{\frac{2}{b}-2}_k {\tilde u}^2_k + \ord{{\tilde u}^3_k}
\eea
with $c_2(b) = \frac{2\pi(b-2)(b-1)}{3 b^2 \sin[2\pi/b]}$ and result in a KTB type (i.e. infinite order) phase transition with 
${\tilde z}_{\star} =1/(8\pi)$. Important to note that $c_2(b) > 0$ for $b>1$. Finally, for $d=3$, the leading order RG flow 
equations  are \cite{d_dim_cg_sg}
\bea
\label{lin_d3_u}
(3+k \partial_k) {\tilde u}_k &=& \frac{1}{8 \pi b \sin(\frac{\pi}{2b})}   {\tilde z}^{-\frac{1}{2b}-1}_k {\tilde u}_k + \ord{{\tilde u}^2_k} \\
\label{lin_d3_z}
(1+ k \partial_k) {\tilde z}_k &=& - \frac{c_3(b)}{8\pi^2}  {\tilde z}^{\frac{3}{2b}-2}_k {\tilde u}^2_k + \ord{{\tilde u}^3_k}
\eea
with $c_3(b) = \frac{\pi(3+4b(b-2))}{16 b^2 \sin[3\pi/(2b)]}$. Due to the tree-level scaling of $\tilde z_k$, the non-trivial fixed point appears 
for $d<2$ and disappears for $d>2$ in the RG flow. However, a "turning point" can be identified for $d>2$ where the irrelevant coupling 
$\tilde u_k$ turns to a relevant one. For $d=3$ the turning point is at ${\tilde z}_{\star} = [24 \pi b \sin(\pi/(2b)]^{-2b/(1+2b)}$.

In the multiplicative approach where the definition of the regulator $R_k$ includes $z_k$ beyond LPA, the linearized RG flow 
equations obtained for the dimensionless couplings are almost identical to those obtained by the additive case. The prefactors of
the r.h.s of the flow equations and the power of the Fourier amplitude $\tilde u$ are identical in the multiplicative and additive cases.
The difference is due to the power of the dimensionless wavefunction renormalization $\tilde z_k$. In the multiplicative case,
the r.h.s of the flow equations of the Fourier amplitude contain $\tilde z^{-1}_k$ and the flow equations of the wavefunction 
renormalization have $\tilde z^{-2}_k$ independently of choice of the dimension $d$ and the parameter $b$. Since the flow 
equations of the multiplicative and additive approaches should give the same phase structure, here I focus on the more
complex additive case \cite{d_dim_cg_sg}.

\begin{figure}
\begin{center}
\begin{minipage}{14cm}
\begin{center}
\includegraphics[width=0.5\linewidth]{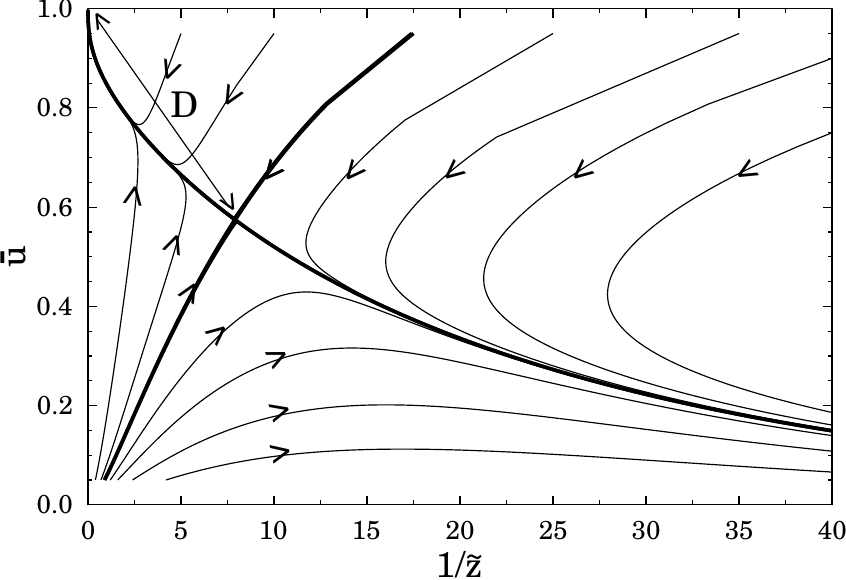}
\caption{
The exact phase diagram of the SG and the equivalent CG models for $d=1$ dimensions (similar RG flow can be drawn for $d<2$). 
Arrows indicate the direction of the flow \cite{trunc_frg_ssb}. 
} 
\label{d1_flow}
\end{center}
\end{minipage}
\end{center}
\end{figure}

\begin{figure}[ht]
\begin{center}
\begin{minipage}{14cm} 
\begin{center} 
\includegraphics[width=0.5\linewidth]{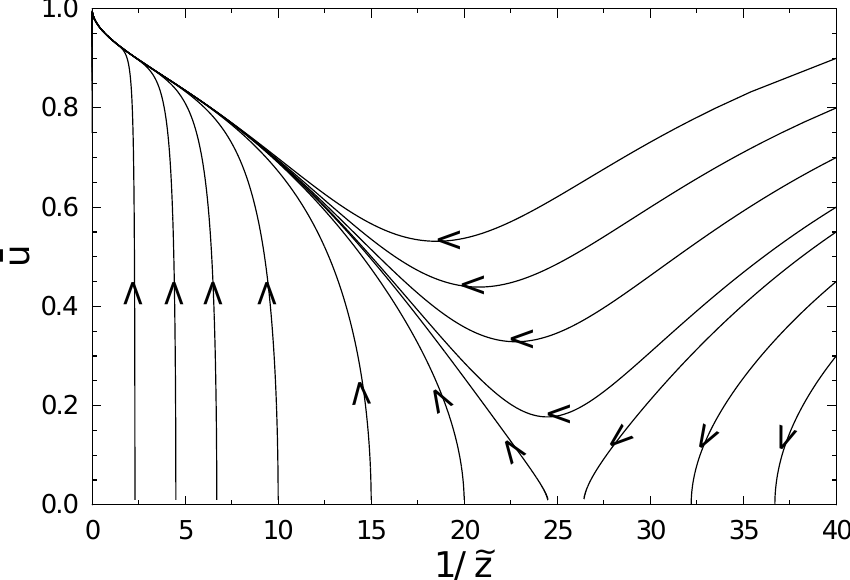}
\caption{
The exact phase diagram of the SG and the equivalent CG models for $d=2$ dimensions which shows the Kosterlitz-Thouless-Berezinski type 
phase transition \cite{d_dim_cg_sg}.
} 
\label{d2_flow}
\end{center}
\end{minipage}
\end{center}
\end{figure}

\begin{figure}
\begin{center}
\begin{minipage}{14cm} 
\begin{center}
\includegraphics[width=0.5\linewidth]{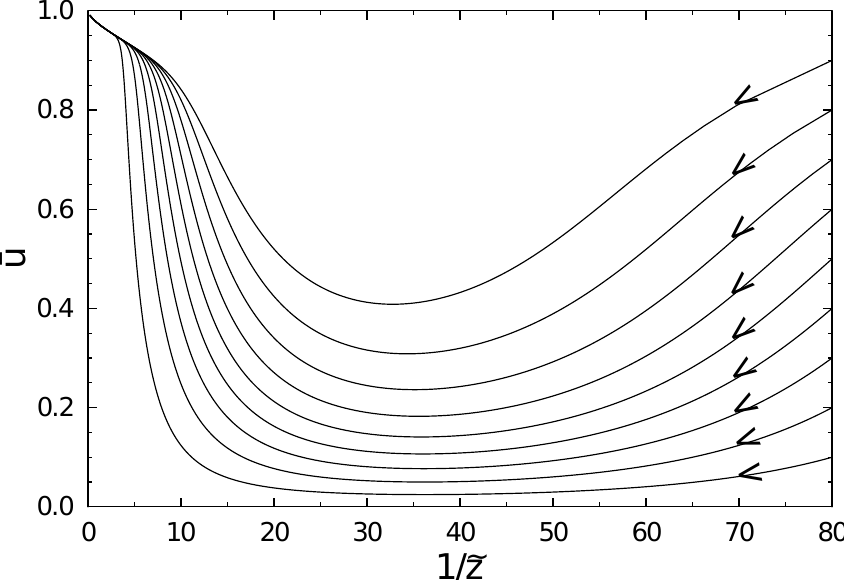}
\caption{
The exact phase diagram of the SG and the equivalent CG models for $d=3$ dimensions which indicates a single phase for $d>2$ \cite{d_dim_cg_sg}. 
} 
\label{d3_flow}
\end{center}
\end{minipage}
\end{center}
\end{figure}

In general, RG equations \eq{exact_u} and \eq{exact_z} (exact for a single Fourier mode) have to be solved numerically. An important 
feature of the exact RG flow is the emergence of a new low-energy/infrared (IR) fixed point related to the degeneracy of the blocked 
action. Namely, Eqs. \eq{exact_u}, \eq{exact_z} become singular at the momentum scale where $\bar{k} - k^{2-d} u_k = 0$ 
with $\bar{k} = \min_{p^2} P = b k^2 [{\tilde z}_k/(b-1)]^{1-1/b}$. Therefore, it is convenient to redefine the dimensionless coupling 
constant as $\bar{u}_k \equiv  k^{2-d} u_k/\bar{k} = k^2{\tilde u}/\bar{k}$ which tends to one in case of degeneracy. Exact RG equations 
\eq{exact_u}, \eq{exact_z} were solved for $b=2$ and flow diagrams are plotted in \fig{d1_flow} for $d=1$, in \fig{d2_flow} for $d=2$, 
and in \fig{d3_flow} for $d=3$ dimensions. 
%
%
%
%
%
%
The IR (symmetry breaking) fixed point ($\bar{u}_{\rm IR} = 1$, $1/\tilde z_{\rm IR} = 0$) which corresponds to degeneracy was found in 
any dimensions. Let me emphasize that only the exact RG flow with the inclusion of the wave function renormalization is suitable for the 
determination of the IR (symmetry breaking) fixed point since the perturbative (truncated) RG equations are non-singular. For $d=2$ 
dimensions the critical value $1/\tilde z_c = \beta_c^2 = 8\pi$ which separates the phases of the model (see \fig{d2_flow}) is found to be 
scheme-independent \cite{d_dim_cg_sg}. 

The $d=1$ case needs further improvement because in quantum mechanics spontaneous symmetry breaking is not allowed 
\cite{trunc_frg_ssb}.  Indeed, for the $d=1$ dimension, based on the RG flow equations \eq{exact_u_rescaled} and 
\eq{exact_z_rescaled}, a saddle point $\bar u_{\star}$, $1/\bar z_{\star}$ appears in the RG flow, see \fig{d1_flow} and thus 
the SG model seems to have two phases \cite{trunc_frg_ssb}. In fractal dimensions, $1<d<2$ the nontrivial saddle point appears 
in the RG flow, too \cite{trunc_frg_ssb}. However, there is an important difference between the cases of fractal dimensions and 
of the $d=1$ dimension; namely, the spontaneously broken phase should vanish for $d=1$ which indicates that the saddle point 
and the nontrivial  IR fixed point ($1/\bar z_{\mr{IR}} \equiv 0$, $\bar u_{\mr {IR}} \equiv 1$) should coincide. Thus, the distance 
between the nontrivial IR fixed point and the saddle point (see \fig{d1_flow}) \cite{trunc_frg_ssb},
\bea
\label{dist}
D \equiv \sqrt{(\bar u_{\mr {IR}} - \bar u_{\star})^2 +  (1/\bar z_{\mr{IR}} - 1/\bar z_{\star})^2}
= \sqrt{(1 - \bar u_{\star})^2 +  1/\bar z_{\star}^2}
\eea
can be used to optimize the scheme dependence of RG equations; i.e., the better the RG scheme the smaller the distance $D$ is. 
This strategy is used in Ref.~\cite{trunc_frg_ssb} for the very general form of the CSS regulator and its Litim limit was found to 
be the optimal choice in LPA'. The other attractive IR fixed point ($\bar u_{k\to 0} = 0$, $1/\bar z_{k\to 0} =\infty$) corresponds to 
the symmetric phase. Let me note, connection between spontaneous symmetry breaking and truncation of the FRG equation has
been studied for $O(N)$ models in Ref.\cite{trunc_frg_ssb}.

\subsubsection{Phase structure of the neutral CG in arbitrary dimension}
\label{sec_cg}
The CG model has been the subject of an intense study in last decades \cite{d_cg_general,d_cg,sg_cg,trunc_rg_sg,samuel} 
and there is a continuous interest in the use of the SG representation of CG systems \cite{sg_cg, trunc_rg_sg,samuel}.
Indeed, since the mapping between the CG and SG models holds in arbitrary dimension \cite{samuel} (and it is exact in case of 
point-like charges) the RG study of the d-dimensional SG model can be directly used to map out the phase structure of the 
CG model \cite{d_dim_cg_sg}. In the framework of the real (or coordinate) space RG approach one can use the dilute gas 
approximation for the CG model which is equivalent to the low fugacity, i.e., small Fourier amplitude limit of the SG model. In 
this RG approach the charges (vortices) are considered as rigid discs with finite diameter, so, this can be seen as sharp cutoff 
version performed in the coordinate space which corresponds to a smooth cutoff version in the momentum space. The 
approximated RG equations of the CG model in arbitrary dimension is given in \cite{d_cg} and reads as
\bea
\label{cg_rg}
\frac{dx}{dl} = -x(x y^2 + d - 2), \,\,\,
\frac{dy}{dl} = -y(x-d) 
\eea
with $\partial_l = -k \partial_k$, $y \sim {\tilde u}_k$ and $x \sim 1/{\tilde T} \sim 1/{\tilde z}_k$ where ${\tilde T}$ is the temperature 
and $y$ is the fugacity. Using these identities Eq. \eq{cg_rg} can be rewritten as
\begin{equation}
\label{cg_uz}
((d-2) + k\partial_k) {\tilde z}_k = - c_z {\tilde u}^2_k, \,\,\,
(d + k\partial_k) {\tilde u}_k =  c_u \frac{1}{{\tilde z}_k} {\tilde u}_k,
\end{equation}
with constants $c_u$, $c_z$ and they are found to be similar to the leading order RG flow equations obtained for the SG model, 
see Eqs.~\eq{lin_d1_u},\eq{lin_d1_z}, Eqs.~\eq{lin_d2_u},\eq{lin_d2_z} and Eqs.~\eq{lin_d3_u},\eq{lin_d2_z}. For example,
the non-trivial fixed point of the 1-dimensional SG model can be identified in the flow generated by \eq{cg_uz}, too. 

It is clear that in $d=2$ dimensions, the SG flow equations of the additive case \eq{lin_d2_u} and \eq{lin_d2_z} in 
the limit $b\to 1$ have identical functional form to \eq{cg_uz}. Since the critical value $1/\hat z_c = 8\pi$ is independent of
the actual choice of the regulator, one has to find $c_u =1/(4\pi)$. By the rescaling of the Fourier amplitude, the value of 
the other constant $c_z$ can be chosen to be identical to $c(b=1)/(8\pi) = 1/(24\pi)$ which results in exactly identical 
flow equations to the additive power-law case with $b=1$. Indeed, the power-law regulator is a smooth cutoff in the 
momentum scape RG and this is found to be identical to the sharp-cutoff of the real space RG approach as expected  
\cite{d_dim_cg_sg,perturb_nonperturb}.

In arbitrary dimension one has to take multiplicative case or the sharp cutoff limit ($b\to \infty$) of the additive case  
in order to find agreement with the second equation of \eq{cg_uz} where the leading order flow equation for the Fourier 
amplitude is $(d + k\partial_k) {\tilde u}_k = \Omega_d {\tilde u}_{k}/({\tilde z}_{k}2(2\pi)^d)$. However, to recover the 
first equation of \eq{cg_uz}, one has to choose a finite value for the parameter $b$ and this is possible only for the additive 
case \cite{d_dim_cg_sg,perturb_nonperturb}.

The exact RG flow signals the existence of the high temperature ($\bar{u}_{\star} = 1$, $1/{\tilde z}_{\star} =0$) and the show
the absence of new further non-trivial fixed points. Since the mapping between the SG and CG models is exact for point-like 
charges the exact RG flow indicates a single phase for the CG for $d>2$.

\subsubsection{Checking the results}
\label{sec_check}
RG equations can be obtained either directly to the SG model or indirectly to its equivalent CG and XY spin model representations.
As I argued, the mapping between the CG and SG models holds in arbitrary dimension \cite{samuel} (and it is exact in case of 
point-like charges). Thus, the RG study of the SG model can be directly used to map out the phase structure of the CG model
and vice versa. 


Let me first rewrite the leading order RG flow equations \eq{lin_d1_u}, \eq{lin_d1_z}, \eq{lin_d2_u}, \eq{lin_d2_z} and \eq{lin_d3_u}, 
\eq{lin_d3_z} in a single form valid in arbitrary dimensions (for the additive definition of the power-law regulator) \cite{d_dim_cg_sg}
\bea
(d + k \partial_k) \tilde u_k = A_{b,d} \,\, \tilde z_k^{\frac{(2-d)-2b}{2b}} \, \tilde u_k  + \ord{{\tilde u}^2_k} \\
((d-2) + k \partial_k) \tilde z_k = - B_{b,d} \,\, \tilde z_k^{\frac{(6-d)-4b}{2b}} \, \tilde u_k^2  + \ord{{\tilde u}^3_k}
\eea
where $A_{b,d}$ and $B_{b,d}$ are constants depending on the dimension $d$ and the regulator parameter $b$. Let me use the 
frequency instead of the wave function renormalization ($\tilde \beta^2 = 1/\tilde z$), where the additive case reads as \cite{d_dim_cg_sg}
\bea
\label{d_lin_u_b}
k\partial_k \tilde u_k &=& \left[ A_{b,d} \, (\tilde \beta_k^2)^{\frac{2b-(2-d)}{2b}} -d\right] \tilde u  \\
\label{d_lin_z_b}
k\partial_k \tilde \beta_k^2 &=&  \tilde \beta_k^2 \left[(d-2)  + B_{b,d} \, \tilde u_k^2 (\tilde \beta_k^2)^{\frac{6b- (6-d)}{2b}} \right].
\eea
From Eqs.~\eq{d_lin_u_b} and \eq{d_lin_z_b} one can take the limit sharp cutoff limit $b \to \infty$ and the additive 
and multiplicative cases \eq{regulator_multiplicative_additive} can be compared to each other
\bea
\label{d_lin_u_z}
{\rm additive, b\to \infty:} \hskip 1.0cm  k\partial_k \tilde u_k &=& \left[ A_{\infty,d} \, \tilde \beta_k^2 -d\right] \tilde u,
\hskip 0.5cm k\partial_k \tilde \beta_k^2 = \tilde \beta_k^2 \left[(d-2)  + B_{\infty,d} \, \tilde u_k^2 \tilde \beta_k^6 \right]. \\
\label{multi_d_lin_u_z}
{\rm multiplicative:} \hskip 1.0cm  k\partial_k \tilde u_k &=& \left[ A_{b,d} \, \tilde \beta_k^2 -d\right] \tilde u,
\hskip 0.5cm k\partial_k \tilde \beta_k^2 = \tilde \beta_k^2 \left[(d-2)  + B_{b,d} \, \tilde u_k^2 \tilde \beta_k^6 \right]. 
\eea
which have the same functional but the coefficients are different. For the multiplicative case these coefficients are 
well-defined (and depend on the parameter $b$ and $d$) but for the additive case the coefficient $B_{\infty,d}$ cannot 
be defined unambigously, since the sharp cutoff confronts to the derivative expansion.

Let me first compare Eqs. \eq{d_lin_u_z} and \eq{multi_d_lin_u_z} to the RG equations (3.2.8) and (3.2.9) of \cite{barkhudarov} 
which is obtained in the dilute gas approximation and reads
\bea
\label{barkhudarov_u_z}
k\partial_k \tilde u_k = \left[ \frac{K_d}{2} \, \tilde \beta_k^2 -d\right] \tilde u,  \hskip 0.5cm
k\partial_k \tilde \beta_k^2 = \tilde \beta_k^2 \left[(d-2)  + \left(\frac{I_1 K_d}{2} +B\right) \, \frac{\tilde u_k^2}{4} \tilde \beta_k^6 \right].
\eea
by using the following identifications $2z \equiv \tilde u$, $\alpha \equiv \beta$ and $\partial_l \equiv -k\partial_k$ where 
$K_d$, $I_1$ and $B$ are constants. It is clearly demonstrated that Eqs.~\eq{d_lin_u_z} and \eq{multi_d_lin_u_z} are 
identical to \eq{barkhudarov_u_z} up to some constant but the coefficient $B_{\infty,d}$ of the 
additive case \eq{d_lin_u_z} cannot be defined unambigously. So, the multiplicative power-law gives better result then 
the additive one and again one can conclude that the sharp-cutoff real space RG corresponds to a smooth cutoff 
regulator of the momentum RG \cite{d_dim_cg_sg,perturb_nonperturb}.

As a next step, let me consider the flow equations above (45) in \cite{malard} which are obtained directly for the SG model 
in $d=2$ dimensions using the Wilson-Kadanoff blocking relation up to leading order terms and reads as
\bea
\label{malard_u}
k\partial_k \tilde u_k &=& 
\left(\frac{\tilde \beta_k^2}{4\pi} -2\right) \tilde u  \\
\label{malard_z}
k\partial_k \tilde \beta_k^2 &=& 
\frac{3 \tilde \beta_k^6 \tilde u_k^2}{4 \pi \Lambda^3}
\eea
where the identifications $g \equiv \tilde u$ and $\partial_l \equiv -k\partial_k$ are used. One finds agreement between 
Eqs. \eq{d_lin_u_b} \eq{d_lin_z_b} and Eqs. \eq{malard_u} \eq{malard_z} since $A_{b,2} = 1/(4\pi)$ and $b=2$ is chosen  
\cite{d_dim_cg_sg,perturb_nonperturb}.

However, in \cite{malard} the same non-perturbative (Wilson-Kadanoff) RG method was used, so, all what one can conclude 
is that the choice for the regulator functions is identified. Thus, if one wants to find connections between renormalization 
schemes and regulators a better choice is Ref.~\cite{yanagisawa} because there one finds a standard perturbative RG approach 
for the SG model with the following perturbative RG flow equations, see Eqs.~(159) and (160) in \cite{yanagisawa} 
\begin{equation}
k \partial_k {\tilde u_k} = \tilde u_k \left(\frac{\beta_k^2}{4\pi} -2\right) -  \tilde u_k^3 \frac{\beta_k^4}{32\pi}, \hskip 0.5cm
k \partial_k {\beta_k^2} = \tilde u_k^2 \frac{\beta_k^6}{32\pi}, 
\end{equation}
where $\tilde \alpha_k = \tilde u_k \beta_k^2$ and $t_k = \beta_k^2$.
These are identical (keeping only the leading order terms) to the additive power-law flow equations Eqs. \eq{d_lin_u_b}, 
\eq{d_lin_z_b} with $b=2$. Of course, one can use again a scheme transformation to relate the FRG flow equations with 
arbitrary choice of the regulator to the perturbative RG flow equations. However, in this case the transformation is not trivial 
since one has to rescale the Fourier amplitude by the frequency, so, practically one should consider different models to be able 
to relate the FRG and perturbative RG $\beta$ functions. It is more reasonable to fix the model and look for a particular choice 
of the regulator by which the FRG flow equations reproduce the functional form of the perturbative RG $\beta$ functions. 
Based on this logic, the additive power-law flow equations Eqs. \eq{d_lin_u_b}, \eq{d_lin_z_b} with $b=2$ are the best choice
 \cite{perturb_nonperturb}.

\subsubsection{Isotropic classical XY spin model in $d=3$}
\label{sec_xy}
The partition function of the d-dimensional isotropic classical XY spin model can be expressed in terms of topological excitations 
of the original degrees of freedom. For $d=2$ dimensions, the dual theory is the vortex gas which is known to belong to the class 
of universality of the neutral CG \cite{nienhuis,huang,lattice_cg}. Two-dimensional generalized models are well known where both 
the CG and the vortex gas are included as particular limiting cases \cite{nienhuis,huang,lattice_cg} and are self-dual under the 
duality transformation. For $d=3$, the dual theory is the gas of interacting vortex loops \cite{nelson,shenoy} (i.e. the lattice CG 
\cite{lattice_cg}). Corresponding flow equations have been derived for the parameters $K$ (i.e. the coupling between the spins) 
and $y$ (i.e. the fugacity of the vortex loops) by real-space RG method ($a \sim 1/k$ where $a$ is the running cutoff in the 
coordinate space while $k$ is the running momentum cutoff) in the limit of low fugacity \cite{nelson,shenoy}, 
\begin{eqnarray}
\label{xy_rg}
a\partial_a K = K-  \frac{4\pi^3}3 K^2 y^2,~~~~
a\partial_a y = \left( 6- \pi^2 K L \right) y,
\end{eqnarray}
where $L$ approaches a constant in the IR limit ($L\to 1$) \cite{nelson}, or it is weakly divergent ($L \to  \ln(a/a_c ) + 1$) 
\cite{shenoy}. Since $a\partial_a = - k\partial_k$ and by using the identities $y \equiv \tilde u$, $K\equiv 1/{\tilde z}$, RG 
equations of \eq{xy_rg} are rewritten as  \cite{d_dim_cg_sg}.
\begin{eqnarray}
\label{xy_uz}
k\partial_k {\tilde z}_k = {\tilde z}_k -  \frac{4\pi^3}3 {\tilde u}_k^2, \,\,\,\,
k\partial_k {\tilde u}_k = 2 \left(\frac{1}{{\tilde z}_k} \frac{\pi^2 L}{2} - 3 \right) {\tilde u}_k,
\end{eqnarray}
which can be compared to the linearized RG obtained for the SG \eq{lin_d3_u}, \eq{lin_d3_z} and the CG \eq{cg_uz} models in 
$d=3$ dimensions. The only qualitative disagreement is the sign of the tree-level scaling term of ${\tilde z}_k$ but it has important 
consequences  since the RG flow of the vortex-loop gas has a non-trivial fixed point which is absent in case of the 3-dimensional 
SG and CG models. Therefore, it demonstrates that the vortex-loop gas has a different scaling behaviour, thus it belongs to a class 
of universality different from that of the SG and CG models for $d\neq 2$. For $d=2$, the couplings $K, {\tilde z}$ have no tree-level 
scaling thus SG, CG, XY models are in the same universality class. Let me emphasize that RG equations are compared at the 
linearized level, however the exact RG study of the SG and CG models is required since it shows the absence of new non-trivial 
fixed points, thus there is no room to find a mapping between the parameters of the vortex-loop gas and the 3-dimensional CG 
which could produce the same phase structure  \cite{d_dim_cg_sg}.

\subsubsection{Central charges of the SG model in $d=2$}
\label{sec_central_charges_sg}
\begin{figure}[ht]
\begin{center}
\begin{minipage}{14cm} 
\begin{center} 
\includegraphics[width=0.5\textwidth]{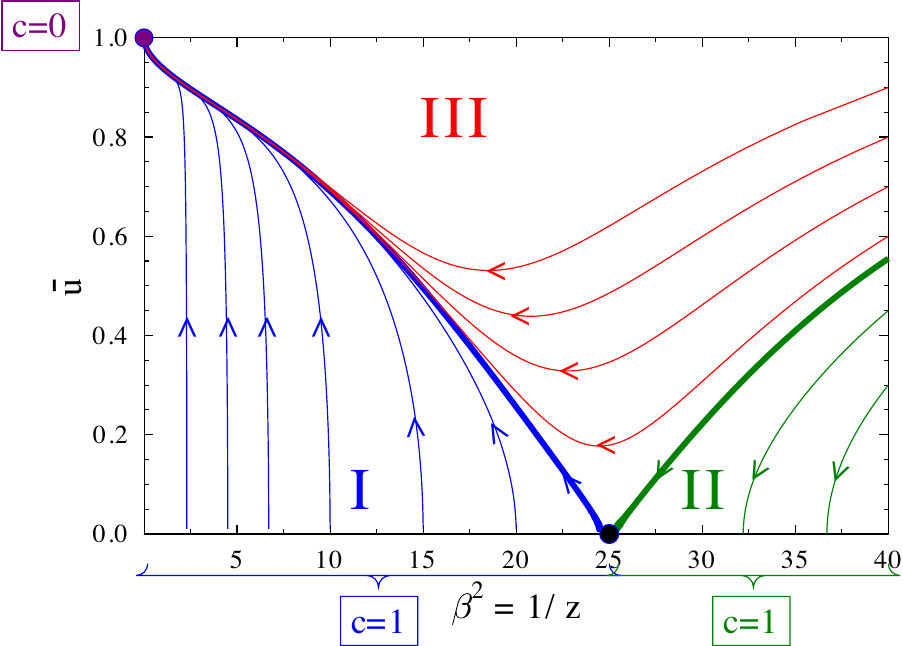}
\caption{
The flow diagram of the SG model in the scale-dependent frequency approximation. The phase space is divided into three 
regions  \cite{c_func_npb}. In region $I$ we have a line of UV repulsive Gaussian fixed points ($\bar u=0,\beta^2<8\pi$). 
Every trajectory starting in the vicinity of this line ends in an IR attractive fixed point (purple full circle, $\bar u =1,\beta^2 =0$). 
The $\Delta c$ observed along the trajectories of this region should be equal to $1$. Region $II$ contains a line of IR attractive 
Gaussian fixed points ($\bar u =0,\beta^2 >8\pi,$) which are the end points of trajectories starting at $\beta^2 \approx\infty$ 
below the thick green line, i.e. the separatrix. Region $III$ contains those trajectories starting at $\beta^2 \approx\infty$ which 
end in the IR attractive fixed point (purple full circle).}
\label{fig_sg_central_charges}
\end{center}
\end{minipage}
\end{center}
\end{figure}

Let me finish the RG study of the SG model at LPA' by the discussion of its conformal properties and their connection to RG 
flow equations \cite{c_func_npb}. In $d=2$ dimensions, by using the mass cutoff, i.e. power-law type regulator with $b=1$,  
the momentum integrals of  \eq{exact_u_rescaled} and \eq{exact_z_rescaled} can be performed and the RG equations 
reads as \cite{c_func_npb}, 
\bea
\label{sg_single_b1_exact}
(2+k\partial_k)\tu_k = \frac{1}{2\pi z_k \tu_k}  \left[1 -  \sqrt{1 - \tu_k^2} \right], 
\hskip 1cm
k\partial_k z_k = -\frac{1}{24\pi} \frac{\tu_k^2}{[1 - \tu_k^2]^\frac{3}{2}}
\eea
with the dimensionless coupling $\tu = k^{-2} u$. The phase diagram obtained at this approximation level is sketched in 
\fig{fig_sg_central_charges} and obtained by power-law type regulator with $b=2$, where one evidences three different 
regions, \cite{c_func_npb}.
%
%

In Ref. \cite{c_func} an explicit expression for the flow equation of the $c$-function in the LPA scheme has been derived with the 
mass cutoff
\bea
\label{c_function_formula}
k\partial_k c_k = \frac{[k\partial_k \tilde V''_k(\varphi_{0,k})]^2}{[1+ \tilde V''_k(\varphi_{0,k})]^3},
\eea
with the dimensionless blocked potential $\tilde V_k(\varphi)$ which is evaluated at its  running minimum $\varphi=\varphi_{0,k}$ 
(i.e. the solution of $\tilde V'_k(\varphi) = 0$). Based on \eq{c_function_formula} a detailed study of the c-function of the SG model 
in the framework of FRG method is discussed in \cite{c_func_npb}. 
The $\Delta c$ is strictly well defined only in region $I$, where I start from a Gaussian fixed point $c_{UV}=1$ and I end up 
on a massive IR fixed point $c_{IR}=0$. The massive IR fixed point related to the degeneracy of the blocked action is an important 
feature of the exact RG flow. In region $II$ the trajectories end in the Gaussian fixed points $c=1$ but they are coming from infinity 
where actually no fixed point is present. Thus, $\Delta c$ is not defined in this region. Region $III$ contains those trajectories which 
start at $\beta=\infty$ but end in the IR massive fixed point at $c=0$. Even in this case the $\Delta c$ is not well defined.

\subsection{The ShG model in $d=2$}
In this subsection I consider the phase structure and conformal properties of the ShG model in $d=2$ dimensions by using 
the FRG method in LPA' \cite{sng_shg_criticality}.  It is important to note that \eq{shg} has a $Z_2$ symmetry, and that the ShG 
model is not periodic. Therefore, in order to study the RG flow of the ShG model and to map out its phase structure one can use 
the Taylor-expanded form of Eq.~\eq{shg}
\bea
\label{shg_expand}
\tilde V_k(\varphi) = \tilde u_k  \left [1+ \frac{1}{2} \beta^2 \varphi^2 + \frac{1}{4!}\beta^4\varphi^4 + ... \right] 
= \sum_{n=0}^{\infty} \frac{1}{(2n)!}  g_{2n} \varphi^{2n}, \hskip 0.5cm g_{2n} = \tilde u_k \beta^{2n}.
\eea
Thus, the ShG model can be considered as an Ising-type model but with restricted initial  values for the couplings. The key point 
is that with ShG-type initial values the RG flow {\em always} starts from the symmetric phase, see \fig{ising_fig}, so, the ShG model 
has a single phase with $\Delta c =1$.

\begin{figure}[ht]
\begin{center}
\begin{minipage}{14cm} 
\begin{center} 
\epsfig{file=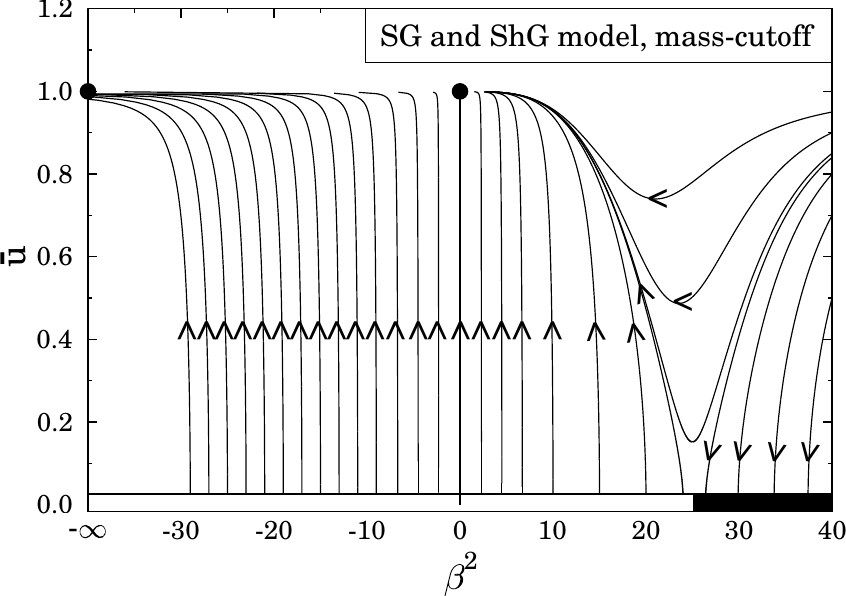,width=7.0 cm}
\caption{
\label{fig_sg_shg_together}
Phase structure of the SG model for regions of positive and negative $\beta^2$, i.e., the RG flow 
diagram of the SG and ShG models are merged into a single one \cite{sng_shg_criticality}. Black circles 
denote the IR attractive fixed points.} 
\end{center}
\end{minipage}
\end{center}
\end{figure}

The phase structure of the ShG model can also be mapped out by using analytic continuation. The simplest way of doing that 
if one replaces the frequency of the SG model by an imaginary one directly which leads to the following  RG flow equations
\cite{sng_shg_criticality}
\bea
\label{shg_flowa}
(2+k\partial_k) \tilde u_k &=& -\frac{\beta^2}{2\pi\tilde u_k} \left[ 1 - \sqrt{1-\tilde u_k^2} \right] \\
\label{shg_flowb}
k\partial_k\beta_k^2 &=& -\frac{1}{24\pi}\frac{\beta_k^4\tilde u_k^2}{[1-\tilde u_k^2]^\frac{3}{2}}.
\eea
Important to note that the RG flow equations of the SG model contains $\beta^2$ and $\beta^4$. 
This means that one can apply the following replacement $\beta^2 \to -\beta^2$ in the flow equations 
of the SG theory in order to obtain the flow equations for the ShG model. Indeed, the flow diagram of the 
ShG can be represented by extending the SG flow diagram for negative values of the frequency $\beta^2$, 
see \fig{fig_sg_shg_together}, which can be compared to figure 1 of Ref.~\cite{malard}. 
%
%
There is a disagreement between the two figures, namely in \cite{malard} the RG trajectories of the negative 
$\beta^2$ regime run into the IR (symmetry breaking) fixed point of the SG model which signals the presence of 
spontaneous symmetry breaking (SSB).  At variance, we argued here that the ShG model has no SSB, 
since it has a single phase which is the symmetric one. Moreover, the flow diagram plotted in figure 1 of \cite{malard}
suggests that the negative and positive $\beta^2$ regions are basically reflected to each other, implying in turn the 
reflection of the critical value of the frequency ($\beta_c^2 = 8 \pi$) too. However, it was also shown that no such 
critical frequency exists for the ShG model i.e., the negative $\beta^2$ case of the SG theory \cite{sng_shg_criticality}. 
Therefore, I conclude that figure 1 of \cite{malard} is misleading.

\subsection{The SnG model in $d=2$}
\begin{figure}[ht]
\begin{center}
\begin{minipage}{14cm} 
\begin{center} 
\epsfig{file=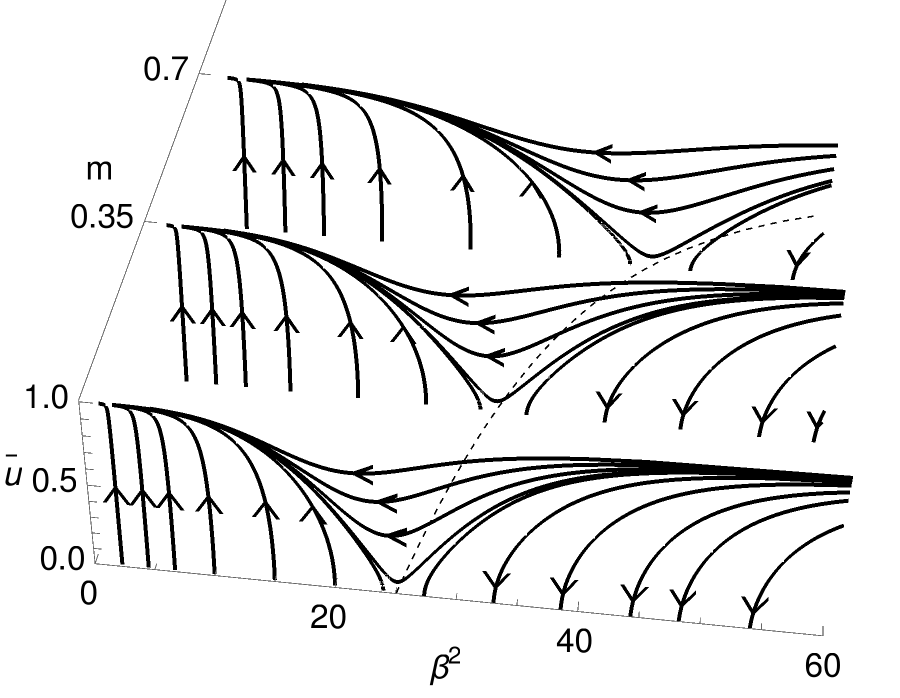,width=8.0 cm}
\caption{
\label{fig_sng_general}
Phase structure of the SnG model for $m=0, 0.35, 0.7$ \cite{sng_shg_criticality}. The dashed line indicates the critical 
frequency $\beta_c^2(m)$ of the BKT phase transition.
} 
\end{center}
\end{minipage}
\end{center}
\end{figure}

I am now in position to perform the functional RG study of the SnG model \cite{sng_shg_criticality}. According to the 
previous discussion, it is based on the Fourier decomposition where the frequency $b^2$ of the fundamental mode plays 
a crucial role in the determination of the phase structure. Thus, beyond LPA, the SnG model can be treated the way as the 
SG model, so the RG equation has to be solved over the functional subspace spanned by the following ansatz \cite{sng_shg_criticality}
\beq
\Gamma_k = \int d^2x \left[\frac{1}{2} z_k (\partial_\mu\varphi_x)^2+V_k(\varphi_x)\right],
\hskip 1cm
V_k(\varphi) =  - \sum_{n=1}^\infty u_n(k) \cos(n\,\varphi),
\eeq
where the local potential contains infinitely many Fourier modes and I use the notation \cite{sng_shg_criticality}
\beq
\label{identifications_bis}
z \equiv \frac{1}{b^2} = \frac{\left[{}_2F_1\left(\hf,\hf,1,m\right)\right]^2}{\beta^2}   
\eeq
via the rescaling of the field $\varphi \to \varphi/b$ in \eq{sn3} and $z_k$ again stands for the field-independent wave-function 
renormalization. It is important to note that $m$ remains a non-scaling parameter even beyond LPA. By using the mass cutoff, 
i.e., the power-law type regulator with $b=1$, the RG equations for the couplings of the SnG reads as \cite{sng_shg_criticality}, 
\bea
\label{single_b1_exact_sn}
(2+k\partial_k)\tu_k = \frac{1}{2\pi z_k \tu_k}  \left[1 -  \sqrt{1 - \tu_k^2} \right],
\hskip 1cm
k\partial_k z_k = -\frac{1}{24\pi} \frac{\tu_k^2}{[1 - \tu_k^2]^\frac{3}{2}}
\eea
with the dimensionless coupling $\tu = k^{-2} u$ which is identical to the flow equations of the SG model but with the different 
definition for $z$. In order to compare the flow diagrams of the SnG and SG models it is convenient to use the squared frequency 
$\beta^2$ instead of the wave function renormalization $z$. Then, the flow diagram of the SnG model obtained in the single-Fourier 
approximation beyond LPA is shown in \fig{fig_sng_general}.
%
%
%

I finally comment on the limit $m\to 1$ of the SnG model \cite{sng_shg_criticality}. I showed that the SnG model, being 
periodic, has a BKT transition in all points but for $m=1$ where it reduces to the ShG model. Therefore, let me discuss whether 
the limit $m\to 1$ is analytic or not. Two facts that would support the analytic behaviour are following \cite{sng_shg_criticality}: 
(i) the ShG as well as the SnG model with $m=1$ show a single phase; 
(ii) this phase is the high-temperature one, where the Fourier amplitude is relevant. However, in favour of the fact that the limit 
$m\to 1$ is not analytic one can argue that 
(i) the frequency is relevant in the ShG model, but irrelevant in the $m\to 1$ limit; and 
(ii) the single phase of the ShG model is the symmetric one, but the $m\to 1$ limit suggests SSB.
In order to clearly make a conclusion on the subtleties of the $m \to 1$ limit,  one has to show a physical quantity which has 
different value at the two cases. To this purpose I propose the susceptibility of the topological charge
\begin{eqnarray}
\chi=\langle Q^2\rangle-\langle Q\rangle^2
\end{eqnarray}
where $Q$ is the winding number, see \cite{sg1}. This serves as a disorder parameter, since the topological susceptibility 
is vanishing whenever the Fourier amplitude is zero. This quantity can be shown to be non-zero in the limit $m\to 1$ of the SnG 
model, but vanishing for the ShG theory. Therefore, I conclude that the limit $m\to 1$ is non analytic.

\subsection{The MSG model in $d=2$}  
\label{sec_msg_beyond_lpa_d2}
Let me study the MSG model beyond LPA where I use the following ansatz \cite{msg_beyond_lpa}
\beq
\label{eaans}
\Gamma_k = \int_x\left[\frac{1}{2} z(k) (\partial_\mu\theta)^2+V_k(\theta)\right],
\hskip 0.7cm
V_k(\theta) =  \hf {\bf M}^2(k) \,\, \theta^2 + u(k) \cos(\theta),
\hskip 0.7cm
{\bf  M}^2 \equiv  \frac{M^2}{\beta^2},
\eeq
where the field $\theta = \beta\varphi$ is rescaled in \eq{msg} and $z(k)$  stands for the field-independent wave-function 
renormalization. The flow equations for the MSG model are identical to those obtained for the rescaled SG model (for $d=2$),
i.e., \eq{exact_u_rescaled} and \eq{exact_z_rescaled} with the only modification, $\hat P = \hat z(k) p^2+{\bf M}^2 + \hat R_k$ 
and with $\partial_k {\bf M} =0$. By using the power-law type regulator function with $b=1$, the RG flow equations for MSG model 
reads as \cite{msg_beyond_lpa}, 
\begin{gather}
\label{single_b1_exact}
(2+k\partial_k)\tu = \frac{1}{2\pi z \tu}  \left[1+{\tilde{\bf M}}^2 - \sqrt{(1+{\tilde{\bf M}}^2)^2 - \tu^2} \right], 
\nn k\partial_kz = -\frac{1}{24\pi} \frac{\tu^2}{[(1+{\tilde{\bf M}}^2)^2 - \tu^2]^\frac{3}{2}}, \hskip 0.5cm
(2+k\partial_k)  {\tilde{\bf M}}^2 = 0,
\end{gather}
with dimensionless couplings $\tu = k^{-2} u$, ${\tilde{\bf M}}^2 = k^{-2} {\bf M}^2$. In the massless limit ($\tilde{\bf M} \to 0$),
Eqs.~\eq{single_b1_exact} reduce to those derived for the SG model \eq{sg_single_b1_exact}.

For nonvanishing mass ($\tilde{\bf M} \neq 0$), the linearized form of Eq. \eq{single_b1_exact} is equivalent to the 
perturbative RG equations of \cite{IcMu1994,PiVa2000}. However, the perturbative RG flow produces arbitrary large ratio 
$u/M^2 = \tu/{\tilde M^2}$ depending on the initial conditions (there is no upper bound), hence no critical value can be 
determined. Consequently, the perturbative RG flow is not suitable for the prediction of the Ising-type phase transition 
of the MSG  model \cite{msg_beyond_lpa}. 

\begin{figure}[ht]
\begin{center}
\begin{minipage}{14cm} 
\begin{center} 
\epsfig{file=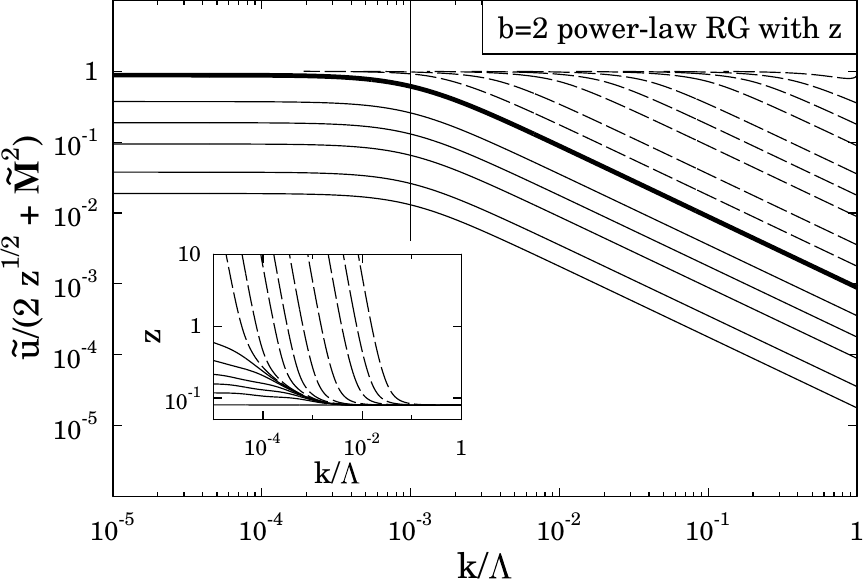,width=8.0 cm}
\caption{
\label{z_b2_phase}
RG trajectories are obtained for the power-law regulator with $b=2$ for the MSG model at LPA' \cite{msg_beyond_lpa}. 
Dashed lines correspond to RG trajectories of the broken symmetric phase. Vertical line shows the dimensionful mass scale 
which remains unchanged under RG transformations. The inset shows the scaling of the wave-function renormalization in 
the two phases. 
} 
\end{center}
\end{minipage}
\end{center}
\end{figure}

So, let me first consider the exact RG flow equations for the MSG model in the mass cutoff scheme, (i.e., for the power-law 
regulator with $b=1$) where RG flow equations are given by Eq. \eq{single_b1_exact}. SI appears in the RG flow in the symmetry
broken phase, i.e. the RG equation becomes singular in the IR limit and the flow stops at some finite momentum scale. In order 
to eliminate (or suppress) the appearance of SI, one has to increase the convergence properties of the RG equations which can 
be done by choosing $b>1$ for the power-law regulator. In this case the (exact) RG flow equations have no analytic form and 
they are solved numerically (see \fig{z_b2_phase}). Independently of the actual value of $b$,  the potential was found to become 
degenerate in the broken symmetric phase and the RG flow is determined by the degeneracy condition \cite{msg_beyond_lpa}
\bea
c(b) z^{1-1/b} - {\tilde u} + \tilde {\bf M}^2 = 0
\eea
where $c(b) = b/(b-1)^{1-1/b}$. Therefore, in the IR limit the ratio \cite{msg_beyond_lpa}
\bea
\label{ratio_z}
r_{b}(k)  =  \frac{\tilde u}{c(b) z^{1-1/b} + \tilde {\bf M}^2}
\eea
tends to one (i.e. $r_{b}(k\to 0) = 1$) in the broken phase (see the dashed lines  in \fig{z_b2_phase} for $b=2$). Therefore, the ratio 
becomes universal in the broken phase. In the symmetric phase it tends to a constant IR value depending on the initial conditions. 
The critical ratio $r_{b}^{c}(k)$ which separates the phases of the single-frequency MSG model is represented by the thick solid line 
in \fig{z_b2_phase} \cite{msg_beyond_lpa}.
%
%

Let me note that the RG flow always stops at a finite momentum scale in the broken phase independently of $b$ but a better 
convergence is obtained for $b>1$ \cite{msg_beyond_lpa}. In general, the single-mode approximation at LPA is "improved"  
by the inclusion of the wave-function renormalization. For example, the critical exponent $\nu$ of the MSG model can be 
obtained in the framework of the power-law RG with $b>1$ if $z(k)$ is kept scale-dependent \cite{msg_beyond_lpa}. It is 
known \cite{dmrg_critical} that the MSG model belongs to the two-dimensional Ising universality class, thus the correlation 
length is a power-law function of the reduced temperature $\xi \sim t^{-\nu}$ with $\nu=1$. Indeed, if one defines 
\cite{msg_beyond_lpa} the correlation length in the symmetric (disordered) phase by the constant IR values of the ratio, 
$\xi \sim [1- r_{b}(k\to 0)]^{-1}$ and the reduced temperature is given by the initial UV ($k=\Lambda$) values, 
$t = [r_{b}(\Lambda)^{-1} - r_{b}^{c}(\Lambda)^{-1}]/ r_{b}^{c}(\Lambda)^{-1}$ then $\nu = 1$ is obtained (see solid lines in 
\fig{z_b2_phase} for $b=2$). Let me note that the correlation length can be defined as $\xi \sim ({\bf M} - k_{c})^{-1}$ in the 
broken phase where $k_{c}$ represents the momentum scale at which the ratio \eq{ratio_z} becomes constant during the 
RG flow. If the reduced temperature is $t = [r_{b}(\Lambda) - r_{b}^{c}(\Lambda)]/ r_{b}^{c}(\Lambda)$ then one obtains 
again the power-law behavior with $\nu =1$. Consequently, the RG equations derived for the single-frequency MSG model 
beyond LPA are sufficient to indicate that the model undergoes a second order Ising-type phase transition \cite{msg_beyond_lpa}.

Let me consider the RG evolution of the wave-function renormalization which is equivalent to the inverse frequency, i.e. 
$z(k) \equiv 1/\beta^2(k)$. In the symmetric phase $z(k)$ becomes a constant in the IR limit depending on the initial conditions 
(see the solid lines in the inset of \fig{z_b2_phase}). In the broken phase, however $z(k)$ runs into infinity for $k \to 0$ 
(see dashed lines in the inset of \fig{z_b2_phase}), i.e. it has a universal behavior in the broken phase thus $\beta(k)$ tends to zero. 
Therefore, if one assumes that bosonization identifications between the parameters of the fermionic and the corresponding bosonic 
theory hold also for the blocked action then my result has a drawback on bosonization, namely it indicates the necessity to construct 
the fermionic counterpart of the MSG model for $\beta^2 \neq 4\pi$ \cite{msg_beyond_lpa}.

\newpage

\plainsection{Summary}
\label{sec_sum}

The renormalization of sine--Gordon (SG) type models represents a challenge in quantum field theory since one 
has to use a method which retains the symmetry (periodicity) of the system. Consequently, the usual perturbative 
treatment which is based on the Taylor expansion of the potential does not work for SG type models, at least in 
$d>2$ dimensions. The Functional Renormalization Group (FRG) approach is one of the examples which is suitable 
to perform the renormalization of such models non-perturbatively which was discussed in this lecture note.

The goal was to determine the low-energy behaviour and conformal properties of various 2-dimensional SG 
type field theoretical models including the massive sine-Gordon (MSG) and layered sine-Gordon (LSG) models  
which are bosonised version of the multi-flavor QED$_2$ and the multi-color QCD$_2$ and to construct an 
LSG type model which can be used to describe the vortex behavior of layered superconductors and study the 
vortex dynamics by the FRG study of this LSG theory. These investigations were done by the FRG method.

It is a natural question to ask whether one can find any role of SG type models in higher dimensions. The answer 
can be found if one looks for special cases where scalar fields have applications such as Branon, Inflaton, Higgs and 
Axion physics. The FRG study of SG type models thus have important applications in higher dimensions which 
was shown in the lecture note.

Finally, one has to mention that the FRG method is designed to perform renormalization non-perturbatively, however, 
it has its limitation, too. Approximations are required to solve this partial integro-differential equation and the solution 
of the approximated FRG equation depends on the choice of the regulator function which requires optimisation. 
These technical issues were also discussed here.


\end{document}